\documentclass[12pt]{article}
\usepackage[T1]{fontenc}
\usepackage[utf8]{inputenc}
\usepackage{lmodern,amsmath,amssymb,amsthm,mathtools,graphicx}
\usepackage[margin=1in]{geometry}
\usepackage{natbib,enumitem,microtype,setspace,needspace,xcolor,booktabs,etoolbox}
\definecolor{BlueBottle}{RGB}{0,130,255}
\usepackage[colorlinks=true,linkcolor=BlueBottle,citecolor=BlueBottle,urlcolor=BlueBottle]{hyperref}
\numberwithin{equation}{section}
\newlength{\algindent}
\newenvironment{algorithmic}[1][]{\setlength{\algindent}{0pt}\begin{enumerate}[nosep,leftmargin=2em,label=\footnotesize\arabic*.]}{\end{enumerate}}
\newcommand{\State}{\item\hspace*{\algindent}}
\newcommand{\Require}{\item[]\textbf{Input} }
\newcommand{\Ensure}{\item[]\textbf{Output} }
\newcommand{\Comment}[1]{\hfill$\triangleright$ #1}
\newcommand{\For}[1]{\State\textbf{for} #1 \textbf{do}\addtolength{\algindent}{1em}}
\newcommand{\If}[1]{\State\textbf{if} #1 \textbf{then}\addtolength{\algindent}{1em}}
\newcommand{\Else}{\addtolength{\algindent}{-1em}\State\textbf{else}\addtolength{\algindent}{1em}}
\newcommand{\EndIf}{\addtolength{\algindent}{-1em}\State\textbf{end if}}
\newcommand{\EndFor}{\addtolength{\algindent}{-1em}\State\textbf{end for}}

\newcommand{\E}{\mathbb E}
\newcommand{\R}{\mathbb R}
\newcommand{\Ind}{\mathbf 1}
\newcommand{\indep}{\mathrel{\perp\!\!\!\perp}}
\theoremstyle{definition}
\newtheorem{assumption}{Assumption}[section]
\newtheoremstyle{referenceexample}
  {0.8em}{0.5em}{\normalfont}{}{\bfseries}{.}{0.5em}
  {\thmname{#1}\thmnumber{ #2}\thmnote{\normalfont\itshape\ (#3)}}
\theoremstyle{referenceexample}
\newtheorem{example}{Example}[section]
\theoremstyle{plain}
\newtheorem{theorem}{Theorem}[section]
\newtheorem{proposition}{Proposition}[section]
\newtheorem{corollary}{Corollary}[section]
\newtheorem{lemma}{Lemma}[section]
\theoremstyle{definition}
\newtheorem{definition}{Definition}[section]
\newtheorem{remark}{Remark}[section]
\newtheorem{algorithm}{Algorithm}[section]
\BeforeBeginEnvironment{example}{\Needspace{5\baselineskip}}
\BeforeBeginEnvironment{assumption}{\Needspace{4\baselineskip}}
\BeforeBeginEnvironment{theorem}{\Needspace{4\baselineskip}}
\BeforeBeginEnvironment{proposition}{\Needspace{4\baselineskip}}
\BeforeBeginEnvironment{corollary}{\Needspace{4\baselineskip}}
\BeforeBeginEnvironment{lemma}{\Needspace{4\baselineskip}}
\BeforeBeginEnvironment{algorithm}{\Needspace{5\baselineskip}}
\hypersetup{pdftitle={Efficient Estimation of Sharp Bounds in a Class of Potential Outcomes Models},
  pdfauthor={Vira Semenova, Gevorg Khandamiryan, Yaroslav Korobka},
  pdfsubject={Identification, inference, and computation}}

\title{Efficient Estimation of Sharp Bounds in a Class of Potential Outcomes Models\thanks{The content of Sections~\ref{sec:lee-selection}--\ref{sec:nuisance-functions}, including the fixed point representation, has circulated in the form of slides since March 2025, presented at, among others, the Yale Econometrics Workshop, Emory, Rutgers, and UCLA. We are grateful to Denis Chetverikov  and Patrick Kline for their guidance and encouragement, and to the audiences at the Yale Econometrics Workshop, Emory, Rutgers, and UCLA for helpful questions.}}
\author{Vira Semenova\thanks{\href{mailto:vsemenova@berkeley.edu}{\texttt{vsemenova@berkeley.edu}}.}\\
\normalsize UC Berkeley
\and Gevorg Khandamiryan\thanks{\href{mailto:gevorgkh@berkeley.edu}{\texttt{gevorgkh@berkeley.edu}}.}\\
\normalsize UC Berkeley
\and Yaroslav Korobka\thanks{\href{mailto:yaroslav.korobka@cerge-ei.cz}{\texttt{yaroslav.korobka@cerge-ei.cz}}.}\\
\normalsize CERGE-EI}
\date{December 22, 2026}

\begin{document}
\maketitle

\begin{abstract}
We study average potential outcomes and average treatment
effects within principal strata whose population shares
are partially identified.
In the sample selection model without monotonicity, the
unknown conditional shares determine both the amount of
trimming and the aggregation weights.
We characterize the sharp lower bound as the unique
fixed point of the map from a candidate treatment effect
to the average treatment effect implied by the resulting
allocation.
A single price determines the optimal share at every
covariate value.
We derive an explicit scalar moment equation for this
fixed point and characterize how many Newton--bisection
iterations suffice to make computational error negligible
relative to sampling error.
Under suitable regularity conditions, our estimator is
root-$n$ consistent, asymptotically normal, and
semiparametrically efficient. We derive a corresponding moment equation
for the general class of potential outcomes models of
\citet*{NavjeevanPintoSantos2026} and obtain the efficient
influence function for finite outcomes.
In the Job Corps experiment, we find that baseline earnings
and household income are pivotal for bounding the
always-employed share away from zero without monotonicity.
\end{abstract}

\section{Introduction}
\label{sec:introduction}

A common identifying assumption in program evaluation is
\emph{monotonicity}, which requires that individuals respond
to a treatment or an instrument in the same direction
\citep{ImbensAngrist1994}.
Violations of monotonicity are behaviorally plausible in
many economic settings.
A job training program may help some individuals find
employment by improving their skills while inducing others
to leave their jobs to attend training.
Similarly, a judge who is more lenient on average than
another judge may nevertheless be stricter in a particular
case \citep{Sigstad2026}.
Relaxing monotonicity generally leaves the population
shares of latent response types
\citep{NavjeevanPintoSantos2026}, also known as principal
strata \citep{FrangakisRubin2002}, partially identified.
This paper characterizes sharp bounds on average treatment
effects within such strata in the presence of baseline
covariates.

Baseline covariates can recover some of the information
lost by relaxing monotonicity.
Our motivating example is the effect of the Job Corps
training program on the wages of individuals who would
be employed regardless of their treatment assignment
(the always-employed).
If the employment rates in the treatment and control
groups sum to at most one, the aggregate data are
consistent with the absence of any always-employed
individuals.
Yet these rates may sum to more than one among
individuals with sufficiently high baseline earnings.
If this group constitutes a positive fraction of the
population, its employment rates establish a strictly
positive lower bound on the population share of the
always-employed.
In our empirical application, we find that baseline
earnings alone suffice to establish the existence of
the always-employed in each of weeks 24 through 105
after random assignment, using pointwise tests, even
though the aggregate data cannot.
We quantify the gains in identifying power from
conditioning on baseline earnings, household income,
and other pretreatment characteristics.

The main challenge in bounding the average treatment
effect for the always-employed is that their unknown
conditional shares enter the bound twice.
Within each covariate group, the share determines the
amount of trimming \citep{HorowitzManski1995} of the
treatment and control wage distributions.
Across groups, these same shares determine the weights
used to aggregate the resulting bounds.
Increasing the share of the always-employed in a given
group weakly raises the lower bound on the wage effect
within that group.
At the same time, it increases the weight of that group
in the population average.
If the group's lower bound is sufficiently low, the
second effect can outweigh the first.
Consequently, minimizing the conditional bounds separately
need not yield the sharp population bound.
This difficulty arises even with a single binary covariate.
As \citet{FreimanSmall2014} observe, the computational
cost of a joint grid search grows exponentially with
the number of covariate groups.
With even a single continuously distributed covariate,
the optimization problem is infinite-dimensional.

The main insight of this paper is that the sharp lower
bound itself determines the weights used to construct it.
We exploit this insight to reduce an infinite-dimensional
optimization problem to a scalar fixed point.
Specifically, a candidate value of the population treatment
effect serves as a common price governing both trimming
and aggregation.
At any given price, the optimal share of the always-selected
solves a one-dimensional convex optimization problem
separately at each covariate value.
At an interior solution, the difference between the
treatment and control trimming thresholds equals this
common price.
When the smallest feasible population share is positive,
the sharp lower bound is the unique price that coincides
with the average treatment effect implied by the resulting
allocation.
To our knowledge, this is the first fixed point
characterization that jointly determines the sharp
population bound and the conditional shares that attain
it in the sample selection model without monotonicity.

Our approach draws on the parametric formulation of
fractional programming developed by \citet{Jagannathan1966}
and \citet{Dinkelbach}.
Recent applications of fractional programming in causal
inference have employed the Charnes--Cooper transformation
to recast linear-fractional programs as linear programs
\citep*{KwonRoth2026,KolesarMontielOleaRoth2026}.
With continuously distributed variables, finite-dimensional
implementations can involve a trade-off between identifying
power and computational cost.
Coarse discretization can yield unnecessarily wide bounds,
while fine discretization can render the resulting linear
program computationally prohibitive.
In the sample selection model without monotonicity,
we exploit the convexity of the conditional numerator
in the share of the always-selected to derive an explicit
scalar moment equation for the sharp bound that accommodates
continuously distributed outcomes and covariates without
discretizing either.
Under conditional monotonicity, the moment equation becomes
affine in the candidate treatment effect and recovers the
ratio-of-moments representation of the generalized Lee
bounds in \citet{Semenova2025}.\footnote{For a refinement
with a propensity score correction, see \citet{Heiler2024}
and \citet*{HeilerKaufmannVeliyev2025}.}

Our second contribution is to characterize the
semiparametric efficiency bound for the sharp lower
endpoint and construct an estimator that attains it.
The key insight is that the same derivative governs
both computation and inference.
By the envelope theorem, the derivative of the moment
function is the negative of the aggregate share of the
always-selected under the optimizing distribution.
This identity turns the Dinkelbach update into a Newton
step and determines the scaling factor in the efficient
influence function of the sharp bound.
We propose a Newton--bisection algorithm and show that
a number of outer iterations proportional to the logarithm
of the sample size suffices to make computational error
negligible relative to sampling error.
A second envelope argument, in the spirit of
\citet{KaidoSantos2014}, allows us to derive the efficient
influence function without differentiating the optimal
share function with respect to the distribution of the
observed data.
Combining this representation with cross-fitting
\citep{ChernozhukovEtAl2018}, we establish root-$n$
consistency, asymptotic normality, and semiparametric
efficiency under suitable regularity and first-stage
rate conditions.

Our analysis extends beyond sample selection to a broad
class of potential outcomes models described by
\citet*{NavjeevanPintoSantos2026}.
Building on the linear characterization of candidate
treatment effects in \citet{BaiMoon}, we express the sharp
lower bound on an average treatment effect or an average
potential outcome within a principal stratum as the unique
zero of an average of conditional program values, provided
the population share of the stratum is bounded away from
zero across feasible distributions.
For outcomes with finite support, we derive the efficient
influence function and establish conditions for uniformly
valid Wald inference on the sharp endpoint.
Our framework also accommodates sensitivity analysis
in the spirit of \citet{MastenPoirier2020} and
\citet{Noack2026}.
In particular, we study how the sharp bound changes as
the researcher relaxes monotonicity by allowing a
progressively larger fraction of the population to
violate it.
Although an aggregate restriction on this fraction links
allocations across covariate groups, we show that a single
shadow price restores separability.
In the sample selection model, this shadow price plays
the same role as the candidate treatment effect and enters
each conditional optimization problem additively with it
(Corollary~\ref{cor:lee-aggregate-floor}).

We illustrate our approach using the Job Corps job training
experiment, for which the plausibility of unconditional
monotonicity has previously been questioned
\citep{Semenova2025}.
We estimate Fr\'echet--Hoeffding bounds on the share of
the always-employed with and without conditioning on
covariates and examine how these bounds depend on the
choice of covariates.
Without covariates, the estimated lower bound is zero
in weeks 45, 90, and 100 after random assignment.
Grouping applicants by baseline earnings and household
income alone raises the estimated lower bound to
$3.6\%$, $6.7\%$, and $8.0\%$, respectively.
Our findings suggest that the choice of baseline
covariates can be pivotal for establishing the existence
of the target population.
A strictly positive lower bound on its share ensures that
the average wage effect for the always-employed is
well-defined throughout the identified set.

\subsection{Related literature}
\label{sec:related-literature}

The identifying power of monotonicity depends on whose
treatment effect is of interest.
In the binary instrumental variables model of
\citet{ImbensAngrist1994}, the first stage identifies the
complier share under monotonicity and only the difference
between the complier and defier shares otherwise
\citep{AngristImbensRubin1996}.\footnote{For alternative
restrictions that accommodate defiers, see
\citet{deChaisemartin2017}.
For the identifying content of partial monotonicity
with multiple instruments, see
\citet{MTW2021,MTW2024}.}
\citet{BaiGeneralized2025} show that, in their instrumental
variables model, generalized monotonicity leaves the bounds
on population average potential outcomes and treatment
effects unchanged relative to instrument exogeneity alone
whenever the restrictions are consistent with the data.
Building on \citet{Manski1990,Manski2003}, we study sharp
bounds on treatment effects within principal strata
\citep{FrangakisRubin2002} whose population shares are
themselves partially identified.
Leading examples are treatment effects among individuals
who would survive under both assignments
\citep{ZhangRubin2003} and wage effects among the
always-employed \citep{ZhangRubinMealli2008,LeeBound}.
Our analysis shows how covariates can establish the
existence of these populations even when the aggregate
data cannot.

Sharp bounds within covariate groups need not aggregate
to a sharp population bound.
Under monotonicity, \citet{LeeBound} trims within groups
and aggregates with identified weights.\footnote{On the use
of covariates to sharpen bounds on principal effects, see
\citet{GrilliMealli2008,LongHudgens2013} and, for multiarm
studies, \citet*{LuoLiHe2023}.
For point identification using auxiliary variables, see
\citet{DingEtAl2011} and \citet*{WangZhouRichardson2017}.}
Under conditional monotonicity, the always-selected share
equals the smaller of the two conditional selection rates,
and our moment equation recovers the generalized Lee
bounds of \citet{Semenova2025}.
Drawing on \citet{HorowitzManski1995}, \citet{Imai2008}
establishes sharpness of the always-survivor bounds
without monotonicity.
Within each group, the smallest feasible share attains
both endpoints when it is positive
\citep{HuberMellace2015}.
Increasing that share, however, also increases the group's
weight in the population average.
\citet{FreimanSmall2014} address this aggregation problem
by searching jointly over two shares for a binary covariate
and ask whether a Newton method could replace the
exponentially costly grid search.
Our Newton--bisection algorithm answers this question
by reducing the search to a single scalar equation even
with continuous covariates.

Our analysis of general response types builds on the
measure-theoretic framework of
\citet*{NavjeevanPintoSantos2026}, who derive necessary
and sufficient conditions for point identification under
restrictions on the joint distribution of potential
outcomes and response types.\footnote{Their framework
accommodates instrumental variables models with partially
identified potential outcome distributions
\citep{BalkePearl1997,Kitagawa2021}, effects for
subpopulations
\citep{HuberLaffersMellace2017,DahlHuberMellace2023},
and mediation through mental health in Moving to Opportunity
\citep{NavjeevanPintoSantos2026} or household support in
the maternal depression intervention of
\citet{BaranovEtAl2020}, studied by \citet{KwonRoth2026}.}
\citet{KSconditionalLP} bound stratum shares and other
linear functionals of type probabilities by averaging
the values of conditional linear programs. Our analysis is complementary to
\citet*[hereafter JLS]{JiLeiSpector2023}, who use optimal
transport duality to construct covariate-assisted confidence
bounds for partially identified causal effects.
In randomized experiments, weak duality gives uniformly
valid one-sided inference even under first-stage
misspecification.
For ratios with an unidentified positive denominator,
JLS characterize the sharp lower endpoint through the
sign of the minimum of a linear functional and invert
confidence bounds on that minimum
(Example~3 of the 2023 manuscript; Remark~2.2 and Example~3
of the revised manuscript).\footnote{In
a generalized optimal transport framework,
\citet{Voronin2026} establishes pointwise consistency
and uniform control of underestimation of the sharp
upper bound at a nearly root-$n$ rate.
The two-sided convergence rate depends on regularization
bias.}
In the sample selection model without monotonicity,
we characterize the conditional shares that attain
the minimum for each candidate treatment effect.
These shares determine the derivative of the moment
function, which we use to construct a root-$n$ consistent,
semiparametrically efficient estimator of the sharp
endpoint under suitable regularity and first-stage
rate conditions.

Following \citet{MastenPoirier2020}, we ask how far
monotonicity can be relaxed before a conclusion about
the treatment effect breaks down.
In the local average treatment effect model,
\citet{Noack2026} varies both the share of defiers and
the distance between the potential outcome distributions
of compliers and defiers.\footnote{In Appendix~A.3,
Noack imposes a common upper bound on the defier share
within each discrete covariate group.
Our framework accommodates such restrictions directly
by narrowing each group's feasible share interval.}
In the terminology of \citet*{NavjeevanPintoSantos2026},
we replace a restriction on the support of response types
with a cap on the population share of the excluded type.
An aggregate cap allows larger violations in some groups
if violations elsewhere are sufficiently small.
In the sample selection model, a cap on the share selected
only under control places a floor on the population share
of the always-selected.
When this floor lies strictly between zero and the largest
feasible share, adding a common shadow price to the
candidate treatment effect restores separability across
covariate groups
(Corollary~\ref{cor:lee-aggregate-floor} and
Proposition~\ref{prop:lee-aggregate-floor}).

Statistical applications of fractional programming include
sensitivity analysis for inverse probability weighting
\citep{ZhaoSmallBhattacharya2019}, principal causal effects
in pretrial release decisions \citep{Ding2023}, and
always-survivor bounds at a given outcome threshold and
covariate value \citep{ChenCuiYang2024}.\footnote{Example~\ref{ex:survivor-weights}
illustrates why assigning every group its smallest feasible
share can miss the population endpoint.}
\citet*{KennedyHarrisKeele2019} study an instrumental
variables model in which treatment is defined only for
selected individuals.
Under monotonicity of selection and of treatment receipt
among the always-selected, they derive efficient estimators
of the survivor-complier effect for fixed values of two
sensitivity parameters that locate the survivor-complier
share and the survivor intention-to-treat effect within
their respective bounds.
\citet{KwonRoth2026} derive sharp bounds on average direct
effects for individuals whose mediator would take the
same specified value under either assignment, allowing
for defiers.
Pooling across mediator values, they use the transformation
of \citet{CharnesCooper1962} under polyhedral restrictions
to compute a lower bound on the fraction of individuals
with an unchanged mediator whose outcome changes.
\citet{KolesarMontielOleaRoth2026} use the same transformation
to conduct inference on treatment effects for policy
compliers.
In bounding true and false positive rates with selectively
observed outcomes, \citet*{RambachanCostonKennedy2025}
emphasize that the common normalization introduced by
the Charnes--Cooper transformation links observations
across covariate groups.
Our formulation preserves separability across groups
by fixing a candidate value of the ratio.

Finally, our analysis draws on the parametric approach
to fractional programming.
\citet{Jagannathan1966} characterizes the optimal value
of a fractional program as the zero of an associated
parametric value function.
\citet{Dinkelbach} computes this zero by optimizing the
numerator minus a multiple of the denominator and
updating the multiple to the ratio at the optimizer.
In the sample selection model without monotonicity,
we use conditional quantiles to establish convexity
of the smallest feasible numerator in the share of
the always-selected.
A candidate treatment effect then serves as a common
price in a one-dimensional convex problem at each
covariate value.
The sharp lower bound is the unique price equal to the
average effect implied by the resulting shares
(Theorem~\ref{thm:lee-dinkelbach}).\footnote{Fixed point
methods also play a central role in the estimation of
dynamic discrete choice models and games
\citep{AguirregabiriaMira2002,AguirregabiriaMira2007,
KasaharaShimotsu2012,DearingBlevins2025}.
In our setting, the fixed point determines the composition
of the population over which the treatment effect is
averaged.}
By the envelope theorem, the derivative of the moment
function is the negative of the resulting aggregate share
(Proposition~\ref{prop:lee-derivative}).
The same derivative turns the Dinkelbach update into a
Newton step and determines the scaling factor in the
efficient influence function.
Our Newton--bisection estimator attains the semiparametric
efficiency bound under the conditions of
Theorems~\ref{thm:ate-efficiency} and~\ref{thm:ate-if}.

\citet{BaiMoon} test a candidate value of a treatment effect
within a generalized principal stratum through a linear
restriction on response-type probabilities, for outcomes and
covariates with finite support and, through a partition of
the support, for continuous outcomes.
We use the same linearization as the objective of a
minimization problem.
This gives each endpoint of the identified set as the root
of a moment equation, accommodates continuous covariates,
and yields the efficient influence function for finite
outcomes.

Section~\ref{sec:lee-selection} develops the sample selection
model. Sections~\ref{sec:lee-inference}
and~\ref{sec:nuisance-functions} derive the influence function
and study estimation and inference.
Section~\ref{sec:general-dinkelbach} studies sharp bounds for
general response types.
Section~\ref{sec:jobcorps} presents the Job Corps application.
Appendices~\ref{appx:extensions}--\ref{app:additional} give
extensions, proofs, and implementation details.
Appendix~\ref{app:uniform} studies uniform inference, and
Appendix~\ref{app:continuous-Q} develops the grid estimator.

\section{Sample selection revisited}
\label{sec:lee-selection}

This section studies the sample selection model of
\cite{LeeBound} without monotonicity.
Section~\ref{sec:lee-bounds} sets up the model and shows
that the share of the target population is only partially
identified.
Section~\ref{sec:convexity} characterizes the sharp bound
as an optimization over this share.
Section~\ref{sec:lee-dinkelbach} represents the bound as
the root of a scalar equation.

The bounds in this paper share one form,
\[
    \beta_L
    =\inf_{\pi\in\mathcal P}
    \frac{\E[\psi_L(\pi(X),X)]}{\E[\pi(X)]}.
\]
Here $\pi(x)$ is the share of a target population at the
covariate value $x$.
The data restrict this share to an interval but do not
identify it, and $\mathcal P$ is the set of share functions
with values in these intervals.
The profile $\psi_L(t,x)$ is the smallest total of the outcome
in the target population at $x$ when its share is $t$; it is
identified, and it is convex in $t$.
The numerator and the denominator depend on the same
unknown function $\pi(\cdot)$, and this is what separates
these bounds from bounds for a population of identified size.
The form arises whenever the target population is a latent
group whose size is only partially identified.
This section derives it in the sample selection model, in
which the target population is the always-selected, and
Sections~\ref{sec:lee-inference}
and~\ref{sec:nuisance-functions} estimate it there.
Section~\ref{sec:general-dinkelbach} obtains the same form
in the mediation model of \cite{KwonRoth2026}
(Example~\ref{ex:kwon-roth}), in which the target population
is the group whose mediator is not affected by the
treatment.

\subsection{Setup}
\label{sec:lee-bounds}

Let $D\in\{0,1\}$ denote a randomized treatment assignment,
and let $X$ denote a vector of baseline covariates that are
determined before assignment.
We interpret treatment effects as intention-to-treat
effects.
Let $Y(1)$ and $Y(0)$ denote the potential outcomes under
treatment and control, and let $S(1)$ and $S(0)$ denote the
corresponding potential selection indicators.
The realized selection indicator is
\[
    S=DS(1)+(1-D)S(0).
\]
The realized outcome is
\[
    Y=DY(1)+(1-D)Y(0),
\]
and it is observed only if $S=1$.
The observed data vector is $W=(X,D,S,SY)$.

The leading example is the Job Corps training program of
Section~\ref{sec:jobcorps}, in which $D$ is the offer of
training, $S$ is employment in a given week, and $Y$ is the
wage.
The target population is the always-selected, the
individuals with $S(1)=S(0)=1$, who are employed with or
without the offer.
The parameter of interest is their average treatment
effect,
\[
    \theta=\E[Y(1)-Y(0)\mid S(1)=S(0)=1].
\]
Two other groups matter for what follows.
An applicant who would still be in training under the
offer, and at work without it, is selected only under
control.
An applicant who would work only with the skills acquired
in training is selected only under treatment.
Both groups can be present in the same week.

For each arm $d\in\{0,1\}$, let
\[
    s(d,x):=\Pr(S=1\mid D=d,X=x)
\]
denote the conditional probability of selection, and let
\[
    \pi(x):=\Pr(S(1)=S(0)=1\mid X=x)
\]
denote the conditional share of the always-selected.

\begin{assumption}[Conditional independence]
\label{ass:lee-independence}
The vector of potential outcomes and potential
selection indicators is independent of treatment
assignment conditional on $X$:
\[
    (Y(1),Y(0),S(1),S(0))\indep D\mid X.
\]
Furthermore, $0<\Pr(D=1\mid X)<1$ almost surely.
\end{assumption}

\begin{assumption}[Monotonicity]
\label{ass:lee-monotonicity}
\[
    S(1)\geq S(0) \quad \text{a.s.}
\]
\end{assumption}

Assumption~\ref{ass:lee-independence} is the conditional
analog of the independence assumption in
\cite{LeeBound}.
It identifies the distribution of each potential selection
indicator given the covariates,
\[
    s(d,x)=\Pr(S(d)=1\mid X=x),
    \qquad d\in\{0,1\},
\]
but not their joint distribution.
Assumption~\ref{ass:lee-monotonicity} rules out the
individuals who are selected only under control.
Under both assumptions, everyone selected under control is
always-selected, and
\[
    \pi(x)=s(0,x).
\]
Monotonicity thus point-identifies the share of the target
population.
We introduce it as a benchmark and do not maintain it.

Without monotonicity, the share $\pi(x)$ is only partially
identified.
Its Fr\'echet--Hoeffding bounds are
\begin{equation}
\label{eq:lee-frechet}
    \underbrace{\max\{s(0,x)+s(1,x)-1,0\}}_{\pi_L(x)}
    \leq \pi(x) \leq
    \underbrace{\min\{s(0,x),s(1,x)\}}_{\pi_U(x)}.
\end{equation}
The lower bound $\pi_L(x)$ is the smallest possible overlap
between the populations selected under treatment and under
control.
The upper bound $\pi_U(x)$ is the largest possible overlap,
in which the smaller population is contained in the larger
one.
Every value between the two bounds is compatible with the
observed selection probabilities, and monotonicity selects
the upper bound.
We write
\begin{equation}
\label{eq:lee-feasible-interval}
    \Pi(x)=[\pi_L(x),\pi_U(x)]
\end{equation}
for the interval of feasible shares at $x$.

We close the setup with the notation for outcomes that
Section~\ref{sec:convexity} uses.
For each arm $d\in\{0,1\}$, let
\[
    F^d(y,x)=\Pr(Y\leq y\mid D=d,S=1,X=x)
\]
denote the conditional distribution of the outcome
among selected individuals, and let
\[
    Q^d(u,x)=\inf\{y:F^d(y,x)\geq u\}
\]
denote the corresponding conditional $u$-quantile,
for $u\in(0,1)$ and $s(d,x)>0$.

\subsection{The sharp bound without monotonicity}
\label{sec:convexity}

We construct the sharp bound as a double optimization.
The inner step fixes a candidate share $t$ of the
always-selected at a covariate value and optimizes over the
outcomes assigned to them.
The outer step optimizes over the share.
The two steps can be taken in sequence because the outcome
data do not restrict the share: the feasible interval
$\Pi(x)$ in \eqref{eq:lee-feasible-interval} depends on the
selection probabilities alone.
This subsection makes both steps formal.

Fix a covariate value $x$ and an arm $d$.
The always-selected are a subset of the individuals
selected in arm $d$.
Let $w(y)\in[0,1]$ denote the probability that an individual
selected in arm $d$ with outcome $y$ is always-selected.
If the share of the always-selected is $t$, then
\begin{equation}
\label{eq:lee-weight-mass}
    \E[S\,w(Y)\mid D=d,X=x]=t ,
\end{equation}
and their outcome total is $\E[S\,Y\,w(Y)\mid D=d,X=x]$.
Define the lower and upper outcome totals in arm $d$ by
\begin{equation}
\label{eq:lee-arm-lower}
    L_d(t,x)
    =\min_{w}\ \E[S\,Y\,w(Y)\mid D=d,X=x]
\end{equation}
and
\begin{equation}
\label{eq:lee-arm-upper}
    U_d(t,x)
    =\max_{w}\ \E[S\,Y\,w(Y)\mid D=d,X=x],
\end{equation}
where $w$ ranges over the measurable functions with values
in $[0,1]$ that satisfy \eqref{eq:lee-weight-mass}, and
$0\leq t\leq s(d,x)$.
For the average treatment effect, the smallest total at a
share $t$ assigns the lowest treated outcomes and the
highest control outcomes to the always-selected,
\begin{equation}
\label{eq:lee-profile-ate}
    \psi_L(t,x)=L_1(t,x)-U_0(t,x).
\end{equation}

The same construction covers every linear target.
For constants $a=(a_1,a_0)\neq(0,0)$, let
\begin{equation}
\label{eq:lee-linear-target}
    \theta_a=\E[a_1Y(1)+a_0Y(0)\mid S(1)=S(0)=1].
\end{equation}
The average treatment effect is $a=(1,-1)$, and the average
potential outcome under treatment $d$ sets $a_d=1$ and the
other coefficient to zero.
For a share $t$, the lower total of the target is
\begin{equation}
\label{lee-eq-profiles}
    \psi_L(t,x)
    =\sum_{d\in\{0,1\}}
    \big\{\max\{a_d,0\}\,L_d(t,x)
    -\max\{-a_d,0\}\,U_d(t,x)\big\},
\end{equation}
which reduces to \eqref{eq:lee-profile-ate} for the average
treatment effect.
An arm with a positive coefficient contributes its lowest
outcomes, and an arm with a negative coefficient
contributes its highest.
The results of this section are stated for $\theta_a$.
Section~\ref{sec:lee-inference} specializes to the average
treatment effect.

A \emph{compatible conditional law} at $x$ is a joint
distribution of $(Y(1),Y(0),S(1),S(0))$ under which, for
each $d$, the pair $(S(d),S(d)Y(d))$ has the observed
distribution of $(S,SY)$ given $D=d$ and $X=x$.

\begin{proposition}[Optimization over outcomes]
\label{lem:lee-trimming}
Fix $x$ with $\E[S|Y|\mid D=d,X=x]<\infty$ for
$d\in\{0,1\}$.
\begin{enumerate}
    \item A compatible conditional law with
    $\Pr(S(1)=S(0)=1)=t$ exists if and only if
    $t\in\Pi(x)$.
    \item For every $t\in\Pi(x)$ and every pair of weight
    functions $(w_1,w_0)$ that satisfy
    \eqref{eq:lee-weight-mass} in their arms, there is a
    compatible conditional law with share $t$ in which the
    always-selected have outcome total
    $\E[S\,Y\,w_d(Y)\mid D=d,X=x]$ in each arm $d$.
    \item For every $t\in\Pi(x)$, the smallest value of
    \[
        \E[\{a_1Y(1)+a_0Y(0)\}\,
        \Ind\{S(1)=S(0)=1\}\mid X=x]
    \]
    over compatible conditional laws with share $t$ is
    $\psi_L(t,x)$, and it is attained.
    \item For $0\leq t\leq s(d,x)$,
    \begin{equation}
    \label{eq:lee-ru}
    \begin{split}
        L_d(t,x)
        &=\sup_{q\in\mathbb R}
        \big\{q\,t-\E[S\,(q-Y)_+\mid D=d,X=x]\big\},\\
        U_d(t,x)
        &=\inf_{q\in\mathbb R}
        \big\{q\,t+\E[S\,(Y-q)_+\mid D=d,X=x]\big\}.
    \end{split}
    \end{equation}
    For $0<t<s(d,x)$, the supremum is attained at
    $q=Q^d(t/s(d,x),x)$ and the infimum at
    $q=Q^d(1-t/s(d,x),x)$.
\end{enumerate}
\end{proposition}

Parts 1 and 2 state that the outcomes do not restrict the
share.
Every share in $\Pi(x)$ is compatible with the outcome
data, and at every such share the two arms can be trimmed
separately: the treated and control outcomes are observed
on different individuals, and the model restricts neither
the joint distribution of $(Y(1),Y(0))$ nor which of the
selected individuals in each arm are always-selected.
Part 3 is the inner optimization.
Part 4 is the identity of \cite{RockafellarUryasev2000}:
each total is the value of a one-dimensional problem in a
cutoff $q$, and the optimal cutoff is the quantile at which
the retained mass equals $t$.
The proposition holds for discrete and continuous outcomes.

\begin{assumption}[Continuous outcome]
\label{ass:lee-continuity}
For each $d\in\{0,1\}$ and almost every $x$ with
$s(d,x)>0$, the distribution function $F^d(\cdot,x)$ is
continuous, and it is strictly increasing on the interval
where it takes values in $(0,1)$.
\end{assumption}

Under Assumption~\ref{ass:lee-continuity}, the outcome has
no point masses, and the quantile function $Q^d(\cdot,x)$
is continuous and strictly increasing on $(0,1)$.
The always-selected then receive all outcomes below a
cutoff, or all outcomes above one, and
\begin{equation}
\label{eq:lee-arm-totals}
\begin{split}
    L_d(t,x)
    &=s(d,x)\int_0^{t/s(d,x)}Q^d(u,x)\,du,\\
    U_d(t,x)
    &=s(d,x)\int_{1-t/s(d,x)}^1Q^d(u,x)\,du.
\end{split}
\end{equation}
This is the trimming argument of \cite{LeeBound}, applied
at an arbitrary share $t$ instead of the share identified
by monotonicity.

\begin{proposition}[Convexity of $\psi_L$]
\label{prop:lee-convexity}
Fix $x$ with $\pi_U(x)>0$ and
$\E[S|Y|\mid D=d,X=x]<\infty$ for $d\in\{0,1\}$.
\begin{enumerate}
    \item The map $t\mapsto\psi_L(t,x)$ is convex and
    continuous on $[0,\pi_U(x)]$.
    \item Under Assumption~\ref{ass:lee-continuity}, it is
    strictly convex on $[0,\pi_U(x)]$ and continuously
    differentiable on $(0,\pi_U(x))$, with
    \begin{equation}
    \label{eq:lee-psi-derivative}
    \begin{split}
        \partial_t\psi_L(t,x)
        =\sum_{d\in\{0,1\}}
        \Big\{&\max\{a_d,0\}\,
        Q^d\Big(\frac{t}{s(d,x)},x\Big)\\
        &-\max\{-a_d,0\}\,
        Q^d\Big(1-\frac{t}{s(d,x)},x\Big)\Big\}.
    \end{split}
    \end{equation}
\end{enumerate}
\end{proposition}

Part 1 follows from \eqref{eq:lee-ru}: each term of
$\psi_L(\cdot,x)$ is a supremum of functions that are affine
in $t$.
It requires no condition on the outcome distributions
beyond integrability.
With a discrete outcome, $\psi_L(\cdot,x)$ is piecewise
linear, and the optimal share in
Section~\ref{sec:lee-dinkelbach} need not be unique.
Part 2 is the continuous case.
The derivative is a signed sum of trimming cutoffs, which
for the average treatment effect is
\[
    Q^1\Big(\frac{t}{s(1,x)},x\Big)
    -Q^0\Big(1-\frac{t}{s(0,x)},x\Big),
\]
the difference between the treated and the control cutoff.
As the share increases, the treated cutoff rises and the
control cutoff falls, so the derivative is increasing.
Appendix~\ref{app:lee-atoms} gives the intermediate cases.

Let $\mathcal P$ denote the set of measurable functions
$\pi(\cdot)$ with $\pi(X)\in\Pi(X)$ almost surely.
The outer step optimizes over this set.

\begin{proposition}[Sharp lower bound]
\label{lem:lee-no-monotonicity}
Suppose Assumption~\ref{ass:lee-independence} holds,
the latent selection model is otherwise unrestricted, and
\[
    \E\big[\E[S\,|Y|\mid D=d,X]\big]<\infty,
    \qquad d\in\{0,1\}.
\]
If $\E[\pi_U(X)]>0$, the sharp lower bound on $\theta_a$ is
\begin{equation}
\label{eq:lee-fractional-bound}
    \beta_L=
    \inf_{\substack{\pi\in\mathcal P\\
                    \E[\pi(X)]>0}}
    \frac{\E[\psi_L(\pi(X),X)]}{\E[\pi(X)]}.
\end{equation}
\end{proposition}

Proposition~\ref{lem:lee-no-monotonicity} characterizes
the sharp lower bound as a
convex-fractional program: the numerator is a convex
functional of the share function $\pi(\cdot)$, and the
denominator is linear.
The upper bound is the negative of the lower bound for the
coefficients $-a$.
Under Assumption~\ref{ass:lee-monotonicity}, the feasible
set reduces to the single function $\pi(x)=s(0,x)$, and for
the average treatment effect
\eqref{eq:lee-fractional-bound} reduces to the trimming
bound of \cite{LeeBound} with covariates.

\subsection{Fixed point representation}
\label{sec:lee-dinkelbach}

This subsection represents the sharp lower bound as the
root of a scalar equation.
The upper bound is symmetric and is treated in
Appendix~\ref{app:lee-upper}.

The bound \eqref{eq:lee-fractional-bound} is a ratio over
share functions.
The share chosen at one covariate value changes the weight
of every other covariate value in the ratio, so the ratio
cannot be minimized one covariate value at a time.
Subtracting a multiple of the denominator from the
numerator removes this coupling.

Fix a scalar $\lambda\in\mathbb R$, which we call the candidate
price.
At a given candidate price, the conditional problem is
\[
    \min_{t\in\Pi(x)}
    \{\psi_L(t,x)-\lambda t\}.
\]
Under Assumption~\ref{ass:lee-continuity}, the objective is
strictly convex in $t$ by
Proposition~\ref{prop:lee-convexity}, and $\Pi(x)$ is an
interval, so the problem has a unique solution,
\begin{equation}
\label{eq:lee-dinkelbach-minimizer}
    \pi^*(x,\lambda)=
    \arg\min_{t\in\Pi(x)}
    \{\psi_L(t,x)-\lambda t\}.
\end{equation}
By construction, $\pi^*(x,\lambda)\geq\pi_L(x)$ for every
$x$ and every $\lambda$.
Averaging the optimized value over covariate values gives
the function
\begin{equation}
\label{eq:lee-dinkelbach-function}
    G_L(\lambda)
    =\E\big[\psi_L(\pi^*(X,\lambda),X)
    -\lambda\,\pi^*(X,\lambda)\big].
\end{equation}
The conditional problems separate across covariate values,
so
\begin{equation}
\label{eq:lee-dinkelbach-inf}
    G_L(\lambda)
    =\inf_{\pi\in\mathcal P}
    \big\{\E[\psi_L(\pi(X),X)]-\lambda\,\E[\pi(X)]\big\},
\end{equation}
the smallest value of the numerator of
\eqref{eq:lee-fractional-bound} minus $\lambda$ times its
denominator.
The candidate price enters the optimized value directly and
through the optimal share.
By the envelope theorem, the second channel has no
first-order effect, so the derivative of the optimized
value with respect to $\lambda$ is $-\pi^*(x,\lambda)$, and
\[
    G_L'(\lambda)=-\E[\pi^*(X,\lambda)].
\]
Proposition~\ref{prop:lee-derivative} makes this precise.

\begin{assumption}[Positive lower bound]
\label{ass:lee-positive-share}
\[
    \E[\pi_L(X)]>0.
\]
\end{assumption}

Assumption~\ref{ass:lee-positive-share} bounds the slope
of $G_L$ away from zero: since
$\pi^*(X,\lambda)\geq\pi_L(X)$,
\[
    G_L'(\lambda)\leq-\E[\pi_L(X)]<0
    \qquad\text{for every }\lambda\in\mathbb R.
\]
It plays the role of the full-rank Jacobian condition in
moment condition models, where a nonsingular derivative of
the moment with respect to the parameter ensures that the
moment equation determines the parameter.
Here the parameter is scalar, and the Jacobian is minus
the aggregate share of the always-selected.
The assumption involves only the identified selection
probabilities and is therefore testable.
It can hold with covariates when its no-covariate analog
fails: by Jensen's inequality,
\[
    \E[\pi_L(X)]
    \geq\max\{\E[s(0,X)]+\E[s(1,X)]-1,\,0\},
\]
and the inequality can be strict.
Section~\ref{sec:jobcorps} gives an example.

Under Assumption~\ref{ass:lee-positive-share}, every
feasible share function has a positive mean, so by
\eqref{eq:lee-dinkelbach-inf}, $G_L(\lambda)\geq0$ if and
only if $\beta_L\geq\lambda$.
The bound is the price at which the smallest net total is
exactly zero.

\begin{theorem}[Fixed point representation]
\label{thm:lee-dinkelbach}
Suppose the conditions of
Proposition~\ref{lem:lee-no-monotonicity} and
Assumptions~\ref{ass:lee-continuity}
and~\ref{ass:lee-positive-share} hold. Then:
\begin{enumerate}
    \item The function $G_L(\lambda)$ is continuous,
    concave, and strictly decreasing in $\lambda$.

    \item The sharp lower bound $\beta_L$ is the unique
    solution to the scalar equation
    \begin{equation}
    \label{eq:lee-dinkelbach-root}
        G_L(\beta_L)=0.
    \end{equation}

    \item The share function $\pi^*(\cdot,\beta_L)$
    attains the infimum in
    \eqref{eq:lee-fractional-bound}. In particular,
    \begin{equation}
    \label{eq:lee-dinkelbach-fixed-point}
        \beta_L
        =
        \frac{
            \E[\psi_L(\pi^*(X,\beta_L),X)]
        }{
            \E[\pi^*(X,\beta_L)]
        }.
    \end{equation}
\end{enumerate}
\end{theorem}

The theorem reduces the optimization over share functions to
a scalar equation.
The next proposition gives the derivative of that equation.

\begin{proposition}[Derivative of $G_L$]
\label{prop:lee-derivative}
Suppose the conditions of
Theorem~\ref{thm:lee-dinkelbach} hold.
The function $G_L$ is continuously differentiable on
$\mathbb R$, with
\begin{equation}
\label{eq:lee-dinkelbach-derivative}
    G_L'(\lambda)=-\E[\pi^*(X,\lambda)].
\end{equation}
In particular,
\begin{equation}
\label{eq:lee-dinkelbach-slope}
    G_L'(\beta_L)
    =-\E[\pi^*(X,\beta_L)]
    \leq-\E[\pi_L(X)]<0.
\end{equation}
\end{proposition}

At the root, the optimal share has a simple form.
A covariate value enters the least favorable population
with more than its minimal share $\pi_L(x)$ exactly when
the derivative of $\psi_L(\cdot,x)$ at the minimal share is
below the bound $\beta_L$, and it enters with its maximal
share $\pi_U(x)$ when the derivative is below $\beta_L$ on
all of $\Pi(x)$.
The least favorable population therefore gives more weight
to the covariate values at which this derivative is below
the bound.

The representation recovers the known bounds under
monotonicity: the trimming bounds of
\cite{HorowitzManski1995} and \cite{LeeBound}, and the
generalized Lee bounds of \cite{Semenova2025}.
The two corollaries below are stated for the average
treatment effect.

\begin{corollary}[Unconditional monotonicity]
\label{cor:lee-monotonicity}
Suppose the conditions of
Proposition~\ref{lem:lee-no-monotonicity} and
Assumption~\ref{ass:lee-monotonicity} hold, and
$\E[s(0,X)]>0$.
Then $\pi(x)=\pi_U(x)=s(0,x)$, the control arm is retained
in full, and for the average treatment effect
\[
    \beta_L
    =\frac{
        \E\big[L_1(s(0,X),X)
        -s(0,X)\,\E[Y\mid D=0,S=1,X]\big]
    }{
        \E[s(0,X)]
    }.
\]
This is the trimming bound of \cite{HorowitzManski1995}
and \cite{LeeBound}, with covariates.
\end{corollary}

\begin{corollary}[Conditional monotonicity]
\label{cor:lee-conditional-monotonicity}
Suppose the conditions of
Proposition~\ref{lem:lee-no-monotonicity} hold,
$\E[\pi_U(X)]>0$, and, for almost every $x$, either
$S(1)\geq S(0)$ almost surely given $X=x$ or
$S(1)\leq S(0)$ almost surely given $X=x$.
Then $\pi(x)=\pi_U(x)$, the feasible set of shares at $x$
reduces to the single point $\pi_U(x)$, and the function
$G_L$ with this feasible set is linear in the candidate price,
\[
    G_L(\lambda)
    =\E[\psi_L(\pi_U(X),X)]-\lambda\,\E[\pi_U(X)].
\]
Its unique root is the generalized Lee bound of
\cite{Semenova2025},
\[
    \beta_L
    =\frac{\E[\psi_L(\pi_U(X),X)]}{\E[\pi_U(X)]}.
\]
\end{corollary}

In both cases the share of the target population is
identified.
The optimal share does not depend on the candidate price, and the
root of $G_L$ is available in closed form.
Without monotonicity, the optimal share moves with the
candidate price, and the root is defined only implicitly.
Appendix~\ref{app:cm-lee} proves the two corollaries and
gives the corresponding moment functions.

Monotonicity sets the share of individuals who are selected
only under control to zero.
A weaker restriction caps this share.
Following the breakdown analysis of
\cite{MastenPoirier2020}, and in the spirit of
\cite{Noack2026}, who studies the sensitivity of local
average treatment effects to violations of monotonicity, we
ask how large this share can be before a conclusion about
the treatment effect fails.
The share of individuals selected only under control is
\begin{equation}
\label{eq:lee-defier-share}
    \Pr(S(1)=0,\,S(0)=1)=\E[s(0,X)]-\E[\pi(X)],
\end{equation}
so a cap $\bar c$ on this share is a floor on the aggregate
share of the always-selected,
\begin{equation}
\label{eq:lee-aggregate-floor}
    \E[\pi(X)]\geq p,
    \qquad p=\E[s(0,X)]-\bar c .
\end{equation}
The restriction is aggregate: it allows a larger share of
selection losses at some covariate values if the share is
smaller at others.
Let $\bar p=\E[\pi_U(X)]$, let
$\mathcal P(p)=\{\pi\in\mathcal P:\ \E[\pi(X)]\geq p\}$, and
let
\begin{equation}
\label{eq:lee-floor-G}
    G_L(\lambda;p)
    =\inf_{\pi\in\mathcal P(p)}
    \big\{\E[\psi_L(\pi(X),X)]-\lambda\,\E[\pi(X)]\big\}
\end{equation}
denote the function $G_L$ under the floor.

\begin{corollary}[Aggregate restriction on monotonicity]
\label{cor:lee-aggregate-floor}
Suppose the conditions of
Proposition~\ref{lem:lee-no-monotonicity} hold and
$0<p\leq\bar p$.
\begin{enumerate}
    \item The sharp lower bound on the average treatment
    effect of the always-selected under the restriction
    \eqref{eq:lee-aggregate-floor} is
    \begin{equation}
    \label{eq:lee-floor-ratio}
        \beta_L(p)=\min_{\pi\in\mathcal P(p)}
        \frac{\E[\psi_L(\pi(X),X)]}{\E[\pi(X)]},
    \end{equation}
    and it is the unique root of the continuous and strictly
    decreasing function $\lambda\mapsto G_L(\lambda;p)$.
    \item For $0<p<\bar p$,
    \begin{equation}
    \label{eq:lee-floor-value}
        G_L(\lambda;p)
        =\max_{\nu\geq0}\{G_L(\lambda+\nu)+\nu\,p\}.
    \end{equation}
    \item The bound $\beta_L(p)$ is nondecreasing in $p$.
    It equals $\beta_L$ when $p\leq\E[\pi_L(X)]$, and at
    $p=\bar p$ it equals the bound
    $\E[\psi_L(\pi_U(X),X)]/\E[\pi_U(X)]$ of
    Corollary~\ref{cor:lee-conditional-monotonicity}.
\end{enumerate}
\end{corollary}

The restriction \eqref{eq:lee-aggregate-floor} links the
choices of the share at different covariate values.
Part 2 shows that a single multiplier $\nu$ on the floor
restores the separate conditional problems: the restricted
function is the function $G_L$ evaluated at the shifted
candidate price $\lambda+\nu$.
The floor $p>0$ keeps the denominator positive, so the
corollary does not require
Assumption~\ref{ass:lee-positive-share}.
Part 3 places the bounds of this section on one scale, from
no restriction at small $p$ to monotonicity at $p=\bar p$.
For a value $c$, the \emph{breakdown point}
\begin{equation}
\label{eq:lee-breakdown-point-main}
    p^\dagger(c)
    =\inf\{p\in(0,\bar p]:\ G_L(c;p)\geq0\}
\end{equation}
is the smallest floor under which the data imply that the
average treatment effect of the always-selected is at least
$c$.
Equivalently, the conclusion holds for every cap on the share
selected only under control that is below
$\E[s(0,X)]-p^\dagger(c)$.
Appendix~\ref{app:lee-floor} proves the corollary and
describes the computation.

Theorem~\ref{thm:lee-dinkelbach} is our main result for
sharp Lee bounds without monotonicity.
It characterizes the sharp lower bound as the unique root
of a scalar function that is continuous and strictly
decreasing.
The linearization of a ratio at a candidate value has
precedents, which Section~\ref{sec:related-literature}
reviews.
What is new, to our knowledge, is the representation of the
sharp bound as the unique solution to a scalar moment
equation that jointly determines the population treatment
effect and the conditional shares of the always-selected.

\section{Influence function and efficiency bound}
\label{sec:lee-inference}

Section~\ref{sec:lee-selection} shows that the sharp lower
bound $\beta_L$ is the unique root of the scalar equation
$G_L(\lambda)=0$, where
\begin{equation}
\label{eq:ate-recall-G}
    G_L(\lambda)
    =\E\Big[\min_{t\in\Pi(X)}\{\psi_L(t,X)-\lambda t\}\Big].
\end{equation}
This section derives the influence function of $\beta_L$.
Section~\ref{sec:ate-overview} gives the influence function
in a general form.
Section~\ref{sec:lee-revisited} computes it in the selection
model and shows that it attains the semiparametric
efficiency bound.
Section~\ref{sec:nuisance-functions} turns the influence
function into an estimator and gives its asymptotic
properties.
We treat the average treatment effect, $a=(1,-1)$ in
\eqref{eq:lee-linear-target};
Appendix~\ref{app:lee-apo} covers the average potential
outcomes.

\subsection{Influence function}
\label{sec:ate-overview}

We observe an i.i.d.\ sample $(W_i)_{i=1}^n$ of the data
vector $W=(X,D,S,SY)$ from a distribution $P$, and $\E$
denotes expectation under $P$.
We maintain the conditions of
Theorem~\ref{thm:lee-dinkelbach}.
Write $s_d(x)=s(d,x)$, and let
\begin{equation}
\label{eq:if-propensity}
    e(x)=\Pr(D=1\mid X=x)
\end{equation}
denote the assignment probability.
The assignment probability is not assumed to be known.

\begin{assumption}[Overlap]
\label{ass:ate-overlap}
For some $\varepsilon>0$, almost surely and for $d=0,1$,
\[
    \varepsilon\leq e(X)\leq1-\varepsilon,
    \qquad
    \varepsilon\leq s_d(X)\leq1-\varepsilon .
\]
\end{assumption}

Assumption~\ref{ass:ate-overlap} has two parts.
The first is the usual overlap condition on the propensity
score: both arms are observed at every covariate value.
It holds by design in a randomized experiment.
The second keeps both selection probabilities away from
zero and one, so that each arm contains selected and
unselected individuals at every covariate value and the
outcome distribution among the selected is well defined.

\begin{assumption}[Outcome densities]
\label{ass:ate-regularity}
For $d=0,1$ and almost every $x$, the conditional outcome
distribution $F^d(\cdot,x)$ has a density $f^d(\cdot,x)$ on a
common compact support
$\mathcal Y=[\underline y,\overline y]$, and for some
$0<\underline f\leq\overline f<\infty$ and almost every
$y\in\mathcal Y$,
\[
    \underline f\leq f^d(y,X)\leq\overline f
    \qquad\text{almost surely.}
\]
\end{assumption}

Assumption~\ref{ass:ate-regularity} strengthens
Assumption~\ref{ass:lee-continuity}.
It asks for a continuous outcome with a bounded density and
for a bounded support.
The lower bound on the density makes the trimming cutoffs
well defined and stable, and the bounded support keeps the
outcome totals bounded.
Let $\Lambda$ be a compact interval of candidate prices
contained in
$(\underline y-\overline y,\overline y-\underline y)$, with
$\beta_L$ in its interior.
Set $Q^d(0,x)=\underline y$ and $Q^d(1,x)=\overline y$, and
extend each distribution function by zero and one outside
its support.

The distribution $P$ enters $G_L$ through three objects at
each covariate value: the profile $\psi_L(t,x)$ and the two
limits $\pi_L(x)$ and $\pi_U(x)$ of the feasible interval.
We study how $\beta_L$ responds to perturbations of $P$
through these three objects.
They are functions of $x$, not finite-dimensional
parameters. We use a bounded-score version of the conditional
mixture derivative in \citet{ChernozhukovNeweySyrgkanis2024}.
Indeed, for a bounded conditionally centered score $a$, the
conditional law with density $1+c a$ relative to the original
kernel is a probability law for small $c>0$. Mixing toward
this law with weight $u$ gives the tilt $1+uc a$.
Dividing its mixture derivative by $c$ yields the formula below.

\begin{definition}[Conditional influence function]
\label{def:cif}
Let $\tau(x;P)$ be a real-valued functional of the
conditional distribution of $W$ given $X=x$.
Consider the conditional kernels
$P_\epsilon(dw\mid x)=\{1+\epsilon\,a(w)\}\,P(dw\mid x)$
with bounded measurable $a$, $\E[a(W)\mid X]=0$, and fixed
marginal law of $X$.
A function $\phi_\tau(W)$ with $\E[\phi_\tau(W)\mid X]=0$ and
$\E[\phi_\tau(W)^2]<\infty$ is a \emph{conditional influence
function} of $\tau$ at $P$ if, for every such path and
almost every $x$,
\begin{equation}
\label{eq:cif-definition}
    \frac{d}{d\epsilon}\,\tau(x;P_\epsilon)\Big|_{\epsilon=0}
    =\E[\phi_\tau(W)\,a(W)\mid X=x].
\end{equation}
\end{definition}

Our aim is the unconditional counterpart for the bound
$\beta_L$ of Section~\ref{sec:lee-selection}.
A function $\varphi(W)$ with mean zero and finite variance is
an \emph{influence function} of $\beta_L$ at $P$ if, for
every regular path through $P$ with score $a(W)$,
\begin{equation}
\label{eq:if-definition}
    \frac{d}{d\epsilon}\,\beta_L(P_\epsilon)\Big|_{\epsilon=0}
    =\E[\varphi(W)\,a(W)].
\end{equation}
Appendix~\ref{app:lee-efficiency} specifies the paths.
Let
\begin{equation}
\label{eq:if-ML}
    M_L(\lambda)=\E[\pi^*(X,\lambda)],
    \qquad
    M_L=M_L(\beta_L),
\end{equation}
denote the aggregate share under the optimal share function,
which is positive by Assumption~\ref{ass:lee-positive-share}.
Let
\begin{equation}
\label{eq:if-slack}
    r^*(x,\lambda)
    =\partial_t\psi_L(\pi^*(x,\lambda),x)-\lambda
\end{equation}
denote the derivative of the conditional objective at the
optimal share.
It is zero when neither limit of $\Pi(x)$ binds, nonnegative
when the lower limit binds, and nonpositive when the upper
limit binds.

The influence function follows from two envelope arguments.
Differentiating the equation
$G_L(\beta_L(P_\epsilon);P_\epsilon)=0$ along a path and
using $G_L'(\beta_L)=-M_L$
(Proposition~\ref{prop:lee-derivative}) gives
\begin{equation}
\label{eq:if-sketch-root}
    \frac{d}{d\epsilon}\,\beta_L(P_\epsilon)\Big|_{\epsilon=0}
    =\frac{1}{M_L}\,
    \frac{d}{d\epsilon}\,G_L(\beta_L;P_\epsilon)
    \Big|_{\epsilon=0}.
\end{equation}
The function $G_L(\beta_L;P)$ is the mean of the conditional
value $\min_{t\in\Pi(x)}\{\psi_L(t,x)-\beta_L t\}$.
A perturbation of $P$ moves the profile, the two limits, and
the optimal share.
The optimal share minimizes the conditional objective, so
its movement has no first-order effect.
What remains is the movement of the profile at the optimal
share and, where a limit binds, the movement of that limit,
weighted by the derivative $r^*(x,\beta_L)$.

\begin{proposition}[Influence function]
\label{thm:ate-general-if}
Suppose Assumptions~\ref{ass:ate-overlap}
and~\ref{ass:ate-regularity} and the conditions of
Theorem~\ref{thm:lee-dinkelbach} hold.
Let $\phi_\psi(W;t)$, $\phi_{\pi_L}(W)$, and
$\phi_{\pi_U}(W)$ denote conditional influence functions of
$\psi_L(t,x)$ at a fixed share $t$ (using the extension
\eqref{eq:appx-psi-extended} and the continuous-in-share version
\eqref{eq:if-profile}), of $\pi_L(x)$, and of
$\pi_U(x)$, the last two at the covariate values at which
their weights in \eqref{eq:if-general} are nonzero.
Then
\begin{equation}
\label{eq:if-general}
\begin{split}
    \varphi_L^{e}(W)
    =\frac{1}{M_L}\Big\{
    &\psi_L(\pi^*(X,\beta_L),X)-\beta_L\,\pi^*(X,\beta_L)
    +\phi_\psi(W;\pi^*(X,\beta_L))\\
    &+\max\{r^*(X,\beta_L),0\}\,\phi_{\pi_L}(W)
    -\max\{-r^*(X,\beta_L),0\}\,\phi_{\pi_U}(W)\Big\}
\end{split}
\end{equation}
is an influence function of $\beta_L$.
\end{proposition}

The insight of Proposition~\ref{thm:ate-general-if} is in what the
influence function does not contain.
It has corrections for the profile and for the two limits of
the feasible interval, and none for the result of the
optimization, the optimal share $\pi^*(x,\beta_L)$.
This is the envelope theorem in a statistical form: a
first-stage error in an optimized quantity has no
first-order effect on the optimized value.
The corrections for the limits are weighted by the
multipliers on the two constraints, so they vanish where a
constraint is slack.
The factor $1/M_L$ is the negative reciprocal of the Jacobian in
Proposition~\ref{prop:lee-derivative}.

\subsection{Lee revisited}
\label{sec:lee-revisited}

This subsection gives the explicit form of the three
corrections in Proposition~\ref{thm:ate-general-if} for the
selection model, including the role of the propensity score
$e(x)$.
The resulting influence function is a moment function for
$\beta_L$, and we show that it attains the semiparametric
efficiency bound.
The selection residuals in the two arms are
\begin{equation}
\label{eq:if-residuals}
\begin{split}
    R_1(W)&=\frac{D}{e(X)}\,\{S-s_1(X)\},\\
    R_0(W)&=\frac{1-D}{1-e(X)}\,\{S-s_0(X)\}.
\end{split}
\end{equation}

\paragraph{Correction for the profile.}
Fix a share $t$.
By \eqref{eq:lee-ru}, $\psi_L(t,x)$ is the value of a problem
in two cutoffs, and at the optimum the cutoffs are
\begin{equation}
\label{eq:if-cutoffs}
    \bar q_1(t,x)=Q^1\Big(\frac{t}{s_1(x)},x\Big),
    \qquad
    \bar q_0(t,x)=Q^0\Big(1-\frac{t}{s_0(x)},x\Big).
\end{equation}
By Proposition~\ref{prop:lee-convexity}, their difference
is the derivative of the profile,
\begin{equation}
\label{eq:lee-dinkelbach-foc}
    \gamma(t,x)=\bar q_1(t,x)-\bar q_0(t,x)
    =\partial_t\psi_L(t,x).
\end{equation}
Let
\begin{equation}
\label{eq:if-hinges}
\begin{split}
    \bar h_1(t,x)
    &=\E\big[S\,(\bar q_1(t,X)-Y)_+\mid D=1,X=x\big],\\
    \bar h_0(t,x)
    &=\E\big[S\,(Y-\bar q_0(t,X))_+\mid D=0,X=x\big]
\end{split}
\end{equation}
denote the two hinge means, so that
$\psi_L(t,x)=t\,\gamma(t,x)-\bar h_1(t,x)-\bar h_0(t,x)$.
The cutoffs are optimal, so by the envelope theorem a
perturbation of the distribution changes $\psi_L(t,x)$ only
through the two hinge means.
The conditional influence function of the profile at a
fixed share is therefore
\begin{equation}
\label{eq:if-profile}
\begin{split}
    \phi_\psi(W;t)
    ={}&-\frac{D}{e(X)}
    \big\{S\,(\bar q_1(t,X)-Y)_+-\bar h_1(t,X)\big\}\\
    &-\frac{1-D}{1-e(X)}
    \big\{S\,(Y-\bar q_0(t,X))_+-\bar h_0(t,X)\big\}.
\end{split}
\end{equation}

\paragraph{Corrections for the limits.}
The lower limit
$\pi_L(x)=\max\{s_0(x)+s_1(x)-1,0\}$ moves one for one with
either selection probability where it is positive.
The upper limit $\pi_U(x)=\min\{s_0(x),s_1(x)\}$ moves only
with the smaller one.
Where the limits are differentiable in the selection
probabilities, their conditional influence functions are
\begin{equation}
\label{eq:if-limits}
\begin{split}
    \phi_{\pi_L}(W)
    &=\Ind\{s_0(X)+s_1(X)>1\}\,\{R_1(W)+R_0(W)\},\\
    \phi_{\pi_U}(W)&=R_{d^\dagger(X)}(W),
\end{split}
\end{equation}
where $d^\dagger(x)$ is the arm with the smaller selection
probability, with $d^\dagger(x)=1$ if $s_1(x)<s_0(x)$ and
$d^\dagger(x)=0$ otherwise.
By the chain rule, the profile evaluated at a limit has the
conditional influence function
\begin{equation}
\label{eq:if-profile-at-limit}
    \phi_\psi(W;\pi_L(X))
    +\gamma(\pi_L(X),X)\,\phi_{\pi_L}(W),
\end{equation}
and the same expression holds with $\pi_U$ in place of
$\pi_L$.

\paragraph{The balancing equation.}
\label{sec:balancing-equation}
\label{sec:ate-assumptions}

The influence function requires the optimal share
$\pi^*(x,\lambda)$ and the two cutoffs at that share.
Under monotonicity, the share is $s_0(x)$ and only the
treated arm is trimmed
(Corollary~\ref{cor:lee-monotonicity}).
Without monotonicity, both arms may have to be trimmed, and
the selection probabilities alone no longer determine how
much.

Fix $X=x$ and a candidate price $\lambda$.
An optimal share in the interior of $\Pi(x)$ has zero
slack, $\gamma(t,x)=\lambda$: the treated cutoff exceeds the
control cutoff by exactly $\lambda$.
We restate this condition in terms of the control cutoff.
Let $q$ denote the control cutoff, so that $q+\lambda$ is
the treated cutoff.
We retain control outcomes at or above $q$ and treated outcomes
at or below $q+\lambda$.
The two retained groups must account for the same share
of the population at $x$, since each represents the
always-selected.
The \emph{balancing cutoff} $q^\circ(x,\lambda)$ is the
value of $q$ that equates the two shares.
It solves the \emph{balancing equation}
\begin{equation}
\label{eq:nuisance-balance-foc}
    \underbrace{s_1(x)F^1(q+\lambda,x)}
               _{\text{treated lower tail}}
    =
    \underbrace{s_0(x)\{1-F^0(q,x)\}}
               _{\text{control upper tail}}.
\end{equation}
Multiplication by $s_d(x)$ is essential.
Retaining the same fraction of selected individuals in both
arms would leave more individuals in the arm with the higher
selection probability.
Let
\begin{equation}
\label{eq:balance-function}
    B(q,x,\lambda)=s_1(x)F^1(q+\lambda,x)
                  -s_0(x)\{1-F^0(q,x)\}
\end{equation}
denote the difference between the two shares.
It is nondecreasing in $q$: if too many treated individuals
remain, we lower $q$, and if too few remain, we raise it.
Under Assumptions~\ref{ass:ate-overlap} and~\ref{ass:ate-regularity}, the function
$B(\cdot,x,\lambda)$ rises continuously and strictly from
$-s_0(x)$ to $s_1(x)$, so the balancing equation has a
unique solution.

The common share at the solution is
\begin{equation}
\label{eq:balance-share}
    t^\circ(x,\lambda)
    =s_1(x)F^1(q^\circ(x,\lambda)+\lambda,x).
\end{equation}
By construction, $t^\circ(x,\lambda)$ cannot exceed the
smaller selection probability $\pi_U(x)$.
If it is below $\pi_L(x)$, we must retain at least
$\pi_L(x)$ in each arm.
By Lemma~\ref{lem:appx-optimal-share}, the optimal share
\eqref{eq:lee-dinkelbach-minimizer} is therefore
\begin{equation}
\label{eq:balance-to-share}
    \pi^*(x,\lambda)=\max\{\pi_L(x),\,t^\circ(x,\lambda)\},
\end{equation}
and the two trimming cutoffs are the cutoffs
\eqref{eq:if-cutoffs} at this share,
\begin{equation}
\label{eq:balance-to-cutoffs}
    q_d^*(x,\lambda)=\bar q_d\big(\pi^*(x,\lambda),x\big),
    \qquad d\in\{0,1\}.
\end{equation}
If neither limit of $\Pi(x)$ binds, then
$q_0^*(x,\lambda)=q^\circ(x,\lambda)$ and
$q_1^*(x,\lambda)=q^\circ(x,\lambda)+\lambda$.
If the upper limit binds, one arm is retained in full.
In terms of the cutoffs, the slack \eqref{eq:if-slack} is
$r^*(x,\lambda)=q_1^*(x,\lambda)-q_0^*(x,\lambda)-\lambda$.

\paragraph{The moment function.}
\label{sec:lee-moments}
\label{sec:ate-dual}

The term in braces in \eqref{eq:if-general}, evaluated at a
candidate price $\lambda$ and at candidate first-stage
functions, is the moment function that we use.
Let $\eta=(s_0,s_1,\pi,q_1,q_0)$ collect candidate
functions: two selection probabilities $s_d(x)$, a share
$\pi(x,\lambda)$, and two cutoffs $q_d(x,\lambda)$.
Let $h=(h_1,h_0)$ collect candidate hinge means
$h_d(x,\lambda)$, and let $e(x)$ also denote a candidate
propensity score.
The true values are
$\eta_0(\lambda)=(s_0,s_1,\pi^*,q_1^*,q_0^*)$, the hinge
means \eqref{eq:if-hinges} at the optimal share,
\begin{equation}
\label{eq:ate-true-hinges}
    h_d^*(x,\lambda)=\bar h_d\big(\pi^*(x,\lambda),x\big),
    \qquad d\in\{0,1\},
\end{equation}
and the assignment probability \eqref{eq:if-propensity}.
The slack of a candidate is
\begin{equation}
\label{eq:ate-slack-candidate}
    r(x,\lambda)=q_1(x,\lambda)-q_0(x,\lambda)-\lambda .
\end{equation}
The moment function is
\begin{equation}
\label{eq:ate-efficient-score}
\begin{split}
    m_L^{e}(W,\lambda,\eta,h,e)
    ={}&r(X,\lambda)\,\pi(X,\lambda)
       -h_1(X,\lambda)-h_0(X,\lambda)\\
    &-\frac{D}{e(X)}
       \Big\{S\,\big(q_1(X,\lambda)-Y\big)_+
       -h_1(X,\lambda)\Big\}\\
    &-\frac{1-D}{1-e(X)}
       \Big\{S\,\big(Y-q_0(X,\lambda)\big)_+
       -h_0(X,\lambda)\Big\}\\
    &+m_S(W,\lambda,\eta).
\end{split}
\end{equation}
The share part $m_S$ consists of the two limit corrections
\eqref{eq:if-limits}, weighted by the candidate slack,
\begin{equation}
\label{eq:ate-share-part}
\begin{split}
    m_S(W,\lambda,\eta)
    ={}&\max\{r(X,\lambda),0\}\,
       \Ind\{s_0(X)+s_1(X)>1\}\,
       \{R_1(W)+R_0(W)\}\\
    &-\max\{-r(X,\lambda),0\}\,
       R_{d^\dagger(X)}(W),
\end{split}
\end{equation}
where the residuals \eqref{eq:if-residuals} and the arm
$d^\dagger$ are formed with the candidate propensity score
and the candidate selection probabilities.

The first line of \eqref{eq:ate-efficient-score} is the
value of the conditional objective at the candidates: by
the correction for the profile above,
$\psi_L(t,x)-\lambda t$ equals the slack times the share
minus the two hinge means.
The second and third lines are the correction
\eqref{eq:if-profile} for the profile.
The propensity score multiplies residuals only.
These residuals have conditional mean zero given $(D,X)$
when the hinge means and the selection probabilities are
correct, so an error in the propensity score changes the
mean of the moment only through its product with the other
errors.
The last line is the correction for the limits.
There is no correction for the cutoffs and none for the
share.

\begin{proposition}[Identification by the moment]
\label{prop:ate-moment}
Under Assumptions~\ref{ass:ate-overlap}
and~\ref{ass:ate-regularity} and the conditions
of Theorem~\ref{thm:lee-dinkelbach}, for every
$\lambda\in\Lambda$, almost every $x$, and every candidate
propensity score $\widetilde e$ with
$\varepsilon\leq\widetilde e(x)\leq1-\varepsilon$,
\begin{equation}
\label{eq:ate-conditional-score-e}
    \E[m_L^{e}(W,\lambda,\eta_0(\lambda),h^*,\widetilde e)
    \mid X=x]
    =\min_{t\in\Pi(x)}\{\psi_L(t,x)-\lambda t\}.
\end{equation}
Consequently,
$\E[m_L^{e}(W,\lambda,\eta_0(\lambda),h^*,e)]=G_L(\lambda)$
for every $\lambda\in\Lambda$, and $\beta_L$ is the unique
solution in $\Lambda$ to the equation
$\E[m_L^{e}(W,\lambda,\eta_0(\lambda),h^*,e)]=0$.
\end{proposition}

By Proposition~\ref{prop:ate-moment}, the bound is
identified by a moment condition in the observed data, and
this identification does not rely on the propensity score.
The second property concerns the first stage.
Let $\widetilde\eta(\lambda)$ be
obtained by solving \eqref{eq:nuisance-balance-foc},
\eqref{eq:balance-to-share}, and
\eqref{eq:balance-to-cutoffs} under candidate selection
probabilities $\widetilde s_d$ and outcome distributions
$\widetilde F^d$ that satisfy the same bounds as the true
functions.
Measure their error by
\begin{equation}
\label{eq:ate-nuisance-distance}
    \delta(x)=\sum_{d=0}^1\Big\{
    |\widetilde s_d(x)-s_d(x)|
    +\sup_y|\widetilde F^d(y,x)-F^d(y,x)|\Big\}.
\end{equation}
Let $\widetilde h_d$ be candidate hinge means and
$\widetilde e$ a candidate propensity score with values in
$[\varepsilon,1-\varepsilon]$, with errors
\begin{equation}
\label{eq:ate-nuisance-distance-e}
    \delta_h(x,\lambda)
    =\sum_{d=0}^1
    |\widetilde h_d(x,\lambda)-h_d^*(x,\lambda)|,
    \qquad
    \delta_e(x)=|\widetilde e(x)-e(x)|.
\end{equation}

\begin{proposition}[Second-order bias of the moment]
\label{prop:ate-bias}
Under Assumptions~\ref{ass:ate-overlap}
and~\ref{ass:ate-regularity} and the conditions
of Theorem~\ref{thm:lee-dinkelbach}, there is a constant
$C$ such that, for every $\lambda\in\Lambda$ and almost
every $x$,
\begin{equation}
\label{eq:ate-bias-e}
\begin{split}
    &\Big|\E[m_L^{e}(W,\lambda,\widetilde\eta(\lambda),
    \widetilde h,\widetilde e)\mid X=x]
    -\min_{t\in\Pi(x)}\{\psi_L(t,x)-\lambda t\}\Big|\\
    &\qquad\leq C\,\Big\{\delta(x)^2
    +\delta_e(x)\,\big(\delta(x)+\delta_h(x,\lambda)\big)\Big\}.
\end{split}
\end{equation}
The constant $C$ does not depend on $x$, on $\lambda$, or on
the candidate functions.
\end{proposition}

By Proposition~\ref{prop:ate-bias}, an error of order
$\delta$ in the selection probabilities and the outcome
distributions changes the conditional mean of the moment by
at most order $\delta^2$, and an error in the propensity
score enters only through its product with the other
errors.
This conclusion requires recomputing the share and both
cutoffs under the perturbed distributions.
Moving one cutoff alone can break the balancing equation.
Appendix~\ref{app:ate-estimated-propensity} proves both
propositions.
If the assignment probability is known, the hinge means
can be dropped from the moment.
Appendix~\ref{app:ate-dual-score} treats this simpler
moment, and Appendix~\ref{app:lee-efficiency} shows that
its variance is larger.

\begin{theorem}[Semiparametric efficiency bound]
\label{thm:ate-efficiency}
Suppose Assumptions~\ref{ass:ate-overlap}
and~\ref{ass:ate-regularity} and the conditions of
Theorem~\ref{thm:lee-dinkelbach} hold.
The function
\begin{equation}
\label{eq:if-lee}
    \varphi_L^{e}(W)
    =\frac{m_L^{e}\big(W,\beta_L,\eta_0(\beta_L),h^*,e\big)}
    {M_L}
\end{equation}
is the influence function \eqref{eq:if-general} with the
corrections \eqref{eq:if-profile} and \eqref{eq:if-limits}.
It is the efficient influence function of $\beta_L$, and the
semiparametric efficiency bound for $\beta_L$ is
$\E[\varphi_L^{e}(W)^2]$.
\end{theorem}

The moment function of this subsection is therefore the
influence function of Proposition~\ref{thm:ate-general-if}, up to
the factor $1/M_L$ and evaluated at a candidate price.
Appendix~\ref{app:lee-efficiency} proves
Proposition~\ref{thm:ate-general-if} and
Theorem~\ref{thm:ate-efficiency}, and it treats the case of a
known assignment probability.

\section{Estimation and inference}
\label{sec:nuisance-functions}
\label{sec:ate-crossfit-evaluation}

The estimator has three steps.
The first step constructs fitted values of the first-stage
functions.
The second step evaluates the estimated moment function at a
candidate price.
The third step finds the root of the sample moment and
reports a standard error.

\begin{definition}[Cross-fitted first stage]
\label{def:ate-crossfit}
Partition the indices $\{1,\ldots,n\}$, independently of the
data, into a fixed number $V\geq2$ of folds
$I_1,\ldots,I_V$ with proportions bounded away from zero.
For each fold $I_v$, construct estimators
$\widehat e(x)$, $\widehat s_d(x)$, and $\widehat F^d(y,x)$ of
the propensity score, the selection probabilities, and the
conditional outcome distributions from the observations
outside $I_v$, with quantile functions $\widehat Q^d(u,x)$.
The fitted functions satisfy the bounds of
Assumptions~\ref{ass:ate-overlap}
and~\ref{ass:ate-regularity}.
For an observation $i\in I_v$, the fitted values are those of
the estimators constructed outside $I_v$.
\end{definition}

The first-stage functions do not depend on the candidate
price and are fitted once.
Appendix~\ref{app:additional} gives one construction, on a
grid of outcome thresholds; see also \citet{Semenova2025}
and \citet{Olma2021} for related estimators of quantiles and
trimmed means.
Algorithm~\ref{alg:nuisance-fitting} computes the estimated
moment function for one observation at one candidate price.

\par\medskip\noindent
\begin{minipage}{\linewidth}
\setstretch{1.06}
\hrule\smallskip
\begin{algorithm}[Estimated moment function]
\label{alg:nuisance-fitting}
\leavevmode
\begin{algorithmic}[1]
\Require a candidate price $\lambda$; an observation
  $W_i$ with $x=X_i$ and $i\in I_v$; the functions
  $\widehat e(x)$, $\widehat s_d(x)$,
  $\widehat F^d(y,x)$, $\widehat Q^d(u,x)$ fitted outside $I_v$
\State solve the balancing equation
  $\widehat s_1(x)\,\widehat F^1(q+\lambda,x)
  =\widehat s_0(x)\,\{1-\widehat F^0(q,x)\}$
  for $q=\widehat q^\circ(x,\lambda)$
\State $\widehat t^\circ(x,\lambda)\gets
  \widehat s_1(x)\,
  \widehat F^1\big(\widehat q^\circ(x,\lambda)+\lambda,x\big)$
  \Comment{common share}
\State $\widehat\pi(x,\lambda)\gets\max\big\{
  (\widehat s_0(x)+\widehat s_1(x)-1)_+,\,
  \widehat t^\circ(x,\lambda)\big\}$
  \Comment{optimal share}
\State $\widehat q_1(x,\lambda)\gets
  \widehat Q^1\big(\widehat\pi(x,\lambda)/\widehat s_1(x),x\big)$
  \Comment{treated cutoff}
\State $\widehat q_0(x,\lambda)\gets
  \widehat Q^0\big(1-\widehat\pi(x,\lambda)/\widehat s_0(x),x\big)$
  \Comment{control cutoff}
\State $\widehat h_1(x,\lambda)$,
  $\widehat h_0(x,\lambda)\gets$ the integrals
  \eqref{eq:appx-fitted-hinge-1} and
  \eqref{eq:appx-fitted-hinge-0} at the two cutoffs
  \Comment{hinge means}
\State $\widehat m_i(\lambda)\gets
  m_L^{e}\big(W_i,\lambda,\widehat\eta(\lambda),
  \widehat h,\widehat e\big)$, the moment function
  \eqref{eq:ate-efficient-score} evaluated at
  $\widehat e(x)$, $\widehat s_0(x)$, $\widehat s_1(x)$,
  $\widehat\pi(x,\lambda)$, $\widehat q_d(x,\lambda)$, and
  $\widehat h_d(x,\lambda)$
\Ensure the estimated moment $\widehat m_i(\lambda)$ and the
  estimated optimal share
  $\widehat\pi_i(\lambda)=\widehat\pi(X_i,\lambda)$
\end{algorithmic}
\end{algorithm}
\smallskip\hrule
\end{minipage}
\par\medskip

\begin{definition}[Sample moment]
\label{def:ate-sample-G}
For a candidate price $\lambda$, let
\begin{equation}
\label{eq:ate-crossfit-moment}
    \widehat G_L(\lambda)
    =\frac1n\sum_{i=1}^n\widehat m_i(\lambda)
\end{equation}
and
\begin{equation}
\label{eq:ate-crossfit-share}
    \widehat M_L(\lambda)
    =\frac1n\sum_{i=1}^n\widehat\pi_i(\lambda),
\end{equation}
where $\widehat m_i(\lambda)$ and $\widehat\pi_i(\lambda)$ are
the outputs of Algorithm~\ref{alg:nuisance-fitting}.
\end{definition}

The function $\widehat G_L$ estimates $G_L$, and
$\widehat M_L(\lambda)$ estimates
$M_L(\lambda)=-G_L'(\lambda)$.
The estimator $\widehat\beta_L$ is a root of $\widehat G_L$.
Algorithm~\ref{alg:ate-estimator} computes it.
Each iteration halves a search interval and then attempts a
Newton step, which in this problem is the update of
\cite{Dinkelbach}: from a candidate price $\xi$, the step
moves to $\xi+\widehat G_L(\xi)/\widehat M_L(\xi)$, the
value of the ratio at the estimated optimal share function.
The step is used only if it falls inside the current
interval, so the interval at least halves in every
iteration whether or not the step is accepted.

\par\medskip\noindent
\begin{minipage}{\linewidth}
\setstretch{1.06}
\hrule\smallskip
\begin{algorithm}[Newton bisection for the sharp bound]
\label{alg:ate-estimator}
\leavevmode
\begin{algorithmic}[1]
\Require the functions $\widehat G_L$ and $\widehat M_L$ of
  Definition~\ref{def:ate-sample-G}; an interval
  $[l_0,u_0]\subseteq\Lambda$; the number of iterations $K$
\If{$\widehat G_L(l_0)=0$ or $\widehat G_L(u_0)=0$}
  \State set $\widehat\beta_L$ to that endpoint and skip
    the iterations
\EndIf
\If{$\widehat G_L(l_0)<0$ or $\widehat G_L(u_0)>0$}
  \State report that the endpoint signs required for the
    search are absent, set
    $\widehat\beta_L\gets(l_0+u_0)/2$, and skip the
    iterations
\EndIf
\State $l\gets l_0$, $u\gets u_0$
\For{$k=1,\ldots,K$}
  \State $\xi\gets(l+u)/2$
    \Comment{bisection step}
  \If{$\widehat G_L(\xi)>0$}
    \State $l\gets\xi$
  \Else
    \State $u\gets\xi$
  \EndIf
  \State $p\gets\xi+\widehat G_L(\xi)/\widehat M_L(\xi)$
    if $\widehat M_L(\xi)>0$
    \Comment{Newton step}
  \If{$\widehat M_L(\xi)>0$ and $l<p<u$}
    \If{$\widehat G_L(p)>0$}
      \State $l\gets p$
    \Else
      \State $u\gets p$
    \EndIf
  \EndIf
\EndFor
\State $\widehat\beta_L\gets(l+u)/2$
\Ensure the estimate $\widehat\beta_L$
\end{algorithmic}
\end{algorithm}
\smallskip\hrule
\end{minipage}
\par\medskip

The sample moment $\widehat G_L$ need not be monotone.
The algorithm keeps the signs
$\widehat G_L(l)>0\geq\widehat G_L(u)$ at the ends of the
search interval throughout, so a sign change of
$\widehat G_L$ stays inside it, and the output is an
approximate root.
A failed sign check means that the required endpoint signs
are absent, not that $\widehat G_L$ has no root in the
interval.
On that event, which has vanishing probability under
Theorem~\ref{thm:ate-consistency}, the estimate is the
midpoint of the initial interval, so that the probability
statements below are well defined.

\begin{definition}[Standard error and confidence interval]
\label{def:ate-se}
Let
\begin{equation}
\label{eq:ate-variance-estimator}
    \widehat V_L=
    \frac{n^{-1}\sum_{i=1}^n
          \big\{\widehat m_i(\widehat\beta_L)
          -\widehat G_L(\widehat\beta_L)\big\}^2}
         {\widehat M_L(\widehat\beta_L)^2}.
\end{equation}
The standard error of $\widehat\beta_L$ is
$\sqrt{\widehat V_L/n}$, and the $(1-\alpha)$ confidence
interval for $\beta_L$ is
\begin{equation}
\label{eq:ate-ci-def}
    \widehat\beta_L\ \pm\
    z_{1-\alpha/2}\sqrt{\widehat V_L/n},
\end{equation}
where $z_p$ is the standard normal $p$-quantile.
If $\widehat M_L(\widehat\beta_L)=0$, the standard error is
not reported.
\end{definition}

The variance estimator is the sample variance of the
estimated influence function \eqref{eq:if-lee}.
Its denominator is the squared estimate of the aggregate
share $M_L$, so a smaller share of the always-selected
amplifies the sampling error.

\subsection{Asymptotic results}
\label{sec:ate-results}
\label{sec:ate-inference-result}

Algorithm~\ref{alg:ate-estimator} chooses its evaluation
points using the data, so we control the error of the
sample moment over the whole interval $\Lambda$.

\begin{assumption}[Uniform convergence]
\label{ass:ate-uniform-convergence}
\[
    \Delta_n:=\sup_{\lambda\in\Lambda}
    |\widehat G_L(\lambda)-G_L(\lambda)|=o_p(1).
\]
\end{assumption}

Let $\underline M:=\E[\pi_L(X)]$, which is positive under
Assumption~\ref{ass:lee-positive-share}.
By Proposition~\ref{prop:lee-derivative}, increasing the
candidate price by one unit lowers $G_L$ by at least
$\underline M$.
An error in the moment therefore translates into an error
in the effect that is at most $1/\underline M$ times as large.

\begin{theorem}[Consistency]
\label{thm:ate-consistency}
\label{prop:ate-consistency}
Suppose the conditions of
Theorem~\ref{thm:lee-dinkelbach} and
Assumption~\ref{ass:ate-uniform-convergence} hold, and
$l_0<\beta_L<u_0$.
The event
$\mathcal B_n=\{\widehat G_L(l_0)>0>\widehat G_L(u_0)\}$
has probability tending to one.
On $\mathcal B_n$, for every integer $K\geq0$, the output
$\widehat\beta_L^{(K)}$ of
Algorithm~\ref{alg:ate-estimator} with $K$ iterations
satisfies
\begin{equation}
\label{eq:ate-finite-iteration-error}
    |\widehat\beta_L^{(K)}-\beta_L|
    \leq\frac{\Delta_n}{\underline M}+\frac{u_0-l_0}{2^{K+1}}.
\end{equation}
Consequently, if $K_n\to\infty$, then
$\widehat\beta_L=\widehat\beta_L^{(K_n)}\to_p\beta_L$.
\end{theorem}

The first term in \eqref{eq:ate-finite-iteration-error}
is statistical error, and the second is the error from
stopping after $K$ iterations.
Assumption~\ref{ass:ate-first-stage} in
Appendix~\ref{app:rate-details} states the first-stage conditions.
They involve two rates.
The rate $\rho_n$ bounds the $L_2$ norm of the error
$\delta(x)$ in \eqref{eq:ate-nuisance-distance} of the fitted
selection probabilities and outcome distributions.
The rate $\rho_{e,n}$ bounds the $L_2$ norm of the error
$\delta_e(x)$ of the fitted propensity score.
Algorithm~\ref{alg:nuisance-fitting} solves the balancing
equation exactly, so the hinge means inherit the rate
$\rho_n$.
For the distribution regressions on a grid of mesh $h_n$ in
Appendix~\ref{app:ate-grid}, $\rho_n$ is the rate of the
binary regressions plus $h_n$.
Under that assumption and
Assumptions~\ref{ass:ate-overlap} and~\ref{ass:ate-regularity},
Appendix~\ref{app:ate-estimated-propensity} establishes
\begin{equation}
\label{eq:ate-uniform-error}
    \Delta_n=O_p(n^{-1/2}+\rho_n^2+\rho_n\rho_{e,n}).
\end{equation}

\begin{theorem}[Limit theorem]
\label{thm:ate-if}
Maintain the sampling and fitting conditions in
Appendix~\ref{app:rate-details}, including
Assumptions~\ref{ass:ate-overlap},
\ref{ass:ate-regularity}, and~\ref{ass:ate-first-stage}, and
the conditions of Theorem~\ref{thm:ate-consistency}.
Suppose the balancing equation is solved exactly, as in
Algorithm~\ref{alg:nuisance-fitting},
$\sqrt n(\rho_n^2+\rho_n\rho_{e,n})\to0$, and
$\sqrt n\,(u_0-l_0)2^{-K_n}\to0$.
Let $\varphi_L^{e}$ be the efficient influence function
\eqref{eq:if-general}, and let
$V_L=\E[\varphi_L^{e}(W)^2]$.
Then
\begin{equation}
\label{eq:ate-root-expansion-e}
    \sqrt n(\widehat\beta_L-\beta_L)
    =\frac1{\sqrt n}\sum_{i=1}^n\varphi_L^{e}(W_i)+o_p(1)
    \rightsquigarrow N(0,V_L).
\end{equation}
\end{theorem}

\begin{theorem}[Consistency of the variance estimator]
\label{thm:ate-variance}
Under the conditions of Theorem~\ref{thm:ate-if}, the
estimator \eqref{eq:ate-variance-estimator} satisfies
\begin{equation}
\label{eq:ate-variance-consistency}
    \widehat V_L\to_p V_L .
\end{equation}
If $V_L>0$, then
\begin{equation}
\label{eq:ate-studentized}
    \frac{\sqrt n(\widehat\beta_L-\beta_L)}
         {\sqrt{\widehat V_L}}
    \rightsquigarrow N(0,1),
\end{equation}
and the confidence interval \eqref{eq:ate-ci-def} covers
$\beta_L$ with probability approaching $1-\alpha$.
\end{theorem}

Theorems~\ref{thm:ate-if} and~\ref{thm:ate-variance} are
pointwise statements.
They hold for a fixed distribution $P$ that satisfies
Assumptions~\ref{ass:ate-overlap}
and~\ref{ass:ate-regularity}.
Under these assumptions, the outcome distributions have no
point masses, and the limits $\pi_L(x)$ and $\pi_U(x)$ enter
the moment function only away from their kinks
(parts 3 and 5 of Lemma~\ref{lem:appx-balancing}), so no point mass of
covariate values sits at a kink where a correction is
active.
The theorems do not deliver convergence that is uniform over
distributions.
In particular, they do not cover sequences of distributions
along which the outcome distributions approach point masses,
the selection probabilities approach the kinks of the limits
while a constraint binds, or the minimum share
$\underline M$ approaches zero.

Theorem~\ref{thm:ate-efficiency} is in the spirit of
\citet[Theorem~1]{LuedtkeVanDerLaan2016}.
They study the mean outcome under an optimal treatment rule,
which is the mean of a pointwise maximum of regression
functions, and they give a necessary and sufficient
condition for its pathwise differentiability, together with
pointwise inference.
The minimal share of the always-selected,
\begin{equation}
\label{eq:minimal-share-max}
    \underline M=\E[\max\{s_0(X)+s_1(X)-1,\,0\}],
\end{equation}
is a functional of the same form, and it is pathwise
differentiable when $s_0(X)+s_1(X)\neq1$ almost surely.
We extend this type of result to the sharp bound.
The extension is less direct, because the bound is not an
explicit functional of the data distribution: it is the
root of a moment equation whose moment is the value of an
optimization problem.
Two features of the result are specific to this problem.
First, the kinks of the limits $\pi_L(x)$ and $\pi_U(x)$
do not restrict the distributions at which the bound is
pathwise differentiable, because under
Assumptions~\ref{ass:ate-overlap}
and~\ref{ass:ate-regularity} a limit binds only away from
its kink.
Second, the counterpart of a non-unique optimal treatment
rule is a non-unique optimal share.
Assumption~\ref{ass:lee-continuity} rules it out, and
Appendix~\ref{app:lee-atoms} shows that $G_L$ can have a
kink at $\beta_L$ without it.

\paragraph{A confidence region for the identified set.}
\label{rem:identified-set-ci}
By Appendix~\ref{app:lee-upper}, the upper bound $\beta_U$ is
the negative of the lower bound for the outcome $-Y$.
Applying Algorithm~\ref{alg:ate-estimator} to $-Y$ gives an
estimate $\widehat\beta_U$ with standard error
$\widehat{\mathrm{se}}(\widehat\beta_U)$.
By Theorems~\ref{thm:ate-if} and~\ref{thm:ate-variance}
applied to each bound and the union bound, the interval
\begin{equation}
\label{eq:identified-set-ci}
    \Big[\widehat\beta_L
    -z_{1-\alpha/2}\,\widehat{\mathrm{se}}(\widehat\beta_L),\
    \widehat\beta_U
    +z_{1-\alpha/2}\,\widehat{\mathrm{se}}(\widehat\beta_U)\Big]
\end{equation}
contains the identified set $[\beta_L,\beta_U]$ with
asymptotic probability at least $1-\alpha$.
The region is conservative, because it does not use the
joint distribution of the two estimates.

\section{General response types}
\label{sec:general-dinkelbach}

This section extends the representation of
Section~\ref{sec:lee-selection} to the class of potential
outcomes models of \citet{NavjeevanPintoSantos2026}.
Section~\ref{sec:general-framework} reviews the framework.
Section~\ref{sec:examples} gives three examples.
Section~\ref{sec:general-measures} gives the fixed point
representation for general measures.
Section~\ref{sec:general-assumptions} specializes to a
discrete outcome and writes the missing-data problem and the
selection model in this form, and Section~\ref{sec:general-main-result} gives the
fixed point representation for discrete outcomes.
Section~\ref{sec:general-moment} gives a moment condition,
Section~\ref{sec:general-efficiency} gives the
semiparametric efficiency bound, and
Section~\ref{sec:general-algorithm} constructs the
fixed point iteration.

Two remarks on scope and notation.
First, Theorem~\ref{thm:general-measures} holds for a
general outcome distribution, and the selection model of
Section~\ref{sec:lee-selection} with a continuous outcome is
a special case of it.
The moment condition, the efficiency bound, and the
algorithm of this section assume that the outcome takes
finitely many values, which makes the conditional problem a
finite linear program.
Second, in Section~\ref{sec:lee-selection} the assignment and
the treatment coincide and are both denoted $D$.
In this section, $Z$ is the assignment and $D$ is the
treatment received.
The symbols $g$, $m$, $c$, $\omega$, $\nu$, and $B$ are defined
anew below for this section and its proofs.
The symbols $M_L,G_L,\psi_L$ and $\Pi(x)$ refer here to
the general program. The scalar $p$ in the aggregate restriction
is local to that restriction. Subscripted $\gamma$ denotes cell
probabilities here, $\xi$ denotes cell measures, and $\nu$
denotes dual variables. Appendix~\ref{app:general-sequential}
uses $\rho$ for a treatment type table.

\subsection{Framework}
\label{sec:general-framework}

We adopt the framework of \citet{NavjeevanPintoSantos2026};
see also \citet{BaiMoon}, who use it for inference on
generalized principal strata.
Let $Y\in\mathcal Y\subseteq\mathbb R$ denote the outcome
of interest.
Let $D\in\mathcal D$ denote the treatment configuration, and
let $Z\in\mathcal Z$ denote the instrument.
Both $D$ and $Z$ may be vector-valued, and their supports are
finite, with $2\leq|\mathcal D|<\infty$ and
$2\leq|\mathcal Z|<\infty$.
Let $X\in\mathcal X$ denote a vector of baseline covariates
determined before the instrument is assigned.

For each $d\in\mathcal D$, let $Y(d)\in\mathcal Y$ denote
the potential outcome under treatment configuration $d$.
For each $z\in\mathcal Z$, let $D(z)\in\mathcal D$ denote
the treatment configuration realized under instrument
value $z$.
The realized outcome is
\begin{equation}
\label{eq:outcome}
    Y=\sum_{d\in\mathcal D}Y(d)\Ind\{D=d\},
\end{equation}
and the realized treatment configuration is
\begin{equation}
\label{eq:treat}
    D=\sum_{z\in\mathcal Z}D(z)\Ind\{Z=z\}.
\end{equation}
Indexing the potential outcomes by $d$ alone incorporates
the exclusion restriction that the instrument affects the
outcome only through the realized treatment configuration.

We collect the potential outcomes in the vector
$R_o=(Y(d):d\in\mathcal D)$, the outcome response type, and
the potential treatment configurations in the vector
$R_t=(D(z):z\in\mathcal Z)$, the treatment response type.
The full response type is $R=(R_o,R_t)$, with values in
$\mathcal R$.
A principal stratum is a subpopulation of individuals who
share the same treatment response type
\citep{FrangakisRubin2002}.
More generally, for a subset $\mathcal R'\subseteq\mathcal R$,
the generalized principal stratum is the subpopulation
$\{R\in\mathcal R'\}$.
Our parameter of interest is the average treatment effect
within a generalized principal stratum,
\begin{equation}
\label{eq:target-parameter}
    \theta=\E[Y(d)-Y(d')\mid R\in\mathcal R'],
\end{equation}
for given treatment configurations $d,d'\in\mathcal D$.
Write $g(R)=Y(d)-Y(d')$.

We observe $W=(Y,D,Z,X)$, with distribution $P$.
The response type $R$ is not observed.
Let $Q$ denote a joint distribution of $(R,Z,X)$.
Equations \eqref{eq:outcome} and \eqref{eq:treat} define a
map $T$ with $W=T(R,Z,X)$, and $Q$ generates the observed
distribution if $P=Q\circ T^{-1}$.

\begin{assumption}[Instrument exogeneity]
\label{ass:instrument-exogeneity}
The response type is independent of the instrument
conditional on covariates,
\[
    R\indep Z\mid X,
\]
and $e_z(x):=\Pr(Z=z\mid X=x)>0$ for every $z\in\mathcal Z$
and almost every $x$.
\end{assumption}

\begin{assumption}[Response type restrictions]
\label{ass:response-types}
For a specified subset $\mathcal R_0\subseteq\mathcal R$,
\[
    \Pr(R\in\mathcal R_0\mid X)=1
    \quad\text{almost surely.}
\]
\end{assumption}

The set $\mathcal R_0$ can restrict treatment responses,
outcome responses, or both.
Treatment monotonicity, for instance, rules out certain
values of $R_t$.
Let $\mathcal Q$ denote the class of distributions that
satisfy Assumptions~\ref{ass:instrument-exogeneity}
and~\ref{ass:response-types}, and let
\begin{equation}
\label{eq:compatible-class}
    \mathcal Q_0(P,\mathcal Q)
    =\{Q\in\mathcal Q:\ P=Q\circ T^{-1}\}
\end{equation}
denote the class of compatible distributions.
For $Q\in\mathcal Q_0(P,\mathcal Q)$, write
\begin{equation}
\label{eq:target-ratio}
    \theta(Q)=\frac{N(Q)}{M(Q)},
    \qquad
    N(Q)=\E_Q[g(R)\Ind\{R\in\mathcal R'\}],
    \qquad
    M(Q)=Q(R\in\mathcal R').
\end{equation}
The numerator averages $g(R)$ over the whole population,
assigning zero outside the stratum, and the denominator is
the share of the stratum.
The identified set is the set of values $\theta(Q)$ over
compatible distributions with $M(Q)>0$, and its sharp bounds
are
\begin{equation}
\label{eq:identified-set}
    \beta_L=\inf_{Q}\theta(Q),
    \qquad
    \beta_U=\sup_{Q}\theta(Q).
\end{equation}
The selection model of Section~\ref{sec:lee-selection} is the
special case in which the response type is augmented with
the potential selection indicators and
$\mathcal R'=\{S(0)=S(1)=1\}$.

\subsection{Examples}
\label{sec:examples}

\begin{example}[Program evaluation with close substitutes]
\label{ex:kline-walters}
Consider the evaluation of the Head Start preschool program
in \cite{KlineWalters2016}; see also \cite{Kamat2024}.
Let $Z\in\{0,1\}$ denote a randomized offer to attend
Head Start, and let $D\in\{h,c,n\}$ denote the child's
preschool choice: Head Start ($h$), a competing preschool
($c$), or home care ($n$).
The treatment response type is $R_t=(D(0),D(1))$.
For each $j\in\{c,n\}$, consider the principal stratum
$\{D(0)=j,\,D(1)=h\}$ of children induced to attend
Head Start who would otherwise choose $j$.
The corresponding average treatment effects, the sub-LATEs,
are
\begin{equation}
\label{eq:kw-target}
    \theta_j=\E[Y(h)-Y(j)\mid D(0)=j,\,D(1)=h],
    \qquad j\in\{c,n\}.
\end{equation}
\cite{KlineWalters2016} require that an offer can change
the preschool choice only by inducing participation in
Head Start,
\begin{equation}
\label{eq:kw-monotonicity}
    \Pr(D(1)\neq D(0),\,D(1)\neq h)=0 .
\end{equation}
Under this restriction, the conditional shares of the two
strata are point-identified,
\begin{equation}
\label{eq:kw-shares}
    \pi_j(x)
    =\Pr(D=j\mid Z=0,X=x)-\Pr(D=j\mid Z=1,X=x),
    \qquad j\in\{c,n\},
\end{equation}
but each sub-LATE is only partially identified.
\end{example}

\begin{example}[Three-arm trials with noncompliance]
\label{ex:cheng-small}
Consider a randomized trial with two active treatments and
a control treatment, as in \cite{ChengSmall2006}.
Let $Z,D\in\{0,1,2\}$ denote the treatment assigned and the
treatment received, where $0$ denotes control.
Suppose $D(z)\in\{0,z\}$ for every $z$.
The treatment response type $R_t=(D(0),D(1),D(2))$ then
takes four values,
\[
    (0,0,0),\qquad(0,1,0),\qquad(0,0,2),\qquad(0,1,2).
\]
The target population is the stratum of joint compliers,
$\{R_t=(0,1,2)\}$, and the parameter of interest is
\begin{equation}
\label{eq:cs-target}
    \theta=\E[Y(1)-Y(2)\mid R_t=(0,1,2)].
\end{equation}
Without a further restriction, the share of joint compliers
is only partially identified.
Unlike in the selection model, the observed outcomes
restrict this share.
The outcome $Y(0)$ of an individual who declines both offers
appears in the control cell under all three assignments, so
the three control-cell outcome distributions share a common
component.
\end{example}

\begin{example}[Mediation analysis]
\label{ex:kwon-roth}
Let $A\in\{0,1\}$ denote a randomized treatment and let
$M(a)\in\mathcal M$ denote the potential value of a discrete
mediator under assignment $a$, as in \cite{KwonRoth2026}.
Set $Z=A$ and $D=(A,M)$, so that $D(z)=(z,M(z))$, and let
$Y(a,m)$ denote the potential outcome.
For a mediator value $m$, the target population is the
stratum $\{M(0)=M(1)=m\}$ of individuals whose mediator is
not affected by the treatment, and the parameter of interest
is the average direct effect
\begin{equation}
\label{eq:kr-target}
    \theta=\E[Y(1,m)-Y(0,m)\mid M(0)=M(1)=m].
\end{equation}
\citet[Appendix~B.1]{KwonRoth2026} derive bounds on this
parameter in a framework in which the shares of the mediator
response types can be partially identified, for example when
the restrictions on these types admit defiers.
Without restrictions on the mediator responses, this example
reduces to the selection model.
Let $S_m=\Ind\{M=m\}$.
The observed vector $(X,A,S_m,S_mY)$ has the structure of
$(X,D,S,SY)$ in Section~\ref{sec:lee-selection}, with
$S_m(a)=\Ind\{M(a)=m\}$ in place of $S(a)$, and the stratum
$\{S_m(0)=S_m(1)=1\}$ is the target population.
The results of Sections~\ref{sec:lee-selection},
\ref{sec:lee-inference},
and~\ref{sec:nuisance-functions} then apply without change, with
the selection probabilities
$\Pr(M=m\mid A=a,X=x)$ and the outcome distributions among
individuals with $M=m$ in each arm.
Relative to \cite{KwonRoth2026}, they add baseline covariates,
the fixed point representation of the sharp bound, and its
efficient estimation.
Observations with $M\neq m$ are kept, and they enter through
the selection probabilities.
Appendix~\ref{app:proofs-general} verifies the reduction.
\end{example}

\subsection{Fixed point representation for general measures}
\label{sec:general-measures}

This subsection gives the representation without a
restriction on the support of the outcome.
The outcome can be discrete, continuous, or mixed, and the
response type can take infinitely many values.

Under Assumption~\ref{ass:instrument-exogeneity}, a
compatible distribution factors as
\begin{equation}
\label{eq:general-factorization}
    Q(dr,dz,dx)=\omega_x(dr)\,e_z(x)\,P_X(dx),
\end{equation}
where $\omega_x$ is the conditional law of the response type
given $X=x$, a probability measure on $\mathcal R_0$.
Let $O_z(r)$ denote the pair $(Y,D)$ observed for response
type $r$ under assignment $z$, and let $P_z(\cdot\mid x)$
denote the conditional distribution of $(Y,D)$ given $Z=z$
and $X=x$.
The set of compatible conditional laws at $x$ is
\begin{equation}
\label{eq:general-C-measures}
    \mathcal C(x)=\big\{\omega:\
    \omega\big(O_z(R)\in B\big)=P_z(B\mid x)
    \ \text{for every }z\in\mathcal Z
    \text{ and every Borel set }B\big\},
\end{equation}
where $\omega$ ranges over the probability measures on
$\mathcal R_0$.
A distribution of the form \eqref{eq:general-factorization}
is compatible if and only if $\omega_X\in\mathcal C(X)$ almost
surely.
Let $m(r)=\Ind\{r\in\mathcal R'\}$ and $c(r)=m(r)\,g(r)$.
For a compatible distribution with conditional laws $\omega_x$,
\begin{equation}
\label{eq:general-NM-measures}
    N(Q)=\E\Big[\int c\,d\omega_X\Big],
    \qquad
    M(Q)=\E\Big[\int m\,d\omega_X\Big].
\end{equation}
Both are linear in the conditional laws.

\begin{assumption}[Integrability and positive share]
\label{ass:general-measures}
\leavevmode
\begin{enumerate}[label=(\roman*)]
\item The class $\mathcal Q_0(P,\mathcal Q)$ is nonempty, and
  there is a function $k(x)$ with $\E[k(X)]<\infty$ such
  that, for almost every $x$, $\int|c|\,d\omega\leq k(x)$ for
  every $\omega\in\mathcal C(x)$.
\item The smallest share of the target population is
  positive,
  \begin{equation}
  \label{eq:general-delta-measures}
      \underline M
      =\inf_{Q\in\mathcal Q_0(P,\mathcal Q)}M(Q)>0 .
  \end{equation}
\end{enumerate}
\end{assumption}

Part (i) holds with a constant $k$ if the outcome is
bounded.
In the selection model it holds with the function $k(x)$ in
\eqref{eq:appx-envelope} under the moment condition of
Proposition~\ref{lem:lee-no-monotonicity}, because the
outcomes of the always-selected are observed in both arms.
It can fail if the target population has a potential outcome
that is never observed and the outcome is unbounded.
Part (ii) is the analog of
Assumption~\ref{ass:lee-positive-share}.
Define
\begin{equation}
\label{eq:general-G-measures}
    G_L(\lambda)
    =\inf_{Q\in\mathcal Q_0(P,\mathcal Q)}
    \{N(Q)-\lambda\,M(Q)\}.
\end{equation}

Throughout this section $\mathcal X$ and $\mathcal Y$ are standard
Borel spaces (with $\mathcal Y$ Borel in $\R$), and
$\mathcal R_0$ and $\mathcal R'$ are Borel. We use Borel
versions of conditional laws and of the integrable envelope.

\begin{theorem}[Fixed point representation for general measures]
\label{thm:general-measures}
Suppose Assumptions~\ref{ass:instrument-exogeneity},
\ref{ass:response-types}, and~\ref{ass:general-measures}
hold.
Then:
\begin{enumerate}
    \item The function $G_L$ is finite, continuous, concave,
    and strictly decreasing, and for $h>0$,
    \begin{equation}
    \label{eq:general-slope-measures}
        -h\leq G_L(\lambda+h)-G_L(\lambda)
        \leq-h\,\underline M .
    \end{equation}
    \item The sharp lower bound $\beta_L$ in
    \eqref{eq:identified-set} is the unique solution to
    $G_L(\beta_L)=0$.
    \item The optimization separates across covariate
    values: for every $\lambda$,
    \begin{equation}
    \label{eq:general-separation}
        G_L(\lambda)
        =\E\Big[\inf_{\omega\in\mathcal C(X)}
        \int(c-\lambda m)\,d\omega\Big],
        \qquad
        \underline M
        =\E\Big[\inf_{\omega\in\mathcal C(X)}\int m\,d\omega\Big].
    \end{equation}
    \item Suppose, in addition, that $\mathcal Y$ is compact,
    $\mathcal R_0$ is closed, and $\mathcal R'$ is
    determined by the treatment response type $R_t$.
    Then, for every $\lambda$, there is a measurable family
    of laws $\omega^*_x(\lambda)\in\mathcal C(x)$ that attains
    the infimum in \eqref{eq:general-separation} for almost
    every $x$, and the distribution with conditional laws
    $\omega^*_x(\beta_L)$ attains the infimum in
    \eqref{eq:identified-set}.
\end{enumerate}
\end{theorem}

Theorem~\ref{thm:general-measures} requires neither a
discrete outcome, nor a finite number of response types, nor
a unique minimizer.
Parts 1 and 2 use two properties only: the numerator and the
denominator are linear in the compatible distribution, and
the denominator is bounded away from zero.
Part 3 is the property that makes the representation
operational.
The class of compatible distributions is restricted
separately at each covariate value, so the infimum over
distributions is the mean of the conditional infima, as in
\eqref{eq:lee-dinkelbach-inf}.
The conditional problem is a linear program over measures
with prescribed distributions of the observed records.
Part 4 gives a least favorable distribution.
In the selection model, parts 1 to 3 are parts 1 and 2 of
Theorem~\ref{thm:lee-dinkelbach}, and they hold without
Assumption~\ref{ass:lee-continuity}.
Appendix~\ref{app:proofs-general} proves the theorem.

The remainder of this section assumes a discrete outcome.
The conditional problem is then a finite linear program,
which delivers a moment condition, an efficiency bound, and
an algorithm.

\subsection{Discrete outcomes}
\label{sec:general-assumptions}

\begin{assumption}[Discrete outcomes]
\label{ass:discrete-table}
The set $\mathcal Y$ is finite and known.
\end{assumption}

Under Assumptions~\ref{ass:response-types}
and~\ref{ass:discrete-table}, the response type takes
finitely many values $r_1,\ldots,r_J$ in $\mathcal R_0$, and
$\omega_x$ is a vector $\omega(x)=(\omega_1(x),\ldots,\omega_J(x))$ of
probabilities.
The set \eqref{eq:general-C-measures} is then described by
finitely many linear equations.
The law $\omega(x)$ reproduces the observed distribution if, for
every $z\in\mathcal Z$ and every value $v$ of $(Y,D)$,
\begin{equation}
\label{eq:discrete-record}
    \sum_{j:\,O_z(r_j)=v}\omega_j(x)
    =\Pr\big((Y,D)=v\mid Z=z,X=x\big).
\end{equation}
Collect these equations and the normalization
$\sum_j\omega_j(x)=1$ into the linear system
\begin{equation}
\label{eq:general-system}
    A\,\omega(x)=b_0(x),\qquad \omega(x)\geq0 .
\end{equation}
The matrix $A$ is known and does not depend on $x$.
The data enter only through the vector $b_0(x)$ of
conditional probabilities.
Let
\begin{equation}
\label{eq:general-compatible-class}
    \mathcal C(x)=\{\omega\geq0:\ A\,\omega=b_0(x)\}
\end{equation}
denote the set of compatible conditional laws.
When $\mathcal C(x)$ is nonempty, every linear dependence
among the rows of $A$ also holds among the entries of
$b_0(x)$.
We then remove redundant rows of $A$ together with the
corresponding entries of $b_0(x)$, so that $A$ has full row
rank.
The reduced system has the same solutions as the full one.
A vector of candidate probabilities that violates these
linear restrictions is not compatible with any conditional
law.
Let $m_j=\Ind\{r_j\in\mathcal R'\}$ and $c_j=m_j\,g(r_j)$.
For a compatible distribution with conditional laws $\omega(x)$,
\begin{equation}
\label{eq:general-NM}
    N(Q)=\E[c^\top \omega(X)],
    \qquad
    M(Q)=\E[m^\top \omega(X)].
\end{equation}

\begin{assumption}[Positive lower bound]
\label{ass:general-positive-share}
The set $\mathcal C(X)$ is nonempty almost surely, and
\begin{equation}
\label{eq:general-delta}
    \underline M=\E\Big[\min_{\omega\in\mathcal C(X)}m^\top \omega\Big]>0 .
\end{equation}
\end{assumption}

Assumption~\ref{ass:general-positive-share} is part (ii) of
Assumption~\ref{ass:general-measures} for a discrete
outcome, by part 3 of Theorem~\ref{thm:general-measures},
and part (i) of that assumption holds because the outcome is
bounded.
In the selection model, the minimum in
\eqref{eq:general-delta} is $\pi_L(x)$.

The next three examples use the data of
Section~\ref{sec:lee-selection}.
The assignment is the variable $D$ of that section, and the
record observed under assignment $d$ is $(S(d),S(d)Y(d))$.
The first example is the missing-data problem, in which the
target population is the whole population.
The other two are the selection model, in which the target
population is the always-selected.
In all three, $g(R)=Y(1)-Y(0)$.
For an outcome value $y$, let
\begin{equation}
\label{eq:lee-lp-cells}
    \gamma_d(y,x)=\Pr(S=1,\,Y=y\mid D=d,X=x),
    \qquad d\in\{0,1\},
\end{equation}
so that $s(d,x)=\sum_y\gamma_d(y,x)$.
For a share $t$, let
\begin{equation}
\label{eq:general-profile}
    \psi_L(t,x)
    =\min\{c^\top \omega:\ \omega\in\mathcal C(x),\ m^\top \omega=t\}
\end{equation}
denote the smallest numerator among the compatible laws
under which the target population has share $t$.

\begin{example}[Missing outcomes]
\label{ex:missing-data}
Let $\mathcal Y=\{y_1,\ldots,y_K\}$ with $y_1<\cdots<y_K$.
Every individual has a potential outcome $Y(d)$ under each
assignment, and $Y(d)$ is missing when $S(d)=0$.
The parameter of interest is the average treatment effect in
the whole population,
\begin{equation}
\label{eq:missing-target}
    \theta=\E[Y(1)-Y(0)],
\end{equation}
so that $\mathcal R'=\mathcal R_0$.
This is the missing-data problem of \cite{ImbensManski2004},
with one such problem in each arm.
The response type is $r=(S(0),S(1),Y(0),Y(1))$, with
$4K^2$ values and masses $\omega_r$.
The system \eqref{eq:general-system} has $2K+1$ equations,
\begin{equation}
\label{eq:missing-system}
\begin{split}
    \sum_{r:\,S(d)=1,\,Y(d)=y_j}\omega_r(x)
    &=\gamma_d(y_j,x),
    \qquad j=1,\ldots,K,\quad d\in\{0,1\},\\
    \sum_{r}\omega_r(x)&=1 .
\end{split}
\end{equation}
The vector $b_0(x)$ consists of the $2K$ cell probabilities
\eqref{eq:lee-lp-cells} and the number one, and
$\mathcal C(x)$ is the set of nonnegative solutions.
Every response type belongs to the target population, so
\begin{equation}
\label{eq:missing-cm}
    m^\top\omega=\sum_r\omega_r=1,
    \qquad
    c^\top\omega=\sum_r\{Y(1)-Y(0)\}(r)\,\omega_r ,
\end{equation}
where $\{Y(1)-Y(0)\}(r)$ is the difference of the two
potential outcomes of type $r$.
\end{example}

\begin{corollary}[Missing outcomes]
\label{cor:missing-data}
In Example~\ref{ex:missing-data}, suppose
Assumption~\ref{ass:lee-independence} holds.
For almost every $x$:
\begin{enumerate}
\item The share of the target population is identified,
  $\{m^\top\omega:\ \omega\in\mathcal C(x)\}=\{1\}$.
\item The function \eqref{eq:general-profile} at $t=1$ is
  \begin{equation}
  \label{eq:missing-psi}
  \begin{split}
      \psi_L(1,x)
      ={}&\sum_jy_j\,\gamma_1(y_j,x)+y_1\,\{1-s(1,x)\}\\
      &-\sum_jy_j\,\gamma_0(y_j,x)-y_K\,\{1-s(0,x)\}.
  \end{split}
  \end{equation}
\item The function \eqref{eq:q-level} is linear in the
  candidate price,
  \begin{equation}
  \label{eq:missing-G}
      G_L(\lambda)=\E[\psi_L(1,X)]-\lambda ,
  \end{equation}
  and the sharp lower bound is its root,
  $\beta_L=\E[\psi_L(1,X)]$.
\end{enumerate}
\end{corollary}

In \eqref{eq:missing-psi}, the missing treated outcomes are
set to the smallest outcome value and the missing control
outcomes to the largest.
This is the worst-case bound for missing data, for which
\cite{ImbensManski2004} study inference.
The example is the benchmark for the rest of the section.
The target population has an identified size, so the
denominator of \eqref{eq:target-ratio} is constant, the
function $G_L$ is linear, and its root is a mean.
There is no optimization over a share and no iteration.
The selection model uses the same data and a different
target population.
Its size is only partially identified, and this is what
makes the bound a ratio and the root implicit.
The corollaries below show that, in the selection model, the
function \eqref{eq:general-profile} is the function
$\psi_L(t,x)$ of Section~\ref{sec:convexity}.

\begin{example}[Selection model with a binary outcome]
\label{ex:lee-binary}
Let $\mathcal Y=\{0,1\}$.
The response type takes nine values.
An always-selected individual has a pair of outcomes
$(Y(1),Y(0))=(j,k)$, with mass $\omega^{\mathrm{as}}_{jk}$.
An individual selected only under treatment has an outcome
$Y(1)=j$, with mass $\omega^{\mathrm{t}}_{j}$.
An individual selected only under control has an outcome
$Y(0)=k$, with mass $\omega^{\mathrm{c}}_{k}$.
An individual who is never selected has mass
$\omega^{\mathrm{n}}$.
Order the entries as
\begin{equation}
\label{eq:lee-binary-q}
    \omega=\big(\omega^{\mathrm{as}}_{11},\,\omega^{\mathrm{as}}_{10},\,
    \omega^{\mathrm{as}}_{01},\,\omega^{\mathrm{as}}_{00},\,
    \omega^{\mathrm{t}}_{1},\,\omega^{\mathrm{t}}_{0},\,
    \omega^{\mathrm{c}}_{1},\,\omega^{\mathrm{c}}_{0},\,
    \omega^{\mathrm{n}}\big)^\top .
\end{equation}
A treated individual with $S=1$ and $Y=1$ is either
always-selected with $Y(1)=1$ or selected only under
treatment with $Y(1)=1$, and the other three cells are
analogous.
The cells with $S=0$ are redundant given the normalization.
The system \eqref{eq:general-system} is
\begin{equation}
\label{eq:lee-binary-system}
    \underbrace{\begin{pmatrix}
    1&1&0&0&1&0&0&0&0\\
    0&0&1&1&0&1&0&0&0\\
    1&0&1&0&0&0&1&0&0\\
    0&1&0&1&0&0&0&1&0\\
    1&1&1&1&1&1&1&1&1
    \end{pmatrix}}_{A}
    \omega(x)
    =
    \underbrace{\begin{pmatrix}
    \gamma_1(1,x)\\ \gamma_1(0,x)\\ \gamma_0(1,x)\\ \gamma_0(0,x)\\ 1
    \end{pmatrix}}_{b_0(x)},
    \qquad \omega(x)\geq0 .
\end{equation}
The set $\mathcal C(x)$ consists of the nonnegative
solutions of these five equations in nine unknowns.
The share of the always-selected and their outcome total are
\begin{equation}
\label{eq:lee-binary-cm}
    m^\top \omega
    =\omega^{\mathrm{as}}_{11}+\omega^{\mathrm{as}}_{10}
    +\omega^{\mathrm{as}}_{01}+\omega^{\mathrm{as}}_{00},
    \qquad
    c^\top \omega=\omega^{\mathrm{as}}_{10}-\omega^{\mathrm{as}}_{01},
\end{equation}
that is, $m=(1,1,1,1,0,0,0,0,0)^\top$ and
$c=(0,1,-1,0,0,0,0,0,0)^\top$.
\end{example}

\begin{corollary}[Selection model with a binary outcome]
\label{cor:lee-binary}
In Example~\ref{ex:lee-binary}, suppose
Assumption~\ref{ass:lee-independence} holds.
For almost every $x$:
\begin{enumerate}
\item The set of feasible shares is the interval
  \eqref{eq:lee-feasible-interval},
  \begin{equation}
  \label{eq:lee-binary-shares}
      \{m^\top \omega:\ \omega\in\mathcal C(x)\}
      =[\pi_L(x),\pi_U(x)].
  \end{equation}
\item For every $t\in\Pi(x)$, the function
  \eqref{eq:general-profile} is the function
  \eqref{eq:lee-profile-ate} of
  Section~\ref{sec:convexity}, and
  \begin{equation}
  \label{eq:lee-binary-psi}
      \psi_L(t,x)
      =\big(t-\gamma_1(0,x)\big)_+
      -\min\{t,\,\gamma_0(1,x)\}.
  \end{equation}
\item For every $\lambda$,
  \begin{equation}
  \label{eq:lee-binary-link}
      \min_{\omega\in\mathcal C(x)}(c-\lambda m)^\top \omega
      =\min_{t\in\Pi(x)}\{\psi_L(t,x)-\lambda t\}.
  \end{equation}
\end{enumerate}
\end{corollary}

The first term in \eqref{eq:lee-binary-psi} is the lower
total $L_1(t,x)$: the always-selected receive the treated
outcomes equal to zero first, and outcomes equal to one only
after these are exhausted.
The second term is the upper total $U_0(t,x)$: they receive
the control outcomes equal to one first.
The function $\psi_L(\cdot,x)$ is convex and piecewise
linear, with slopes $-1$, $0$, and $1$ and kinks at
$\gamma_1(0,x)$ and $\gamma_0(1,x)$.
By part 1, the minimum in \eqref{eq:general-delta} is
$\pi_L(x)$, and
Assumption~\ref{ass:general-positive-share} is
Assumption~\ref{ass:lee-positive-share}.

\begin{example}[Selection model with a discrete outcome]
\label{ex:lee-discrete}
Let $\mathcal Y=\{y_1,\ldots,y_K\}$ with
$y_1<\cdots<y_K$.
The response type takes $K^2+2K+1$ values, with masses
\begin{equation}
\label{eq:lee-discrete-q}
    \omega=\big((\omega^{\mathrm{as}}_{jk})_{j,k\leq K},\,
    (\omega^{\mathrm{t}}_{j})_{j\leq K},\,
    (\omega^{\mathrm{c}}_{k})_{k\leq K},\,
    \omega^{\mathrm{n}}\big),
\end{equation}
where $\omega^{\mathrm{as}}_{jk}$ is the mass of the
always-selected with $(Y(1),Y(0))=(y_j,y_k)$,
$\omega^{\mathrm{t}}_{j}$ is the mass selected only under
treatment with $Y(1)=y_j$, $\omega^{\mathrm{c}}_{k}$ is the mass
selected only under control with $Y(0)=y_k$, and
$\omega^{\mathrm{n}}$ is the mass that is never selected.
The system \eqref{eq:general-system} has $2K+1$ equations,
\begin{equation}
\label{eq:lee-discrete-system}
\begin{split}
    \sum_{k=1}^K\omega^{\mathrm{as}}_{jk}(x)+\omega^{\mathrm{t}}_{j}(x)
    &=\gamma_1(y_j,x),\qquad j=1,\ldots,K,\\
    \sum_{j=1}^K\omega^{\mathrm{as}}_{jk}(x)+\omega^{\mathrm{c}}_{k}(x)
    &=\gamma_0(y_k,x),\qquad k=1,\ldots,K,\\
    \sum_{j,k}\omega^{\mathrm{as}}_{jk}(x)
    +\sum_j\omega^{\mathrm{t}}_{j}(x)
    +\sum_k\omega^{\mathrm{c}}_{k}(x)+\omega^{\mathrm{n}}(x)&=1 .
\end{split}
\end{equation}
The matrix $A$ collects the coefficients of
\eqref{eq:lee-discrete-system}, and it has full row rank.
To see this, take a linear combination of the equations that
vanishes.
The unknown $\omega^{\mathrm{n}}$ appears only in the last
equation, so that equation has coefficient zero.
Each of the first $2K$ equations then contains an unknown,
$\omega^{\mathrm{t}}_{j}$ or $\omega^{\mathrm{c}}_{k}$, that
appears in no other of these equations, so its coefficient is
zero as well.
The vector $b_0(x)$ consists of the $2K$ cell probabilities
\eqref{eq:lee-lp-cells} and the number one, and
$\mathcal C(x)$ is the set of nonnegative solutions.
The share and the outcome total are
\begin{equation}
\label{eq:lee-discrete-cm}
    m^\top \omega=\sum_{j,k}\omega^{\mathrm{as}}_{jk},
    \qquad
    c^\top \omega=\sum_{j,k}(y_j-y_k)\,\omega^{\mathrm{as}}_{jk}.
\end{equation}
\end{example}

\begin{corollary}[Selection model with a discrete outcome]
\label{cor:lee-discrete}
In Example~\ref{ex:lee-discrete}, suppose
Assumption~\ref{ass:lee-independence} holds.
For almost every $x$:
\begin{enumerate}
\item The set of feasible shares is
  $\{m^\top \omega:\ \omega\in\mathcal C(x)\}=[\pi_L(x),\pi_U(x)]$.
\item For every $t\in\Pi(x)$, the function
  \eqref{eq:general-profile} is the function
  \eqref{eq:lee-profile-ate} of
  Section~\ref{sec:convexity},
  \begin{equation}
  \label{eq:lee-discrete-psi}
      \psi_L(t,x)=L_1(t,x)-U_0(t,x),
  \end{equation}
  with
  \begin{equation}
  \label{eq:lee-discrete-L}
      L_1(t,x)=\min\Big\{\sum_{j}y_j\,a_j:\
      0\leq a_j\leq \gamma_1(y_j,x),\ \sum_ja_j=t\Big\}
  \end{equation}
  and
  \begin{equation}
  \label{eq:lee-discrete-U}
      U_0(t,x)=\max\Big\{\sum_{k}y_k\,a_k:\
      0\leq a_k\leq \gamma_0(y_k,x),\ \sum_ka_k=t\Big\}.
  \end{equation}
\item For every $\lambda$,
  \begin{equation}
  \label{eq:lee-discrete-link}
      \min_{\omega\in\mathcal C(x)}(c-\lambda m)^\top \omega
      =\min_{t\in\Pi(x)}\{\psi_L(t,x)-\lambda t\}.
  \end{equation}
  Consequently, the function \eqref{eq:q-level} is the
  function $G_L$ of Section~\ref{sec:lee-dinkelbach}, and
  Theorem~\ref{thm:general-dinkelbach} coincides with
  Proposition~\ref{prop:appx-atoms}, the version of
  Theorem~\ref{thm:lee-dinkelbach} without
  Assumption~\ref{ass:lee-continuity}.
\end{enumerate}
\end{corollary}

In \eqref{eq:lee-discrete-L}, $a_j$ is the row sum
$\sum_k\omega^{\mathrm{as}}_{jk}$, the mass of always-selected
individuals with treated outcome $y_j$.
The minimum fills the cells from the lowest outcome, and the
maximum in \eqref{eq:lee-discrete-U} fills them from the
highest.
The function $\psi_L(\cdot,x)$ is convex and piecewise
linear, with kinks at the cumulative cell probabilities.
The two parts of the corollary correspond to the two
properties of the selection model in
Proposition~\ref{lem:lee-trimming}.
Part 1 states that the outcomes do not restrict the share:
the interval depends on $b_0(x)$ only through the selection
probabilities $s(1,x)$ and $s(0,x)$.
Part 2 states that, at a fixed share, the linear program
separates into one trimming problem per arm.
Appendix~\ref{app:proofs-general} proves the three
corollaries of this subsection.

\subsection{Fixed point representation for discrete outcomes}
\label{sec:general-main-result}

This subsection represents the sharp lower bound as the root
of a scalar equation when the outcome is discrete.
It follows the steps of Section~\ref{sec:lee-dinkelbach} and
compares the two representations at each step.

Recall the selection model.
The bound \eqref{eq:lee-fractional-bound} is a ratio over
share functions $\pi(\cdot)$.
At a candidate price $\lambda$, the conditional problem is
\[
    \min_{t\in\Pi(x)}\{\psi_L(t,x)-\lambda t\},
\]
its solution is the optimal share $\pi^*(x,\lambda)$, and
$G_L(\lambda)$ is the mean of the optimized value.
Theorem~\ref{thm:lee-dinkelbach} shows that $\beta_L$ is the
unique root of $G_L$.

In the general class, the choice at a covariate value is a
law $\omega\in\mathcal C(x)$ of the response type, not a
share.
By \eqref{eq:general-NM}, the sharp lower bound is
\begin{equation}
\label{eq:q-fractional}
    \beta_L=\inf_{\omega(\cdot):\,\omega(X)\in\mathcal C(X)}
    \frac{\E[c^\top \omega(X)]}{\E[m^\top \omega(X)]},
\end{equation}
where the infimum is over measurable functions
$\omega(\cdot)$.
As in Section~\ref{sec:lee-dinkelbach}, we subtract $\lambda$
times the denominator from the numerator.
At a candidate price $\lambda$, the conditional problem is
the linear program
\begin{equation}
\label{eq:general-conditional-lp}
    \min_{\omega\in\mathcal C(x)}(c-\lambda m)^\top\omega .
\end{equation}
Let $\omega^*(x,\lambda)$ denote a solution, which we call
an optimal law.
It is the counterpart of the optimal share
$\pi^*(x,\lambda)$ in
\eqref{eq:lee-dinkelbach-minimizer}.
Averaging the optimized value over covariate values gives
\begin{equation}
\label{eq:q-level}
    G_L(\lambda)
    =\E\Big[\min_{\omega\in\mathcal C(X)}
    (c-\lambda m)^\top \omega\Big],
\end{equation}
the counterpart of \eqref{eq:lee-dinkelbach-function}.
By part 3 of Theorem~\ref{thm:general-measures}, this is the
function \eqref{eq:general-G-measures}.

The two conditional problems are linked by minimizing in two
steps, first over the laws with a given share and then over
the share.
Let
\begin{equation}
\label{eq:general-share-set}
    \Pi(x)=\{m^\top \omega:\ \omega\in\mathcal C(x)\}
\end{equation}
denote the set of feasible shares, and recall the function
$\psi_L(t,x)$ in \eqref{eq:general-profile}.

\begin{proposition}[Convexity of $\psi_L$ in the general class]
\label{prop:general-convexity}
Suppose Assumptions~\ref{ass:instrument-exogeneity},
\ref{ass:response-types}, and~\ref{ass:discrete-table} hold.
For almost every $x$ at which $\mathcal C(x)$ is nonempty:
\begin{enumerate}
    \item The set $\Pi(x)$ is a closed interval.
    \item The map $t\mapsto\psi_L(t,x)$ is convex,
    continuous, and piecewise linear on $\Pi(x)$.
    \item For every $\lambda$,
    \begin{equation}
    \label{eq:general-profile-link}
        \min_{\omega\in\mathcal C(x)}(c-\lambda m)^\top \omega
        =\min_{t\in\Pi(x)}\{\psi_L(t,x)-\lambda t\}.
    \end{equation}
    A law $\omega\in\mathcal C(x)$ solves the problem on the
    left-hand side if and only if its share
    $t=m^\top\omega$ solves the problem on the right-hand
    side and $c^\top\omega=\psi_L(t,x)$.
\end{enumerate}
\end{proposition}

Proposition~\ref{prop:general-convexity} is the counterpart
of Proposition~\ref{prop:lee-convexity}.
Convexity follows from mixing: a mixture of two compatible
laws is compatible, and its share and its numerator are the
mixtures of the two shares and of the two numerators.
The argument does not use the form of $\psi_L$, and it
applies to the general measures of
Section~\ref{sec:general-measures} as well.
There are two differences from the selection model with a
continuous outcome.
First, $\psi_L(\cdot,x)$ is piecewise linear and not
strictly convex, so the optimal share need not be unique.
Second, the two objects on the right-hand side of
\eqref{eq:general-profile-link} are explicit in the selection
model and not in general.
By Corollaries~\ref{cor:lee-binary}
and~\ref{cor:lee-discrete}, in the selection model the
interval $\Pi(x)$ depends on the selection probabilities
alone, and $\psi_L(t,x)$ is the difference of two trimmed
totals.
Section~\ref{sec:lee-selection} therefore works with the
share.
In the general class, the observed outcomes restrict the
response types.
In Example~\ref{ex:cheng-small}, the feasible shares of the
joint compliers are determined by the outcome distributions
in the control cells.
The interval $\Pi(x)$ and the function $\psi_L(t,x)$ are
then themselves values of linear programs in $b_0(x)$.
Appendix~\ref{app:general-sequential} characterizes when
the outcomes restrict the response types and when the
two-step form reduces to trimming.
We therefore solve \eqref{eq:general-conditional-lp} as a
single linear program in the law $\omega$.
Its matrix is known, and its right-hand side $b_0(x)$
consists of conditional probabilities of observed events.
The data enter the program only through the right-hand side,
and the moment condition of
Section~\ref{sec:general-moment} rests on this property.

\begin{theorem}[Fixed point representation for discrete outcomes]
\label{thm:general-dinkelbach}
Suppose Assumptions~\ref{ass:instrument-exogeneity},
\ref{ass:response-types}, \ref{ass:discrete-table},
and~\ref{ass:general-positive-share} hold.
Then:
\begin{enumerate}
    \item The function $G_L$ is finite, continuous, concave,
    and strictly decreasing, and for $h>0$,
    \begin{equation}
    \label{eq:q-slope}
        -h\leq G_L(\lambda+h)-G_L(\lambda)\leq-h\,\underline M .
    \end{equation}
    \item The sharp lower bound $\beta_L$ is the unique
    solution to $G_L(\beta_L)=0$.
    \item For every $\lambda$, there is a measurable function
    $\omega^*(x,\lambda)$ that attains the minimum in
    \eqref{eq:q-level} at a vertex of $\mathcal C(x)$, and
    $\omega^*(\cdot,\beta_L)$ attains the infimum in
    \eqref{eq:q-fractional}.
\end{enumerate}
\end{theorem}

Theorem~\ref{thm:general-dinkelbach} has the three parts of
Theorem~\ref{thm:lee-dinkelbach}.
Part 1 gives the shape of $G_L$, and
\eqref{eq:q-slope} is the counterpart of the slope bound
that follows Assumption~\ref{ass:lee-positive-share}.
Part 2 is the scalar equation
\eqref{eq:lee-dinkelbach-root}.
Part 3 is attainment: the optimal law at the bound,
$\omega^*(\cdot,\beta_L)$, is a least favorable
distribution, as the optimal share $\pi^*(\cdot,\beta_L)$ is
in \eqref{eq:lee-dinkelbach-fixed-point}.
Let
\begin{equation}
\label{eq:general-NM-lambda}
    N_L(\lambda)=\E[c^\top \omega^*(X,\lambda)],
    \qquad
    M_L(\lambda)=\E[m^\top \omega^*(X,\lambda)]
\end{equation}
denote the numerator and the share of the target population
under the optimal law, so that
$G_L(\lambda)=N_L(\lambda)-\lambda\,M_L(\lambda)$ and
$\beta_L=N_L(\beta_L)/M_L(\beta_L)$.

The two optimizers differ in form.
In the selection model, the least favorable law at a
covariate value is described by three numbers: the optimal
share $\pi^*(x,\lambda)$ and the two trimming cutoffs
$q_d^*(x,\lambda)=\bar q_d(\pi^*(x,\lambda),x)$ in
\eqref{eq:balance-to-cutoffs}.
The always-selected receive the treated outcomes below
$q_1^*(x,\lambda)$ and the control outcomes above
$q_0^*(x,\lambda)$.
In the general class, the optimal law $\omega^*(x,\lambda)$
is a vertex of the polytope $\mathcal C(x)$, and it has no
such description.
Its share $m^\top\omega^*(x,\lambda)$ takes the place of
$\pi^*(x,\lambda)$.
The cutoffs are multipliers on the constraints that fix the
mass retained in each arm, and their place is taken by the
solution $\nu^*(x,\lambda)$ of the dual program in
Section~\ref{sec:general-moment}.

\begin{proposition}[Derivative of $G_L$ in the general class]
\label{prop:general-derivative}
Suppose the conditions of
Theorem~\ref{thm:general-dinkelbach} hold, and let
$\mathcal C^*(x,\lambda)$ denote the set of solutions of
\eqref{eq:general-conditional-lp}.
For every $\lambda$, the one-sided derivatives of $G_L$ exist
and are
\begin{equation}
\label{eq:general-one-sided}
    G_L'(\lambda^-)
    =-\E\Big[\min_{\omega\in\mathcal C^*(X,\lambda)}
    m^\top\omega\Big],
    \qquad
    G_L'(\lambda^+)
    =-\E\Big[\max_{\omega\in\mathcal C^*(X,\lambda)}
    m^\top\omega\Big].
\end{equation}
The function $G_L$ is differentiable at $\lambda$ if and only
if, for almost every $x$, all solutions of
\eqref{eq:general-conditional-lp} have the same share.
In that case,
\begin{equation}
\label{eq:general-derivative}
    G_L'(\lambda)=-M_L(\lambda)\leq-\underline M<0 .
\end{equation}
\end{proposition}

Proposition~\ref{prop:general-derivative} is the counterpart
of Proposition~\ref{prop:lee-derivative}.
In the selection model with a continuous outcome, the optimal
share is unique, and $G_L$ is differentiable at every
candidate price.
With a discrete outcome, $G_L$ can have kinks, and the
derivative at the bound exists only if the share of the
target population is the same under every optimal law.
Part (ii) of Assumption~\ref{ass:general-regular} below
imposes this condition at $\lambda=\beta_L$.

\begin{corollary}[Sharp identified set]
\label{cor:general-sharp}
Under the conditions of Theorem~\ref{thm:general-dinkelbach},
let $G_U(\lambda)=\E[\max_{\omega\in\mathcal C(X)}
(c-\lambda m)^\top \omega]$.
The function $G_U$ is strictly decreasing, and the sharp
upper bound $\beta_U$ is its unique root.
The identified set is the closed interval
$[\beta_L,\beta_U]$: for every
$\theta_0\in[\beta_L,\beta_U]$, there is a compatible
distribution $Q\in\mathcal Q_0(P,\mathcal Q)$ with
$\theta(Q)=\theta_0$, and no compatible distribution has
$\theta(Q)$ outside this interval.
\end{corollary}

Corollary~\ref{cor:general-sharp} states sharpness in both
directions.
Every value in the interval is generated by a distribution
that satisfies the model and reproduces the data, and the
interval contains no other value.
By Proposition~\ref{prop:general-convexity} and
Corollary~\ref{cor:lee-discrete},
Theorem~\ref{thm:lee-dinkelbach} has a discrete counterpart in
Theorem~\ref{thm:general-dinkelbach}. The general measure result covers continuous outcomes.

\subsection{A moment condition}
\label{sec:general-moment}

The dual of the linear program in \eqref{eq:q-level} is
\begin{equation}
\label{eq:clp-dual}
    \max_{\nu}\ \nu^\top b_0(x)
    \quad\text{subject to}\quad
    A^\top\nu\leq c-\lambda m .
\end{equation}
Because $A$ does not depend on $x$, the feasible set of the
dual is the same at every covariate value.
It has a finite set of vertices $\mathcal T(\lambda)$, and
by strong duality,
\begin{equation}
\label{eq:general-dual-value}
    \min_{\omega\in\mathcal C(x)}(c-\lambda m)^\top \omega
    =\max_{\nu\in\mathcal T(\lambda)}\nu^\top b_0(x).
\end{equation}
Let $\nu^*(x,\lambda)$ denote the first maximizing vertex in
a fixed ordering of $\mathcal T(\lambda)$.
Let $B(W)$ be the vector whose entry for the row $(z,v)$ of
\eqref{eq:discrete-record} is
\begin{equation}
\label{eq:general-B}
    B_{z,v}(W)=\frac{\Ind\{Z=z,\,(Y,D)=v\}}{e_z(X)},
\end{equation}
and whose entry for the normalization row is one, so that
$\E[B(W)\mid X]=b_0(X)$.
For a function $\nu(x,\lambda)$, define the moment function
\begin{equation}
\label{eq:discrete-observed}
    m_L^{\mathrm{gen}}(W,\lambda,\nu)
    =\nu(X,\lambda)^\top B(W).
\end{equation}

\begin{proposition}[Moment condition for the general bound]
\label{prop:general-moment}
Suppose the conditions of
Theorem~\ref{thm:general-dinkelbach} hold and the assignment
probabilities $e_z(x)$ are known.
\begin{enumerate}
    \item For every $\lambda$,
    \begin{equation}
    \label{eq:general-moment-id}
        \E[m_L^{\mathrm{gen}}(W,\lambda,\nu^*)]=G_L(\lambda),
    \end{equation}
    and $\beta_L$ is the unique solution to
    $\E[m_L^{\mathrm{gen}}(W,\lambda,\nu^*)]=0$.
    \item Let $\widetilde\nu(x,\lambda)$ be a maximizing vertex
    of \eqref{eq:clp-dual} when $b_0(x)$ is replaced by a
    candidate $\widetilde b(x)$ in the set
    $\{A\omega:\ \omega\geq0,\ \sum_j\omega_j=1\}$, so that the program
    with $\widetilde b(x)$ is feasible and bounded.
    Then, for almost every $x$,
    \begin{equation}
    \label{eq:general-moment-bias}
    \begin{split}
        0&\leq
        \nu^*(x,\lambda)^\top b_0(x)
        -\widetilde\nu(x,\lambda)^\top b_0(x)\\
        &\leq
        \{\nu^*(x,\lambda)-\widetilde\nu(x,\lambda)\}^\top
        \{b_0(x)-\widetilde b(x)\}.
    \end{split}
    \end{equation}
\end{enumerate}
\end{proposition}

Part 1 is the analog of Proposition~\ref{prop:ate-moment}.
The multiplier $\nu^*(x,\lambda)$ plays the role of the
trimming cutoffs, and $B(W)$ plays the role of the weighted
outcomes.
Part 2 bounds the effect of estimating the conditional
probabilities.
The error is the product of the error in the multiplier and
the error in the probabilities, and it is zero whenever the
candidate probabilities select the same vertex as the true
ones.
The multiplier takes finitely many values.
Uniqueness of the maximizing vertex alone therefore does
not make the product of second order, and inference with
estimated multipliers requires additional conditions.
Estimated probabilities that lie outside the set in part 2
can make the primal program infeasible and the dual
unbounded, so the fitted probabilities must be projected
onto that set.
In the selection model with a continuous outcome, the
cutoffs vary continuously, and no such condition is needed.

\paragraph{Example~\ref{ex:kline-walters} (continued).}
Under \eqref{eq:kw-monotonicity}, the linear program has an
explicit solution.
For $z\in\{0,1\}$ and $k\in\{h,c,n\}$, let
\begin{equation}
\label{eq:kw-cell-measure}
    \xi_{z,k,x}(B)=\Pr(D=k,\,Y\in B\mid Z=z,X=x).
\end{equation}
The children in the stratum $\{D(0)=j,D(1)=h\}$ have
outcome measure $\xi_{0,j,x}-\xi_{1,j,x}$ under alternative
$j$, which is identified.
Their Head Start outcomes are pooled with those of the other
complier stratum in the measure
$\xi_{1,h,x}-\xi_{0,h,x}$.
Let $L^{h}(t,x)$ denote the smallest total of a sub-measure
of $\xi_{1,h,x}-\xi_{0,h,x}$ with mass $t$, as in
\eqref{eq:lee-arm-lower}.
The share is fixed at $\pi_j(x)$, and
\begin{equation}
\label{eq:kw-value}
    \min_{\omega\in\mathcal C(x)}(c-\lambda m)^\top \omega
    =L^{h}(\pi_j(x),x)
    -\int y\,d(\xi_{0,j,x}-\xi_{1,j,x})(y)
    -\lambda\,\pi_j(x).
\end{equation}
The function $G_L$ is linear in $\lambda$, and its root is
the ratio
\begin{equation}
\label{eq:kw-bound}
    \beta_{L,j}
    =\frac{\E\big[L^{h}(\pi_j(X),X)
    -\int y\,d(\xi_{0,j,X}-\xi_{1,j,X})(y)\big]}
    {\E[\pi_j(X)]}.
\end{equation}
The upper bound replaces the lowest mass $\pi_j(x)$ of the
pooled measure by the highest.

\paragraph{Example~\ref{ex:cheng-small} (continued).}
For each outcome value $y$, let
\begin{equation}
\label{eq:discrete-cs-cells}
\begin{split}
    A_y(x)&=\Pr(Y=y\mid Z=0,X=x),\\
    B_y(x)&=\Pr(D=0,\,Y=y\mid Z=1,X=x),\\
    C_y(x)&=\Pr(D=0,\,Y=y\mid Z=2,X=x).
\end{split}
\end{equation}
The mass $t_y$ of joint compliers with $Y(0)=y$ satisfies
\begin{equation}
\label{eq:discrete-cs-interval}
    \ell_y(x)\leq t_y\leq u_y(x),
\end{equation}
with $\ell_y(x)=(A_y(x)-B_y(x)-C_y(x))_+$ and
$u_y(x)=A_y(x)-\max\{B_y(x),C_y(x)\}$.
The feasible shares of joint compliers form the interval
\begin{equation}
\label{eq:cs-share-interval}
    \Pi(x)=\Big[\sum_y\ell_y(x),\ \sum_yu_y(x)\Big].
\end{equation}
For $j\in\{1,2\}$, let
$\gamma_{jk}(x)=\Pr(D=j,\,Y=y_k\mid Z=j,X=x)$, and let $w_{jk}$
denote the part of $\gamma_{jk}(x)$ assigned to the joint
compliers.
The linear program in \eqref{eq:q-level} reduces to
\begin{equation}
\label{eq:discrete-active}
\begin{split}
    \min_{t,w}\ &\sum_{k}y_k\,(w_{1k}-w_{2k})-\lambda\,t\\
    \text{subject to}\quad
    &t\in\Pi(x),\qquad
    \sum_{k}w_{jk}=t,\qquad
    0\leq w_{jk}\leq \gamma_{jk}(x),\qquad j\in\{1,2\}.
\end{split}
\end{equation}
At a fixed $t$, the cells of treatment 1 are filled from the
lowest outcome and those of treatment 2 from the highest.
The multipliers $z_1$ and $z_2$ on the two equality
constraints are the two trimming cutoffs, and the value of
\eqref{eq:discrete-active} is
\begin{equation}
\label{eq:active-dual}
\begin{split}
    \max_{z_1,z_2\in\R}\Big\{
    &\min_{t\in\Pi(x)}t\,(z_1-z_2-\lambda)\\
    &-\sum_k\gamma_{1k}(x)\,(z_1-y_k)_+
     -\sum_k\gamma_{2k}(x)\,(y_k-z_2)_+\Big\}.
\end{split}
\end{equation}
This is the dual criterion of the selection model, with the
recipients of the two active treatments in place of the two
selected samples.
The difference is the interval \eqref{eq:cs-share-interval},
which is determined by the control outcomes.

\subsection{Efficiency bound}
\label{sec:general-efficiency}

This subsection gives the semiparametric efficiency bound
for $\beta_L$ in the general class.
It is the analog of Theorem~\ref{thm:ate-efficiency}.

The moment \eqref{eq:discrete-observed} applies the weights
$1/e_z(X)$ to indicators.
As in Section~\ref{sec:lee-revisited}, the efficient moment
applies them to residuals.
Let $b(x)$ be a candidate for $b_0(x)$, with entry
$b_{z,v}(x)$ in the row $(z,v)$ of
\eqref{eq:discrete-record}, and let $e_z(x)$ also denote a
candidate assignment probability.
Define
\begin{equation}
\label{eq:general-efficient-moment}
\begin{split}
    m_L^{\mathrm{gen},e}(W,\lambda,\nu,b,e)
    ={}&\nu(X,\lambda)^\top b(X)\\
    &+\sum_{(z,v)}\nu_{z,v}(X,\lambda)\,
    \frac{\Ind\{Z=z\}}{e_z(X)}\,
    \big\{\Ind\{(Y,D)=v\}-b_{z,v}(X)\big\},
\end{split}
\end{equation}
where the sum is over the rows $(z,v)$ of the reduced system
\eqref{eq:general-system}.
The first term is the value of the dual program at the
candidates.
The second term is the correction for the conditional
probabilities.
At $b=b_0$, the residuals have mean zero given $(Z,X)$, so
the conditional mean of the moment given $X$ is
$\nu(X,\lambda)^\top b_0(X)$ for every candidate assignment
probability.
With $M_L(\lambda)$ in \eqref{eq:general-NM-lambda}, let
\begin{equation}
\label{eq:general-ML}
    M_L=M_L(\beta_L)=\E[m^\top \omega^*(X,\beta_L)]
\end{equation}
denote the share of the target population under the optimal
law at the bound.

\begin{assumption}[Regular distribution]
\label{ass:general-regular}
\leavevmode
\begin{enumerate}[label=(\roman*)]
\item For some $\varepsilon>0$, $e_z(X)\geq\varepsilon$
  almost surely for every $z\in\mathcal Z$.
\item At $\lambda=\beta_L$ and for almost every $x$, the
  linear program in \eqref{eq:q-level} has a unique solution
  $\omega^*(x,\beta_L)$, and its dual \eqref{eq:clp-dual} has a
  unique solution $\nu^*(x,\beta_L)$.
\item For almost every $x$, $b_0(x)=A\,\omega$ for some $\omega$ with
  all entries positive.
  Every linear dependence among the rows of the full system
  \eqref{eq:discrete-record} is a combination of the
  adding-up identities $\sum_vb_{0,z,v}(x)=1$,
  $z\in\mathcal Z$, and of the identities $b_{0,z,v}(x)=0$
  for the cells $(z,v)$ that no response type in
  $\mathcal R_0$ generates.
\end{enumerate}
\end{assumption}

Part (i) is overlap.
Part (ii) is the counterpart of the unique optimal share in
Section~\ref{sec:lee-selection}.
In the selection model with a continuous outcome, uniqueness
follows from Assumption~\ref{ass:lee-continuity}.
With a discrete outcome, the value of the linear program is
piecewise linear in $b_0(x)$, and part (ii) excludes the
distributions under which $b_0(X)$ lies, with positive
probability, at a point where two dual vertices attain the
maximum.
These distributions are the counterpart of the exceptional
laws of \cite{LuedtkeVanDerLaan2016}.
Part (iii) states that the model restricts the distribution
of the observed data only through inequalities, and that
these hold strictly.
The model is then locally nonparametric.

In particular, let $J_z$ count the possible records under $z$.
The row condition can be checked before estimation by verifying
$\operatorname{rank}(\bar A)=1+\sum_z(J_z-1)$ for the full
record matrix $\bar A$. Indeed the affine space of normalized
tables on those records has dimension $\sum_z(J_z-1)$, and
the affine hull of the columns has dimension
$\operatorname{rank}(\bar A)-1$ by normalization.
Positive weights place $b_0(x)$ in the relative interior of
the column hull. The condition is sufficient and can exclude
models with extra observable equalities. It requires no uniform
distance from the boundary.

\begin{theorem}[Semiparametric efficiency bound in the general class]
\label{thm:general-efficiency}
Suppose the conditions of
Theorem~\ref{thm:general-dinkelbach} and
Assumption~\ref{ass:general-regular} hold.
\begin{enumerate}
\item The function
  \begin{equation}
  \label{eq:general-eif}
      \varphi_L^{\mathrm{gen}}(W)
      =\frac{m_L^{\mathrm{gen},e}
      \big(W,\beta_L,\nu^*,b_0,e\big)}{M_L}
  \end{equation}
  is the efficient influence function of $\beta_L$ in the model
  with unrestricted assignment probabilities. The efficiency
  bound for
  $\beta_L$ is $\E[\varphi_L^{\mathrm{gen}}(W)^2]$.
\item If the assignment probabilities are known, the
  function
  $m_L^{\mathrm{gen}}(W,\beta_L,\nu^*)/M_L$ is an influence
  function of $\beta_L$.
  With
  $\kappa_z(x)=\sum_v\nu^*_{z,v}(x,\beta_L)\,b_{0,z,v}(x)$,
  its variance exceeds the efficiency bound by
  \begin{equation}
  \label{eq:general-variance-gap}
      \frac{1}{M_L^2}\,
      \E\bigg[\mathrm{Var}\bigg(\sum_{z\in\mathcal Z}
      \frac{\Ind\{Z=z\}}{e_z(X)}\,\kappa_z(X)
      \ \Big|\ X\bigg)\bigg].
  \end{equation}
\end{enumerate}
\end{theorem}

Theorem~\ref{thm:general-efficiency} has the form of
Proposition~\ref{thm:ate-general-if}.
The influence function consists of the conditional value,
which is $\nu^*(X,\beta_L)^\top b_0(X)$ by duality, and of a
correction for the right-hand side of the linear program,
weighted by the dual solution.
There is no correction for the primal solution
$\omega^*(x,\beta_L)$ and none for the dual solution.
The factor $1/M_L$ is the negative reciprocal of the derivative
$G_L'(\beta_L)=-M_L$.
Part 2 is the analog of the comparison in
Appendix~\ref{app:lee-efficiency}: the moment
\eqref{eq:discrete-observed} identifies the bound when the
assignment probabilities are known, and it is not efficient
in general.
Appendix~\ref{app:proofs-general} also establishes efficiency
of the same gradient under known assignment. Theorem~\ref{thm:general-efficiency}
concerns the parameter. Appendix~\ref{app:finite-est} gives a
limit theorem for a cross-fitted estimator under additional
conditions on the dual basis and the probability of near ties.
For the related problem of estimating a mean LP value, see
\cite{KSconditionalLP}.

\subsection{The fixed point iteration}
\label{sec:general-algorithm}

This section constructs the algorithm that computes the root
of $G_L$.
Recall the numerator $N_L(\lambda)$ and the share
$M_L(\lambda)$ under the optimal law in
\eqref{eq:general-NM-lambda}, with
$G_L(\lambda)=N_L(\lambda)-\lambda\,M_L(\lambda)$.
Following \citet{Dinkelbach}, the next candidate price is the value
of the ratio at the current minimizer,
\begin{equation}
\label{eq:general-update}
    \lambda_{k+1}
    =\frac{N_L(\lambda_k)}{M_L(\lambda_k)}
    =\lambda_k+\frac{G_L(\lambda_k)}{M_L(\lambda_k)}.
\end{equation}
A positive value of $G_L(\lambda_k)$ calls for a higher
candidate price, and division by the share converts the
discrepancy in the total into a discrepancy per member of
the target population.
Algorithm~\ref{alg:general-estimator} states the iteration
for a generic pair of functions $(G,M)$.

\par\medskip\noindent
\begin{minipage}{\linewidth}
\setstretch{1.06}
\hrule\smallskip
\begin{algorithm}[Fixed point iteration]
\label{alg:general-estimator}
\leavevmode
\begin{algorithmic}[1]
\Require a routine that returns $G(\lambda)$ and $M(\lambda)$
  for a candidate price $\lambda$; a starting value $\lambda_0$; a
  tolerance $\mathrm{tol}\geq0$; a maximal number of
  iterations $K$
\For{$k=0,1,\ldots,K-1$}
  \State compute $G(\lambda_k)$ and $M(\lambda_k)$
  \If{$|G(\lambda_k)|\leq\mathrm{tol}$}
    \State stop and return $\lambda_k$
  \EndIf
  \State $\lambda_{k+1}\gets
    \lambda_k+G(\lambda_k)/M(\lambda_k)$
\EndFor
\Ensure the last candidate price $\lambda_K$
\end{algorithmic}
\end{algorithm}
\smallskip\hrule
\end{minipage}
\par\medskip

\begin{proposition}[Convergence of the fixed point iteration]
\label{prop:general-iteration}
Suppose the conditions of
Theorem~\ref{thm:general-dinkelbach} hold.
Apply Algorithm~\ref{alg:general-estimator} to
$(G_L,M_L)$ with $\mathrm{tol}=0$ and any finite $\lambda_0$.
Then $\lambda_1\geq\beta_L$, and for every $k\geq1$,
\begin{equation}
\label{eq:general-contraction}
    0\leq\lambda_{k+1}-\beta_L
    \leq(1-\underline M)\,(\lambda_k-\beta_L).
\end{equation}
\end{proposition}

After the first step, the candidate prices decrease monotonically
to the sharp lower bound at a geometric rate.
The rate is governed by $\underline M$, the quantity in
Assumption~\ref{ass:general-positive-share}.
Each iteration solves one linear program at each covariate
value.

In the sample, the routine is constructed as follows.
Fit the conditional probabilities $\widehat b(x)$ in
\eqref{eq:discrete-record} outside each fold, and project
them onto the set $\{A\omega:\ \omega\geq0,\ \sum_j\omega_j=1\}$.
For a candidate price $\lambda$ and each observation $i$, solve
the linear program
\begin{equation}
\label{eq:general-sample-lp}
    \min_{\omega\geq0}\ (c-\lambda m)^\top \omega
    \quad\text{subject to}\quad
    A\,\omega=\widehat b(X_i),
\end{equation}
and store a minimizing vertex $\widehat \omega(X_i,\lambda)$ and a
maximizing dual vertex $\widehat\nu(X_i,\lambda)$.
The plug-in pair is
\begin{equation}
\label{eq:general-plugin-G}
    \widehat G_L^{\mathrm{pl}}(\lambda)
    =\frac1n\sum_{i=1}^n
    (c-\lambda m)^\top\widehat \omega(X_i,\lambda)
\end{equation}
and
\begin{equation}
\label{eq:general-plugin-M}
    \widehat M_L(\lambda)
    =\frac1n\sum_{i=1}^nm^\top\widehat \omega(X_i,\lambda).
\end{equation}
The function $\widehat G_L^{\mathrm{pl}}$ is the function
$G_L$ of a population in which $X$ has the empirical
distribution on the indexed observations and the conditional
probabilities are the corresponding fold-specific fits.
Hence Proposition~\ref{prop:general-iteration} applies to
$(\widehat G_L^{\mathrm{pl}},\widehat M_L)$ whenever the
sample analog of $\underline M$ is positive, and
Algorithm~\ref{alg:general-estimator} converges to the
unique root $\widehat\lambda$ of
$\widehat G_L^{\mathrm{pl}}$.
The moment-based criterion uses the dual vertices,
\begin{equation}
\label{eq:general-moment-G}
    \widehat G_L(\lambda)
    =\frac1n\sum_{i=1}^n
    \widehat\nu(X_i,\lambda)^\top B(W_i).
\end{equation}
It need not be monotone in $\lambda$.
A sign change can occur at a jump. We compute a bracket midpoint $\widehat\beta_L$ by the sign check and
the iterations of Algorithm~\ref{alg:ate-estimator}, on an
interval centered at $\widehat\lambda$ whose endpoints stay on opposite sides of the population root at a fixed positive distance with probability tending to one. Take the interval inside a fixed compact set and let the iteration count diverge.
By part 1 of Theorem~\ref{thm:general-dinkelbach}, the
consistency argument of
Theorem~\ref{thm:ate-consistency} applies once
$\widehat G_L$ converges uniformly to $G_L$.
We do not provide a limiting distribution for
$\widehat\beta_L$: by
Proposition~\ref{prop:general-moment}, it depends on the
behavior of the estimated vertices.
Appendix~\ref{app:finite-est} gives a limit theorem for a
different estimator, the root of an affine criterion built
from the efficient moment.

Appendix~\ref{app:proofs-general} proves
Theorem~\ref{thm:general-dinkelbach},
Propositions~\ref{prop:general-convexity}
and~\ref{prop:general-derivative},
Corollary~\ref{cor:general-sharp},
Proposition~\ref{prop:general-moment}, and
Proposition~\ref{prop:general-iteration}.

\section{Job Corps}
\label{sec:jobcorps}

In this section, we review the basics of the empirical
analysis of the Job Corps training program in
\citet{LeeBound}.
We then show that the share of the always-employed
applicants is strictly positive in selected weeks without
a monotonicity assumption, and that conditioning on
earnings and employment before random assignment suffices
for this finding in weeks where the no-covariate lower
bound is zero.

\subsection{Data and estimation}
\label{sec:jc-data}

\citet{LeeBound} studies the effect of winning a lottery to
attend Job Corps, a federal vocational and training
program, on applicants' wages.
In the mid-1990s, Job Corps used lottery-based admission
to assess its effectiveness.
The control group of $3{,}599$ applicants was essentially
embargoed from the program for three years, while the
remaining $5{,}546$ applicants (the treated group) could
enroll in Job Corps as usual.
The sample consists of $9{,}145$ Job Corps applicants and
has data on lottery outcome, hours worked and earnings for
208 consecutive weeks after random assignment.
In addition, the data contain educational attainment,
employment, recruiting experiences, household composition,
income, drug use, arrest records, and applicants'
background information.
These data were collected as part of a baseline interview,
conducted by Mathematica Policy Research (MPR) shortly
after randomization \citep{Schochet}.

Following \citet{LeeBound}, we focus on the
always-employed applicants, those who would be employed
whether or not they win the lottery.
We treat each of the 208 weeks as a separate cross-section
and suppress the week index.
The always-employed population changes from week to week,
as applicants leave training and enter the labor market.
\citet{LeeBound} assumes that winning the lottery
affects employment in the same direction for every
applicant.
We do not impose this monotonicity assumption in any
week.\footnote{In the Job Corps experiment,
\citet*{BlancoFloresFloresLagunes2013} bound average and
quantile wage effects, and \citet{ChenFlores2015} account
for selection and noncompliance.
Using a finite mixture model, \citet{FrumentoEtAl2012} find
evidence against employment monotonicity among compliers.}
Without it, the share of the always-employed is not
point-identified in any week, and its sharp lower bound
may be zero.

Following Section~\ref{sec:lee-selection}, let $D$ denote
the lottery outcome, with $D=1$ for applicants assigned to
the treatment group, and let $S$ denote employment status.
We classify an applicant as employed, $S=1$, if both
earnings and hours worked in that week are positive.
The outcome $Y$ is the log hourly wage, observed only if
$S=1$.
The baseline interview yields $5{,}177$ raw covariates
\citep{Semenova2025}.
To abstract from high-dimensional regularization, we take
$X$ to be the $28$ baseline covariates used by
\citet{LeeBound}, which consist of $27$ variables and a
constant.
We maintain Assumption~\ref{ass:lee-independence}.
The observed data in a given week are therefore a
cross-section of the vector $(D,X,S,S\cdot Y)$.

The employment probabilities determine the bounds on the
share of the always-employed.
Let
\begin{equation}
\label{eq:jc-sdx}
    s(d,x)=\Pr(S=1\mid D=d,X=x)
\end{equation}
denote the conditional employment probability, and let
\begin{equation}
\label{eq:jc-h}
    h(x)=s(1,x)+s(0,x)-1 .
\end{equation}
If the two employment probabilities sum to more than one,
the groups employed under treatment and under control
must overlap, and $h(x)$ is the smallest possible overlap
among applicants with $X=x$.
Averaging the conditional bounds in \eqref{eq:lee-frechet}
gives the lower bound
\begin{equation}
\label{eq:jc-pi-L}
    \pi_L=\E[\pi_L(X)]=\E[h(X)_+]
\end{equation}
and the upper bound
\begin{equation}
\label{eq:jc-pi-U}
    \pi_U=\E[\pi_U(X)]=\E[\min\{s(1,X),s(0,X)\}].
\end{equation}
The no-covariate lower bound, denoted $\pi_L^0$, replaces
$s(d,x)$ in \eqref{eq:jc-pi-L} by $\E[s(d,X)]$, the
marginal probability of employment under assignment $d$
in the same population.
By Jensen's inequality, $\pi_L\geq\pi_L^0$, and the
inequality is strict if and only if $h(X)$ takes both
positive and negative values with positive probability.
Thus, the lower bound on the share can be positive with
covariates even when it is zero without them.

Our first exercise is to test whether the share of the
always-employed exceeds a fixed constant, using only
subgroup employment rates.
Let $A_1,\dots,A_K$ be sets of covariate values defined by
baseline variables only.
We take $K=8$: all applicants, applicants with positive
earnings in the year before random assignment, applicants
whose prior annual earnings are at or above the 50th,
60th, 70th, 80th, or 90th percentile, and applicants who
had a job at random assignment.
For each set, let
\begin{equation}
\label{eq:jc-mu}
    \mu_k=\E\big[\Ind\{X\in A_k\}\,h(X)\big].
\end{equation}
For every $k$,
\begin{equation}
\label{eq:jc-mu-chain}
    \mu_k\leq\E[h(X)_+]=\pi_L\leq\pi ,
\end{equation}
where $\pi$ is the share of the always-employed.
We therefore test
\begin{equation}
\label{eq:jc-null}
    H_0:\ \max_{1\leq k\leq K}\mu_k\leq c ,
\end{equation}
and a rejection of $H_0$ implies $\pi>c$.
The estimator of $\mu_k$ is
\begin{equation}
\label{eq:jc-mu-hat}
    \widehat\mu_k
    =\widehat p_k\,
    \big(\widehat s_{1k}+\widehat s_{0k}-1\big),
\end{equation}
where $\widehat p_k$ is the sample share of applicants
with $X\in A_k$ and $\widehat s_{dk}$ is the employment
rate among applicants with $D=d$ and $X\in A_k$.
All three quantities are computed with the study design
weights.
The product \eqref{eq:jc-mu-hat} estimates $\mu_k$ when
$\widehat s_{dk}$ estimates $\E[s(d,X)\mid X\in A_k]$.
We maintain that, after weighting, the lottery outcome is
independent of the covariates within each set $A_k$, so
that the two arms have the same covariate composition
there.
The test statistic is
\begin{equation}
\label{eq:jc-tstat}
    T=\max_{1\leq k\leq K}
    \frac{\widehat\mu_k-c}{\widehat\sigma_k},
\end{equation}
where $\widehat\sigma_k$ is the standard error of
$\widehat\mu_k$.\footnote{The standard errors treat the
percentile cutoffs as fixed and applicants as independent
draws.}
The standard error accounts for the estimation of
$\widehat p_k$ and of both employment rates.
The critical value is the self-normalized critical value
of \citet{CCK2019}.
Its use here rests on a normal approximation for each
studentized estimate and on a union bound over the sets,
which allows the sets to overlap.
The pointwise critical value accounts for the maximum over
the $K$ sets in a given week and equals $2.50$ at the
$5\%$ level.
The simultaneous critical value accounts for the maximum
over all $K\times 208$ pairs of sets and weeks and equals
$4.02$.
Inverting the test gives a lower confidence limit for
$\pi$,
\begin{equation}
\label{eq:jc-lcl}
    \max_{1\leq k\leq K}
    \big(\widehat\mu_k-\mathrm{cv}\cdot\widehat\sigma_k\big),
\end{equation}
where $\mathrm{cv}$ is either critical value.
This test requires neither selection monotonicity nor a
parametric model for the employment probabilities.

Our second exercise is to quantify the lower bound
$\pi_L$ with a richer set of covariates, using a
week-specific cross-sectional logistic regression.
The vector $X$ contains both discrete and continuous
components.
Let
\begin{equation}
\label{eq:logit-link}
    \Lambda(u)=\frac{\exp(u)}{1+\exp(u)}
\end{equation}
denote the logistic CDF.
We specify
\begin{equation}
\label{eq:sel}
    s(D,X)=\Lambda(X'\alpha_0+D\cdot X'\gamma_0),
\end{equation}
where $X$ includes a constant, $D\cdot X$ is the vector
of covariates interacted with the lottery outcome, and
$\alpha_0$ and $\gamma_0$ are fixed vectors.
Let $(\widehat\alpha,\widehat\gamma)$ denote the estimate
of $(\alpha_0,\gamma_0)$ from an unweighted logistic
regression with a ridge penalty on the standardized
covariates,\footnote{Unpenalized maximum
likelihood gives lower bounds that differ from the
penalized ones by less than $0.0002$ in weeks 45, 90,
and 100.} and let
\begin{equation}
\label{eq:sel-hat}
    \widehat s(d,x)
    =\Lambda(x'\widehat\alpha+d\,x'\widehat\gamma).
\end{equation}
We estimate $\pi_L$ and $\pi_U$ by replacing $s(d,x)$ in
\eqref{eq:jc-pi-L} and \eqref{eq:jc-pi-U} with
$\widehat s(d,x)$ and averaging over applicants with the
study design weights.
We estimate $\pi_L^0$ in the same way from the marginal
employment rates.
We also report the fifth percentile of $400$ bootstrap
replications of the estimate of $\pi_L$.
This percentile is descriptive.
The positive part in \eqref{eq:jc-pi-L} is not
differentiable at zero, and the percentile need not be a
valid lower confidence limit.
Under misspecification of \eqref{eq:sel}, the fitted
positive part can also overstate $\pi_L$.
We use these logistic estimates to measure the size of the
lower bound, and the test of the first exercise to
establish that it is positive.

\subsection{Results}
\label{sec:jc-results}

Week 90 illustrates how prior earnings establish that the
always-employed exist.
The marginal employment rates are approximately $46\%$ in
both arms, so the no-covariate lower bound is zero.
Consider the applicants whose prior annual earnings are at
or above the 80th percentile, who make up $19.9\%$ of the
population.
Their employment rate in week 90 is $63.0\%$ in the
treatment group and $65.9\%$ in the control group.
The estimated lower bound on the share of these
applicants who are employed under both lottery outcomes
is therefore $28.9\%$.
The population inequality is
\begin{equation}
\label{eq:jc-week90}
    \pi\geq\pi_L\geq\mu_k ,
\end{equation}
and the estimate of its right-hand side is
\begin{equation}
\label{eq:jc-week90-hat}
    \widehat\mu_k
    =0.199\times(0.630+0.659-1)=0.058 ,
\end{equation}
with a standard error of $0.005$.
With $c=0.02$, the test statistic is $7.8$, and the
pointwise critical value is $2.50$.
The lower confidence limit \eqref{eq:jc-lcl} for the
share of the always-employed in week 90 is $4.8\%$ with
the pointwise critical value and $3.9\%$ with the
simultaneous one.
Both limits are attained by the applicants at or above
the 70th percentile of prior earnings, for whom the
estimate is $6.3\%$ with a standard error of $0.6$
percentage points.
Thus, in week 90, the marginal employment rates cannot
establish that the always-employed exist, and prior
earnings can.

\begin{figure}[!htbp]
\centering
\caption{Lower bound on the share of always-employed
Job Corps applicants by week}
\label{fig:jc-share-trace}
\includegraphics[width=\linewidth]
{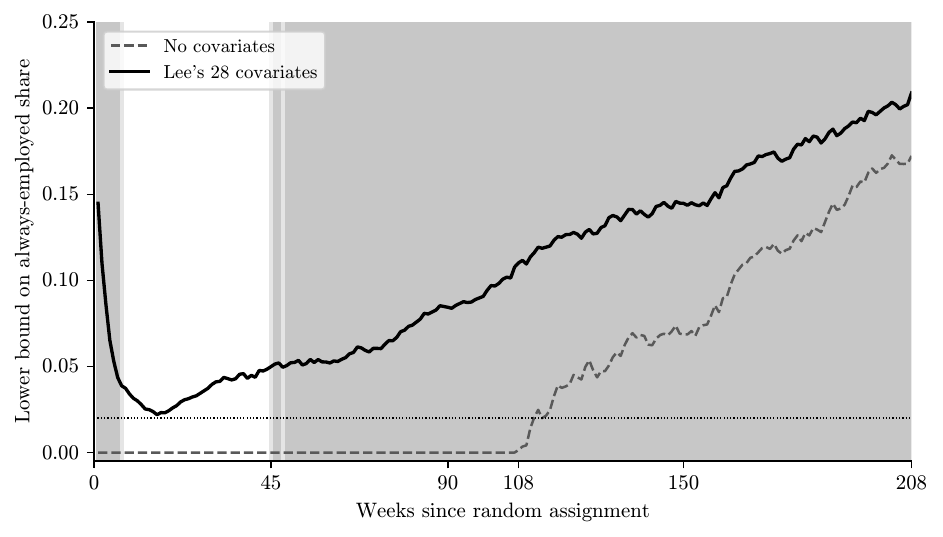}
\par\smallskip
\begin{minipage}{\linewidth}
\footnotesize
\textit{Notes.}
The horizontal axis shows the number of weeks since
random assignment.
The vertical axis shows the estimated lower bound on the
share of applicants with $S(0)=S(1)=1$.
The solid line is the estimate of $\pi_L$ with the $28$
baseline covariates of \citet{LeeBound}, and the dashed
line is the estimate of the no-covariate bound $\pi_L^0$.
A week is shaded if the test statistic $T$ exceeds the
pointwise critical value at the $p=0.05$ (dark gray) or
$p\in(0.05,0.10]$ (light gray) significance level.
For each week, $\pi_L$ is defined in equation
\eqref{eq:jc-pi-L} and estimated as in equation
\eqref{eq:sel-hat}, the null hypothesis is as in equation
\eqref{eq:jc-null} with $c=0.02$ (dotted line), and the
test statistic $T$ is as in equation \eqref{eq:jc-tstat}.
Computations use design weights.
\end{minipage}
\end{figure}

Figure~\ref{fig:jc-share-trace} shows the results of
testing the inequality in \eqref{eq:jc-null} for each of
the 208 weeks.
With $c=0.02$, the null hypothesis is rejected at
$p=0.05$ in weeks 1--6, 46--47, and 49--208.
With $c=0$, it is rejected in weeks 1--14 and 20--208;
with $c=0.05$, in weeks 1--4, week 88, and weeks 93--208.
The rejections in the first weeks come from the applicants
who had a job at random assignment, who are employed in
week 1 at a rate of about $88\%$ in both arms.
With the prior-earnings sets alone and $c=0$, the null
hypothesis is first rejected in week 24 and is rejected in
every later week.
These statements are pointwise in the week.
As a robustness exercise, we repeat the calculation with
the simultaneous critical value.
The lower confidence limit \eqref{eq:jc-lcl} is then
positive in every week from 28 to 208 and exceeds $2\%$
in every week from 67 to 208.
These limits treat the earnings percentiles as fixed and
do not account for clustering in the survey design.
The subgroup of applicants with positive prior earnings
involves no estimated cutoff, and it alone gives a
positive simultaneous lower confidence limit in week 90.
In each of the weeks 1--105, a one-sided test at the
$5\%$ level, pointwise in the week, rejects the hypothesis
that the marginal employment rates sum to at least one.
In these weeks, the data do not support a positive
no-covariate lower bound.
Thus, in these weeks, covariates are required to establish
a positive lower bound on the share of the
always-employed, and prior earnings suffice in the weeks
where the test rejects.

Table~\ref{tab:atshare} and the two lines in
Figure~\ref{fig:jc-share-trace} quantify the lower bound
on the share of the always-employed.
We experiment with different choices of the covariate
set, starting with no covariates in column (1) and
proceeding to the $28$ covariates of \citet{LeeBound} in
column (7).
Without covariates, the estimated lower bound is zero in
weeks 45, 90, and 100.
Columns (2)--(4) condition on one discrete characteristic
at a time: Hispanic origin, the number of children, and
marital status.
The lower bound remains zero in columns (2) and (3) and
is at most $0.3\%$ in column (4).
Column (5) partitions applicants into $25$ cells by annual
earnings before random assignment and household income
category, and uses cell employment rates.
The lower bounds in column (5) are $3.6\%$, $6.7\%$, and
$8.0\%$ in the three weeks.
Columns (6) and (7) use the logistic regression
\eqref{eq:sel}.
With earnings and income, the lower bounds are $3.3\%$,
$5.6\%$, and $7.2\%$; with all $28$ covariates, they rise
to $5.0\%$, $8.4\%$, and $9.4\%$.
Over the full horizon, the lower bound with the $28$
covariates falls from $14.5\%$ in week 1 to $2.2\%$ in
week 16 and rises afterwards, reaching $20.9\%$ in
week 208, compared with $17.2\%$ without covariates.
Thus, the covariate sets with prior earnings and income
deliver a lower bound of $3$ to $9$ percent in weeks where
the no-covariate lower bound is zero, with or without the
logistic approximation.

\begin{table}[!htbp]
\centering
\caption{Bounds on the share of always-employed
Job Corps applicants}
\label{tab:atshare}
\vspace{0.6ex}
\footnotesize
\setlength{\tabcolsep}{2pt}
\renewcommand{\arraystretch}{1.12}
\begin{tabular*}{\linewidth}
{@{\extracolsep{\fill}}lccccccc@{}}
\toprule
 & (1) & (2) & (3) & (4) & (5) & (6) & (7) \\
 & & \multicolumn{4}{c}{Discrete cells}
   & \multicolumn{2}{c}{Logistic regression} \\
\cmidrule(lr){3-6}\cmidrule(lr){7-8}
Week
 & \shortstack{No\\covariates}
 & \shortstack{Hispanic\\origin}
 & \shortstack{Number of\\children}
 & Married
 & \shortstack{Earnings\\$\times$ income}
 & \shortstack{Earnings\\and income}
 & \shortstack{Lee's 28\\covariates} \\
\midrule
45
 & $[0.000,0.342]$
 & $[0.000,0.342]$
 & $[0.000,0.341]$
 & $[0.000,0.341]$
 & $[\mathbf{0.036},0.340]$
 & $[\mathbf{0.033},0.345]$
 & $[\mathbf{0.050},0.341]$ \\
 & $(0.000)$
 & $(0.000)$
 & $(0.000)$
 & $(0.000)$
 & $(0.031)$
 & $(0.028)$
 & $(0.045)$ \\
\addlinespace
90
 & $[0.000,0.460]$
 & $[0.000,0.459]$
 & $[0.000,0.456]$
 & $[0.003,0.458]$
 & $[\mathbf{0.067},0.440]$
 & $[\mathbf{0.056},0.441]$
 & $[\mathbf{0.084},0.444]$ \\
 & $(0.000)$
 & $(0.000)$
 & $(0.000)$
 & $(0.001)$
 & $(0.060)$
 & $(0.050)$
 & $(0.076)$ \\
\addlinespace
100
 & $[0.000,0.480]$
 & $[0.000,0.478]$
 & $[0.000,0.479]$
 & $[0.002,0.480]$
 & $[\mathbf{0.080},0.463]$
 & $[\mathbf{0.072},0.472]$
 & $[\mathbf{0.094},0.461]$ \\
 & $(0.000)$
 & $(0.000)$
 & $(0.000)$
 & $(0.000)$
 & $(0.071)$
 & $(0.063)$
 & $(0.087)$ \\
\bottomrule
\end{tabular*}
\par\smallskip
\begin{minipage}{\linewidth}
\footnotesize
\textit{Notes.}
Each row is a week after random assignment.
Brackets give the estimates of $[\pi_L,\pi_U]$, the
bounds on the share of applicants with $S(0)=S(1)=1$.
Parentheses give the fifth percentile of $400$ bootstrap
replications of the estimate of $\pi_L$; it is descriptive
and is not a confidence limit.
Columns (2)--(5) use employment rates in discrete cells.
Columns (2)--(4) condition on one characteristic at a
time.
Column (5) uses $25$ cells: five groups of annual
earnings before random assignment (zero and the quartiles
of positive earnings) by five household income
categories.
Columns (6)--(7) use the logistic regression
\eqref{eq:sel}, with the earnings and income covariates in
column (6) and the $28$ baseline covariates of
\citet{LeeBound} in column (7).
Computations use design weights.
\end{minipage}
\end{table}

The evidence on the share of the always-employed has two
implications for the analysis of wage effects.
First, the test supports
Assumption~\ref{ass:lee-positive-share},
$\E[\pi_L(X)]>0$, which is stronger than the statement
that the always-employed exist: it holds in weeks in which
the marginal employment rates alone are consistent with an
empty target population.
Second, the same quantity $\underline M=\E[\pi_L(X)]$ controls how
an error in the moment equation translates into an error
in the bound.
By the slope bound \eqref{eq:appx-G-linear-bounds} in
Appendix~\ref{app:ate-consistency}, for every $\lambda$,
\begin{equation}
\label{eq:jc-secant}
    |G_L(\lambda)|\geq \underline M\,|\lambda-\beta_L| .
\end{equation}
This inequality does not require differentiability of
$G_L$, and it holds when recorded wages have mass points.
Thus, the employment data are informative about both the
existence of the target population and the sensitivity of
the sharp bound to estimation error.

A positive lower bound on the share need not imply
informative bounds on the wage effect.
Appendix~\ref{app:lee-floor} shows how a lower bound on the
share in the spirit of \citet{MastenPoirier2020} narrows the
identified set, and how to find the smallest such bound that
determines the sign of the wage effect.

\appendix

\section{Extensions}
\label{appx:extensions}

The appendices are organized as follows.
Appendix~\ref{appx:extensions} gives four extensions of
Section~\ref{sec:lee-selection}.
Appendix~\ref{appx:proofs} proves the results of
Sections~\ref{sec:lee-selection}
and~\ref{sec:general-dinkelbach} and
Theorem~\ref{thm:ate-consistency}, and it states the
first-stage conditions.
Appendix~\ref{app:additional} gives the implementation of the
first stage, proves the results of
Sections~\ref{sec:lee-inference}
and~\ref{sec:nuisance-functions} for an estimated propensity
score and the efficiency bound, characterizes when the bound
is a sequential program, and treats inference in
Example~\ref{ex:kline-walters}.
Appendix~\ref{app:uniform} gives uniform inference for the
general bound with a discrete outcome under a margin
condition.
Appendix~\ref{app:continuous-Q} gives a consistent estimator
of the general bound with a scalar continuous outcome.

This appendix collects four extensions of
Section~\ref{sec:lee-selection}: the sharp upper bound, the bounds
on the average potential outcomes, a sensitivity analysis that
restricts the aggregate share of the always-selected, and the
case of conditional monotonicity.
The notation is that of Section~\ref{sec:lee-selection}.
Proofs use the results of Appendix~\ref{appx:proofs}.

\subsection{Upper bound}
\label{app:lee-upper}

For a share $t\in\Pi(x)$, the largest possible
treatment-effect total assigns the highest treated outcomes and
the lowest control outcomes to the always-selected.
Define
\begin{equation}
\label{eq:appx-psi-upper}
    \psi_U(t,x)=U_1(t,x)-L_0(t,x),
    \qquad \pi_L(x)\leq t\leq\pi_U(x).
\end{equation}
Define the corresponding function by
\begin{equation}
\label{eq:appx-G-upper}
    G_U(\lambda)
    =\E\Big[\max_{t\in\Pi(X)}\{\psi_U(t,X)-\lambda t\}\Big],
\end{equation}
and let $\pi_U^*(x,\lambda)$ denote a maximizer of
$t\mapsto\psi_U(t,x)-\lambda t$ over $\Pi(x)$.
The subscript in $\pi_U^*(x,\lambda)$ refers to the upper bound
on the effect.
The upper limit $\pi_U(x)$ of the feasible interval carries no
star and no second argument.

The upper bound follows from the lower bound by a reflection of
the outcome.
Let $Y^-=-Y$ and $Y^-(d)=-Y(d)$, and keep $D$, $S$, and $X$
unchanged.
For a Borel set $B$, write $-B=\{-y:y\in B\}$.
The observed outcome measure of the reflected outcome is
\begin{equation}
\label{eq:appx-reflected-measure}
    \mu^-_{d,x}(B)=\mu_{d,x}(-B).
\end{equation}
A measure $\rho$ satisfies $0\leq\rho\leq\mu_{d,x}$ and
$\rho(\R)=t$ if and only if its reflection
$\rho^-(B)=\rho(-B)$ satisfies $0\leq\rho^-\leq\mu^-_{d,x}$ and
$\rho^-(\R)=t$, and $\int y\,d\rho^-=-\int y\,d\rho$.
Denote the outcome totals \eqref{eq:lee-arm-lower} and
\eqref{eq:lee-arm-upper} of the reflected outcome by $L_d^-$ and
$U_d^-$.
Then
\begin{equation}
\label{eq:appx-reflected-totals}
    L_d^-(t,x)=-U_d(t,x),
    \qquad
    U_d^-(t,x)=-L_d(t,x),
\end{equation}
and the function \eqref{lee-eq-profiles} of the reflected
outcome is
\begin{equation}
\label{eq:appx-reflected-profile}
    \psi_L^-(t,x)=L_1^-(t,x)-U_0^-(t,x)=-\psi_U(t,x).
\end{equation}
The selection probabilities, the interval $\Pi(x)$, and the set
$\mathcal P$ do not depend on the outcome and are unchanged.

\begin{corollary}[Sharp upper bound]
\label{cor:appx-upper}
Suppose the conditions of Proposition~\ref{lem:lee-no-monotonicity}
hold.
\begin{enumerate}
\item For almost every $x$, the map $t\mapsto\psi_U(t,x)$ is
  concave and continuous on $[0,\pi_U(x)]$.
  The sharp upper bound on
  $\E[Y(1)-Y(0)\mid S(1)=S(0)=1]$ is
  \begin{equation}
  \label{eq:appx-upper-fractional}
      \beta_U=
      \sup_{\substack{\pi\in\mathcal P\\ \E[\pi(X)]>0}}
      \frac{\E[\psi_U(\pi(X),X)]}{\E[\pi(X)]}.
  \end{equation}
\item Suppose Assumption~\ref{ass:lee-positive-share} holds.
  The function $G_U$ in \eqref{eq:appx-G-upper} is finite,
  continuous, convex, and strictly decreasing, and $\beta_U$ is
  the unique solution to $G_U(\lambda)=0$.
  Every measurable selection $\pi_U^*(\cdot,\beta_U)$ of
  maximizers attains the supremum in
  \eqref{eq:appx-upper-fractional}.
\item Suppose
  Assumptions~\ref{ass:lee-continuity}
  and~\ref{ass:lee-positive-share} hold.
  For almost every $x$ with $\pi_U(x)>0$, the map
  $t\mapsto\psi_U(t,x)$ is strictly concave on $[0,\pi_U(x)]$
  and continuously differentiable on $(0,\pi_U(x))$, with
  \begin{equation}
  \label{eq:appx-upper-foc}
      \partial_t\psi_U(t,x)
      =Q^1\Big(1-\frac{t}{s(1,x)},x\Big)
      -Q^0\Big(\frac{t}{s(0,x)},x\Big).
  \end{equation}
  The maximizer $\pi_U^*(x,\lambda)$ is unique.
  It solves $\partial_t\psi_U(t,x)=\lambda$ if this equation has
  a solution in $(\pi_L(x),\pi_U(x))$, it equals $\pi_U(x)$ if
  $\partial_t\psi_U(t,x)>\lambda$ on this interval, and it
  equals $\pi_L(x)$ if $\partial_t\psi_U(t,x)<\lambda$ on this
  interval.
  The function $G_U$ is continuously differentiable, with
  \begin{equation}
  \label{eq:appx-upper-derivative}
      G_U'(\lambda)=-\E[\pi_U^*(X,\lambda)]
      \leq-\E[\pi_L(X)]<0.
  \end{equation}
\end{enumerate}
\end{corollary}

Under Assumption~\ref{ass:lee-positive-share}, the
identified set for the average treatment effect of the
always-selected is the closed interval $[\beta_L,\beta_U]$.
The class of compatible distributions is convex, and a
mixture of the two distributions that attain $\beta_L$ and
$\beta_U$ has a numerator and a share that are affine in the
mixing weight, with a share of at least $\E[\pi_L(X)]$.
The effect is therefore continuous in the mixing weight and
takes every value between the two bounds.

\begin{proof}[Proof of Corollary~\ref{cor:appx-upper}]
The reflected model satisfies
Assumption~\ref{ass:lee-independence} and the moment condition
of Proposition~\ref{lem:lee-no-monotonicity}, because both are
invariant to a change of sign of the outcome.
The parameter of the reflected model is
$\E[Y^-(1)-Y^-(0)\mid S(1)=S(0)=1]=-\theta$.
A latent law is compatible with the observed distribution of
$(X,D,S,SY)$ if and only if its reflection is compatible with
the observed distribution of $(X,D,S,SY^-)$.
Hence the supremum of $\theta$ over compatible latent laws is
minus the infimum of $-\theta$ over compatible latent laws of
the reflected model.

Part 1.
By Lemma~\ref{lem:appx-extremal}, $U_1(\cdot,x)$ is concave and
$L_0(\cdot,x)$ is convex, and both are continuous, which gives
the first claim.
By Proposition~\ref{lem:lee-no-monotonicity} applied to the reflected
model and by \eqref{eq:appx-reflected-profile}, the sharp lower
bound on $-\theta$ is
\begin{equation}
\label{eq:appx-upper-step1}
    \inf_{\substack{\pi\in\mathcal P\\ \E[\pi(X)]>0}}
    \frac{\E[\psi_L^-(\pi(X),X)]}{\E[\pi(X)]}
    =-\sup_{\substack{\pi\in\mathcal P\\ \E[\pi(X)]>0}}
    \frac{\E[\psi_U(\pi(X),X)]}{\E[\pi(X)]}.
\end{equation}
The sharp upper bound on $\theta$ is minus this quantity, which
is \eqref{eq:appx-upper-fractional}.

Part 2.
Let $G_L^-$ denote the function
\eqref{eq:lee-dinkelbach-function} of the reflected model.
By \eqref{eq:appx-reflected-profile},
\begin{equation}
\label{eq:appx-upper-step2}
    G_L^-(\lambda)
    =\E\Big[\min_{t\in\Pi(X)}\{-\psi_U(t,X)-\lambda t\}\Big]
    =-G_U(-\lambda).
\end{equation}
By parts 1 and 2 of Theorem~\ref{thm:lee-dinkelbach}, which do
not use Assumption~\ref{ass:lee-continuity}, the function
$G_L^-$ is finite, continuous, concave, and strictly decreasing,
and its unique root is the sharp lower bound $-\beta_U$ of the
reflected model.
Since $G_U(\lambda)=-G_L^-(-\lambda)$, the function $G_U$ is
finite, continuous, convex, and strictly decreasing, and
$G_U(\lambda)=0$ if and only if $-\lambda=-\beta_U$.
A share $t$ minimizes $-\psi_U(t,x)+\beta_Ut$ over $\Pi(x)$ if
and only if it maximizes $\psi_U(t,x)-\beta_Ut$.
Part 3 of Theorem~\ref{thm:lee-dinkelbach}, in the form of
Proposition~\ref{prop:appx-atoms}, then shows that every
measurable selection of maximizers attains the infimum of the
reflected ratio, hence the supremum in
\eqref{eq:appx-upper-fractional}.

Part 3.
The distribution function of $Y^-$ among the selected in arm $d$
is $y\mapsto1-F^d(-y,x)$ under
Assumption~\ref{ass:lee-continuity}.
It is continuous, and strictly increasing where it takes values
in $(0,1)$, so the reflected model satisfies
Assumption~\ref{ass:lee-continuity}.
Its quantile function is
$u\mapsto-Q^d(1-u,x)$.
Proposition~\ref{prop:lee-convexity} applied to the reflected
model gives that $-\psi_U(\cdot,x)$ is strictly convex and
continuously differentiable, with derivative
$-Q^1(1-t/s(1,x),x)+Q^0(t/s(0,x),x)$.
This is \eqref{eq:appx-upper-foc} with the sign reversed.
The description of the maximizer is
Lemma~\ref{lem:appx-optimal-share} for the reflected model at the
candidate price $-\lambda$, since the unique minimizer of
$-\psi_U(t,x)+\lambda t$ is the unique maximizer of
$\psi_U(t,x)-\lambda t$.
Finally, Proposition~\ref{prop:lee-derivative} for the
reflected model gives that $G_L^-$ is continuously
differentiable and that its derivative at $-\lambda$ is
$-\E[\pi_U^*(X,\lambda)]$.
Differentiating $G_U(\lambda)=-G_L^-(-\lambda)$ gives
\eqref{eq:appx-upper-derivative}.
The inequality holds because $\pi_U^*(X,\lambda)\geq\pi_L(X)$.
\end{proof}

\subsection{Average potential outcomes}
\label{app:lee-apo}

Fix an arm $d\in\{0,1\}$.
This subsection states and proves the claims of
the linear target \eqref{eq:lee-linear-target} with
$a_d=1$ and the other coefficient equal to zero, that is, for
the parameter
$\E[Y(d)\mid S(1)=S(0)=1]$.
Define
\begin{equation}
\label{eq:appx-apo-G}
    G_{L,d}(\lambda)
    =\E\Big[\min_{t\in\Pi(X)}\{L_d(t,X)-\lambda t\}\Big].
\end{equation}
When $s(d,x)=0$, the interval $\Pi(x)$ is $\{0\}$, and the
product $s(d,x)F^d(\lambda,x)$ below is defined to be zero.

\begin{corollary}[Average potential outcome]
\label{cor:appx-apo}
Suppose the conditions of Proposition~\ref{lem:lee-no-monotonicity}
hold.
\begin{enumerate}
\item The sharp lower bound on
  $\E[Y(d)\mid S(1)=S(0)=1]$ is
  \begin{equation}
  \label{eq:appx-apo-fractional}
      \beta_{L,d}=
      \inf_{\substack{\pi\in\mathcal P\\ \E[\pi(X)]>0}}
      \frac{\E[L_d(\pi(X),X)]}{\E[\pi(X)]}.
  \end{equation}
\item Suppose Assumption~\ref{ass:lee-positive-share} holds.
  The function $G_{L,d}$ is finite, continuous, concave, and
  strictly decreasing, and $\beta_{L,d}$ is its unique root.
  For every $\lambda$ and almost every $x$, the share
  \begin{equation}
  \label{eq:appx-apo-optimizer}
      \pi_d^*(x,\lambda)
      =\min\big\{\max\{s(d,x)F^d(\lambda,x),\,\pi_L(x)\},\,
      \pi_U(x)\big\}
  \end{equation}
  minimizes $t\mapsto L_d(t,x)-\lambda t$ over $\Pi(x)$, and
  $\pi_d^*(\cdot,\beta_{L,d})$ attains the infimum in
  \eqref{eq:appx-apo-fractional}.
\item If, in addition, $F^d(\cdot,x)$ is continuous for almost
  every $x$ with $s(d,x)>0$, the minimizer
  \eqref{eq:appx-apo-optimizer} is unique, and $G_{L,d}$ is
  continuously differentiable with
  \begin{equation}
  \label{eq:appx-apo-derivative}
      G_{L,d}'(\lambda)=-\E[\pi_d^*(X,\lambda)]
      \leq-\E[\pi_L(X)]<0.
  \end{equation}
\end{enumerate}
\end{corollary}

\begin{proof}[Proof of Corollary~\ref{cor:appx-apo}]
Part 1.
We repeat the two steps of the proof of
Proposition~\ref{lem:lee-no-monotonicity} in
Appendix~\ref{appx:proofs-sec3}.
In the first step, a compatible latent law with share function
$\pi(\cdot)$ has
$\E[Y(d)\Ind\{S(1)=S(0)=1\}\mid X=x]\geq L_d(\pi(x),x)$,
because the outcome measure of the always-selected in arm $d$
is dominated by $\mu_{d,x}$ and has mass $\pi(x)$.
In the second step, the latent law
\eqref{eq:appx-completion} is constructed for an arbitrary
pair of sub-measures with common mass $\pi(x)$.
We take the lower-tail measure
\eqref{eq:appx-lower-tail-measure} of $\mu_{d,x}$ in arm $d$
and the lower-tail measure of the other arm, both with mass
$\pi(x)$.
The resulting law is compatible, and its value of
$\E[Y(d)\mid S(1)=S(0)=1]$ is the ratio in
\eqref{eq:appx-apo-fractional}.

Part 2.
By Lemma~\ref{lem:appx-extremal}, the map $t\mapsto L_d(t,x)$
is convex and continuous on $[0,s(d,x)]$, it is measurable in
$x$, and $|L_d(t,x)|\leq\int|y|\,d\mu_{d,x}(y)$.
The proof of parts 1 to 3 of Theorem~\ref{thm:lee-dinkelbach}
in Appendix~\ref{appx:proofs-sec3} uses only these properties
of $\psi_L$ and the conclusion of part 1 above.
It therefore applies with $L_d$ in place of $\psi_L$ and gives
the properties of $G_{L,d}$, the root, and attainment by any
measurable selection of minimizers.

It remains to verify \eqref{eq:appx-apo-optimizer}.
Fix $x$ with $s(d,x)>0$ and $\lambda$, and suppress $x$.
By Lemma~\ref{lem:appx-extremal}, the left derivative of
$t\mapsto L_d(t)-\lambda t$ at $t\in(0,s(d)]$ is
$Q^d(t/s(d))-\lambda$, with $Q^d(1)$ the supremum of the
support, possibly infinite.
For $u\in(0,1)$, the inequality $Q^d(u)\leq\lambda$ holds if
and only if $u\leq F^d(\lambda)$.
Hence the left derivative is nonpositive for
$t\leq s(d)F^d(\lambda)$ and positive for
$t>s(d)F^d(\lambda)$.
A convex function with this property is nonincreasing on
$[0,s(d)F^d(\lambda)]$ and nondecreasing on
$[s(d)F^d(\lambda),s(d)]$.
Its minimum over the interval $\Pi\subseteq[0,s(d)]$ is
therefore attained at the point of $\Pi$ closest to
$s(d)F^d(\lambda)$, which is \eqref{eq:appx-apo-optimizer}.
The map $x\mapsto\pi_d^*(x,\lambda)$ is measurable.

Part 3.
If $F^d(\cdot,x)$ is continuous, the quantile function
$Q^d(\cdot,x)$ is strictly increasing, and $L_d(\cdot,x)$ is
strictly convex by Lemma~\ref{lem:appx-extremal}.
The minimizer is then unique, and
\eqref{eq:appx-apo-derivative} follows from part 3 of
Proposition~\ref{prop:appx-atoms}, whose proof uses only
convexity and continuity of the conditional objective.
\end{proof}

Under Assumption~\ref{ass:lee-continuity}, the condition
$\gamma(t,x)=\lambda$ of Lemma~\ref{lem:appx-optimal-share} becomes
$Q^d(t/s(d,x),x)=\lambda$, whose solution is
$t=s(d,x)F^d(\lambda,x)$.
This equation characterizes the optimal share in the
interior of $\Pi(x)$; at a binding limit it need not hold.
The sharp upper bound on $\E[Y(d)\mid S(1)=S(0)=1]$ follows
from the reflection of Appendix~\ref{app:lee-upper}.
Under Assumption~\ref{ass:lee-positive-share}, it is the
unique root of
$\lambda\mapsto\E[\max_{t\in\Pi(X)}\{U_d(t,X)-\lambda t\}]$,
and under Assumption~\ref{ass:lee-continuity} the maximizer is
\begin{equation}
\label{eq:appx-apo-upper-optimizer}
    \min\big\{\max\{s(d,x)\{1-F^d(\lambda,x)\},\,\pi_L(x)\},\,
    \pi_U(x)\big\}.
\end{equation}
The always-selected receive the outcomes above the cutoff
$\lambda$, up to the limits of the feasible interval.

\begin{remark}[A moment for the treated mean]
\label{rem:appx-apo-moment}
For $d=1$, let $\pi_1^*(x,\lambda)$ be the share
\eqref{eq:appx-apo-optimizer}, let
$q_1^*(x,\lambda)=Q^1(\pi_1^*(x,\lambda)/s_1(x),x)$ be the
single trimming cutoff, and let
$r_1(x,\lambda)=q_1(x,\lambda)-\lambda$ denote the slack of a
candidate cutoff.
In the notation of Section~\ref{sec:lee-moments}, the moment
function for the lower bound on
$\E[Y(1)\mid S(1)=S(0)=1]$ is
\begin{equation}
\label{eq:appx-apo-moment}
\begin{split}
    m_{L,1}(W,\lambda,\eta)
    ={}&\frac{D}{e(X)}
    \Big\{q_1(X,\lambda)\,\pi(X,\lambda)
    -S\,\big(q_1(X,\lambda)-Y\big)_+\Big\}
    -\lambda\,\pi(X,\lambda)\\
    &+\max\{r_1(X,\lambda),0\}\,
    \Ind\{s_0(X)+s_1(X)>1\}\,\{R_1(W)+R_0(W)\}\\
    &-\max\{-r_1(X,\lambda),0\}\,R_0(W).
\end{split}
\end{equation}
At the true functions, its conditional mean given $X=x$ is
$L_1(\pi_1^*(x,\lambda),x)-\lambda\,\pi_1^*(x,\lambda)$.
The control arm enters only through its selection probability.
The upper limit of $\Pi(x)$ can bind only where
$s_0(x)<s_1(x)$, because the unconstrained share
$s_1(x)F^1(\lambda,x)$ never exceeds $s_1(x)$, which is why
the last term uses the control residual.
The moment is stated for a known assignment probability.
The arguments for Lemma~\ref{lem:appx-known-moment} and
Theorems~\ref{thm:ate-consistency}
and~\ref{thm:appx-known-if} apply
with the control outcome terms removed, provided that the
candidate prices $\lambda$ are restricted to a compact interval
$\Lambda_1$ contained in the interior
$(\underline y,\overline y)$ of the outcome support, with the
bound in the interior of $\Lambda_1$.
This interval replaces $\Lambda$.
Without the restriction, the unconstrained share
$s_1(x)F^1(\lambda,x)$ can reach zero or $s_1(x)$, and the
quadratic bias bound can fail.
\end{remark}

\subsection{An aggregate restriction on the share}
\label{app:lee-floor}

This subsection proves
Corollary~\ref{cor:lee-aggregate-floor} of
Section~\ref{sec:lee-dinkelbach}, which is parts 1 to 4 of
Proposition~\ref{prop:lee-aggregate-floor} below together with
the two limiting cases discussed after
\eqref{eq:appx-floor-set}, and it describes the optimal share
under the floor.

How large a share of individuals could lose selection under
treatment before the data cease to imply that the average
treatment effect is at least a given value $c$?
Following \citet{MastenPoirier2020}, we characterize the set of
restrictions on the latent selection model under which this
conclusion holds.

The share of individuals selected only under control is
\begin{equation}
\label{eq:appx-defier-share}
    \Pr(S(1)=0,\,S(0)=1)=\E[s(0,X)]-\E[\pi(X)].
\end{equation}
A cap $\bar c$ on this share is therefore equivalent to the
floor \eqref{eq:lee-aggregate-floor} on the aggregate share of
the always-selected, with $p=\E[s(0,X)]-\bar c$.
The cap $\bar c=0$ imposes
Assumption~\ref{ass:lee-monotonicity}.
A cap is feasible only if
$\bar c\geq\E[(s(0,X)-s(1,X))_+]$, that is, only if
$p\leq\E[\pi_U(X)]$.
An aggregate cap allows a larger share of selection losses at
some covariate values if the share is smaller at others.

Let $\bar p=\E[\pi_U(X)]$.
A floor $p\leq\E[\pi_L(X)]$ does not restrict $\mathcal P$, a
floor $p>\bar p$ is infeasible, and the floor $p=\bar p$ forces
$\pi(X)=\pi_U(X)$ almost surely.
For $0<p\leq\bar p$, let
\begin{equation}
\label{eq:appx-floor-set}
    \mathcal P(p)=\{\pi\in\mathcal P:\ \E[\pi(X)]\geq p\}
\end{equation}
and define the restricted function
\begin{equation}
\label{eq:appx-floor-G}
    G_L(\lambda;p)
    =\inf_{\pi\in\mathcal P(p)}
    \big\{\E[\psi_L(\pi(X),X)]-\lambda\,\E[\pi(X)]\big\}.
\end{equation}
The restriction \eqref{eq:lee-aggregate-floor} links the choices
of the share at different covariate values.
A single multiplier restores the separate conditional problems.
In this subsection, $G_L(\lambda)$ is defined by
\eqref{eq:lee-dinkelbach-function} whether or not
Assumption~\ref{ass:lee-positive-share} holds.
The floor $p>0$ keeps the denominator positive.

\begin{proposition}[An aggregate restriction on the share]
\label{prop:lee-aggregate-floor}
Suppose the conditions of Proposition~\ref{lem:lee-no-monotonicity}
hold and $0<p\leq\bar p$.
\begin{enumerate}
\item The sharp lower bound on
  $\E[Y(1)-Y(0)\mid S(1)=S(0)=1]$ under the restriction
  \eqref{eq:lee-aggregate-floor} is
  \begin{equation}
  \label{eq:lee-remark-floor-ratio}
      \beta_L(p)=\min_{\pi\in\mathcal P(p)}
      \frac{\E[\psi_L(\pi(X),X)]}{\E[\pi(X)]}.
  \end{equation}
\item The function $\lambda\mapsto G_L(\lambda;p)$ is
  continuous and strictly decreasing, and
  \begin{equation}
  \label{eq:lee-remark-floor-root}
      G_L(\lambda;p)=0
      \quad\text{if and only if}\quad
      \lambda=\beta_L(p).
  \end{equation}
\item For $0<p<\bar p$,
  \begin{equation}
  \label{eq:lee-remark-floor-value}
      G_L(\lambda;p)
      =\max_{\nu\geq0}\{G_L(\lambda+\nu)+\nu p\}.
  \end{equation}
  For every maximizing multiplier $\nu^*$, there is a measurable
  selection $\pi^*(\cdot,\lambda+\nu^*)$ of the minimizers in
  \eqref{eq:lee-dinkelbach-minimizer} at the candidate price
  $\lambda+\nu^*$ that attains the infimum in
  \eqref{eq:appx-floor-G} and satisfies
  \begin{equation}
  \label{eq:lee-remark-floor-complementarity}
      \E[\pi^*(X,\lambda+\nu^*)]\geq p,
      \qquad
      \nu^*\big\{\E[\pi^*(X,\lambda+\nu^*)]-p\big\}=0.
  \end{equation}
  Under Assumption~\ref{ass:lee-continuity}, the minimizers are
  unique and no selection is needed.
\item The bound $\beta_L(p)$ is nondecreasing in $p$.
\end{enumerate}
\end{proposition}

The multiplier $\nu^*$ is the price of the floor.
Raising the candidate price from $\lambda$ to $\lambda+\nu$ weakly raises
the optimal share at every covariate value.
A maximizing multiplier need not be unique.
For $p<\bar p$, the smallest one is
$\inf\{\nu\geq0:\E[\pi^*_{\max}(X,\lambda+\nu)]\geq p\}$.

Fix a value $c$.
By part 2 of Proposition~\ref{prop:lee-aggregate-floor},
$G_L(c;p)\geq0$ if and only if $c\leq\beta_L(p)$, that is, if
and only if the data and the floor $p$ imply that the average
treatment effect of the always-selected is at least $c$.
By part 4, the set of such floors is an interval that extends
to $\bar p$.
The \emph{breakdown point} is the smallest floor that sustains
the conclusion,
\begin{equation}
\label{eq:lee-breakdown-point}
    p^\dagger(c)
    =\inf\{p\in(0,\bar p]:\ G_L(c;p)\geq0\},
\end{equation}
with $p^\dagger(c)=+\infty$ if the set is empty.
A breakdown point of zero is an infimum over positive
floors and need not be attained.
When $0<p^\dagger(c)\leq\bar p$, the conclusion holds for every
cap on the share selected only under control that is below
$\E[s(0,X)]-p^\dagger(c)$, and it fails for every cap above
this value.
Since $G_L(c;p)$ is nondecreasing in $p$, the breakdown point
can be computed by bisection over $p$ with the candidate price fixed
at $c$.

\begin{proof}[Proof of Proposition~\ref{prop:lee-aggregate-floor}]
Let $k(x)=\sum_{d}\int|y|\,d\mu_{d,x}(y)$, which satisfies
$\E[k(X)]<\infty$ and $|\psi_L(t,x)|\leq k(x)$.
For $\pi\in\mathcal P$, write
\begin{equation}
\label{eq:appx-floor-objective}
    T_\lambda(\pi)
    =\E[\psi_L(\pi(X),X)]-\lambda\,\E[\pi(X)].
\end{equation}

Sharpness.
The two steps of the proof of
Proposition~\ref{lem:lee-no-monotonicity} hold for each share
function separately.
A compatible latent law with share function $\pi(\cdot)$
satisfies \eqref{eq:lee-aggregate-floor} if and only if
$\pi\in\mathcal P(p)$.
Hence the sharp lower bound under the restriction is the
infimum of the ratio in \eqref{eq:lee-remark-floor-ratio} over
$\mathcal P(p)$.
Attainment of this infimum is shown below.

Part 2.
Let $\lambda_2>\lambda_1$ and $h=\lambda_2-\lambda_1$.
For every $\pi\in\mathcal P(p)$,
\begin{equation}
\label{eq:appx-floor-slope0}
    T_{\lambda_1}(\pi)-h\,\bar p
    \leq T_{\lambda_2}(\pi)
    \leq T_{\lambda_1}(\pi)-h\,p,
\end{equation}
because $p\leq\E[\pi(X)]\leq\bar p$.
Taking the infimum over $\mathcal P(p)$ gives
\begin{equation}
\label{eq:appx-floor-slope}
    -h\,\bar p
    \leq G_L(\lambda_2;p)-G_L(\lambda_1;p)
    \leq-h\,p.
\end{equation}
The function $G_L(\cdot;p)$ is finite because
$|T_\lambda(\pi)|\leq\E[k(X)]+|\lambda|$.
By \eqref{eq:appx-floor-slope} it is continuous and strictly
decreasing, it tends to $+\infty$ as $\lambda\to-\infty$, and
it tends to $-\infty$ as $\lambda\to+\infty$.
It therefore has a unique root $b$.

Part 3.
Fix $\lambda$ and $0<p<\bar p$.
For $\nu\geq0$ and $\pi\in\mathcal P(p)$,
\begin{equation}
\label{eq:appx-floor-weak}
    T_\lambda(\pi)
    \geq T_\lambda(\pi)-\nu\{\E[\pi(X)]-p\}
    =T_{\lambda+\nu}(\pi)+\nu p
    \geq G_L(\lambda+\nu)+\nu p.
\end{equation}
Hence $G_L(\lambda;p)\geq G_L(\lambda+\nu)+\nu p$ for every
$\nu\geq0$.
For the reverse inequality, define for $r\leq\bar p$ the value
\begin{equation}
\label{eq:appx-floor-value}
    w(r)=\inf\{T_\lambda(\pi):\ \pi\in\mathcal P,\
    \E[\pi(X)]\geq r\}.
\end{equation}
The function $w$ is finite and nondecreasing, and
$w(p)=G_L(\lambda;p)$.
It is convex.
Indeed, $\psi_L(\cdot,x)$ is convex by
Proposition~\ref{prop:appx-atoms}, so for
$\pi,\pi'\in\mathcal P$ and $\theta\in[0,1]$ the mixture
$\theta\pi+(1-\theta)\pi'$ belongs to $\mathcal P$, has
expectation $\theta\E[\pi(X)]+(1-\theta)\E[\pi'(X)]$, and
satisfies
$T_\lambda(\theta\pi+(1-\theta)\pi')
\leq\theta T_\lambda(\pi)+(1-\theta)T_\lambda(\pi')$.
Since $p$ is an interior point of the domain
$(-\infty,\bar p]$, the convex function $w$ has a subgradient
$\nu^*$ at $p$, and $\nu^*\geq0$ because $w$ is nondecreasing.
For every $\pi\in\mathcal P$,
\begin{equation}
\label{eq:appx-floor-subgradient}
    T_\lambda(\pi)\geq w(\E[\pi(X)])
    \geq w(p)+\nu^*\{\E[\pi(X)]-p\}.
\end{equation}
Rearranging gives
$T_{\lambda+\nu^*}(\pi)+\nu^*p\geq w(p)$ for every
$\pi\in\mathcal P$.
Taking the infimum over $\mathcal P$ and using
\eqref{eq:lee-dinkelbach-inf}, which holds by
Proposition~\ref{prop:appx-atoms}, gives
$G_L(\lambda+\nu^*)+\nu^*p\geq G_L(\lambda;p)$.
This proves \eqref{eq:lee-remark-floor-value} and that the
maximum is attained.

Let $\nu^*$ be any maximizer in
\eqref{eq:lee-remark-floor-value}.
Let $\pi^*_{\min}(x,\lambda+\nu^*)$ and
$\pi^*_{\max}(x,\lambda+\nu^*)$ denote the smallest and the
largest minimizer in \eqref{eq:lee-dinkelbach-minimizer} at the
candidate price $\lambda+\nu^*$.
By Proposition~\ref{prop:appx-atoms}, both are measurable, and
the left and right derivatives of the concave function $G_L$ at
$\lambda+\nu^*$ are
$-\E[\pi^*_{\min}(X,\lambda+\nu^*)]$ and
$-\E[\pi^*_{\max}(X,\lambda+\nu^*)]$.
The concave function $\nu\mapsto G_L(\lambda+\nu)+\nu p$ is
maximized over $\nu\geq0$ at $\nu^*$.
If $\nu^*>0$, its left derivative at $\nu^*$ is nonnegative and
its right derivative is nonpositive, so
\begin{equation}
\label{eq:appx-floor-bracket}
    \E[\pi^*_{\min}(X,\lambda+\nu^*)]\leq p
    \leq\E[\pi^*_{\max}(X,\lambda+\nu^*)].
\end{equation}
Choose a constant $\theta\in[0,1]$ such that
$\pi^*=\theta\pi^*_{\min}+(1-\theta)\pi^*_{\max}$ has
expectation $p$.
The set of minimizers at each $x$ is an interval, so
$\pi^*(x,\lambda+\nu^*)$ is a minimizer, and
$T_{\lambda+\nu^*}(\pi^*)=G_L(\lambda+\nu^*)$.
Then $\pi^*\in\mathcal P(p)$ and
\begin{equation}
\label{eq:appx-floor-attain}
    T_\lambda(\pi^*)
    =T_{\lambda+\nu^*}(\pi^*)+\nu^*p
    =G_L(\lambda+\nu^*)+\nu^*p
    =G_L(\lambda;p).
\end{equation}
If $\nu^*=0$, the right derivative at zero is nonpositive, so
$\E[\pi^*_{\max}(X,\lambda)]\geq p$.
Then $\pi^*=\pi^*_{\max}(\cdot,\lambda)$ belongs to
$\mathcal P(p)$ and
$T_\lambda(\pi^*)=G_L(\lambda)=G_L(\lambda;p)$.
In both cases \eqref{eq:lee-remark-floor-complementarity}
holds and the infimum in \eqref{eq:appx-floor-G} is attained.
Under Assumption~\ref{ass:lee-continuity}, the minimizer is
unique by Proposition~\ref{prop:lee-convexity}, so
$\pi^*_{\min}=\pi^*_{\max}$.

Part 1.
Let $b$ be the root of $G_L(\cdot;p)$.
Every $\pi\in\mathcal P(p)$ satisfies
$T_b(\pi)\geq G_L(b;p)=0$, and dividing by
$\E[\pi(X)]\geq p>0$ shows that the ratio in
\eqref{eq:lee-remark-floor-ratio} is at least $b$.
If $p<\bar p$, part 3 gives a share function
$\pi^*\in\mathcal P(p)$ with $T_b(\pi^*)=0$, whose ratio equals
$b$.
If $p=\bar p$, every $\pi\in\mathcal P(\bar p)$ satisfies
$\E[\pi_U(X)-\pi(X)]\leq0$ with a nonnegative integrand, so
$\pi(X)=\pi_U(X)$ almost surely, and the ratio of $\pi_U$
equals $b$ because $T_b(\pi_U)=G_L(b;\bar p)=0$.
In both cases the minimum in \eqref{eq:lee-remark-floor-ratio}
is attained and equals $b$, which also proves
\eqref{eq:lee-remark-floor-root}.

Part 4.
The sets $\mathcal P(p)$ shrink as $p$ increases, so the
minimum in \eqref{eq:lee-remark-floor-ratio} is nondecreasing
in $p$.
For the same reason, $G_L(c;p)$ is nondecreasing in $p$ for
every fixed $c$.
\end{proof}

\subsection{Conditional monotonicity}
\label{app:cm-lee}

Suppose that, at each covariate value, the treatment can
only raise selection or can only lower it, and that the
direction may vary with the covariates, as in
\citet{Semenova2025}.
This subsection proves
Corollaries~\ref{cor:lee-monotonicity}
and~\ref{cor:lee-conditional-monotonicity} of
Section~\ref{sec:lee-dinkelbach} and gives the moment
functions for the resulting ratio.

\begin{corollary}[Moments under conditional monotonicity]
\label{cor:appx-cm-moments}
Suppose the conditions of
Corollary~\ref{cor:lee-conditional-monotonicity} hold.
Then the sharp lower bound of that corollary is
\begin{equation}
\label{eq:cm-lee-ratio}
    \beta_L^{\mathrm{cm}}
    =\frac{\E[\psi_L(\pi_U(X),X)]}{\E[\pi_U(X)]}.
\end{equation}
Suppose, in addition, that $s_d(x)>0$ for $d\in\{0,1\}$ and
almost every $x$, that the outcome has bounded support
$[\underline y,\overline y]$, and that the assignment
probability $e(x)$ is known and bounded away from zero and
one.
Set $Q^d(0,x)=\underline y$ and $Q^d(1,x)=\overline y$.
Let $q_1(x)=Q^1(\pi_U(x)/s_1(x),x)$ and
$q_0(x)=Q^0(1-\pi_U(x)/s_0(x),x)$, and define
\begin{equation}
\label{eq:cm-lee-numerator}
\begin{split}
    n^{\mathrm{cm}}(W)
    ={}&\frac{D}{e(X)}
    \Big\{q_1(X)\,\pi_U(X)-S\,\big(q_1(X)-Y\big)_+\Big\}\\
    &-\frac{1-D}{1-e(X)}
    \Big\{q_0(X)\,\pi_U(X)+S\,\big(Y-q_0(X)\big)_+\Big\}\\
    &+\{q_1(X)-q_0(X)\}\,R_{d^\dagger(X)}(W)
\end{split}
\end{equation}
and
\begin{equation}
\label{eq:cm-lee-denominator}
    d^{\mathrm{cm}}(W)=\pi_U(X)+R_{d^\dagger(X)}(W).
\end{equation}
Then $\E[n^{\mathrm{cm}}(W)]=\E[\psi_L(\pi_U(X),X)]$ and
$\E[d^{\mathrm{cm}}(W)]=\E[\pi_U(X)]$, so that
$\beta_L^{\mathrm{cm}}
=\E[n^{\mathrm{cm}}(W)]/\E[d^{\mathrm{cm}}(W)]$.
\end{corollary}

\begin{proof}[Proof of Corollaries~\ref{cor:lee-monotonicity}, \ref{cor:lee-conditional-monotonicity}, and~\ref{cor:appx-cm-moments}]
If $S(1)\geq S(0)$ given $X=x$, then $\{S(0)=1\}$ implies
$\{S(1)=1\}$, so $\pi(x)=s_0(x)=\pi_U(x)$.
The other direction is symmetric.
The bound \eqref{eq:cm-lee-ratio} follows from the argument
for Proposition~\ref{lem:lee-no-monotonicity} at the single share
$\pi_U(x)$: in the construction of
Lemma~\ref{lem:appx-completion} with $t=\pi_U(x)$, the type
that is selected only in the arm with the smaller selection
probability has mass zero, so the constructed distribution
satisfies conditional monotonicity.
With the feasible set $\{\pi_U(x)\}$, the conditional
problem has the value
$\psi_L(\pi_U(x),x)-\lambda\,\pi_U(x)$, which gives the linear
form of $G_L$ in
Corollary~\ref{cor:lee-conditional-monotonicity}, and its
root is \eqref{eq:cm-lee-ratio} because
$\E[\pi_U(X)]>0$.
By \eqref{eq:appx-H1} and \eqref{eq:appx-H0}, the first two
lines of \eqref{eq:cm-lee-numerator} have conditional mean
$L_1(\pi_U(x),x)-U_0(\pi_U(x),x)$ given $X=x$, and the
selection residual has conditional mean zero.
Corollary~\ref{cor:lee-monotonicity} is the special case in
which the direction is the same at every covariate value.
There, $S(1)\geq S(0)$ gives $\pi_U(x)=s(0,x)$, so
$\E[\pi_U(X)]=\E[s(0,X)]>0$, and the only sub-measure of
$\mu_{0,x}$ with mass $s(0,x)$ is $\mu_{0,x}$ itself, so
$U_0(s(0,x),x)=s(0,x)\,\E[Y\mid D=0,S=1,X=x]$.
\end{proof}

When $s_1(x)>s_0(x)$, the control arm is retained in full,
$q_0(x)=\underline y$, and \eqref{eq:cm-lee-numerator} equals
the trimmed treated outcome total minus the control outcome total
plus $q_1(X)$ times the difference between the control
selection residual and the residual of the retained treated
share.
The two moments coincide with those of
\citet[Section~4]{Semenova2025}.
They are the moment \eqref{eq:ate-orthogonal-score} with the
share fixed at $\pi_U(x)$: the share part uses the residual
of the smaller selection probability for either sign of the slack,
and the bound is a single ratio, so no search over $\lambda$
is needed.

\section{Proofs of the main text}
\label{appx:proofs}

\subsection{Proofs for Section~\ref{sec:lee-selection}}
\label{appx:proofs-sec3}

Throughout this appendix, statements that involve a covariate
value $x$ hold for almost every $x$ with respect to the
distribution of $X$.
Let
\begin{equation}
\label{eq:appx-envelope}
    k(x)=\sum_{d=0}^1\int|y|\,d\mu_{d,x}(y).
\end{equation}
The moment condition of Proposition~\ref{lem:lee-no-monotonicity}
states that $\E[k(X)]<\infty$, so $k(x)<\infty$ for almost
every $x$.
We fix versions of the conditional distributions such that
$\mu_{d,x}(B)$ is measurable in $x$ for every Borel set $B$.

The proofs use the observed outcome measure of the selected
individuals in arm $d$,
\begin{equation}
\label{eq:appx-mu}
    \mu_{d,x}(B)=\Pr(Y\in B,\,S=1\mid D=d,X=x),
\end{equation}
which has total mass $s(d,x)$.
A weight function $w$ with values in $[0,1]$ corresponds to
the measure $\rho(dy)=w(y)\,\mu_{d,x}(dy)$, which satisfies
$0\leq\rho\leq\mu_{d,x}$, and every such measure has this
form by the Radon--Nikodym theorem.
Under this correspondence,
$\E[S\,w(Y)\mid D=d,X=x]=\rho(\R)$ and
$\E[S\,Y\,w(Y)\mid D=d,X=x]=\int y\,d\rho(y)$, so the totals
\eqref{eq:lee-arm-lower} and \eqref{eq:lee-arm-upper} are the
smallest and the largest value of $\int y\,d\rho$ over
measures $\rho$ with $0\leq\rho\leq\mu_{d,x}$ and
$\rho(\R)=t$.
Likewise,
$\E[S\,(q-Y)_+\mid D=d,X=x]=\int(q-y)_+\,d\mu_{d,x}(y)$ and
$\E[S\,(Y-q)_+\mid D=d,X=x]=\int(y-q)_+\,d\mu_{d,x}(y)$.
The proofs are written for the average treatment effect,
$a=(1,-1)$, for which $\psi_L(t,x)=L_1(t,x)-U_0(t,x)$.
For a general target \eqref{eq:lee-linear-target}, each arm
with $a_d>0$ is treated as the treated arm below, with its
lower total, each arm with $a_d<0$ as the control arm, with
its upper total, and an arm with $a_d=0$ receives an
arbitrary sub-measure of mass $t$.
The arguments are otherwise unchanged, with
$\gamma(t,x)$ replaced by the right-hand side of
\eqref{eq:lee-psi-derivative}.

The first lemma characterizes the outcome totals
\eqref{eq:lee-arm-lower} and \eqref{eq:lee-arm-upper} for an
arbitrary outcome distribution.
It contains Proposition~\ref{lem:lee-trimming} as a special case and
is also used in Appendix~\ref{app:lee-atoms}.

\begin{lemma}[Extremal sub-measures]
\label{lem:appx-extremal}
Let $\mu$ be a finite measure on $\R$ with mass $s>0$ and
$\int|y|\,d\mu(y)<\infty$.
Let $F$ be the distribution function of $\mu/s$ and
$Q(u)=\inf\{y:F(y)\geq u\}$ its quantile function on $(0,1)$.
Let $Q(u^+)$ denote the right limit, and set
$Q(1)=\lim_{u\uparrow1}Q(u)$ and
$Q(0^+)=\lim_{u\downarrow0}Q(u)$, which may be infinite.
For $t\in[0,s]$, define the measures
\begin{equation}
\label{eq:appx-lower-tail-measure}
    \rho^-_t(B)=s\int_0^{t/s}\Ind\{Q(u)\in B\}\,du
\end{equation}
and
\begin{equation}
\label{eq:appx-upper-tail-measure}
    \rho^+_t(B)=s\int_{1-t/s}^1\Ind\{Q(u)\in B\}\,du .
\end{equation}
Let $L(t)$ and $U(t)$ denote the minimum and the maximum of
$\int y\,d\rho$ over measures $\rho$ with
$0\leq\rho\leq\mu$ and $\rho(\R)=t$.
\begin{enumerate}
\item The measures $\rho^-_t$ and $\rho^+_t$ satisfy the two
  constraints.
  The measure $\rho^-_t$ attains the minimum and $\rho^+_t$
  attains the maximum, so that
  \begin{equation}
  \label{eq:appx-L-formula}
      L(t)=s\int_0^{t/s}Q(u)\,du
  \end{equation}
  and
  \begin{equation}
  \label{eq:appx-U-formula}
      U(t)=s\int_{1-t/s}^1Q(u)\,du .
  \end{equation}
  Both are bounded in absolute value by $\int|y|\,d\mu(y)$.
\item For every $\tau\in\R$ and $t\in[0,s]$,
  \begin{equation}
  \label{eq:appx-L-dual}
      L(t)\geq\tau t-\int(\tau-y)_+\,d\mu(y)
  \end{equation}
  and
  \begin{equation}
  \label{eq:appx-U-dual}
      U(t)\leq\tau t+\int(y-\tau)_+\,d\mu(y).
  \end{equation}
  For $0<t<s$, equality holds in \eqref{eq:appx-L-dual} at
  $\tau=Q(t/s)$ and in \eqref{eq:appx-U-dual} at
  $\tau=Q(1-t/s)$.
  For $t=s$, equality holds in \eqref{eq:appx-L-dual} at every
  $\tau$ with $\mu((\tau,\infty))=0$ and in
  \eqref{eq:appx-U-dual} at every $\tau$ with
  $\mu((-\infty,\tau))=0$.
  For every $t\in[0,s]$, $L(t)$ is the supremum over $\tau$ of
  the right-hand side of \eqref{eq:appx-L-dual}, and $U(t)$ is
  the infimum over $\tau$ of the right-hand side of
  \eqref{eq:appx-U-dual}.
\item The function $L$ is convex and continuous on $[0,s]$,
  and $U$ is concave and continuous on $[0,s]$.
  The left derivative of $L$ at $t\in(0,s]$ is $Q(t/s)$, and
  its right derivative at $t\in[0,s)$ is $Q((t/s)^+)$.
  The left derivative of $U$ at $t\in(0,s]$ is
  $Q((1-t/s)^+)$, and its right derivative at $t\in[0,s)$ is
  $Q(1-t/s)$.
\item If $F$ is continuous, then $L$ is strictly convex and
  $U$ is strictly concave on $[0,s]$, and for $0<t<s$ the
  measure $\rho^-_t$ is the restriction of $\mu$ to
  $(-\infty,Q(t/s)]$ and $\rho^+_t$ is the restriction of $\mu$
  to $[Q(1-t/s),\infty)$.
  If $Q$ is continuous on $(0,1)$, then $L$ and $U$ are
  continuously differentiable on $(0,s)$.
\end{enumerate}
\end{lemma}

\begin{proof}[Proof of Lemma~\ref{lem:appx-extremal}]
For $u\in(0,1)$ and $y\in\R$, the inequality $Q(u)\leq y$ holds
if and only if $u\leq F(y)$.
Hence the image of Lebesgue measure on $(0,1)$ under $Q$ is
$\mu/s$.

Part 1.
By the preceding sentence,
$\rho^\pm_t(B)\leq s\int_0^1\Ind\{Q(u)\in B\}\,du=\mu(B)$, and
$\rho^\pm_t(\R)=t$.
The integrals of $y$ under $\rho^-_t$ and $\rho^+_t$ are the
right-hand sides of \eqref{eq:appx-L-formula} and
\eqref{eq:appx-U-formula}, and they are bounded by
$s\int_0^1|Q(u)|\,du=\int|y|\,d\mu(y)$.
Optimality is shown in part 2.

Part 2.
Let $\rho$ satisfy the two constraints.
For every $\tau$,
\begin{equation}
\label{eq:appx-dual-chain}
    \int y\,d\rho
    =\tau t-\int(\tau-y)\,d\rho
    \geq\tau t-\int(\tau-y)_+\,d\rho
    \geq\tau t-\int(\tau-y)_+\,d\mu .
\end{equation}
Both inequalities are equalities if $\rho$ vanishes on
$(\tau,\infty)$ and coincides with $\mu$ on $(-\infty,\tau)$.
Let $0<t<s$ and $\tau=Q(t/s)$.
Since $Q$ is nondecreasing, $Q(u)<\tau$ implies $u<t/s$, and
$Q(u)>\tau$ implies $u>t/s$.
By \eqref{eq:appx-lower-tail-measure}, the measure $\rho^-_t$
therefore coincides with $\mu$ on $(-\infty,\tau)$ and vanishes
on $(\tau,\infty)$.
Hence $\int y\,d\rho^-_t=\tau t-\int(\tau-y)_+\,d\mu$, and by
\eqref{eq:appx-dual-chain} no feasible $\rho$ has a smaller
integral.
This proves that $\rho^-_t$ attains the minimum,
\eqref{eq:appx-L-dual}, and the equality at $\tau=Q(t/s)$.
For $t=s$, the only feasible measure is $\mu$, and
$\tau s-\int(\tau-y)_+\,d\mu=\int\min\{\tau,y\}\,d\mu$, which
equals $\int y\,d\mu$ if $\mu((\tau,\infty))=0$ and increases
to $\int y\,d\mu$ as $\tau\to\infty$ in general.
For $t=0$, the only feasible measure is zero, and
$-\int(\tau-y)_+\,d\mu$ increases to zero as $\tau\to-\infty$.
The supremum representation follows in all three cases.
The claims for $U$ follow in the same way from
\begin{equation}
\label{eq:appx-dual-chain-upper}
    \int y\,d\rho
    =\tau t+\int(y-\tau)\,d\rho
    \leq\tau t+\int(y-\tau)_+\,d\rho
    \leq\tau t+\int(y-\tau)_+\,d\mu ,
\end{equation}
with equality if $\rho$ vanishes on $(-\infty,\tau)$ and
coincides with $\mu$ on $(\tau,\infty)$.
For $0<t<s$ and $\tau=Q(1-t/s)$, the measure $\rho^+_t$ has
these two properties by the same two implications.

Part 3.
The function $Q$ is nondecreasing and integrable on $(0,1)$.
Hence the integral \eqref{eq:appx-L-formula} is continuous and
convex in $t$, with one-sided derivatives equal to the
one-sided limits of the integrand, and $Q$ is left-continuous.
The integral \eqref{eq:appx-U-formula} is treated in the same
way.

Part 4.
If $F$ is continuous, then $Q$ is strictly increasing on
$(0,1)$, because $Q(u)=Q(u')=y$ for $u<u'$ would imply
$F(y)-F(y^-)\geq u'-u$.
For $0\leq t_1<t_2<t_3\leq s$, the secant slopes of $L$
over $[t_1,t_2]$ and over $[t_2,t_3]$ are averages of $Q$
over two consecutive intervals of ranks, so the first is
strictly smaller than the second.
Hence $L$ is strictly convex, and the same comparison shows
that $U$ is strictly concave.
A continuous $F$ can be constant on an interval, in which
case $Q$ has a jump and $L$ is not differentiable at the
corresponding share.
Moreover, $\mu$ has no atoms, so a measure that coincides with
$\mu$ on $(-\infty,\tau)$ and vanishes on $(\tau,\infty)$ is the
restriction of $\mu$ to $(-\infty,\tau]$.
The statement for $\rho^+_t$ is symmetric.
If $Q$ is continuous, the one-sided derivatives in part 3
coincide and are continuous.
\end{proof}

\begin{proof}[Proof of Proposition~\ref{lem:lee-trimming}]
Parts 1 and 2 are Lemma~\ref{lem:appx-completion} below, read
through the correspondence between weight functions and
sub-measures.
The proof of that lemma does not use this proposition.

Part 3.
Consider a compatible conditional law with share $t$, and let
$\rho_d(B)$ denote the probability that $S(1)=S(0)=1$ and
$Y(d)\in B$.
Since $\{S(1)=S(0)=1\}$ is contained in $\{S(d)=1\}$, we
have $0\leq\rho_d\leq\mu_{d,x}$ and $\rho_d(\R)=t$, so
$L_d(t,x)\leq\int y\,d\rho_d(y)\leq U_d(t,x)$.
Multiplying by $a_d$ and summing over $d$ shows that the
conditional numerator is at least $\psi_L(t,x)$.
By part 1 of Lemma~\ref{lem:appx-extremal}, the totals
$L_d(t,x)$ and $U_d(t,x)$ are attained by sub-measures of
$\mu_{d,x}$ with mass $t$.
By part 2 of the proposition, a compatible conditional law
with share $t$ assigns to the always-selected the minimizing
sub-measure in each arm with $a_d>0$ and the maximizing one
in each arm with $a_d<0$, and its conditional numerator
equals $\psi_L(t,x)$.

Part 4 is part 2 of Lemma~\ref{lem:appx-extremal} with
$\mu=\mu_{d,x}$ and $s=s(d,x)$.
The formulas \eqref{eq:lee-arm-totals} are part 1 of that
lemma with $F=F^d(\cdot,x)$ and $Q=Q^d(\cdot,x)$.
Under Assumption~\ref{ass:lee-continuity}, part 4 of the lemma
shows that, for $0<t<s(d,x)$, the minimizing and the
maximizing sub-measures are the restrictions of $\mu_{d,x}$ to
outcomes below $Q^d(t/s(d,x),x)$ and above
$Q^d(1-t/s(d,x),x)$.
\end{proof}

\begin{proof}[Proof of Proposition~\ref{prop:lee-convexity}]
Fix $x$ with $\pi_U(x)>0$ and $k(x)<\infty$.
Then $s(1,x)>0$ and $s(0,x)>0$, and
Lemma~\ref{lem:appx-extremal} applies to both arms.

Part 1.
By \eqref{eq:lee-ru}, $L_d(\cdot,x)$ is a supremum of functions
that are affine in $t$, and so is $-U_d(\cdot,x)$.
Hence each term of \eqref{lee-eq-profiles} is convex, and
$\psi_L(\cdot,x)$ is convex.
Continuity on $[0,\pi_U(x)]$ follows from part 3 of
Lemma~\ref{lem:appx-extremal}.

Part 2.
Under Assumption~\ref{ass:lee-continuity}, the distribution
functions $F^d(\cdot,x)$ are continuous and the quantile
functions $Q^d(\cdot,x)$ are continuous on $(0,1)$.
By part 4 of Lemma~\ref{lem:appx-extremal}, $L_d(\cdot,x)$ is
strictly convex and $U_d(\cdot,x)$ is strictly concave on
$[0,s(d,x)]$.
Since $a\neq(0,0)$, at least one term of
\eqref{lee-eq-profiles} is strictly convex, and the others are
convex, so $\psi_L(\cdot,x)$ is strictly convex on
$[0,\pi_U(x)]$.
By part 3 of the same lemma and the continuity of the quantile
functions, $L_d(\cdot,x)$ and $U_d(\cdot,x)$ are continuously
differentiable on the interior, with derivatives
$Q^d(t/s(d,x),x)$ and $Q^d(1-t/s(d,x),x)$, which gives
\eqref{eq:lee-psi-derivative}.
\end{proof}

The next lemma shows that, at a fixed covariate value, every
feasible share and every pair of sub-measures with that mass
arise from a latent law.
We write $\delta_a$ for the point mass at $a$.

\begin{lemma}[Completion]
\label{lem:appx-completion}
Fix $x$ and write $s_d=s(d,x)$.
Let $t\in[0,1]$.
There is a joint distribution of $(S(1),S(0))$ with
$\Pr(S(d)=1)=s_d$ for $d\in\{0,1\}$ and
$\Pr(S(1)=S(0)=1)=t$ if and only if $t\in\Pi(x)$.
For $t\in\Pi(x)$, let $\rho_1$ and $\rho_0$ be measures with
$0\leq\rho_d\leq\mu_{d,x}$ and $\rho_d(\R)=t$.
Define the measure $K_x$ on the values
$(y_1,y_0,a_1,a_0)$ of $(Y(1),Y(0),S(1),S(0))$ by
\begin{equation}
\label{eq:appx-completion}
\begin{split}
    K_x
    ={}&\frac{\rho_1\otimes\rho_0}{t}\otimes\delta_{(1,1)}
    +(\mu_{1,x}-\rho_1)\otimes\delta_0\otimes\delta_{(1,0)}\\
    &+\delta_0\otimes(\mu_{0,x}-\rho_0)\otimes\delta_{(0,1)}
    +(1-s_1-s_0+t)\,
     \delta_0\otimes\delta_0\otimes\delta_{(0,0)},
\end{split}
\end{equation}
where the first term is zero if $t=0$.
Then $K_x$ is a probability measure, and under $K_x$,
\begin{equation}
\label{eq:appx-completion-observed}
    K_x(Y(d)\in B,\,S(d)=1)=\mu_{d,x}(B),
    \qquad d\in\{0,1\},
\end{equation}
and
\begin{equation}
\label{eq:appx-completion-target}
    K_x(Y(d)\in B,\,S(1)=S(0)=1)=\rho_d(B),
    \qquad d\in\{0,1\}.
\end{equation}
\end{lemma}

\begin{proof}[Proof of Lemma~\ref{lem:appx-completion}]
A joint distribution of $(S(1),S(0))$ with the given margins
and $\Pr(S(1)=S(0)=1)=t$ assigns the probabilities $t$,
$s_1-t$, $s_0-t$, and $1-s_1-s_0+t$ to the values $(1,1)$,
$(1,0)$, $(0,1)$, and $(0,0)$.
These four numbers sum to one, and they are nonnegative if and
only if $\max\{s_1+s_0-1,0\}\leq t\leq\min\{s_1,s_0\}$, which is
$t\in\Pi(x)$.

Let $t\in\Pi(x)$.
The four terms of \eqref{eq:appx-completion} are nonnegative
measures, because $\rho_d\leq\mu_{d,x}$ and
$1-s_1-s_0+t\geq0$.
Their masses are $t$, $s_1-t$, $s_0-t$, and $1-s_1-s_0+t$, so
$K_x$ is a probability measure.
The event $\{Y(1)\in B,S(1)=1\}$ receives mass
$\rho_1(B)\rho_0(\R)/t=\rho_1(B)$ from the first term and
$\mu_{1,x}(B)-\rho_1(B)$ from the second, and no mass from the
other two.
This gives \eqref{eq:appx-completion-observed} for $d=1$.
The case $d=0$ uses the first and the third term in the same
way.
Only the first term charges $\{S(1)=S(0)=1\}$, which gives
\eqref{eq:appx-completion-target}.
\end{proof}

The first term of \eqref{eq:appx-completion} couples the two
sub-measures independently.
Any other coupling would serve, because the model does not
restrict the joint distribution of $(Y(1),Y(0))$.
The outcomes of individuals who are not selected in an arm are
never observed and are set to zero.

\begin{proof}[Proof of Proposition~\ref{lem:lee-no-monotonicity}]
A \emph{compatible latent law} is a joint distribution of
the vector
\begin{equation}
\label{eq:appx-latent-vector}
    (X,D,Y(1),Y(0),S(1),S(0))
\end{equation}
that satisfies
Assumption~\ref{ass:lee-independence} and induces the observed
distribution of $W=(X,D,S,SY)$.
The parameter $\theta$ is defined for compatible latent laws
with $\Pr(S(1)=S(0)=1)>0$.
We show that every such law has $\theta\geq\beta_L$, and that
for every $\pi\in\mathcal P$ with $\E[\pi(X)]>0$ there is such a
law whose $\theta$ equals the ratio in
\eqref{eq:lee-fractional-bound}.
The set of these $\pi$ is nonempty because it contains $\pi_U$.
The two claims together state that $\beta_L$ is the infimum of
$\theta$ over compatible latent laws.

Preliminaries.
By part 2 of Lemma~\ref{lem:appx-extremal}, $L_1(t,x)$ is the
supremum over rational $\tau$ of
$\tau t-\int(\tau-y)_+\,d\mu_{1,x}(y)$, and $U_0(t,x)$ is the
corresponding infimum.
The integrals are measurable in $x$.
Hence $(t,x)\mapsto\psi_L(t,x)$ is measurable on
$\{(t,x):0\leq t\leq\pi_U(x)\}$, and
$x\mapsto\psi_L(\pi(x),x)$ is measurable for every
$\pi\in\mathcal P$.
By part 1 of the same lemma, $|\psi_L(t,x)|\leq k(x)$, so
$\E[\psi_L(\pi(X),X)]$ is finite.

Lower bound.
Fix a compatible latent law with $\Pr(S(1)=S(0)=1)>0$, and let
$\Gamma=\{S(1)=S(0)=1\}$.
Let $\pi(x)=\Pr(\Gamma\mid X=x)$ and
$\rho_{d,x}(B)=\Pr(Y(d)\in B,\Gamma\mid X=x)$.
Since $\Gamma\subseteq\{S(d)=1\}$,
Assumption~\ref{ass:lee-independence} and the definition of the
observed variables give
\begin{equation}
\label{eq:appx-domination}
    \rho_{d,x}(B)
    \leq\Pr(Y(d)\in B,\,S(d)=1\mid X=x)
    =\Pr(Y\in B,\,S=1\mid D=d,X=x)
    =\mu_{d,x}(B).
\end{equation}
The measure $\rho_{d,x}$ has mass $\pi(x)$, and
$\pi(x)\in\Pi(x)$ by the first claim of
Lemma~\ref{lem:appx-completion}.
Hence $\pi\in\mathcal P$, and by the definitions
\eqref{eq:lee-arm-lower} and \eqref{eq:lee-arm-upper},
\begin{equation}
\label{eq:appx-conditional-bound}
    \E[(Y(1)-Y(0))\Ind_\Gamma\mid X=x]
    =\int y\,d\rho_{1,x}-\int y\,d\rho_{0,x}
    \geq L_1(\pi(x),x)-U_0(\pi(x),x).
\end{equation}
The integrals are finite because $\rho_{d,x}\leq\mu_{d,x}$.
Taking expectations and dividing by
$\Pr(\Gamma)=\E[\pi(X)]>0$ gives
\begin{equation}
\label{eq:appx-ratio-bound}
    \theta\geq\frac{\E[\psi_L(\pi(X),X)]}{\E[\pi(X)]}
    \geq\beta_L .
\end{equation}

Attainment.
Fix $\pi\in\mathcal P$ with $\E[\pi(X)]>0$.
For each $x$ with $\pi(x)>0$, let $\rho_{1,x}$ be the
lower-tail measure \eqref{eq:appx-lower-tail-measure} of
$\mu_{1,x}$ and $\rho_{0,x}$ the upper-tail measure
\eqref{eq:appx-upper-tail-measure} of $\mu_{0,x}$, both with
mass $t=\pi(x)$.
For $x$ with $\pi(x)=0$, let both be zero.
By part 1 of Lemma~\ref{lem:appx-extremal},
\begin{equation}
\label{eq:appx-attained-total}
    \int y\,d\rho_{1,x}-\int y\,d\rho_{0,x}
    =\psi_L(\pi(x),x).
\end{equation}
These measures depend measurably on $x$.
Indeed, $\{(u,x):Q^d(u,x)\leq a\}=\{(u,x):u\leq F^d(a,x)\}$, so
$Q^d$ is jointly measurable, and
\eqref{eq:appx-lower-tail-measure} and
\eqref{eq:appx-upper-tail-measure} integrate a jointly
measurable indicator over a range of $u$ with measurable
endpoints.
Let $K_x$ be the measure \eqref{eq:appx-completion} formed with
$t=\pi(x)$ and these sub-measures.
It is a probability kernel.
Define the latent law as follows: $X$ has its observed
distribution; given $X=x$, the vector
$(Y(1),Y(0),S(1),S(0))$ has distribution $K_x$; and $D$ is
drawn independently of this vector given $X=x$, with
$\Pr(D=1\mid X=x)$ equal to its observed value.
This law satisfies Assumption~\ref{ass:lee-independence} by
construction.
It induces the observed distribution of $(X,D)$.
By independence of $D$ and
\eqref{eq:appx-completion-observed}, for $d\in\{0,1\}$,
\begin{equation}
\label{eq:appx-observed-match}
    \Pr(Y\in B,\,S=1\mid D=d,X=x)
    =K_x(Y(d)\in B,\,S(d)=1)
    =\mu_{d,x}(B).
\end{equation}
The conditional distribution of $(S,SY)$ given $(D,X)$ is
determined by the measures $\mu_{d,x}$, because
$\Pr(S=0\mid D=d,X=x)=1-\mu_{d,x}(\R)$.
The law is therefore compatible.
By \eqref{eq:appx-completion-target},
$\Pr(\Gamma\mid X=x)=\pi(x)$ and
$\E[(Y(1)-Y(0))\Ind_\Gamma\mid X=x]$ equals the left-hand side
of \eqref{eq:appx-attained-total}.
Taking expectations, the parameter of this law is
\begin{equation}
\label{eq:appx-attained-ratio}
    \theta=\frac{\E[\psi_L(\pi(X),X)]}{\E[\pi(X)]}.
\end{equation}
Taking the infimum over $\pi$ proves
\eqref{eq:lee-fractional-bound}.
\end{proof}

The infimum in \eqref{eq:lee-fractional-bound} can equal
$-\infty$ when $\E[\pi_L(X)]=0$ and the outcome is unbounded.
Under Assumption~\ref{ass:lee-positive-share}, it is finite and
attained by part 3 of Theorem~\ref{thm:lee-dinkelbach}.

The next lemma supplies the measurable selection behind the
equality of \eqref{eq:lee-dinkelbach-function} and
\eqref{eq:lee-dinkelbach-inf}.

\begin{lemma}[Measurable minimizers]
\label{lem:appx-selection}
Suppose the conditions of Proposition~\ref{lem:lee-no-monotonicity}
hold, and fix $\lambda\in\R$.
For almost every $x$, the function
$t\mapsto\psi_L(t,x)-\lambda t$ is convex and continuous on
$\Pi(x)$.
Its set of minimizers over $\Pi(x)$ is a nonempty closed
interval
$[\pi^*_{\min}(x,\lambda),\pi^*_{\max}(x,\lambda)]$.
The functions
\begin{equation}
\label{eq:appx-value-function}
    x\mapsto\min_{t\in\Pi(x)}\{\psi_L(t,x)-\lambda t\},
    \qquad
    x\mapsto\pi^*_{\min}(x,\lambda),
    \qquad
    x\mapsto\pi^*_{\max}(x,\lambda)
\end{equation}
are measurable, the first is bounded in absolute value by
$k(x)+|\lambda|$, and
\begin{equation}
\label{eq:appx-interchange}
    \E\Big[\min_{t\in\Pi(X)}\{\psi_L(t,X)-\lambda t\}\Big]
    =\min_{\pi\in\mathcal P}
    \big\{\E[\psi_L(\pi(X),X)]-\lambda\,\E[\pi(X)]\big\}.
\end{equation}
The minimum on the right-hand side of
\eqref{eq:appx-interchange} is attained by $\pi\in\mathcal P$
if and only if $\pi(X)$ is a minimizer of
$t\mapsto\psi_L(t,X)-\lambda t$ over $\Pi(X)$ almost surely.
\end{lemma}

\begin{proof}[Proof of Lemma~\ref{lem:appx-selection}]
Write $f_\lambda(t,x)=\psi_L(t,x)-\lambda t$.
If $\pi_U(x)=0$, then $\Pi(x)=\{0\}$ and $f_\lambda(0,x)=0$.
If $\pi_U(x)>0$ and $k(x)<\infty$, part 3 of
Lemma~\ref{lem:appx-extremal} shows that $L_1(\cdot,x)$ is
convex and continuous and $U_0(\cdot,x)$ is concave and
continuous on $[0,\pi_U(x)]$.
Hence $f_\lambda(\cdot,x)$ is convex and continuous on the
compact interval $\Pi(x)$, and its minimizers form a nonempty
closed interval.
The bound follows from $|\psi_L(t,x)|\leq k(x)$ and
$0\leq t\leq1$.

For a measurable function $c(x)$ with
$\pi_L(x)\leq c(x)\leq\pi_U(x)$, continuity gives
\begin{equation}
\label{eq:appx-rational-min}
    \min_{\pi_L(x)\leq t\leq c(x)}f_\lambda(t,x)
    =\inf_{w\in[0,1]\cap\mathbb Q}
    f_\lambda\big(\pi_L(x)+w\{c(x)-\pi_L(x)\},x\big).
\end{equation}
Each function on the right-hand side is measurable in $x$ by
the preliminaries in the proof of
Proposition~\ref{lem:lee-no-monotonicity}.
Taking $c(x)=\pi_U(x)$ shows that the first function in
\eqref{eq:appx-value-function} is measurable.
For a constant $c$, the smallest minimizer exceeds $c$ if and
only if either $c<\pi_L(x)$, or $\pi_L(x)\leq c<\pi_U(x)$ and
the minimum of $f_\lambda(\cdot,x)$ over $[\pi_L(x),c]$ is
strictly larger than its minimum over $\Pi(x)$.
By \eqref{eq:appx-rational-min}, this set of $x$ is measurable.
Hence $\pi^*_{\min}(\cdot,\lambda)$ is measurable, and the same
argument applied to intervals $[c,\pi_U(x)]$ shows that
$\pi^*_{\max}(\cdot,\lambda)$ is measurable.

For every $\pi\in\mathcal P$, the inequality
$f_\lambda(\pi(x),x)\geq\min_{t\in\Pi(x)}f_\lambda(t,x)$ holds
for almost every $x$, with equality if and only if $\pi(x)$ is
a minimizer.
Both sides are integrable.
Taking expectations shows that the left-hand side of
\eqref{eq:appx-interchange} is at most
$\E[f_\lambda(\pi(X),X)]$ for every $\pi\in\mathcal P$, with
equality if and only if $\pi(X)$ is a minimizer almost surely.
The measurable function $\pi^*_{\min}(\cdot,\lambda)$ belongs
to $\mathcal P$ and gives equality.
\end{proof}

The proofs below use the form \eqref{eq:lee-dinkelbach-inf}
of the function $G_L$ and the following description of the
optimal share, with
$\gamma(t,x)$ as in \eqref{eq:lee-dinkelbach-foc}.

\begin{lemma}[Optimal share]
\label{lem:appx-optimal-share}
Suppose the conditions of
Proposition~\ref{lem:lee-no-monotonicity} and
Assumption~\ref{ass:lee-continuity} hold, and fix $\lambda$.
For almost every $x$ with $\pi_L(x)=\pi_U(x)$, the optimal
share $\pi^*(x,\lambda)$ equals this common value.
For almost every $x$ with $\pi_L(x)<\pi_U(x)$, the function
$\gamma(\cdot,x)$ is continuous and strictly increasing on
$(\pi_L(x),\pi_U(x))$.
If $\gamma(t,x)=\lambda$ has a solution in this interval,
$\pi^*(x,\lambda)$ is this solution.
If $\gamma(t,x)>\lambda$ on the interval, then
$\pi^*(x,\lambda)=\pi_L(x)$.
If $\gamma(t,x)<\lambda$ on the interval, then
$\pi^*(x,\lambda)=\pi_U(x)$.
\end{lemma}

\begin{proof}[Proof of Lemma~\ref{lem:appx-optimal-share}]
If $\pi_L(x)=\pi_U(x)$, the feasible interval is a single
point, which is the minimizer.
Let $\pi_L(x)<\pi_U(x)$ and $k(x)<\infty$.
Then $\pi_U(x)>0$, so $s(1,x)>0$ and $s(0,x)>0$, and for
$t\in(\pi_L(x),\pi_U(x))$ the arguments $t/s(1,x)$ and
$1-t/s(0,x)$ lie in $(0,1)$.
Under Assumption~\ref{ass:lee-continuity}, the quantile
functions are continuous and strictly increasing on $(0,1)$, so
$\gamma(\cdot,x)$ in \eqref{eq:lee-dinkelbach-foc} is continuous and
strictly increasing.
By Proposition~\ref{prop:lee-convexity}, the function
$t\mapsto\psi_L(t,x)-\lambda t$ is strictly convex and
continuous on $\Pi(x)$, and its derivative on
$(\pi_L(x),\pi_U(x))$ is $\gamma(t,x)-\lambda$.
The minimizer is therefore unique.
By continuity and strict monotonicity of $\gamma(\cdot,x)$, exactly
one of three cases occurs.
If $\gamma(t,x)=\lambda$ at some interior $t$, the derivative
vanishes there, and this $t$ minimizes the convex objective.
If $\gamma(t,x)>\lambda$ on the interior, the objective is strictly
increasing on $\Pi(x)$, and the minimizer is $\pi_L(x)$.
If $\gamma(t,x)<\lambda$ on the interior, the objective is strictly
decreasing, and the minimizer is $\pi_U(x)$.
\end{proof}

\begin{proof}[Proof of Theorem~\ref{thm:lee-dinkelbach}]
Part 1.
Parts 1 to 3 do not use Assumption~\ref{ass:lee-continuity}.
Without that assumption, the minimizer in
\eqref{eq:lee-dinkelbach-minimizer} need not be unique, and
the integrand in \eqref{eq:lee-dinkelbach-function} denotes
the minimum value
$\min_{t\in\Pi(x)}\{\psi_L(t,x)-\lambda t\}$, which does not
depend on the choice of a minimizer.
By Lemma~\ref{lem:appx-selection}, the integrand in
\eqref{eq:lee-dinkelbach-function} is measurable and bounded by
$k(X)+|\lambda|$, so $G_L(\lambda)$ is finite, and
\eqref{eq:lee-dinkelbach-inf} holds with the infimum attained.
For each $\pi\in\mathcal P$, the map
$\lambda\mapsto\E[\psi_L(\pi(X),X)]-\lambda\,\E[\pi(X)]$ is
affine.
An infimum of affine functions is concave, so $G_L$ is concave.
Let $\lambda>\lambda'$.
For every $x$ and $t\in\Pi(x)$,
\begin{equation}
\label{eq:appx-pointwise-slope}
    \psi_L(t,x)-\lambda' t-(\lambda-\lambda')\pi_U(x)
    \leq\psi_L(t,x)-\lambda t
    \leq\psi_L(t,x)-\lambda' t-(\lambda-\lambda')\pi_L(x).
\end{equation}
Minimizing over $t\in\Pi(x)$ and taking expectations gives
\begin{equation}
\label{eq:appx-G-slope}
    -(\lambda-\lambda')\,\E[\pi_U(X)]
    \leq G_L(\lambda)-G_L(\lambda')
    \leq-(\lambda-\lambda')\,\E[\pi_L(X)].
\end{equation}
Since $0<\E[\pi_L(X)]\leq\E[\pi_U(X)]\leq1$ under
Assumption~\ref{ass:lee-positive-share}, the function $G_L$ is
Lipschitz continuous and strictly decreasing.

Part 2.
By \eqref{eq:appx-G-slope} with one argument equal to zero,
$G_L(\lambda)\geq G_L(0)+|\lambda|\,\E[\pi_L(X)]$ for
$\lambda<0$ and
$G_L(\lambda)\leq G_L(0)-\lambda\,\E[\pi_L(X)]$ for
$\lambda>0$.
Hence $G_L$ takes positive and negative values, and by part 1
it has a unique root $b$.
By \eqref{eq:lee-dinkelbach-inf}, every $\pi\in\mathcal P$
satisfies
\begin{equation}
\label{eq:appx-root-inequality}
    \E[\psi_L(\pi(X),X)]-b\,\E[\pi(X)]\geq G_L(b)=0 .
\end{equation}
Dividing by $\E[\pi(X)]\geq\E[\pi_L(X)]>0$ shows that the ratio
in \eqref{eq:lee-fractional-bound} is at least $b$ for every
$\pi\in\mathcal P$.
By Lemma~\ref{lem:appx-selection}, equality holds in
\eqref{eq:appx-root-inequality} for every measurable selection
$\pi^*(\cdot,b)$ of minimizers, and the ratio of such a
selection equals $b$.
Hence $\beta_L=b$ by Proposition~\ref{lem:lee-no-monotonicity}.
Since $G_L$ is strictly decreasing with root $\beta_L$, it
follows that $G_L(\lambda)\geq0$ if and only if
$\lambda\leq\beta_L$, as stated before the theorem.

Part 3.
The preceding paragraph shows that every measurable selection
$\pi^*(\cdot,\beta_L)$ of minimizers attains the infimum in
\eqref{eq:lee-fractional-bound}, which is
\eqref{eq:lee-dinkelbach-fixed-point}.
Under Assumption~\ref{ass:lee-continuity} the minimizer is
unique, and it is measurable because it equals
$\pi^*_{\min}(\cdot,\beta_L)$.
\end{proof}

\begin{proof}[Proof of Proposition~\ref{prop:lee-derivative}]
Under Assumption~\ref{ass:lee-continuity}, the minimizer in
\eqref{eq:lee-dinkelbach-minimizer} is unique for almost every
$x$ and every $\lambda$, by
Proposition~\ref{prop:lee-convexity} when
$\pi_L(x)<\pi_U(x)$ and trivially otherwise.
Part 3 of Proposition~\ref{prop:appx-atoms} in
Appendix~\ref{app:lee-atoms} then shows that the left and the
right derivative of $G_L$ at $\lambda$ both equal
$-\E[\pi^*(X,\lambda)]$.
Hence $G_L$ is differentiable at every $\lambda$, with
derivative \eqref{eq:lee-dinkelbach-derivative}.
A concave function that is differentiable on $\R$ is
continuously differentiable.
Because $\pi^*(X,\lambda)\geq\pi_L(X)$ for every $\lambda$,
the derivative satisfies
$G_L'(\lambda)\leq-\E[\pi_L(X)]$ for every $\lambda$, which is
the display after Assumption~\ref{ass:lee-positive-share}
and, at $\lambda=\beta_L$, the inequality in
\eqref{eq:lee-dinkelbach-slope}.
The last inequality is
Assumption~\ref{ass:lee-positive-share}.
\end{proof}

The comparison with the no-covariate bound after
Assumption~\ref{ass:lee-positive-share} is Jensen's
inequality for the convex function $u\mapsto\max\{u,0\}$,
applied to $u=s(0,X)+s(1,X)-1$, since
$\pi_L(x)=\max\{s(0,x)+s(1,x)-1,0\}$.
The inequality is strict if and only if $s(0,X)+s(1,X)-1$
takes both positive and negative values with positive
probability.

\subsection{Results without the continuity assumption}
\label{app:lee-atoms}

This subsection states the results of
Section~\ref{sec:lee-selection} without
Assumption~\ref{ass:lee-continuity}.
The outcome distribution may have point masses, and its
support may have gaps.
Lemma~\ref{lem:appx-extremal} replaces
Proposition~\ref{lem:lee-trimming}: the minimizing sub-measure
retains the outcomes strictly below the cutoff $Q^d(t/s(d,x),x)$
and a fraction of the point mass at the cutoff.
The inequalities \eqref{eq:appx-L-dual} and
\eqref{eq:appx-U-dual} are the representation of a tail
expectation as the optimal value of a hinge criterion, due to
\citet{RockafellarUryasev2000}.
Recall that $\pi^*_{\min}(x,\lambda)$ and
$\pi^*_{\max}(x,\lambda)$ denote the smallest and the largest
minimizer in \eqref{eq:lee-dinkelbach-minimizer}.

\begin{proposition}[Results without continuity]
\label{prop:appx-atoms}
Suppose the conditions of Proposition~\ref{lem:lee-no-monotonicity}
hold.
\begin{enumerate}
\item For almost every $x$ with $\pi_U(x)>0$, the function
  $\psi_L(\cdot,x)$ is a supremum of affine functions of $t$.
  It is convex and continuous on $[0,\pi_U(x)]$.
  Its left derivative at $t\in(0,\pi_U(x)]$ is
  \begin{equation}
  \label{eq:appx-psi-left}
      \partial_t^-\psi_L(t,x)
      =Q^1\Big(\frac{t}{s(1,x)},x\Big)
      -Q^0\Big(\Big(1-\frac{t}{s(0,x)}\Big)^+,x\Big),
  \end{equation}
  and its right derivative at $t\in[0,\pi_U(x))$ is
  \begin{equation}
  \label{eq:appx-psi-right}
      \partial_t^+\psi_L(t,x)
      =Q^1\Big(\Big(\frac{t}{s(1,x)}\Big)^+,x\Big)
      -Q^0\Big(1-\frac{t}{s(0,x)},x\Big).
  \end{equation}
  If $F^1(\cdot,x)$ or $F^0(\cdot,x)$ is continuous, then
  $\psi_L(\cdot,x)$ is strictly convex.
  If $Q^1(\cdot,x)$ and $Q^0(\cdot,x)$ are continuous on
  $(0,1)$, then $\psi_L(\cdot,x)$ is continuously
  differentiable on $(0,\pi_U(x))$.
  A share $t\in\Pi(x)$ minimizes $\psi_L(t,x)-\lambda t$ over
  $\Pi(x)$ if and only if
  $\partial_t^-\psi_L(t,x)\leq\lambda$ when $t>\pi_L(x)$ and
  $\partial_t^+\psi_L(t,x)\geq\lambda$ when $t<\pi_U(x)$.
\item The equality of \eqref{eq:lee-dinkelbach-function} and
  \eqref{eq:lee-dinkelbach-inf} holds, and $G_L$ is finite and
  concave.
  Under Assumption~\ref{ass:lee-positive-share}, parts 1, 2,
  and 3 of Theorem~\ref{thm:lee-dinkelbach} hold, with
  $\pi^*(\cdot,\beta_L)$ in part 3 any measurable selection of
  minimizers, for example $\pi^*_{\min}(\cdot,\beta_L)$ or
  $\pi^*_{\max}(\cdot,\beta_L)$.
\item For every $\lambda\in\R$, the left and the right
  derivative of $G_L$ exist and are
  \begin{equation}
  \label{eq:appx-G-left}
      G_L'(\lambda^-)=-\E[\pi^*_{\min}(X,\lambda)]
  \end{equation}
  and
  \begin{equation}
  \label{eq:appx-G-right}
      G_L'(\lambda^+)=-\E[\pi^*_{\max}(X,\lambda)].
  \end{equation}
  The function $G_L$ is differentiable at $\lambda$ if and only
  if the minimizer in \eqref{eq:lee-dinkelbach-minimizer} is
  unique for almost every $x$.
  In that case $G_L'(\lambda)=-\E[\pi^*(X,\lambda)]$.
\end{enumerate}
\end{proposition}

\begin{proof}[Proof of Proposition~\ref{prop:appx-atoms}]
Part 1.
By part 2 of Lemma~\ref{lem:appx-extremal}, $L_1(t,x)$ is a
supremum over $\tau$ of functions that are affine in $t$, and
$-U_0(t,x)$ is as well.
The sum of two such suprema is a supremum of affine functions.
Convexity, continuity, and the one-sided derivatives follow
from part 3 of that lemma, applied to $L_1(\cdot,x)$ and
$U_0(\cdot,x)$.
If $F^1(\cdot,x)$ is continuous, $L_1(\cdot,x)$ is strictly
convex by part 4 and $-U_0(\cdot,x)$ is convex, so the sum is
strictly convex.
The case of a continuous $F^0(\cdot,x)$ is symmetric.
If both quantile functions are continuous, the one-sided
derivatives coincide and are continuous.
The last claim is the characterization of a minimizer of a
convex function on an interval by its one-sided derivatives.

Part 2.
The equality and finiteness are
Lemma~\ref{lem:appx-selection}.
The proof of parts 1 to 3 of
Theorem~\ref{thm:lee-dinkelbach} in
Appendix~\ref{appx:proofs-sec3} does not use
Assumption~\ref{ass:lee-continuity}.

Part 3.
Fix $x$ and write $f_\lambda(t)=\psi_L(t,x)-\lambda t$ and
$v(\lambda)=\min_{t\in\Pi(x)}f_\lambda(t)$, suppressing $x$.
Let $h>0$.
Evaluating $f_{\lambda+h}$ at the largest minimizer of
$f_\lambda$ gives
\begin{equation}
\label{eq:appx-envelope-upper}
    v(\lambda+h)
    \leq f_\lambda(\pi^*_{\max}(\lambda))
    -h\,\pi^*_{\max}(\lambda)
    =v(\lambda)-h\,\pi^*_{\max}(\lambda).
\end{equation}
Evaluating $f_\lambda$ at the smallest minimizer of
$f_{\lambda+h}$ gives
\begin{equation}
\label{eq:appx-envelope-lower}
    v(\lambda)
    \leq f_{\lambda+h}(\pi^*_{\min}(\lambda+h))
    +h\,\pi^*_{\min}(\lambda+h)
    =v(\lambda+h)+h\,\pi^*_{\min}(\lambda+h).
\end{equation}
Together,
\begin{equation}
\label{eq:appx-envelope-sandwich}
    -\pi^*_{\min}(\lambda+h)
    \leq\frac{v(\lambda+h)-v(\lambda)}{h}
    \leq-\pi^*_{\max}(\lambda).
\end{equation}
We show that
$\pi^*_{\min}(\lambda+h)\to\pi^*_{\max}(\lambda)$ as
$h\downarrow0$.
First, for $t<\pi^*_{\max}(\lambda)$,
\begin{equation}
\label{eq:appx-monotone-selection}
    f_{\lambda+h}(t)-f_{\lambda+h}(\pi^*_{\max}(\lambda))
    =f_\lambda(t)-f_\lambda(\pi^*_{\max}(\lambda))
    +h\{\pi^*_{\max}(\lambda)-t\}>0,
\end{equation}
so no minimizer of $f_{\lambda+h}$ lies below
$\pi^*_{\max}(\lambda)$, and
$\pi^*_{\min}(\lambda+h)\geq\pi^*_{\max}(\lambda)$.
Second, $f_{\lambda+h}$ converges to $f_\lambda$ uniformly on
$\Pi(x)$ as $h\downarrow0$, so every limit point of
$\pi^*_{\min}(\lambda+h)$ minimizes $f_\lambda$ and is at most
$\pi^*_{\max}(\lambda)$.
Hence the difference quotient in
\eqref{eq:appx-envelope-sandwich} converges to
$-\pi^*_{\max}(\lambda)$.
It is bounded in absolute value by one.
By dominated convergence, the right derivative of
$G_L(\lambda)=\E[v(\lambda)]$ exists and equals
\eqref{eq:appx-G-right}.
The same argument with $h<0$, exchanging the roles of the
smallest and the largest minimizer, gives
\eqref{eq:appx-G-left}.
The two derivatives coincide if and only if
$\E[\pi^*_{\max}(X,\lambda)-\pi^*_{\min}(X,\lambda)]=0$.
The integrand is nonnegative, so this holds if and only if the
minimizer is unique for almost every $x$.
The argument uses only that the conditional objective is
convex and continuous in $t$, measurable in $x$, and bounded
by an integrable function.
\end{proof}

By part 1 of Proposition~\ref{prop:appx-atoms}, the optimal
share is unique whenever one of the two outcome distributions
has no point masses, and $G_L$ is then differentiable at every
$\lambda$.
If both distributions have point masses, $G_L$ can have kinks.
Under Assumption~\ref{ass:lee-positive-share}, it remains
concave and strictly decreasing, and its root $\beta_L$
remains unique.
At a kink of $G_L$ at $\beta_L$, the estimator of
Section~\ref{sec:nuisance-functions} is not covered by
Theorem~\ref{thm:ate-if}, which uses the derivative
\eqref{eq:lee-dinkelbach-slope}.

The next example shows, with degenerate outcomes, that the
share of the always-selected matters for the aggregate bound
through the weights alone.

\begin{example}[Weights and the share of the always-selected]
\label{ex:survivor-weights}
Let $X$ take two values, $x_1$ and $x_2$, with probability
$1/2$ each, and let $s(0,x)=s(1,x)=3/4$ at both values, so
that $\Pi(x)=[1/2,3/4]$.
At $x_1$, every selected outcome equals zero in both arms.
At $x_2$, every selected outcome equals one under treatment
and zero under control.
The average treatment effect of the always-selected is then
zero at $x_1$ and one at $x_2$ under every compatible
distribution, and
\[
    \psi_L(t,x_1)=\psi_U(t,x_1)=0,
    \qquad
    \psi_L(t,x_2)=\psi_U(t,x_2)=t .
\]
For a share function with values $\pi_1=\pi(x_1)$ and
$\pi_2=\pi(x_2)$, the ratio in
\eqref{eq:lee-fractional-bound} is
$\pi_2/(\pi_1+\pi_2)$.
By Proposition~\ref{lem:lee-no-monotonicity} and
Corollary~\ref{cor:appx-upper},
\[
    \beta_L=\frac{1/2}{3/4+1/2}=0.4,
    \qquad
    \beta_U=\frac{3/4}{1/2+3/4}=0.6 ,
\]
attained at $(\pi_1,\pi_2)=(3/4,1/2)$ and at
$(\pi_1,\pi_2)=(1/2,3/4)$, and the identified set is
$[0.4,0.6]$.
For $0<\lambda<1$,
$G_L(\lambda)=-3\lambda/8+(1-\lambda)/4$, whose root is
$0.4$.
Evaluating the ratio at the smallest feasible share in each
group, $\pi_1=\pi_2=1/2$, gives the single value $0.5$.
The two conditional effects are point identified in this
example, and the entire width of the identified set comes
from the weights.
\end{example}

\subsection{Proofs for Sections~\ref{sec:lee-inference} and~\ref{sec:nuisance-functions}}
\label{app:ate-dual-score}

This subsection proves Theorem~\ref{thm:ate-consistency},
a root expansion for cross-fitted moments
(Lemma~\ref{lem:appx-root-expansion}), and the versions of
Propositions~\ref{prop:ate-moment} and~\ref{prop:ate-bias}
and of Theorem~\ref{thm:ate-if} for a known assignment
probability.
Appendix~\ref{app:ate-estimated-propensity} builds on them
to prove the results of the main text.
The conditions of Section~\ref{sec:ate-overview} hold
throughout: the sample
$(W_i)_{i=1}^n$ is i.i.d.\ from $P$, the conditions of
Theorem~\ref{thm:lee-dinkelbach} hold, the outcome distributions
have densities on $\mathcal Y=[\underline y,\overline y]$,
Assumptions~\ref{ass:ate-overlap} and~\ref{ass:ate-regularity} hold, and $\Lambda$ is a
compact interval in
$(\underline y-\overline y,\overline y-\underline y)$.
Let
\begin{equation}
\label{eq:appx-margin}
    c_\Lambda
    =\min_{\lambda\in\Lambda}
    \{\overline y-\underline y-|\lambda|\},
    \qquad
    c_1=\varepsilon\,\underline f\,c_\Lambda,
    \qquad
    c_2=\frac{c_1}{2}.
\end{equation}
The three constants are positive.
The letter $C$ denotes a constant that depends only on
$\varepsilon$, $\underline f$, $\overline f$, $\underline y$,
$\overline y$, and $\Lambda$, and whose value may change from
line to line.

\subsubsection{The moment with a known assignment probability}
\label{appx:known-moment}

If the assignment probability $e(x)$ is known, the hinge
means can be dropped from the moment
\eqref{eq:ate-efficient-score}.
For a candidate $\eta=(s_0,s_1,\pi,q_1,q_0)$, define the
outcome part
\begin{equation}
\label{eq:ate-outcome-part}
\begin{split}
    m_Y(W,\lambda,\eta)
    ={}&\frac{D}{e(X)}
       \Big\{q_1(X,\lambda)\,\pi(X,\lambda)
       -S\,\big(q_1(X,\lambda)-Y\big)_+\Big\}\\
    &-\frac{1-D}{1-e(X)}
       \Big\{q_0(X,\lambda)\,\pi(X,\lambda)
       +S\,\big(Y-q_0(X,\lambda)\big)_+\Big\}\\
    &-\lambda\,\pi(X,\lambda)
\end{split}
\end{equation}
and the moment function
\begin{equation}
\label{eq:ate-orthogonal-score}
    m_L(W,\lambda,\eta)
    =m_Y(W,\lambda,\eta)+m_S(W,\lambda,\eta),
\end{equation}
with the share part $m_S$ in \eqref{eq:ate-share-part}.
By \eqref{eq:appx-augmented-moment}, the moment
\eqref{eq:ate-efficient-score} equals $m_L$ plus two terms
that have conditional mean zero given $X$ at the true
assignment probability.
The treated term of the outcome part equals the trimmed
outcome total plus a correction,
\begin{equation}
\label{eq:ate-hinge-identity}
\begin{split}
    q_1(X,\lambda)\,\pi(X,\lambda)
    -S\,\big(q_1(X,\lambda)-Y\big)_+
    ={}&SY\,\Ind\{Y\leq q_1(X,\lambda)\}\\
    &-q_1(X,\lambda)\,
     \big\{S\,\Ind\{Y\leq q_1(X,\lambda)\}
     -\pi(X,\lambda)\big\}.
\end{split}
\end{equation}
The correction is the cutoff times the error in the
retained share, as in \citet[Section~4]{Semenova2025}.
The control term is symmetric.
In this subsection, $\widehat m_i(\lambda)$, $\widehat G_L$,
$\widehat\beta_L$, and $\widehat V_L$ denote the outputs of
Algorithms~\ref{alg:nuisance-fitting}
and~\ref{alg:ate-estimator} computed with the moment $m_L$
and the known $e(x)$ in place of $m_L^{e}$ and
$\widehat e$.

\begin{lemma}[Moment with a known assignment probability]
\label{lem:appx-known-moment}
Under Assumptions~\ref{ass:ate-overlap}
and~\ref{ass:ate-regularity} and the conditions
of Theorem~\ref{thm:lee-dinkelbach}, for every
$\lambda\in\Lambda$ and almost every $x$,
\begin{equation}
\label{eq:ate-conditional-score}
    \E[m_L(W,\lambda,\eta_0(\lambda))\mid X=x]
    =\min_{t\in\Pi(x)}\{\psi_L(t,x)-\lambda t\},
\end{equation}
and, for $\widetilde\eta(\lambda)$ and $\delta(x)$ as in
Proposition~\ref{prop:ate-bias},
\begin{equation}
\label{eq:ate-bias}
    \Big|\E[m_L(W,\lambda,\widetilde\eta(\lambda))\mid X=x]
    -\min_{t\in\Pi(x)}\{\psi_L(t,x)-\lambda t\}\Big|
    \leq C\,\delta(x)^2 .
\end{equation}
The constant $C$ does not depend on $x$, on $\lambda$, or on
the candidate functions.
Consequently,
$\E[m_L(W,\lambda,\eta_0(\lambda))]=G_L(\lambda)$ for
every $\lambda\in\Lambda$, and $\beta_L$ is the unique
solution in $\Lambda$ to the equation
$\E[m_L(W,\lambda,\eta_0(\lambda))]=0$.
\end{lemma}

\subsubsection{Proof of Lemma~\ref{lem:appx-known-moment}}
\label{appx:ate-moment-proof}

The proof has three steps.
Lemma~\ref{lem:appx-balancing} describes the solution of the
balancing equation and bounds it away from the points where the
limits $\pi_L(x)$ and $\pi_U(x)$ have kinks.
Lemma~\ref{lem:appx-dual} shows that the two cutoffs maximize a
strongly concave criterion.
Lemma~\ref{lem:appx-bias} combines the two to bound the bias.

\begin{lemma}[The balancing solution]
\label{lem:appx-balancing}
For every $\lambda\in\Lambda$ and almost every $x$, the
following hold.
\begin{enumerate}
\item The balancing equation \eqref{eq:nuisance-balance-foc}
  has a unique solution $q^\circ(x,\lambda)$.
  The common share \eqref{eq:balance-share} satisfies
  \begin{equation}
  \label{eq:appx-share-bounds}
      c_2\leq t^\circ(x,\lambda)\leq\pi_U(x),
  \end{equation}
  and $\pi_U(x)-\pi_L(x)\geq\varepsilon$.
\item The share \eqref{eq:balance-to-share} and the cutoffs
  \eqref{eq:balance-to-cutoffs} satisfy
  \begin{equation}
  \label{eq:appx-equal-shares}
      \pi^*(x,\lambda)
      =s_1(x)\,F^1(q_1^*(x,\lambda),x)
      =s_0(x)\,\{1-F^0(q_0^*(x,\lambda),x)\},
  \end{equation}
  and both cutoffs lie in $\mathcal Y$.
\item If $\pi_L(x)>t^\circ(x,\lambda)$, then
  $\pi^*(x,\lambda)=\pi_L(x)$, $r^*(x,\lambda)>0$, and
  $s_0(x)+s_1(x)-1\geq c_2$.
\item If $\pi_L(x)\leq t^\circ(x,\lambda)<\pi_U(x)$, then
  $\pi^*(x,\lambda)=t^\circ(x,\lambda)$,
  $q_0^*(x,\lambda)=q^\circ(x,\lambda)$,
  $q_1^*(x,\lambda)=q^\circ(x,\lambda)+\lambda$, and
  $r^*(x,\lambda)=0$.
\item If $t^\circ(x,\lambda)=\pi_U(x)$, then
  $\pi^*(x,\lambda)=\pi_U(x)$, $r^*(x,\lambda)\leq0$, and
  $|s_1(x)-s_0(x)|\geq c_1$.
\item The share $\pi^*(x,\lambda)$ is the unique minimizer in
  \eqref{eq:lee-dinkelbach-minimizer}, and
  \begin{equation}
  \label{eq:appx-complementarity}
      r^*(x,\lambda)\,\pi^*(x,\lambda)
      =\max\{r^*(x,\lambda),0\}\,\pi_L(x)
      -\max\{-r^*(x,\lambda),0\}\,\pi_U(x).
  \end{equation}
\item For $\lambda,\lambda'\in\Lambda$,
  \begin{equation}
  \label{eq:appx-share-lipschitz}
      |\pi^*(x,\lambda)-\pi^*(x,\lambda')|
      \leq\frac{\overline f}{2}\,|\lambda-\lambda'|
  \end{equation}
  and, for $d\in\{0,1\}$,
  \begin{equation}
  \label{eq:appx-cutoff-lipschitz}
      |q_d^*(x,\lambda)-q_d^*(x,\lambda')|
      \leq\frac{\overline f}{2\,\varepsilon\,\underline f}\,
      |\lambda-\lambda'| .
  \end{equation}
\end{enumerate}
The same statements hold, with the same constants, for the
solution $\widetilde\eta(\lambda)$ computed from candidate
functions $\widetilde s_d$ and $\widetilde F^d$ that satisfy
the bounds of Assumptions~\ref{ass:ate-overlap} and~\ref{ass:ate-regularity}.
\end{lemma}

\begin{proof}[Proof of Lemma~\ref{lem:appx-balancing}]
Fix $x$ and $\lambda\in\Lambda$, and suppress these arguments.
Write $\ell=\overline y-\underline y$.
The density bounds give, for $y\in\mathcal Y$,
\begin{equation}
\label{eq:appx-cdf-bounds}
    F^d(y)\geq\underline f\,(y-\underline y),
    \qquad
    1-F^d(y)\geq\underline f\,(\overline y-y).
\end{equation}
The first inequality also holds for $y<\underline y$, and the
second for $y>\overline y$.
The quantile function $Q^d$, with $Q^d(0)=\underline y$ and
$Q^d(1)=\overline y$, is the inverse of $F^d$ on $\mathcal Y$.
It is strictly increasing and Lipschitz on $[0,1]$ with
constant $1/\underline f$, and its derivative is at least
$1/\overline f$ almost everywhere.

Part 1.
The function $B(q)$ in \eqref{eq:balance-function} is
continuous and nondecreasing.
It equals $-s_0$ for
$q\leq\min\{\underline y,\underline y-\lambda\}$ and $s_1$ for
$q\geq\max\{\overline y,\overline y-\lambda\}$.
For $q$ between these two points, at least one of $q$ and
$q+\lambda$ lies in $\mathcal Y$, because $|\lambda|<\ell$.
The derivative of $B$ is then at least
$\varepsilon\underline f$ almost everywhere, and $B$ is
strictly increasing on this interval.
Hence $B(q)=0$ has a unique solution $q^\circ$.
The inequality $t^\circ\leq\pi_U$ follows from the two
expressions $t^\circ=s_1F^1(q^\circ+\lambda)$ and
$t^\circ=s_0\{1-F^0(q^\circ)\}$.
Suppose $t^\circ<c_2$.
Since $c_2/\varepsilon\leq\underline f\ell/2\leq1/2$, both
$F^1(q^\circ+\lambda)=t^\circ/s_1$ and
$1-F^0(q^\circ)=t^\circ/s_0$ are below one, so
$q^\circ+\lambda<\overline y$ and $q^\circ>\underline y$.
By \eqref{eq:appx-cdf-bounds},
\begin{equation}
\label{eq:appx-small-share-1}
    q^\circ+\lambda
    \leq\underline y+\frac{t^\circ}{\varepsilon\underline f}
\end{equation}
and
\begin{equation}
\label{eq:appx-small-share-2}
    q^\circ
    \geq\overline y-\frac{t^\circ}{\varepsilon\underline f}.
\end{equation}
Subtracting gives
$\lambda\leq-\ell+2t^\circ/(\varepsilon\underline f)$, so
$t^\circ\geq\varepsilon\underline f(\ell+\lambda)/2\geq c_2$,
a contradiction.
Finally,
$\pi_U-\pi_L\geq\min\{\min\{s_0,s_1\},1-\max\{s_0,s_1\}\}
\geq\varepsilon$.

Part 2.
By part 1, $0<\pi^*\leq\pi_U$, so $\pi^*/s_1\in(0,1]$ and
$1-\pi^*/s_0\in[0,1)$.
The cutoffs \eqref{eq:balance-to-cutoffs} lie in $\mathcal Y$,
and \eqref{eq:appx-equal-shares} holds because $F^d(Q^d(u))=u$
for $u\in[0,1]$.

Parts 3 to 5.
Since $t^\circ>0$, the point $q^\circ+\lambda$ exceeds
$\underline y$ and $q^\circ$ is below $\overline y$.
If $t^\circ<\pi_U$, both $t^\circ/s_1$ and $1-t^\circ/s_0$ lie
in $(0,1)$, so
\begin{equation}
\label{eq:appx-balancing-quantiles}
    q^\circ+\lambda=Q^1\Big(\frac{t^\circ}{s_1}\Big),
    \qquad
    q^\circ=Q^0\Big(1-\frac{t^\circ}{s_0}\Big).
\end{equation}
In the case of part 4, $\pi^*=t^\circ$, and
\eqref{eq:appx-balancing-quantiles} gives the two cutoffs and
$r^*=0$.
In the case of part 3, $\pi^*=\pi_L>t^\circ$.
Since the quantile functions are strictly increasing,
$q_1^*=Q^1(\pi_L/s_1)>q^\circ+\lambda$ and
$q_0^*=Q^0(1-\pi_L/s_0)<q^\circ$, so $r^*>0$.
Moreover $\pi_L>t^\circ\geq c_2>0$ implies
$\pi_L=s_0+s_1-1\geq c_2$.
In the case of part 5, $\pi^*=\max\{\pi_L,\pi_U\}=\pi_U$.
Suppose first that $s_1\leq s_0$, so that $t^\circ=s_1$.
Then $F^1(q^\circ+\lambda)=1$, so
$q^\circ+\lambda\geq\overline y=q_1^*$, and
$F^0(q^\circ)=1-s_1/s_0$.
By \eqref{eq:appx-cdf-bounds} and
$q^\circ\geq\overline y-\lambda$,
\begin{equation}
\label{eq:appx-tie-bound}
    \frac{s_0-s_1}{s_0}
    =F^0(q^\circ)
    \geq F^0(\overline y-\lambda)
    \geq\min\{1,\underline f(\ell-\lambda)\}
    \geq\underline f\,c_\Lambda ,
\end{equation}
so $s_0-s_1\geq c_1$.
In particular $s_1<s_0$, so $1-s_1/s_0\in(0,1)$ and
$q_0^*=Q^0(1-s_1/s_0)=q^\circ$.
Hence $r^*=\overline y-q^\circ-\lambda\leq0$.
If instead $s_0<s_1$ and $t^\circ=s_0$, then $F^0(q^\circ)=0$,
so $q^\circ\leq\underline y=q_0^*$, and
$F^1(q^\circ+\lambda)=s_0/s_1$.
By \eqref{eq:appx-cdf-bounds} and
$q^\circ+\lambda\leq\underline y+\lambda$,
\begin{equation}
\label{eq:appx-tie-bound-2}
    \frac{s_1-s_0}{s_1}
    =1-F^1(q^\circ+\lambda)
    \geq1-F^1(\underline y+\lambda)
    \geq\min\{1,\underline f(\ell-\lambda)\}
    \geq\underline f\,c_\Lambda ,
\end{equation}
so $s_1-s_0\geq c_1$, and
$q_1^*=Q^1(s_0/s_1)=q^\circ+\lambda$.
Hence $r^*=q^\circ-\underline y\leq0$.

Part 6.
With the endpoint values of the quantile functions, the
function $\gamma(t)$ in \eqref{eq:lee-dinkelbach-foc} extends to a
continuous and strictly increasing function on $[\pi_L,\pi_U]$.
By Proposition~\ref{prop:lee-convexity}, $\gamma(t)-\lambda$ is the
derivative of $\psi_L(t)-\lambda t$ on $(\pi_L,\pi_U)$, and by
\eqref{eq:balance-to-cutoffs} and \eqref{eq:if-slack},
$r^*=\gamma(\pi^*)-\lambda$.
By parts 3 to 5, $r^*>0$ only if $\pi^*=\pi_L$, and $r^*<0$
only if $\pi^*=\pi_U$.
These are the first-order conditions for a minimum of the
strictly convex function $\psi_L(t)-\lambda t$ over
$[\pi_L,\pi_U]$, and they give
\eqref{eq:appx-complementarity}.

Part 7.
The derivative of $\gamma$ is at least $2/\overline f$ almost
everywhere, because $s_d\leq1$.
Let $t=\pi^*(\lambda)$ and $t'=\pi^*(\lambda')$.
The first-order conditions at the two minimizers are
$\{\gamma(t)-\lambda\}(t'-t)\geq0$ and
$\{\gamma(t')-\lambda'\}(t-t')\geq0$.
Adding them gives
\begin{equation}
\label{eq:appx-monotone-vi}
    \frac{2}{\overline f}\,(t-t')^2
    \leq\{\gamma(t)-\gamma(t')\}(t-t')
    \leq(\lambda-\lambda')(t-t'),
\end{equation}
which is \eqref{eq:appx-share-lipschitz}.
The bound \eqref{eq:appx-cutoff-lipschitz} follows from
\eqref{eq:balance-to-cutoffs}, the Lipschitz constant
$1/\underline f$ of the quantile functions, and
$s_d\geq\varepsilon$.

The proof uses only the bounds of
Assumptions~\ref{ass:ate-overlap} and~\ref{ass:ate-regularity} and the definition of
$\Lambda$, so it applies to the candidate functions.
\end{proof}

Parts 3 and 5 of Lemma~\ref{lem:appx-balancing} are the facts
that make the bias bound uniform.
The limit $\pi_L(x)$ has a kink where $s_0(x)+s_1(x)=1$, and
the limit $\pi_U(x)$ has a kink where $s_0(x)=s_1(x)$.
The slack can be positive only at a distance of at least
$c_2$ from the first kink, and it can be negative only at a
distance of at least $c_1$ from the second.
A limit can bind with zero slack, and the share part
\eqref{eq:ate-share-part} is then zero.
In particular, the indicator in \eqref{eq:ate-share-part}
equals one whenever the slack is positive.

Fix $x$ and $\lambda$.
For cutoffs $q$, define the two shortfall functions
\begin{equation}
\label{eq:appx-H1}
    H_1(q,x)=\int(q-y)_+\,d\mu_{1,x}(y)
\end{equation}
and
\begin{equation}
\label{eq:appx-H0}
    H_0(q,x)=\int(y-q)_+\,d\mu_{0,x}(y).
\end{equation}
For $(q_1,q_0)\in\mathcal Y^2$, define the \emph{dual
criterion}
\begin{equation}
\label{eq:appx-dual-criterion}
    \Phi(q_1,q_0;x,\lambda)
    =\min_{t\in\Pi(x)}\,t\,(q_1-q_0-\lambda)
    -H_1(q_1,x)-H_0(q_0,x).
\end{equation}
The minimum in \eqref{eq:appx-dual-criterion} is
\begin{equation}
\label{eq:appx-J}
    \min_{t\in\Pi(x)}\,t\,r
    =\max\{r,0\}\,\pi_L(x)-\max\{-r,0\}\,\pi_U(x).
\end{equation}

\begin{lemma}[Dual criterion]
\label{lem:appx-dual}
For every $\lambda\in\Lambda$, almost every $x$, and every
$(q_1,q_0)\in\mathcal Y^2$,
\begin{equation}
\label{eq:appx-weak-duality}
    \Phi(q_1,q_0;x,\lambda)
    \leq\min_{t\in\Pi(x)}\{\psi_L(t,x)-\lambda t\}
    =\Phi(q_1^*(x,\lambda),q_0^*(x,\lambda);x,\lambda),
\end{equation}
and
\begin{equation}
\label{eq:appx-strong-concavity}
\begin{split}
    &\Phi(q_1^*(x,\lambda),q_0^*(x,\lambda);x,\lambda)
    -\Phi(q_1,q_0;x,\lambda)\\
    &\qquad\geq\frac{\varepsilon\underline f}{2}
    \Big\{\big(q_1-q_1^*(x,\lambda)\big)^2
    +\big(q_0-q_0^*(x,\lambda)\big)^2\Big\}.
\end{split}
\end{equation}
\end{lemma}

\begin{proof}[Proof of Lemma~\ref{lem:appx-dual}]
Suppress $x$ and $\lambda$.
By part 2 of Lemma~\ref{lem:appx-extremal} with
$\mu=\mu_{1,x}$ and $\mu=\mu_{0,x}$, for every $t\in\Pi$ and
$(q_1,q_0)\in\mathcal Y^2$,
\begin{equation}
\label{eq:appx-two-duals}
    q_1t-H_1(q_1)\leq L_1(t),
    \qquad
    q_0t+H_0(q_0)\geq U_0(t).
\end{equation}
Hence
$t(q_1-q_0-\lambda)-H_1(q_1)-H_0(q_0)
\leq\psi_L(t)-\lambda t$ for every $t\in\Pi$.
The left-hand side is at least $\Phi(q_1,q_0)$, and minimizing
the right-hand side over $t$ gives the inequality in
\eqref{eq:appx-weak-duality}.
For the equality, part 2 of Lemma~\ref{lem:appx-extremal}
gives equality in both parts of \eqref{eq:appx-two-duals} at
$t=\pi^*$, $q_1=q_1^*$, and $q_0=q_0^*$.
Indeed, if $\pi^*<s_1$ then $q_1^*=Q^1(\pi^*/s_1)$ with
$\pi^*/s_1\in(0,1)$, and if $\pi^*=s_1$ then
$q_1^*=\overline y$ and $\mu_{1,x}$ puts no mass above
$\overline y$; the control arm is symmetric.
Therefore, using \eqref{eq:appx-complementarity},
\begin{equation}
\label{eq:appx-dual-value}
    \Phi(q_1^*,q_0^*)
    =r^*\pi^*-H_1(q_1^*)-H_0(q_0^*)
    =L_1(\pi^*)-U_0(\pi^*)-\lambda\pi^* ,
\end{equation}
which is the minimum of $\psi_L(t)-\lambda t$ over $\Pi$ by
part 6 of Lemma~\ref{lem:appx-balancing}.

For \eqref{eq:appx-strong-concavity}, note that on
$\mathcal Y$ the functions $H_1$ and $H_0$ have the derivatives
\begin{equation}
\label{eq:appx-H-derivatives}
    H_1'(q)=s_1F^1(q),
    \qquad
    H_0'(q)=-s_0\{1-F^0(q)\},
\end{equation}
which are absolutely continuous with derivatives $s_1f^1(q)$
and $s_0f^0(q)$, both at least $\varepsilon\underline f$ and at
most $\overline f$.
The function \eqref{eq:appx-J} is concave in $r$, and
$r=q_1-q_0-\lambda$ is affine in $(q_1,q_0)$.
Hence $\Phi$ is strongly concave on $\mathcal Y^2$: for
$a,b\in\mathcal Y^2$ and $\theta\in[0,1]$,
\begin{equation}
\label{eq:appx-strong-concavity-def}
    \Phi(\theta a+(1-\theta)b)
    \geq\theta\Phi(a)+(1-\theta)\Phi(b)
    +\frac{\varepsilon\underline f}{2}\,
    \theta(1-\theta)\,\|a-b\|^2 ,
\end{equation}
where $\|\cdot\|$ is the Euclidean norm.
Take $b=(q_1^*,q_0^*)$ and $a=(q_1,q_0)$.
The left-hand side is at most $\Phi(b)$ by
\eqref{eq:appx-weak-duality}.
Rearranging, dividing by $\theta$, and letting
$\theta\downarrow0$ gives \eqref{eq:appx-strong-concavity}.
\end{proof}

We now state the bias bound in a form that also covers an
approximate solution of the conditional problem.
Let $\widetilde s_d$ and $\widetilde F^d$ satisfy the bounds
of Assumptions~\ref{ass:ate-overlap} and~\ref{ass:ate-regularity}, let $\delta(x)$ be
their error \eqref{eq:ate-nuisance-distance}, and let
$\widetilde\eta(\lambda)
=(\widetilde s_0,\widetilde s_1,\widetilde\pi,
\widetilde q_1,\widetilde q_0)$ be the exact solution of
\eqref{eq:nuisance-balance-foc}, \eqref{eq:balance-to-share},
and \eqref{eq:balance-to-cutoffs} under these functions, with
slack
$\widetilde r(x,\lambda)
=\widetilde q_1(x,\lambda)-\widetilde q_0(x,\lambda)-\lambda$.
Let
$\check\eta(\lambda)
=(\widetilde s_0,\widetilde s_1,\check\pi,\check q_1,\check q_0)$
be another candidate with the same selection probabilities, with
$\check\pi(x,\lambda)\in[0,1]$ and
$\check q_d(x,\lambda)\in\mathcal Y$.
Measure the distance of $\check\eta$ from the exact solution by
\begin{equation}
\label{eq:appx-optimization-loss}
\begin{split}
    A(x,\lambda)
    ={}&\big(\check\pi(x,\lambda)-\widetilde\pi(x,\lambda)\big)^2
    +\sum_{d=0}^1
    \big(\check q_d(x,\lambda)-\widetilde q_d(x,\lambda)\big)^2\\
    &+|\widetilde r(x,\lambda)|\,
    \big|\check\pi(x,\lambda)-\widetilde\pi(x,\lambda)\big| .
\end{split}
\end{equation}
The last term is first order in the error of the share.
It is present only where a limit of $\Pi(x)$ binds under the
candidate functions.
If the conditional problem is solved exactly, then
$\check\eta=\widetilde\eta$ and $A(x,\lambda)=0$.

\begin{lemma}[Conditional bias and stability of the moment]
\label{lem:appx-bias}
For every $\lambda\in\Lambda$ and almost every $x$,
\begin{equation}
\label{eq:appx-solution-stability}
    |\widetilde\pi(x,\lambda)-\pi^*(x,\lambda)|
    +\sum_{d=0}^1|\widetilde q_d(x,\lambda)-q_d^*(x,\lambda)|
    \leq C\,\delta(x),
\end{equation}
\begin{equation}
\label{eq:appx-bias-approx}
    \Big|\E[m_L(W,\lambda,\check\eta(\lambda))\mid X=x]
    -\min_{t\in\Pi(x)}\{\psi_L(t,x)-\lambda t\}\Big|
    \leq C\,\{\delta(x)^2+A(x,\lambda)\},
\end{equation}
and, almost surely,
\begin{equation}
\label{eq:appx-moment-stability}
    \big|m_L(W,\lambda,\check\eta(\lambda))
    -m_L(W,\lambda,\eta_0(\lambda))\big|
    \leq C\,\big\{\delta(X)+\sqrt{A(X,\lambda)}\big\}.
\end{equation}
\end{lemma}

\begin{proof}[Proof of Lemma~\ref{lem:appx-bias}]
Fix $x$ and $\lambda\in\Lambda$, and suppress these arguments.
Objects computed from $\widetilde s_d$ and $\widetilde F^d$
carry a tilde: $\widetilde\pi_L$, $\widetilde\pi_U$,
$\widetilde d^\dagger$, $\widetilde H_d$, and
$\widetilde\Phi$.
Write $q^*=(q_1^*,q_0^*)$,
$\widetilde q=(\widetilde q_1,\widetilde q_0)$, and
$\check q=(\check q_1,\check q_0)$.

Step 1: the conditional mean.
Let $\eta=(\widetilde s_0,\widetilde s_1,\pi,q_1,q_0)$ be any
candidate with slack $r=q_1-q_0-\lambda$.
Since $\E[D/e(X)\mid X]=1$ and
$\E[\{D/e(X)\}\,S\,(q_1-Y)_+\mid X=x]=H_1(q_1)$, and similarly
in the control arm, the conditional mean of the outcome part
\eqref{eq:ate-outcome-part} is
\begin{equation}
\label{eq:appx-mean-outcome}
    \E[m_Y(W,\lambda,\eta)\mid X=x]
    =r\,\pi-H_1(q_1)-H_0(q_0).
\end{equation}
The selection residuals formed with $\widetilde s_d$ have
conditional means $s_1-\widetilde s_1$ and
$s_0-\widetilde s_0$.
Hence the conditional mean of the share part
\eqref{eq:ate-share-part} is
\begin{equation}
\label{eq:appx-mean-share}
\begin{split}
    \E[m_S(W,\lambda,\eta)\mid X=x]
    ={}&\max\{r,0\}\,
    \Ind\{\widetilde s_0+\widetilde s_1>1\}\,
    \{(s_1-\widetilde s_1)+(s_0-\widetilde s_0)\}\\
    &-\max\{-r,0\}\,
    (s_{\widetilde d^\dagger}
     -\widetilde s_{\widetilde d^\dagger}).
\end{split}
\end{equation}

Step 2: stability of the cutoffs.
By \eqref{eq:appx-H-derivatives} and its analog for the
candidate functions, the derivatives of $H_d-\widetilde H_d$
are bounded by $\delta$ in absolute value.
The limits satisfy $|\pi_L-\widetilde\pi_L|\leq\delta$ and
$|\pi_U-\widetilde\pi_U|\leq\delta$, so by \eqref{eq:appx-J}
the difference of the first terms of $\Phi$ and
$\widetilde\Phi$ is Lipschitz in $r$ with constant $\delta$.
Therefore, for $a,b\in\mathcal Y^2$,
\begin{equation}
\label{eq:appx-difference-lipschitz}
    \big|\{\Phi(a)-\widetilde\Phi(a)\}
    -\{\Phi(b)-\widetilde\Phi(b)\}\big|
    \leq2\sqrt2\,\delta\,\|a-b\| .
\end{equation}
By Lemma~\ref{lem:appx-dual} applied to the candidate
functions, $\widetilde q$ maximizes $\widetilde\Phi$ over
$\mathcal Y^2$, so
$\widetilde\Phi(\widetilde q)\geq\widetilde\Phi(q^*)$.
Together with \eqref{eq:appx-strong-concavity} and
\eqref{eq:appx-difference-lipschitz},
\begin{equation}
\label{eq:appx-value-loss}
    \frac{\varepsilon\underline f}{2}\,
    \|\widetilde q-q^*\|^2
    \leq\Phi(q^*)-\Phi(\widetilde q)
    \leq\{\Phi(q^*)-\widetilde\Phi(q^*)\}
    -\{\Phi(\widetilde q)-\widetilde\Phi(\widetilde q)\}
    \leq2\sqrt2\,\delta\,\|\widetilde q-q^*\| .
\end{equation}
Hence $\|\widetilde q-q^*\|\leq C\delta$ and
\begin{equation}
\label{eq:appx-value-loss-2}
    0\leq\Phi(q^*)-\Phi(\widetilde q)\leq C\,\delta^2 .
\end{equation}
By \eqref{eq:appx-equal-shares} for the true and the candidate
functions,
$|\widetilde\pi-\pi^*|
=|\widetilde s_1\widetilde F^1(\widetilde q_1)-s_1F^1(q_1^*)|
\leq\delta+\overline f\,|\widetilde q_1-q_1^*|$.
This proves \eqref{eq:appx-solution-stability}.

Step 3: bias at the exact solution.
By part 6 of Lemma~\ref{lem:appx-balancing} for the candidate
functions,
$\widetilde r\,\widetilde\pi
=\max\{\widetilde r,0\}\widetilde\pi_L
-\max\{-\widetilde r,0\}\widetilde\pi_U$.
Adding and subtracting the first term of $\Phi(\widetilde q)$
in \eqref{eq:appx-mean-outcome} and using
\eqref{eq:appx-mean-share} and
\eqref{eq:appx-weak-duality} gives
\begin{equation}
\label{eq:appx-bias-decomposition}
\begin{split}
    &\E[m_L(W,\lambda,\widetilde\eta)\mid X=x]
    -\min_{t\in\Pi}\{\psi_L(t)-\lambda t\}\\
    &\qquad=\{\Phi(\widetilde q)-\Phi(q^*)\}
    +\max\{\widetilde r,0\}\,T_L
    -\max\{-\widetilde r,0\}\,T_U ,
\end{split}
\end{equation}
where
\begin{equation}
\label{eq:appx-TL}
    T_L=\widetilde\pi_L-\pi_L
    +\Ind\{\widetilde s_0+\widetilde s_1>1\}\,
    \{(s_1-\widetilde s_1)+(s_0-\widetilde s_0)\}
\end{equation}
and
\begin{equation}
\label{eq:appx-TU}
    T_U=\widetilde\pi_U-\pi_U
    +s_{\widetilde d^\dagger}
    -\widetilde s_{\widetilde d^\dagger}.
\end{equation}
The first term of \eqref{eq:appx-bias-decomposition} is bounded
by \eqref{eq:appx-value-loss-2}.
Consider the second term, and suppose $\widetilde r>0$.
By parts 4 and 5 of Lemma~\ref{lem:appx-balancing} for the
candidate functions, the lower limit binds, and by part 3,
$\widetilde s_0+\widetilde s_1-1\geq c_2$.
Then $\widetilde\pi_L=\widetilde s_0+\widetilde s_1-1$, the
indicator equals one, and
\begin{equation}
\label{eq:appx-TL-value}
    T_L=(s_0+s_1-1)-\max\{s_0+s_1-1,0\}
    =-\max\{1-s_0-s_1,0\}.
\end{equation}
This is zero unless $s_0+s_1<1$.
In that case
$\delta\geq(\widetilde s_0+\widetilde s_1)-(s_0+s_1)
\geq c_2+(1-s_0-s_1)$, so $|T_L|\leq\delta$ and
$\delta\geq c_2$, and therefore $|T_L|\leq\delta^2/c_2$.
Consider the third term, and suppose $\widetilde r<0$.
By parts 3 to 5 of Lemma~\ref{lem:appx-balancing}, the upper
limit binds and
$|\widetilde s_1-\widetilde s_0|\geq c_1$.
Then
$\widetilde\pi_U=\widetilde s_{\widetilde d^\dagger}$ and
\begin{equation}
\label{eq:appx-TU-value}
    T_U=s_{\widetilde d^\dagger}-\min\{s_0,s_1\}\geq0 .
\end{equation}
This is zero unless the smaller of the true selection probabilities
is in the other arm.
In that case $s_1-s_0$ and $\widetilde s_1-\widetilde s_0$ are
nonzero and have opposite signs, so
$T_U=|s_1-s_0|$ and
$\delta\geq|s_1-s_0|+|\widetilde s_1-\widetilde s_0|
\geq T_U+c_1$.
Hence $T_U\leq\delta^2/c_1$.
Since $|\widetilde r|\leq2(\overline y-\underline y)$, the
three terms of \eqref{eq:appx-bias-decomposition} are bounded
by $C\delta^2$.
This is \eqref{eq:appx-bias-approx} for
$\check\eta=\widetilde\eta$.

Step 4: bias at an approximate solution.
Let $\check r=\check q_1-\check q_0-\lambda$.
By \eqref{eq:appx-mean-outcome},
\begin{equation}
\label{eq:appx-approx-difference}
\begin{split}
    &\E[m_Y(W,\lambda,\check\eta)\mid X=x]
    -\E[m_Y(W,\lambda,\widetilde\eta)\mid X=x]\\
    &\qquad=\widetilde r\,(\check\pi-\widetilde\pi)
    +(\check r-\widetilde r)(\check\pi-\widetilde\pi)\\
    &\qquad\quad
    +\big\{\widetilde\pi\,(\check q_1-\widetilde q_1)
    -H_1(\check q_1)+H_1(\widetilde q_1)\big\}\\
    &\qquad\quad
    -\big\{\widetilde\pi\,(\check q_0-\widetilde q_0)
    +H_0(\check q_0)-H_0(\widetilde q_0)\big\}.
\end{split}
\end{equation}
The first term is bounded by $A$, and the second by $2A$.
By \eqref{eq:appx-H-derivatives} and a second-order expansion,
\begin{equation}
\label{eq:appx-H-expansion}
    \big|H_1(\check q_1)-H_1(\widetilde q_1)
    -s_1F^1(\widetilde q_1)(\check q_1-\widetilde q_1)\big|
    \leq\frac{\overline f}{2}\,
    (\check q_1-\widetilde q_1)^2 ,
\end{equation}
and
$|\widetilde\pi-s_1F^1(\widetilde q_1)|
=|\widetilde s_1\widetilde F^1(\widetilde q_1)
-s_1F^1(\widetilde q_1)|\leq\delta$
by \eqref{eq:appx-equal-shares} for the candidate functions.
Hence the third term of \eqref{eq:appx-approx-difference} is
bounded by
$\delta|\check q_1-\widetilde q_1|
+\overline f(\check q_1-\widetilde q_1)^2/2
\leq C(\delta^2+A)$.
The fourth term is treated in the same way.
By \eqref{eq:appx-mean-share}, the conditional means of the
share part at $\check\eta$ and $\widetilde\eta$ differ by at
most $2\delta|\check r-\widetilde r|\leq C(\delta^2+A)$,
because the two candidates have the same selection probabilities.
Combining these bounds with Step 3 proves
\eqref{eq:appx-bias-approx}.

Step 5: stability of the moment.
The outcome part \eqref{eq:ate-outcome-part} is Lipschitz in
$(\pi,q_1,q_0)$ on $[0,1]\times\mathcal Y^2$ with a constant
that depends only on $\varepsilon$, $\underline y$, and
$\overline y$.
By \eqref{eq:appx-solution-stability} and
\eqref{eq:appx-optimization-loss}, its values at $\check\eta$
and $\eta_0$ differ by at most $C(\delta+\sqrt A)$.
For the share part, compare first $\check\eta$ with
$\widetilde\eta$.
The two have the same selection probabilities, hence the same
indicator, the same arm $\widetilde d^\dagger$, and the same
selection residuals, which are bounded by $1/\varepsilon$.
Their share parts differ by at most
$C|\check r-\widetilde r|\leq C\sqrt A$.
Compare next $\widetilde\eta$ with $\eta_0$.
The slacks differ by at most $C\delta$ by
\eqref{eq:appx-solution-stability}, and the selection
residuals by at most $\delta/\varepsilon$.
If
$\Ind\{\widetilde s_0+\widetilde s_1>1\}
=\Ind\{s_0+s_1>1\}$, the first lines of
\eqref{eq:ate-share-part} at $\widetilde\eta$ and $\eta_0$
differ by at most $C\delta$.
If the indicators differ and the first line is not zero at both
candidates, then either $\widetilde r>0$ and
$\widetilde s_0+\widetilde s_1-1\geq c_2$ while
$s_0+s_1\leq1$, or $r^*>0$ and $s_0+s_1-1\geq c_2$ while
$\widetilde s_0+\widetilde s_1\leq1$, by part 3 of
Lemma~\ref{lem:appx-balancing}.
In both cases $\delta\geq c_2$, and the difference of the two
bounded first lines is at most $C\leq(C/c_2)\,\delta$.
The second line is treated in the same way with part 5 of
Lemma~\ref{lem:appx-balancing}: if
$\widetilde d^\dagger\neq d^\dagger$ and the second line is
not zero at both candidates, then $\delta\geq c_1$.
This proves \eqref{eq:appx-moment-stability}.
\end{proof}

\begin{proof}[Proof of Lemma~\ref{lem:appx-known-moment}]
Apply Lemma~\ref{lem:appx-bias} with
$\widetilde s_d=s_d$ and $\widetilde F^d=F^d$, so that
$\delta(x)=0$, and with $\check\eta=\widetilde\eta=\eta_0$, so
that $A(x,\lambda)=0$.
The bound \eqref{eq:appx-bias-approx} gives
\eqref{eq:ate-conditional-score}.
For general candidate functions and
$\check\eta=\widetilde\eta$, the same bound with
$A(x,\lambda)=0$ is \eqref{eq:ate-bias}, and the constant does
not depend on $x$ or $\lambda$.
Taking expectations in \eqref{eq:ate-conditional-score} and
using \eqref{eq:ate-recall-G} gives
$\E[m_L(W,\lambda,\eta_0(\lambda))]=G_L(\lambda)$ for
$\lambda\in\Lambda$.
The expectation exists because the moment is bounded.
By part 2 of Theorem~\ref{thm:lee-dinkelbach}, $\beta_L$ is the
unique root of $G_L$, and $\beta_L\in\Lambda$.
\end{proof}

The bound \eqref{eq:appx-bias-approx} is the error bound for an
approximate solution announced in
Section~\ref{sec:lee-moments}.
An error in the two cutoffs enters the bias through its square
and through its product with $\delta(x)$.
An error in the share enters through its square where the
slack is zero.
A limit of $\Pi(x)$ can bind with zero slack.
Where the slack is not zero, a limit binds, and an error in
the share enters to first order.
In that case the share must be set to the binding limit
exactly, which Algorithm~\ref{alg:nuisance-fitting} does when
the balancing equation is solved exactly.

\subsubsection{Proof of Theorem~\ref{thm:ate-consistency}}
\label{app:ate-consistency}

\begin{proof}[Proof of Theorem~\ref{thm:ate-consistency}]
By \eqref{eq:appx-G-slope}, which holds under the conditions
of Proposition~\ref{lem:lee-no-monotonicity}, and
$G_L(\beta_L)=0$, for every $\lambda$,
\begin{equation}
\label{eq:appx-G-linear-bounds}
    G_L(\lambda)\leq-\underline M(\lambda-\beta_L)
    \ \text{ if }\lambda\geq\beta_L,
    \qquad
    G_L(\lambda)\geq \underline M(\beta_L-\lambda)
    \ \text{ if }\lambda\leq\beta_L .
\end{equation}
In particular $G_L(l_0)\geq \underline M(\beta_L-l_0)>0$ and
$G_L(u_0)\leq-\underline M(u_0-\beta_L)<0$.
Since $l_0,u_0\in\Lambda$,
\begin{equation}
\label{eq:appx-bracket-event}
    \widehat G_L(l_0)\geq G_L(l_0)-\Delta_n,
    \qquad
    \widehat G_L(u_0)\leq G_L(u_0)+\Delta_n ,
\end{equation}
so $\mathcal B_n$ contains the event
$\{\Delta_n<\underline M\min\{\beta_L-l_0,u_0-\beta_L\}\}$, whose
probability tends to one by
Assumption~\ref{ass:ate-uniform-convergence}.

On $\mathcal B_n$, the algorithm does not stop at the sign
check.
We show by induction that every pair $(l,u)$ held by the
algorithm satisfies
\begin{equation}
\label{eq:appx-bracket-invariant}
    \widehat G_L(l)>0\geq\widehat G_L(u).
\end{equation}
The initial pair $(l_0,u_0)$ satisfies it on $\mathcal B_n$.
In each iteration, the midpoint $\xi$ replaces $l$ if
$\widehat G_L(\xi)>0$ and replaces $u$ otherwise, which
preserves \eqref{eq:appx-bracket-invariant} and divides
$u-l$ by two.
If the Newton step $p$ lies strictly between
the new endpoints, it replaces $l$ if $\widehat G_L(p)>0$
and replaces $u$ otherwise, which again preserves
\eqref{eq:appx-bracket-invariant} and does not increase
$u-l$.
Hence after $K$ iterations
$u-l\leq(u_0-l_0)2^{-K}$, and both points lie in
$[l_0,u_0]\subseteq\Lambda$.
By \eqref{eq:appx-bracket-invariant} and the definition of
$\Delta_n$,
\begin{equation}
\label{eq:appx-bracket-population}
    G_L(l)>-\Delta_n,
    \qquad
    G_L(u)\leq\Delta_n .
\end{equation}
If $l\geq\beta_L$, the first inequality and
\eqref{eq:appx-G-linear-bounds} give
$\underline M(l-\beta_L)<\Delta_n$.
If $u\leq\beta_L$, the second inequality and
\eqref{eq:appx-G-linear-bounds} give
$\underline M(\beta_L-u)\leq\Delta_n$.
Hence, in all cases,
\begin{equation}
\label{eq:appx-bracket-location}
    l<\beta_L+\frac{\Delta_n}{\underline M},
    \qquad
    u\geq\beta_L-\frac{\Delta_n}{\underline M}.
\end{equation}
The output is the midpoint
$\widehat\beta_L^{(K)}=l+(u-l)/2=u-(u-l)/2$.
By \eqref{eq:appx-bracket-location},
\begin{equation}
\label{eq:appx-midpoint-bound}
    -\frac{\Delta_n}{\underline M}-\frac{u-l}{2}
    \leq\widehat\beta_L^{(K)}-\beta_L
    <\frac{\Delta_n}{\underline M}+\frac{u-l}{2},
\end{equation}
which is \eqref{eq:ate-finite-iteration-error}.
If $K_n\to\infty$, both terms on the right-hand side of
\eqref{eq:ate-finite-iteration-error} converge to zero in
probability, and $\Pr(\mathcal B_n)\to1$, so
$\widehat\beta_L\to_p\beta_L$.
\end{proof}

We next bound the uniform error of the sample moment with a
known assignment probability.
For a function $f$ of $W$, write $Pf=\E[f(W)]$, where the
expectation is over an observation independent of the sample,
and $\|f\|_{P,2}=(Pf^2)^{1/2}$.
Let $n_v$ be the number of observations in fold $I_v$, and let
$P_{n,v}f$ and $P_nf$ denote the averages of $f(W_i)$ over
$i\in I_v$ and over the whole sample.
The following maximal inequality is standard.

\begin{lemma}[Maximal inequality]
\label{lem:appx-maximal}
Let $W_1,\ldots,W_N$ be i.i.d.\ with distribution $P$, and let
$\Lambda_0$ be an interval of length $|\Lambda_0|$.
Let $\{f_\lambda:\lambda\in\Lambda_0\}$ be measurable functions
with $|f_\lambda(w)-f_{\lambda'}(w)|\leq L_0|\lambda-\lambda'|$
and $|f_\lambda(w)|\leq F(w)$ for all $w$, where
$b=\|F\|_{P,2}$ is positive and finite.
There is a universal constant $C_0$ such that
\begin{equation}
\label{eq:appx-maximal}
    \E\Big[\sup_{\lambda\in\Lambda_0}
    \Big|\frac{1}{\sqrt N}\sum_{i=1}^N
    \{f_\lambda(W_i)-Pf_\lambda\}\Big|\Big]
    \leq C_0\,b\,
    \sqrt{1+\log\Big(1+\frac{L_0|\Lambda_0|}{b}\Big)} .
\end{equation}
\end{lemma}

\begin{proof}[Proof of Lemma~\ref{lem:appx-maximal}]
For $\epsilon\in(0,1]$, cover $\Lambda_0$ by at most
$1+L_0|\Lambda_0|/(\epsilon b)$ intervals with centers
$\lambda_j$ and radius $\epsilon b/(2L_0)$.
The brackets
$[f_{\lambda_j}-\epsilon b/2,\,f_{\lambda_j}+\epsilon b/2]$
cover the class and have $L_2(P)$ size $\epsilon b$.
This is the bracketing bound for classes that are Lipschitz in
a parameter in
\citet[Theorem~2.7.11]{vanderVaartWellner1996}.
The bracketing integral of the class is therefore at most
\begin{equation}
\label{eq:appx-bracketing-integral}
    \int_0^1\sqrt{1+\log\Big(1+\frac{L_0|\Lambda_0|}
    {\epsilon b}\Big)}\,d\epsilon
    \leq\sqrt{1+\log\Big(1+\frac{L_0|\Lambda_0|}{b}\Big)}
    +\int_0^1\sqrt{\log(1/\epsilon)}\,d\epsilon ,
\end{equation}
and the maximal inequality for bracketing integrals in the same
reference (Theorem~2.14.2) bounds the left-hand side of
\eqref{eq:appx-maximal} by a universal constant times $b$ times
this integral.
\end{proof}

\begin{lemma}[Uniform error of the sample moment]
\label{lem:appx-uniform-error}
Under Assumptions~\ref{ass:ate-overlap} and~\ref{ass:ate-regularity} and
Assumption~\ref{ass:ate-first-stage},
\begin{equation}
\label{eq:appx-uniform-error}
    \Delta_n
    =O_p\big(n^{-1/2}+\rho_n^2+a_n^2\big).
\end{equation}
\end{lemma}

\begin{proof}[Proof of Lemma~\ref{lem:appx-uniform-error}]
Let $\widehat m_v(W,\lambda)
=m_L(W,\lambda,\widehat\eta_v(\lambda))$ denote the moment
evaluated at the candidate fitted outside fold $I_v$, in the
notation of Appendix~\ref{app:rate-details}.
By Lemma~\ref{lem:appx-known-moment},
$G_L(\lambda)=P\,m_L(\cdot,\lambda,\eta_0(\lambda))$, and by
\eqref{eq:ate-crossfit-moment},
\begin{equation}
\label{eq:appx-fold-decomposition}
    \widehat G_L(\lambda)-G_L(\lambda)
    =\sum_{v=1}^V\frac{n_v}{n}
    \Big\{(P_{n,v}-P)\widehat m_v(\cdot,\lambda)
    +P\widehat m_v(\cdot,\lambda)-G_L(\lambda)\Big\}.
\end{equation}
Condition on the observations outside $I_v$.
The fitted functions are then fixed, and the observations in
$I_v$ are i.i.d.\ with distribution $P$.
By \eqref{eq:appx-bias-approx} and the tower property,
\begin{equation}
\label{eq:appx-fold-bias}
    \sup_{\lambda\in\Lambda}
    |P\widehat m_v(\cdot,\lambda)-G_L(\lambda)|
    \leq C\,\E\Big[\delta_{n,v}(X)^2
    +\sup_{\lambda\in\Lambda}A_{n,v}(X,\lambda)\Big],
\end{equation}
which is $O_p(\rho_n^2+a_n^2)$ by
Assumption~\ref{ass:ate-first-stage}.
The moment function is bounded by a constant $C$ on the range
of the candidates.
It is Lipschitz in $(\pi,q_1,q_0,\lambda)$ for given selection
rates, and the candidates are Lipschitz in $\lambda$ by part
(ii) of Assumption~\ref{ass:ate-first-stage}.
Hence $\lambda\mapsto\widehat m_v(w,\lambda)$ is bounded by $C$
and Lipschitz with a deterministic constant.
By Lemma~\ref{lem:appx-maximal} with a constant envelope,
\begin{equation}
\label{eq:appx-fold-empirical}
    \E\Big[\sup_{\lambda\in\Lambda}
    |(P_{n,v}-P)\widehat m_v(\cdot,\lambda)|\ \Big|\
    (W_i)_{i\notin I_v}\Big]
    \leq C\,n_v^{-1/2}.
\end{equation}
Since $n_v/n$ is bounded away from zero and $V$ is fixed,
Markov's inequality and \eqref{eq:appx-fold-decomposition}
give \eqref{eq:appx-uniform-error}.
\end{proof}

\subsubsection{A root expansion for cross-fitted moments}
\label{app:root-expansion}

The next lemma isolates the properties of a moment function
that the limit theory uses.
It is applied twice: to the moment $m_L$ for a known
assignment probability in Theorem~\ref{thm:appx-known-if},
and to the moment \eqref{eq:ate-efficient-score} in
Appendix~\ref{app:ate-estimated-propensity}.

\begin{lemma}[Root expansion for a cross-fitted moment]
\label{lem:appx-root-expansion}
Suppose the conditions of Theorem~\ref{thm:lee-dinkelbach}
and Assumptions~\ref{ass:ate-overlap}
and~\ref{ass:ate-regularity} hold, $l_0<\beta_L<u_0$ with
$[l_0,u_0]\subseteq\Lambda$, and
$\sqrt n\,(u_0-l_0)2^{-K_n}\to0$.
Let $m^{0}(w,\lambda)$ be a measurable function.
For each fold $I_v$, let $\widehat m_v(w,\lambda)$,
$\widehat\pi_v(x,\lambda)$, and $F_v(w)$ be measurable
functions that are determined by the observations outside
$I_v$ and by auxiliary randomness independent of the data.
Let $\widehat G_L$ and $\widehat M_L$ be the averages
\eqref{eq:ate-crossfit-moment} and
\eqref{eq:ate-crossfit-share} with
$\widehat m_i(\lambda)=\widehat m_v(W_i,\lambda)$ and
$\widehat\pi_i(\lambda)=\widehat\pi_v(X_i,\lambda)$ for
$i\in I_v$, let $\widehat\beta_L$ be the output of
Algorithm~\ref{alg:ate-estimator} with $K_n$ iterations, and
let $\widehat V_L$ be \eqref{eq:ate-variance-estimator}.
Suppose that, for a deterministic constant $C$ and every
fold, the following hold.
\begin{enumerate}[label=(\alph*)]
\item $P\,m^{0}(\cdot,\lambda)=G_L(\lambda)$ for every
  $\lambda\in\Lambda$.
\item For every $w$, the functions
  $\lambda\mapsto m^{0}(w,\lambda)$ and
  $\lambda\mapsto\widehat m_v(w,\lambda)$ are bounded by $C$
  in absolute value and Lipschitz on $\Lambda$ with the
  constant $C$.
\item Almost surely, for all $\lambda\in\Lambda$,
  \[
      |\widehat m_v(W,\lambda)-m^{0}(W,\lambda)|
      +|\widehat\pi_v(X,\lambda)-\pi^*(X,\lambda)|
      \leq F_v(W),
  \]
  and $\max_v\|F_v\|_{P,2}=o_p(1)$.
\item
  $\max_v\sup_{\lambda\in\Lambda}
  |P\,\widehat m_v(\cdot,\lambda)-G_L(\lambda)|
  =o_p(n^{-1/2})$.
\end{enumerate}
Then $\Delta_n=O_p(n^{-1/2})$.
With $M_L$ in \eqref{eq:if-ML},
$\varphi^{0}(W)=(M_L)^{-1}\,m^{0}(W,\beta_L)$, and
$V^{0}=\E[\varphi^{0}(W)^2]$,
\begin{equation}
\label{eq:appx-generic-expansion}
    \sqrt n(\widehat\beta_L-\beta_L)
    =\frac1{\sqrt n}\sum_{i=1}^n\varphi^{0}(W_i)+o_p(1)
    \rightsquigarrow N(0,V^{0}).
\end{equation}
Moreover, $\widehat V_L\to_pV^{0}$, and if $V^{0}>0$, then
$\sqrt n(\widehat\beta_L-\beta_L)/\sqrt{\widehat V_L}
\rightsquigarrow N(0,1)$.
\end{lemma}

\begin{proof}[Proof of Lemma~\ref{lem:appx-root-expansion}]
The decomposition \eqref{eq:appx-fold-decomposition} is an
identity and holds for the functions $\widehat m_v$ of the
lemma.
Condition on the observations outside $I_v$.
The function $\widehat m_v$ is then fixed, and the
observations in $I_v$ are i.i.d.\ with distribution $P$.
By condition (b) and Lemma~\ref{lem:appx-maximal} with a
constant envelope, the bound \eqref{eq:appx-fold-empirical}
holds.
Together with condition (d) and Markov's inequality, this
gives $\Delta_n=O_p(n^{-1/2})$, so
Assumption~\ref{ass:ate-uniform-convergence} holds and
Theorem~\ref{thm:ate-consistency} applies.

Step 1: uniform expansion.
We show that
\begin{equation}
\label{eq:appx-uniform-expansion}
    \sup_{\lambda\in\Lambda}
    \Big|\widehat G_L(\lambda)-G_L(\lambda)
    -(P_n-P)m^{0}(\cdot,\lambda)\Big|
    =o_p(n^{-1/2}).
\end{equation}
Since $P_n=\sum_v(n_v/n)P_{n,v}$ and
$Pm^{0}(\cdot,\lambda)=G_L(\lambda)$, the difference inside the
absolute value is
\begin{equation}
\label{eq:appx-expansion-decomposition}
    \sum_{v=1}^V\frac{n_v}{n}
    \Big\{(P_{n,v}-P)
    \{\widehat m_v(\cdot,\lambda)-m^{0}(\cdot,\lambda)\}
    +P\widehat m_v(\cdot,\lambda)-G_L(\lambda)\Big\}.
\end{equation}
The second term in braces is $o_p(n^{-1/2})$ uniformly in
$\lambda$ by condition (d).
For the first term, condition on the observations outside
$I_v$.
By condition (c), the class
$\{\widehat m_v(\cdot,\lambda)-m^{0}(\cdot,\lambda):
\lambda\in\Lambda\}$ has the envelope $F_v$, and
$\|F_v\|_{P,2}=o_p(1)$.
By condition (b), the functions in this class are Lipschitz
in $\lambda$ with the constant $2C$.
If $\|F_v\|_{P,2}=0$, the class is zero almost surely.
Otherwise, Lemma~\ref{lem:appx-maximal} gives
\begin{equation}
\label{eq:appx-fold-equicontinuity}
    \E\Big[\sup_{\lambda\in\Lambda}
    \big|\sqrt{n_v}(P_{n,v}-P)
    \{\widehat m_v(\cdot,\lambda)-m^{0}(\cdot,\lambda)\}\big|
    \ \Big|\ (W_i)_{i\notin I_v}\Big]
    \leq\varpi(\|F_v\|_{P,2}),
\end{equation}
where
$\varpi(b)=C_0\,b\sqrt{1+\log(1+C/b)}$ tends to zero as
$b\downarrow0$.
The right-hand side of \eqref{eq:appx-fold-equicontinuity} is
$o_p(1)$, and a conditional application of Markov's inequality
shows that the first term of
\eqref{eq:appx-expansion-decomposition} is $o_p(n^{-1/2})$
uniformly in $\lambda$.

Step 2: stochastic equicontinuity.
Let $\epsilon_n\downarrow0$ with $\sqrt n\,\epsilon_n\to\infty$.
By condition (b), the class
$\{m^{0}(\cdot,\lambda)-m^{0}(\cdot,\beta_L):
|\lambda-\beta_L|\leq\epsilon_n\}$ is Lipschitz in $\lambda$
with the constant $L_m=C$ and has the constant envelope
$L_m\epsilon_n$.
By Lemma~\ref{lem:appx-maximal} on the interval
$[\beta_L-\epsilon_n,\beta_L+\epsilon_n]$,
\begin{equation}
\label{eq:appx-equicontinuity}
    \sup_{|\lambda-\beta_L|\leq\epsilon_n}
    \big|\sqrt n(P_n-P)
    \{m^{0}(\cdot,\lambda)-m^{0}(\cdot,\beta_L)\}\big|
    =O_p(\epsilon_n)=o_p(1).
\end{equation}

Step 3: expansion of the estimator.
Let $(l_n,u_n)$ be the pair held by
Algorithm~\ref{alg:ate-estimator} after $K_n$ iterations, so
that $\widehat\beta_L=(l_n+u_n)/2$ and
$u_n-l_n\leq(u_0-l_0)2^{-K_n}=o(n^{-1/2})$.
On the event $\mathcal B_n$, whose probability tends to one,
the proof of Theorem~\ref{thm:ate-consistency} gives
$\widehat G_L(l_n)>0\geq\widehat G_L(u_n)$ and
\eqref{eq:appx-bracket-location}.
Hence
$|l_n-\beta_L|+|u_n-\beta_L|
\leq2\Delta_n/\underline M+2(u_n-l_n)=O_p(n^{-1/2})$.
Let $\lambda_n$ denote either $l_n$ or $u_n$, and let
$Z_n=(P_n-P)m^{0}(\cdot,\beta_L)=P_nm^{0}(\cdot,\beta_L)$.
Since $\Pr(|\lambda_n-\beta_L|\leq\epsilon_n)\to1$,
\eqref{eq:appx-uniform-expansion} and
\eqref{eq:appx-equicontinuity} give
\begin{equation}
\label{eq:appx-moment-at-bracket}
    \widehat G_L(\lambda_n)
    =G_L(\lambda_n)+Z_n+o_p(n^{-1/2}).
\end{equation}
By Proposition~\ref{prop:lee-derivative}, $G_L$ is
differentiable at $\beta_L$ with derivative $-M_L$ and
$G_L(\beta_L)=0$, so
$G_L(\lambda_n)=-M_L(\lambda_n-\beta_L)+o_p(n^{-1/2})$.
The two inequalities
$\widehat G_L(l_n)>0\geq\widehat G_L(u_n)$ therefore give
\begin{equation}
\label{eq:appx-sandwich}
    M_L(l_n-\beta_L)<Z_n+o_p(n^{-1/2}),
    \qquad
    M_L(u_n-\beta_L)\geq Z_n+o_p(n^{-1/2}).
\end{equation}
Since $l_n\leq\widehat\beta_L\leq u_n$ and
$u_n-l_n=o(n^{-1/2})$,
\begin{equation}
\label{eq:appx-root-expansion}
    M_L(\widehat\beta_L-\beta_L)
    =Z_n+o_p(n^{-1/2}).
\end{equation}
Dividing by $M_L\geq \underline M>0$ gives the expansion in
\eqref{eq:appx-generic-expansion}.
The summands $\varphi^{0}(W_i)$ are i.i.d., bounded, and have
mean zero because $Pm^{0}(\cdot,\beta_L)=G_L(\beta_L)=0$ by
condition (a).
The central limit theorem gives the normal limit.

Step 4: variance estimator.
By condition (c),
$\sup_\lambda|\widehat\pi_v(X,\lambda)-\pi^*(X,\lambda)|
\leq F_v(W)$.
Conditional on the observations outside $I_v$,
$\E[P_{n,v}F_v]\leq\|F_v\|_{P,2}$ and
$\E[P_{n,v}F_v^2]=\|F_v\|_{P,2}^2$, so
$P_{n,v}F_v=o_p(1)$ and $P_{n,v}F_v^2=o_p(1)$.
By \eqref{eq:appx-share-lipschitz}, consistency of
$\widehat\beta_L$, and the law of large numbers,
$P_n\pi^*(\cdot,\widehat\beta_L)\to_pM_L$.
Hence
$\widehat M_L(\widehat\beta_L)\to_pM_L$.
Next, by condition (c) and the Lipschitz property of $m^{0}$
in $\lambda$ in condition (b),
\begin{equation}
\label{eq:appx-variance-step}
    \frac1n\sum_{i=1}^n
    \big\{\widehat m_i(\widehat\beta_L)
    -m^{0}(W_i,\beta_L)\big\}^2
    \leq2\sum_{v=1}^V\frac{n_v}{n}P_{n,v}F_v^2
    +2L_m^2(\widehat\beta_L-\beta_L)^2
    =o_p(1).
\end{equation}
Together with the law of large numbers for
$m^{0}(W,\beta_L)$ and its square and the Cauchy--Schwarz
inequality, this gives
$n^{-1}\sum_i\widehat m_i(\widehat\beta_L)^2
\to_p\E[m^{0}(W,\beta_L)^2]$ and
$\widehat G_L(\widehat\beta_L)\to_p0$.
Hence the numerator of \eqref{eq:ate-variance-estimator}
converges in probability to $\E[m^{0}(W,\beta_L)^2]$, and
$\widehat V_L\to_pV^{0}$.
If $V^{0}>0$, the studentized limit follows from Slutsky's
lemma.
\end{proof}

\subsubsection{The estimator with a known assignment probability}
\label{app:search-proofs}

\begin{theorem}[Asymptotic linearity with a known assignment probability]
\label{thm:appx-known-if}
Suppose the assignment probability $e(x)$ is known and the
estimator uses the moment $m_L$ in
\eqref{eq:ate-orthogonal-score}.
Maintain the sampling and fitting conditions in
Appendix~\ref{app:rate-details}, including
Assumptions~\ref{ass:ate-overlap},
\ref{ass:ate-regularity},
and~\ref{ass:ate-first-stage}, and the conditions of
Theorem~\ref{thm:ate-consistency}.
Suppose $\sqrt n(\rho_n^2+a_n^2)\to0$ and
$\sqrt n\,(u_0-l_0)2^{-K_n}\to0$.
With $M_L$ in \eqref{eq:if-ML}, define
\begin{equation}
\label{eq:ate-influence}
    \varphi_L(W)
    =(M_L)^{-1}\,m_L(W,\beta_L,\eta_0(\beta_L)),
    \qquad V_L^{0}=\E[\varphi_L(W)^2].
\end{equation}
Then
\begin{equation}
\label{eq:ate-root-expansion}
    \sqrt n(\widehat\beta_L-\beta_L)
    =\frac1{\sqrt n}\sum_{i=1}^n\varphi_L(W_i)+o_p(1)
    \rightsquigarrow N(0,V_L^{0}).
\end{equation}
The estimator \eqref{eq:ate-variance-estimator} satisfies
$\widehat V_L\to_p V_L^{0}$, and if $V_L^{0}>0$, the
studentized estimator converges in distribution to
$N(0,1)$.
\end{theorem}

\begin{proof}[Proof of Theorem~\ref{thm:appx-known-if}]
Apply Lemma~\ref{lem:appx-root-expansion} with
$m^{0}(W,\lambda)=m_L(W,\lambda,\eta_0(\lambda))$,
$\widehat m_v(W,\lambda)
=m_L(W,\lambda,\widehat\eta_v(\lambda))$, the share
$\widehat\pi_v$ in $\widehat\eta_v$, and
\begin{equation}
\label{eq:appx-envelope-fold}
    F_v(W)=C\Big\{\delta_{n,v}(X)
    +\sup_{\lambda\in\Lambda}\sqrt{A_{n,v}(X,\lambda)}\Big\}.
\end{equation}
Condition (a) is Lemma~\ref{lem:appx-known-moment}.
Condition (b) for $\widehat m_v$ is shown in the proof of
Lemma~\ref{lem:appx-uniform-error}, and the same argument
with part 7 of Lemma~\ref{lem:appx-balancing} gives it for
$m^{0}$.
For condition (c), the bound on the moment is
\eqref{eq:appx-moment-stability}.
By \eqref{eq:appx-solution-stability} and
\eqref{eq:appx-optimization-loss},
\[
    |\widehat\pi_v-\pi^*|
    \leq|\widehat\pi_v-\widetilde\pi_v|
    +|\widetilde\pi_v-\pi^*|
    \leq\sqrt{A_{n,v}}+C\,\delta_{n,v},
\]
which gives the bound on the share after enlarging the
constant in \eqref{eq:appx-envelope-fold}.
By Assumption~\ref{ass:ate-first-stage},
$\|F_v\|_{P,2}=O_p(\rho_n+a_n)=o_p(1)$.
Condition (d) follows from \eqref{eq:appx-fold-bias} and
$\sqrt n(\rho_n^2+a_n^2)\to0$.
The conclusions of the lemma, with
$\varphi^{0}=\varphi_L$ and $V^{0}=V_L^{0}$, are those of the
theorem.
\end{proof}

\subsection{First-stage conditions}
\label{app:rate-details}

This subsection states the sampling and fitting conditions of
Theorems~\ref{thm:ate-if} and~\ref{thm:appx-known-if} and
defines the rates $\rho_n$, $\rho_{e,n}$, and $a_n$.
The sample $(W_i)_{i=1}^n$ is i.i.d.\ from $P$, the
conditions of Section~\ref{sec:ate-overview} hold, and the
folds are
those of Section~\ref{sec:nuisance-functions}.

Fix a fold $I_v$.
Let $\widehat s_{d,v}$ and $\widehat F^d_v$ denote the
selection probabilities and outcome distributions fitted on the
observations outside $I_v$.
Let $\delta_{n,v}(x)$ denote their error
\eqref{eq:ate-nuisance-distance},
\begin{equation}
\label{eq:appx-fitted-distance}
    \delta_{n,v}(x)=\sum_{d=0}^1\Big\{
    |\widehat s_{d,v}(x)-s_d(x)|
    +\sup_y|\widehat F^d_v(y,x)-F^d(y,x)|\Big\}.
\end{equation}
Let $\widetilde\eta_v(\lambda)$ denote the exact solution of
\eqref{eq:nuisance-balance-foc}, \eqref{eq:balance-to-share},
and \eqref{eq:balance-to-cutoffs} under the fitted functions.
Let
$\widehat\eta_v(\lambda)
=(\widehat s_{0,v},\widehat s_{1,v},\widehat\pi_v,
\widehat q_{1,v},\widehat q_{0,v})$
denote the candidate that
Algorithm~\ref{alg:nuisance-fitting} uses for observations in
$I_v$.
It coincides with $\widetilde\eta_v(\lambda)$ if the balancing
equation is solved exactly.
Let $A_{n,v}(x,\lambda)$ denote the loss
\eqref{eq:appx-optimization-loss} of
$\widehat\eta_v(\lambda)$ relative to
$\widetilde\eta_v(\lambda)$.
Norms and expectations of fitted functions are taken over an
observation that is independent of the sample, with the fitted
functions held fixed, and
$\|f\|_2=\{\E[f(X)^2]\}^{1/2}$.

\begin{assumption}[First-stage approximation]
\label{ass:ate-first-stage}
There are deterministic sequences $\rho_n\to0$,
$\rho_{e,n}\to0$, and $a_n\to0$ such that the following hold
for every fold $I_v$.
\begin{enumerate}[label=(\roman*)]
\item With probability one, the fitted functions
  $\widehat s_{d,v}$ and $\widehat F^d_v$ satisfy the bounds
  that Assumptions~\ref{ass:ate-overlap} and~\ref{ass:ate-regularity} impose on $s_d$ and
  $F^d$: the selection probabilities lie in
  $[\varepsilon,1-\varepsilon]$, and the outcome distributions
  have densities between $\underline f$ and $\overline f$ on
  $\mathcal Y$.
\item The functions $\widehat\pi_v(x,\lambda)$ and
  $\widehat q_{d,v}(x,\lambda)$ are measurable, take values in
  $[0,1]$ and $\mathcal Y$, and are Lipschitz in
  $\lambda\in\Lambda$ with a constant that does not depend on
  $x$, on $n$, or on the sample.
\item The first-stage prediction error satisfies
  \begin{equation}
  \label{eq:appx-rate-rho}
      \max_{1\leq v\leq V}\|\delta_{n,v}\|_2=O_p(\rho_n),
  \end{equation}
  and the error in solving the conditional problem satisfies
  \begin{equation}
  \label{eq:appx-rate-a}
      \max_{1\leq v\leq V}
      \E\Big[\sup_{\lambda\in\Lambda}A_{n,v}(X,\lambda)\Big]
      =O_p(a_n^2).
  \end{equation}
\item When the assignment probability is estimated, the
  propensity score $\widehat e_v$ fitted on the observations
  outside $I_v$ takes values in
  $[\varepsilon,1-\varepsilon]$ and satisfies
  \begin{equation}
  \label{eq:appx-rate-e}
      \max_{1\leq v\leq V}\|\widehat e_v-e\|_2
      =O_p(\rho_{e,n}).
  \end{equation}
\end{enumerate}
\end{assumption}

The rate $\rho_n$ measures the prediction error of the
selection probabilities and the outcome distributions, in the
root-mean-square sense over covariates and uniformly over
outcomes.
The rate $a_n$ measures the error from solving the conditional
problem approximately.
If the balancing equation is solved exactly, as in
Appendix~\ref{app:ate-grid}, then
$A_{n,v}(x,\lambda)=0$ and one can take $a_n=0$, and part (ii)
holds by part 7 of Lemma~\ref{lem:appx-balancing}.
Theorem~\ref{thm:appx-known-if} requires
$\sqrt n(\rho_n^2+a_n^2)\to0$, which holds if both rates are
$o(n^{-1/4})$.
Theorem~\ref{thm:ate-if} takes the balancing equation to be
solved exactly and requires
$\sqrt n(\rho_n^2+\rho_n\rho_{e,n})\to0$.
Part (i) is imposed by construction in
Appendix~\ref{app:ate-grid}.
The loss \eqref{eq:appx-optimization-loss} contains the term
$|\widetilde r|\,|\check\pi-\widetilde\pi|$.
Condition \eqref{eq:appx-rate-a} bounds the expected
supremum of this loss, including the product term.
Reproducing the binding limit of the feasible interval
exactly is sufficient.
A pointwise bound of order $a_n^2$ on the share error is
not required.
All fitted functions, including an approximate solver, must
be determined by the training observations of the fold and
by auxiliary randomness independent of the data.

\subsection{Proofs for Section~\ref{sec:general-dinkelbach}}
\label{app:proofs-general}

Throughout, $\bar g=\max_j|g(r_j)|$, which is finite because
the response type takes finitely many values under
Assumptions~\ref{ass:response-types}
and~\ref{ass:discrete-table}.
The set $\mathcal C(x)$ is defined by the full system
\eqref{eq:general-system}, which includes every equation in
\eqref{eq:discrete-record}.
When $\mathcal C(x)$ is nonempty, the removed equations are
linear combinations of the retained ones, and $b_0(x)$
satisfies the same combinations.
The reduced system with full row rank then has the same
solutions, and feasibility of the reduced system together
with these linear restrictions on $b_0(x)$ is equivalent to
compatibility with the full observed distribution.

\begin{proof}[Proof of Theorem~\ref{thm:general-measures}]
Write $\mathcal Q_0=\mathcal Q_0(P,\mathcal Q)$ and
$T_\lambda(Q)=N(Q)-\lambda\,M(Q)$.
We take $\mathcal X$ and $\mathcal R_0$ to be Borel subsets
of complete separable metric spaces and fix regular versions
of the conditional distributions $P_z(\cdot\mid x)$.

Parts 1 and 2.
By part (i) of Assumption~\ref{ass:general-measures},
$|N(Q)|\leq\E[k(X)]$ for every $Q\in\mathcal Q_0$, and
$\underline M\leq M(Q)\leq1$.
Hence $G_L(\lambda)$ is finite.
For each $Q$, the map $\lambda\mapsto T_\lambda(Q)$ is
affine, so $G_L$ is concave.
For $h>0$,
$T_\lambda(Q)-h\leq T_{\lambda+h}(Q)
\leq T_\lambda(Q)-h\,\underline M$, and taking the infimum
over $Q$ gives \eqref{eq:general-slope-measures}.
Hence $G_L$ is Lipschitz and strictly decreasing, it tends to
$+\infty$ as $\lambda\to-\infty$ and to $-\infty$ as
$\lambda\to+\infty$, and it has a unique root $b$.
Every $Q\in\mathcal Q_0$ satisfies
$N(Q)-b\,M(Q)\geq G_L(b)=0$, and $M(Q)\geq\underline M>0$, so
$\theta(Q)\geq b$.
For every $\epsilon>0$, there is $Q\in\mathcal Q_0$ with
$N(Q)-b\,M(Q)\leq\epsilon$, so
$\theta(Q)\leq b+\epsilon/\underline M$.
Hence $\beta_L=b$.

Part 3.
Let $Q$ be a distribution of $(R,Z,X)$ under which $R$ takes
values in $\mathcal R_0$ and is independent of $Z$ given $X$.
It has the form \eqref{eq:general-factorization} with a
measurable family $\omega_x$ if its marginal distribution of
$(Z,X)$ is that of the data.
On $\{Z=z\}$, the observed pair $(Y,D)$ equals $O_z(R)$, so
the conditional distribution of $(Y,D)$ given $Z=z$ and
$X=x$ under $Q$ is the distribution of $O_z(R)$ under $\omega_x$.
Since $\mathcal Z$ is finite and $e_z(x)>0$,
$Q\in\mathcal Q_0$ if and only if $\omega_X\in\mathcal C(X)$
almost surely.

Let $f_\lambda(\omega)=\int(c-\lambda m)\,d\omega$ and
$v(x,\lambda)=\inf_{\omega\in\mathcal C(x)}f_\lambda(\omega)$.
Let $\mathcal M$ denote the set of probability measures on
$\mathcal R_0$ with the topology of weak convergence, which
is a Borel space.
The interchange of the infimum and the expectation has four
steps.

Step (a): the graph is Borel.
Let $\Gamma=\{(x,\omega)\in\mathcal X\times\mathcal M:\
\omega\in\mathcal C(x)\}$.
For a Borel set $E$ of values of $(Y,D)$ and $z\in\mathcal Z$,
the maps $\omega\mapsto\omega(O_z(R)\in E)$ and
$x\mapsto P_z(E\mid x)$ are Borel.
Two probability measures on the values of $(Y,D)$ coincide
if they agree on a countable collection of sets that
generates the Borel sets and is closed under finite
intersections.
Hence $\Gamma$ is a countable intersection of the Borel sets
$\{(x,\omega):\ \omega(O_z(R)\in E)=P_z(E\mid x)\}$.

Step (b): the objective is Borel.
For a bounded Borel function $h$ on $\mathcal R_0$, the map
$\omega\mapsto\int h\,d\omega$ is Borel on $\mathcal M$.
The positive and the negative part of $c-\lambda m$ are
increasing limits of bounded Borel functions, so their
integrals are Borel maps from $\mathcal M$ to $[0,\infty]$
by monotone convergence.
Since $\mathcal Q_0$ is nonempty, there is a Borel family
$\omega^{0}_x$ with $\omega^{0}_x\in\mathcal C(x)$ for almost
every $x$, and the set of $x$ with
$(x,\omega^{0}_x)\in\Gamma$ is Borel.
Let $\mathcal X_0$ be a Borel subset of this set with
$P_X(\mathcal X_0)=1$ on which the bound in part (i) of
Assumption~\ref{ass:general-measures} holds.
On $\Gamma_0=\Gamma\cap(\mathcal X_0\times\mathcal M)$, the
function $f_\lambda$ is Borel, and
$|f_\lambda(\omega)|\leq k(x)+|\lambda|$.

Step (c): selection.
The set $\Gamma_0$ is Borel, its section at every
$x\in\mathcal X_0$ is the nonempty set $\mathcal C(x)$, and
$f_\lambda$ is Borel on it.
Borel sets are analytic, and Borel functions are lower
semianalytic.
By \citet[Proposition~7.47]{BertsekasShreve1978}, the
function $v(\cdot,\lambda)$ is lower semianalytic on
$\mathcal X_0$, hence universally measurable.
It is finite, because $|v(x,\lambda)|\leq k(x)+|\lambda|$.
By part (a) of
\citet[Proposition~7.50]{BertsekasShreve1978}, for every
$\epsilon>0$ there is a universally measurable map
$x\mapsto\omega^\epsilon_x$ on $\mathcal X_0$ with
$\omega^\epsilon_x\in\mathcal C(x)$ and
$f_\lambda(\omega^\epsilon_x)\leq v(x,\lambda)+\epsilon$.
A universally measurable map into a Borel space coincides
with a Borel map outside a set of $P_X$-measure zero, so we
take $\omega^\epsilon_x$ to be Borel in $x$.

Step (d): interchange.
For every $Q\in\mathcal Q_0$,
$T_\lambda(Q)=\E[f_\lambda(\omega_X)]\geq\E[v(X,\lambda)]$.
The distribution with conditional laws $\omega^\epsilon_x$
belongs to $\mathcal Q_0$ and has
$T_\lambda\leq\E[v(X,\lambda)]+\epsilon$.
Since $\epsilon$ is arbitrary, this gives the first equality
in \eqref{eq:general-separation}.
The second follows from the same argument with $m$ in place
of $c-\lambda m$.

Part 4.
Under the additional conditions, $\mathcal R_0$ is compact,
so the set of probability measures on $\mathcal R_0$ is
compact in the weak topology.
The map $O_z$ selects the coordinate $Y(D(z))$ of the
outcome response type and the coordinate $D(z)$ of the
treatment response type, which takes finitely many values, so
$O_z$ is continuous.
Hence $\mathcal C(x)$ is closed and therefore compact.
The treatment response type takes finitely many values, so
$m$ is continuous, and $g$ is continuous and bounded.
Hence $f_\lambda$ is continuous, and the infimum over
$\mathcal C(x)$ is attained for every $x$ at which
$\mathcal C(x)$ is nonempty.
By part (b) of
\citet[Proposition~7.50]{BertsekasShreve1978}, there is a
universally measurable selection of minimizers, which we
again take to be Borel.
For $\lambda=\beta_L$, the distribution $Q^*$ with these
conditional laws satisfies
$N(Q^*)-\beta_L\,M(Q^*)=G_L(\beta_L)=0$, so
$\theta(Q^*)=\beta_L$.
\end{proof}

\begin{lemma}[Compatible laws and measurable solutions]
\label{lem:appx-general-laws}
Suppose Assumptions~\ref{ass:instrument-exogeneity},
\ref{ass:response-types}, and~\ref{ass:discrete-table} hold
and $\mathcal C(X)$ is nonempty almost surely.
\begin{enumerate}
\item A distribution $Q$ of $(R,Z,X)$ belongs to
  $\mathcal Q_0(P,\mathcal Q)$ if and only if it has the form
  \eqref{eq:general-factorization} with a measurable function
  $\omega(\cdot)$ such that $\omega(X)\in\mathcal C(X)$ almost surely.
\item For every vector $a\in\R^J$, there is a measurable
  function $\omega_a(x)$ such that $\omega_a(x)$ is a vertex of
  $\mathcal C(x)$ and minimizes $a^\top \omega$ over
  $\mathcal C(x)$ for almost every $x$.
\end{enumerate}
\end{lemma}

\begin{proof}[Proof of Lemma~\ref{lem:appx-general-laws}]
Part 1.
Let $Q\in\mathcal Q_0(P,\mathcal Q)$.
By Assumption~\ref{ass:instrument-exogeneity}, $Q$ factors as
in \eqref{eq:general-factorization}, where $\omega(x)$ is the
conditional law of $R$ given $X=x$, and the marginal
distribution of $(Z,X)$ is that of the data.
By Assumption~\ref{ass:response-types}, $\omega(x)$ is supported
on $r_1,\ldots,r_J$.
For every $z$ and $v$, the event $\{(Y,D)=v\}$ coincides with
$\{O_z(R)=v\}$ on $\{Z=z\}$, so
\begin{equation}
\label{eq:appx-general-record}
    \Pr\big((Y,D)=v\mid Z=z,X=x\big)
    =Q\big(O_z(R)=v\mid Z=z,X=x\big)
    =\sum_{j:\,O_z(r_j)=v}\omega_j(x),
\end{equation}
where the last equality uses the conditional independence of
$R$ and $Z$.
Hence $\omega(x)\in\mathcal C(x)$ for almost every $x$.
Conversely, let $\omega(\cdot)$ be measurable with
$\omega(X)\in\mathcal C(X)$, and define $Q$ by
\eqref{eq:general-factorization}.
Then $R$ and $Z$ are independent given $X$, $R$ takes values
in $\mathcal R_0$, and by \eqref{eq:appx-general-record} read
from right to left, the conditional distribution of $(Y,D)$
given $(Z,X)$ under $Q$ is that of the data.
The marginal distribution of $(Z,X)$ is also that of the
data, so $P=Q\circ T^{-1}$.

Part 2.
The set $\mathcal C(x)$ is a nonempty polytope contained in
the unit simplex, so the linear function $a^\top \omega$ attains
its minimum at a vertex.
Every vertex is a basic feasible solution.
Enumerate the finitely many sets of $\operatorname{rank}(A)$
columns of $A$ in a fixed order.
For each set whose columns are linearly independent, solve
the corresponding square system for the selected coordinates
and set the others to zero.
The solution is a linear function of $b_0(x)$, hence
measurable in $x$.
It is a vertex of $\mathcal C(x)$ when it is nonnegative,
and every vertex arises in this way.
Let $\omega_a(x)$ be the first nonnegative solution in the
enumeration that attains the smallest value of $a^\top \omega$
among the nonnegative ones.
The comparisons are measurable, so $\omega_a(\cdot)$ is
measurable.
\end{proof}

\begin{proof}[Proof of Theorem~\ref{thm:general-dinkelbach}]
Let $v(x,\lambda)=\min_{\omega\in\mathcal C(x)}(c-\lambda m)^\top \omega$.
Every $\omega\in\mathcal C(x)$ is a probability vector, and
$|c_j|\leq\bar g$ and $0\leq m_j\leq1$, so
\begin{equation}
\label{eq:appx-general-envelope}
    |v(x,\lambda)|\leq\bar g+|\lambda| .
\end{equation}
Hence $G_L(\lambda)=\E[v(X,\lambda)]$ is finite.

Part 1.
For each $x$, $v(x,\cdot)$ is a minimum of functions that
are affine in $\lambda$, so it is concave, and so is $G_L$.
Let $h>0$.
For every $\omega\in\mathcal C(x)$,
\begin{equation}
\label{eq:appx-general-shift}
    (c-(\lambda+h)m)^\top \omega
    =(c-\lambda m)^\top \omega-h\,m^\top \omega ,
\end{equation}
and
$\min_{\omega'\in\mathcal C(x)}m^\top \omega'\leq m^\top \omega\leq1$.
Minimizing \eqref{eq:appx-general-shift} over
$\omega\in\mathcal C(x)$ gives
\begin{equation}
\label{eq:appx-general-pointwise-slope}
    -h\leq v(x,\lambda+h)-v(x,\lambda)
    \leq-h\min_{\omega'\in\mathcal C(x)}m^\top \omega' .
\end{equation}
Taking expectations gives \eqref{eq:q-slope}.
By \eqref{eq:q-slope} and $\underline M>0$, the function $G_L$ is
Lipschitz and strictly decreasing, it tends to $+\infty$ as
$\lambda\to-\infty$, and it tends to $-\infty$ as
$\lambda\to+\infty$.

Part 3, first claim.
Apply part 2 of Lemma~\ref{lem:appx-general-laws} with
$a=c-\lambda m$ to obtain $\omega^*(x,\lambda)$.

Part 2 and part 3, second claim.
By part 1, $G_L$ has a unique root $b$.
Let $\omega(\cdot)$ be measurable with $\omega(X)\in\mathcal C(X)$.
Then $(c-b\,m)^\top \omega(x)\geq v(x,b)$ for almost every $x$, and
taking expectations gives
\begin{equation}
\label{eq:appx-general-ratio-ineq}
    \E[c^\top \omega(X)]-b\,\E[m^\top \omega(X)]\geq G_L(b)=0 .
\end{equation}
Since $\E[m^\top \omega(X)]\geq\underline M>0$, the ratio in
\eqref{eq:q-fractional} is at least $b$.
For $\omega(\cdot)=\omega^*(\cdot,b)$, the inequality
\eqref{eq:appx-general-ratio-ineq} is an equality, so the
ratio equals $b$.
Hence the infimum in \eqref{eq:q-fractional} is $b$ and is
attained.
By part 1 of Lemma~\ref{lem:appx-general-laws} and
\eqref{eq:general-NM}, the set of values $\theta(Q)$ over
compatible distributions equals the set of values of the
ratio in \eqref{eq:q-fractional} over measurable $\omega(\cdot)$
with $\omega(X)\in\mathcal C(X)$, and every such distribution has
$M(Q)\geq\underline M>0$.
Therefore $b$ is the sharp lower bound $\beta_L$.
The claim for $\beta_U$ follows by applying the result to
$-g$.
\end{proof}

\begin{proof}[Proof of Proposition~\ref{prop:general-convexity}]
Fix $x$ at which $\mathcal C(x)$ is nonempty.

Part 1.
The set $\mathcal C(x)$ is a polytope, hence compact and
convex, and $\omega\mapsto m^\top\omega$ is linear.
Its image $\Pi(x)$ is a compact convex subset of the real
line, that is, a closed interval.

Part 2.
Let $t_1,t_2\in\Pi(x)$ and $\alpha\in[0,1]$, and let
$\omega_1$ and $\omega_2$ attain the minimum in
\eqref{eq:general-profile} at $t_1$ and at $t_2$.
The mixture $\bar\omega=\alpha\omega_1+(1-\alpha)\omega_2$
belongs to $\mathcal C(x)$, its share is
$\alpha t_1+(1-\alpha)t_2$, and
$c^\top\bar\omega
=\alpha\,\psi_L(t_1,x)+(1-\alpha)\,\psi_L(t_2,x)$.
Hence
$\psi_L(\alpha t_1+(1-\alpha)t_2,x)
\leq\alpha\,\psi_L(t_1,x)+(1-\alpha)\,\psi_L(t_2,x)$.
If $\Pi(x)$ is a single point, the remaining claims are
immediate.
Otherwise $m^\top$ is not a linear combination of the rows of
$A$, so the matrix with the rows of $A$ and the row $m^\top$
has full row rank.
As in the proof of Proposition~\ref{prop:general-moment}, the
dual of the program \eqref{eq:general-profile} then has a
finite set of vertices $(\nu,\nu_m)$ that does not depend on
$t$, and for $t\in\Pi(x)$,
\begin{equation}
\label{eq:appx-general-profile-dual}
    \psi_L(t,x)=\max_{(\nu,\nu_m)}
    \{\nu^\top b_0(x)+\nu_m\,t\}.
\end{equation}
A maximum of finitely many affine functions is continuous
and piecewise linear.

Part 3.
On the set of laws $\omega\in\mathcal C(x)$ with
$m^\top\omega=t$, the objective is $c^\top\omega-\lambda t$,
and its minimum over this set is $\psi_L(t,x)-\lambda t$.
Minimizing over $t\in\Pi(x)$ gives
\eqref{eq:general-profile-link}.
A law $\omega$ with share $t$ attains the left-hand side if
and only if $c^\top\omega-\lambda t$ equals the right-hand
side, which holds if and only if
$c^\top\omega=\psi_L(t,x)$ and $t$ is a minimizer.
\end{proof}

\begin{proof}[Proof of Proposition~\ref{prop:general-derivative}]
Fix $x$ and let
$v(x,\lambda)=\min_{\omega\in\mathcal C(x)}
(c-\lambda m)^\top\omega$.
The minimum is attained at one of the finitely many vertices
$\omega^1,\ldots,\omega^V$ of $\mathcal C(x)$, so
$v(x,\cdot)$ is the minimum of the affine functions
$\lambda\mapsto(c-\lambda m)^\top\omega^i$.
Its left derivative at $\lambda$ is the largest slope
$-m^\top\omega^i$ among the vertices that attain the minimum
at $\lambda$, and its right derivative is the smallest.
The set $\mathcal C^*(x,\lambda)$ is the convex hull of these
vertices, and $m^\top\omega$ is linear, so the two one-sided
derivatives are
$-\min_{\omega\in\mathcal C^*(x,\lambda)}m^\top\omega$ and
$-\max_{\omega\in\mathcal C^*(x,\lambda)}m^\top\omega$.
The difference quotients of the concave function
$v(x,\cdot)$ are monotone in the increment and lie in
$[-1,0]$ by \eqref{eq:appx-general-pointwise-slope}.
By monotone convergence, the one-sided derivatives of
$G_L(\lambda)=\E[v(X,\lambda)]$ are the means of the
one-sided derivatives of $v(X,\cdot)$, which is
\eqref{eq:general-one-sided}.
The two one-sided derivatives of $G_L$ coincide if and only
if the minimum and the maximum of $m^\top\omega$ over
$\mathcal C^*(X,\lambda)$ coincide almost surely.
In that case their common value is
$m^\top\omega^*(X,\lambda)$, which gives the equality in
\eqref{eq:general-derivative}.
The inequality holds because
$m^\top\omega^*(x,\lambda)
\geq\min_{\omega\in\mathcal C(x)}m^\top\omega$.
\end{proof}

\begin{proof}[Proof of Proposition~\ref{prop:general-moment}]
Fix $\lambda$ and write $a=c-\lambda m$.

Part 1.
For almost every $x$, the primal program
$\min\{a^\top \omega:\ A\omega=b_0(x),\ \omega\geq0\}$ is feasible and
bounded, so by linear programming duality its value equals
the value of \eqref{eq:clp-dual}, and the dual is feasible.
The dual feasible set $\{\nu:\ A^\top\nu\leq a\}$ contains no
line: if $A^\top u=0$, then $u=0$, because $A$ has full row
rank.
A nonempty polyhedron that contains no line has at least one
vertex, and a linear function that is bounded above on it
attains its maximum at a vertex.
The set of vertices $\mathcal T(\lambda)$ is finite and does
not depend on $x$, which gives \eqref{eq:general-dual-value}.
The first maximizing vertex $\nu^*(x,\lambda)$ is a
measurable function of $x$ with finitely many values, hence
bounded.
Since $\nu^*(X,\lambda)$ is a function of $X$ and
$\E[B(W)\mid X]=b_0(X)$,
\begin{equation}
\label{eq:appx-general-moment-cond}
    \E[m_L^{\mathrm{gen}}(W,\lambda,\nu^*)\mid X]
    =\nu^*(X,\lambda)^\top b_0(X)
    =\min_{\omega\in\mathcal C(X)}(c-\lambda m)^\top \omega .
\end{equation}
Taking expectations gives \eqref{eq:general-moment-id}.
The uniqueness of the root is part 2 of
Theorem~\ref{thm:general-dinkelbach}.

Part 2.
Both $\nu^*(x,\lambda)$ and $\widetilde\nu(x,\lambda)$ are
feasible for \eqref{eq:clp-dual}.
Since $\nu^*(x,\lambda)$ maximizes $\nu^\top b_0(x)$ over the
feasible set, the first inequality in
\eqref{eq:general-moment-bias} holds.
The program with $\widetilde b(x)$ is feasible and bounded
because $\widetilde b(x)=A\omega$ for a probability vector $\omega$,
so a maximizing vertex $\widetilde\nu(x,\lambda)$ exists.
Since $\widetilde\nu(x,\lambda)$ maximizes
$\nu^\top\widetilde b(x)$ over the same set,
\begin{equation}
\label{eq:appx-general-candidate-opt}
    \{\nu^*(x,\lambda)-\widetilde\nu(x,\lambda)\}^\top
    \widetilde b(x)\leq0 .
\end{equation}
Therefore
\begin{equation}
\label{eq:appx-general-bias-chain}
\begin{split}
    \{\nu^*(x,\lambda)-\widetilde\nu(x,\lambda)\}^\top b_0(x)
    ={}&\{\nu^*(x,\lambda)-\widetilde\nu(x,\lambda)\}^\top
       \{b_0(x)-\widetilde b(x)\}\\
    &+\{\nu^*(x,\lambda)-\widetilde\nu(x,\lambda)\}^\top
       \widetilde b(x),
\end{split}
\end{equation}
and \eqref{eq:appx-general-candidate-opt} gives the second
inequality in \eqref{eq:general-moment-bias}.
\end{proof}

\begin{proof}[Proof of Corollary~\ref{cor:general-sharp}]
Apply Theorem~\ref{thm:general-dinkelbach} with $-g$ in place
of $g$, which replaces $c$ by $-c$.
The resulting function is
$\lambda\mapsto\E[\min_{\omega\in\mathcal C(X)}
(-c-\lambda m)^\top \omega]=-G_U(-\lambda)$.
It is strictly decreasing in $\lambda$, so $G_U$ is strictly
decreasing, and its unique root is the sharp lower bound
$-\beta_U$ on $\E[-g(R)\mid R\in\mathcal R']$.
Hence $\beta_U$ is the unique root of $G_U$, it is the
supremum of $\theta(Q)$ over compatible distributions, and it
is attained by the distribution with conditional laws
$\omega^*_U(x)$, a measurable maximizer of $(c-\beta_Um)^\top \omega$
over $\mathcal C(x)$.
Let $\omega^*_L(x)=\omega^*(x,\beta_L)$.
By part 3 of Theorem~\ref{thm:general-dinkelbach}, the
distribution with conditional laws $\omega^*_L(x)$ attains
$\beta_L$.
No compatible distribution has $\theta(Q)$ outside
$[\beta_L,\beta_U]$, because these are the infimum and the
supremum of $\theta(Q)$.

It remains to attain the interior values.
For $\alpha\in[0,1]$, let
\begin{equation}
\label{eq:appx-general-mixture}
    \omega_\alpha(x)=\alpha\,\omega^*_U(x)+(1-\alpha)\,\omega^*_L(x).
\end{equation}
The set $\mathcal C(x)$ is convex, so
$\omega_\alpha(x)\in\mathcal C(x)$, and $\omega_\alpha(\cdot)$ is
measurable.
By part 1 of Lemma~\ref{lem:appx-general-laws}, the
distribution $Q_\alpha$ with conditional laws $\omega_\alpha(x)$
is compatible.
Its numerator $\E[c^\top \omega_\alpha(X)]$ and its denominator
$\E[m^\top \omega_\alpha(X)]$ are affine in $\alpha$, and the
denominator is at least $\underline M>0$.
Hence $\alpha\mapsto\theta(Q_\alpha)$ is continuous on
$[0,1]$, with $\theta(Q_0)=\beta_L$ and
$\theta(Q_1)=\beta_U$.
By the intermediate value theorem, it takes every value in
$[\beta_L,\beta_U]$.
\end{proof}

The two examples of Section~\ref{sec:general-moment} are
verified as follows.
In Example~\ref{ex:kline-walters}, restriction
\eqref{eq:kw-monotonicity} leaves five treatment response
types: three that do not respond to the offer and the two
complier strata.
Alternative $j\in\{c,n\}$ is chosen without an offer by the
stratum $\{D(0)=j,D(1)=j\}$ and by the stratum
$\{D(0)=j,D(1)=h\}$, and with an offer only by the first.
Subtracting the two cell measures gives the outcome measure
$\xi_{0,j,x}-\xi_{1,j,x}$ of the second stratum under
alternative $j$, and its mass is \eqref{eq:kw-shares}.
Head Start is chosen with an offer by the always-takers and
by both complier strata, and without an offer only by the
always-takers, so $\xi_{1,h,x}-\xi_{0,h,x}$ is the pooled
Head Start outcome measure of the two complier strata.
The joint distribution of the potential outcomes within a
stratum is unrestricted.
Hence any sub-measure of the pooled measure with mass
$\pi_j(x)$ can be assigned to stratum $j$, with the remainder
assigned to the other stratum, and
Lemma~\ref{lem:appx-extremal} gives the smallest total
$L^{h}(\pi_j(x),x)$.
This proves \eqref{eq:kw-value}, and \eqref{eq:kw-bound}
follows because \eqref{eq:kw-value} is affine in $\lambda$
with slope $-\pi_j(x)$.

In Example~\ref{ex:cheng-small}, fix $X=x$.
For each $y\in\mathcal Y$, let
\begin{equation}
\label{eq:appx-cs-ty}
    t_y=\Pr\big(R_t=(0,1,2),\,Y(0)=y\mid X=x\big).
\end{equation}
All masses below are conditional on $X=x$ alone.
The masses of the types $(0,1,0)$, $(0,0,2)$, and $(0,0,0)$
are then $A_y(x)-B_y(x)-t_y$, $A_y(x)-C_y(x)-t_y$, and
$B_y(x)+C_y(x)-A_y(x)+t_y$, because the individuals who
decline offer 1 are the types $(0,0,2)$ and $(0,0,0)$, and
those who decline offer 2 are the types $(0,1,0)$ and
$(0,0,0)$.
Nonnegativity of the four masses is
\eqref{eq:discrete-cs-interval}.
Summing over $y$ gives \eqref{eq:cs-share-interval}, and
every share in the interval is attained by mixing the lower
and the upper allocation with a common weight.
Under offer $j\in\{1,2\}$, the recipients of treatment $j$
are the joint compliers and the type that accepts only offer
$j$.
For a given share $t$, any allocation $w_{jk}$ with
$0\leq w_{jk}\leq \gamma_{jk}(x)$ and $\sum_kw_{jk}=t$ can be
assigned to the joint compliers, with the remainder assigned
to the other type, and the joint distribution of
$(Y(0),Y(1),Y(2))$ within a type is unrestricted.
This gives \eqref{eq:discrete-active}.
The dual form \eqref{eq:active-dual} follows by attaching
multipliers $z_1$ and $z_2$ to the two equality constraints
and minimizing over each $w_{jk}$ on its interval.
The program \eqref{eq:discrete-active} is a feasible and
bounded finite-dimensional linear program, so linear
programming duality gives equality of the two values and
attainment.

\begin{proof}[Proof of Proposition~\ref{prop:general-iteration}]
For every $\lambda$, the function $\omega^*(\cdot,\lambda)$ is a
measurable selection from $\mathcal C(\cdot)$, so
$M_L(\lambda)\in[\underline M,1]$, and by
\eqref{eq:q-fractional} the ratio
$N_L(\lambda)/M_L(\lambda)$ is at least $\beta_L$.
Hence $\lambda_{k+1}\geq\beta_L$ for every $k\geq0$, which
gives the first claim and the left inequality in
\eqref{eq:general-contraction}.
Let $k\geq1$, so that $\lambda_k\geq\beta_L$.
The selection $\omega^*(\cdot,\beta_L)$ is feasible at the
candidate price $\lambda_k$, and
$G_L(\beta_L)=0$, so
\begin{equation}
\label{eq:appx-iteration-G}
    G_L(\lambda_k)
    \leq\E[(c-\lambda_km)^\top \omega^*(X,\beta_L)]
    =-(\lambda_k-\beta_L)\,M_L(\beta_L)
    \leq-\underline M\,(\lambda_k-\beta_L).
\end{equation}
In particular $G_L(\lambda_k)\leq0$, and since
$0<M_L(\lambda_k)\leq1$,
\begin{equation}
\label{eq:appx-iteration-step}
    \lambda_{k+1}-\beta_L
    =\lambda_k-\beta_L+\frac{G_L(\lambda_k)}{M_L(\lambda_k)}
    \leq\lambda_k-\beta_L+G_L(\lambda_k)
    \leq(1-\underline M)\,(\lambda_k-\beta_L).
\end{equation}
\end{proof}

In Example~\ref{ex:kwon-roth}, the reduction to the
selection model is verified as follows.
The masses of the four combinations of
$(S_m(0),S_m(1))$ are $t$, $s_0-t$, $s_1-t$, and
$1-s_0-s_1+t$, where $s_a=\Pr(M=m\mid A=a,X=x)$, so the
feasible shares are those of \eqref{eq:lee-frechet}.
Every such table of $(S_m(0),S_m(1))$ extends to a table of
$(M(0),M(1))$ with the observed mediator distribution in each
arm: in an arm in which the indicator is zero, draw a
category other than $m$ with the observed proportions among
the categories other than $m$ in that arm.
Given a table, assign to the type $(m,m)$ any two
sub-measures of the two category-$m$ outcome measures with
mass $t$, and distribute the remainder of each observed cell
over the other types in that cell in proportion to their
masses.
The potential outcomes $Y(1,M(1))$ and $Y(0,M(0))$ of a type
are distinct coordinates with unrestricted dependence, so
the product of the two normalized measures is an admissible
joint law.
Hence the conclusion of Lemma~\ref{lem:appx-completion}
holds, and with it Proposition~\ref{lem:lee-no-monotonicity} and
the results that follow from it.

\begin{proof}[Proof of Corollary~\ref{cor:missing-data}]
Fix $x$ and suppress it.
Part 1 holds because $m_r=1$ for every response type and
$\omega$ is a probability vector.

Part 2.
Let $\omega\in\mathcal C(x)$, and write $\E_\omega$ for
expectations under $\omega$.
By \eqref{eq:missing-system},
\begin{equation}
\label{eq:appx-missing-arm}
    \E_\omega[Y(1)]
    =\sum_jy_j\,\gamma_1(y_j)
    +\E_\omega[Y(1)\,\Ind\{S(1)=0\}]
    \geq\sum_jy_j\,\gamma_1(y_j)+y_1\,\{1-s(1,x)\},
\end{equation}
because $Y(1)\geq y_1$ and the event $\{S(1)=0\}$ has
probability $1-s(1,x)$.
In the same way,
$\E_\omega[Y(0)]\leq\sum_jy_j\,\gamma_0(y_j)+y_K\,\{1-s(0,x)\}$.
Hence $c^\top\omega=\E_\omega[Y(1)]-\E_\omega[Y(0)]$ is at
least the right-hand side of \eqref{eq:missing-psi}.
For the reverse inequality, draw $(S(1),Y(1))$ with
$\Pr(S(1)=1,\,Y(1)=y_j)=\gamma_1(y_j)$ and
$\Pr(S(1)=0,\,Y(1)=y_1)=1-s(1,x)$, and draw
$(S(0),Y(0))$ independently with
$\Pr(S(0)=1,\,Y(0)=y_j)=\gamma_0(y_j)$ and
$\Pr(S(0)=0,\,Y(0)=y_K)=1-s(0,x)$.
This law satisfies \eqref{eq:missing-system} and attains
both bounds.

Part 3.
By part 1, $(c-\lambda m)^\top\omega=c^\top\omega-\lambda$
for every $\omega\in\mathcal C(x)$, so the conditional
minimum is $\psi_L(1,x)-\lambda$.
Taking expectations gives \eqref{eq:missing-G}.
\end{proof}

\begin{proof}[Proof of Corollaries~\ref{cor:lee-binary} and~\ref{cor:lee-discrete}]
We prove Corollary~\ref{cor:lee-discrete}.
Fix $x$, suppress it, and write $\gamma_d(y_j)$ for
\eqref{eq:lee-lp-cells} and $s_d=\sum_j\gamma_d(y_j)$.
The measure $\mu_{d,x}$ in \eqref{eq:appx-mu} places mass
$\gamma_d(y_j)$ on $y_j$.

Let $\omega\in\mathcal C(x)$ and $t=m^\top \omega$.
Let $a_j=\sum_k\omega^{\mathrm{as}}_{jk}$ and
$a'_k=\sum_j\omega^{\mathrm{as}}_{jk}$.
By the first two lines of \eqref{eq:lee-discrete-system} and
$\omega\geq0$, we have $0\leq a_j\leq \gamma_1(y_j)$ and
$0\leq a'_k\leq \gamma_0(y_k)$, and $\sum_ja_j=\sum_ka'_k=t$.
Summing the first line over $j$ gives
$\sum_j\omega^{\mathrm{t}}_j=s_1-t$, and summing the second line
over $k$ gives $\sum_k\omega^{\mathrm{c}}_k=s_0-t$.
The third line then gives
$\omega^{\mathrm{n}}=1-s_1-s_0+t$.
Nonnegativity of these three numbers and of $t$ gives
$\max\{s_1+s_0-1,0\}\leq t\leq\min\{s_1,s_0\}$, so
$t\in\Pi(x)$.
By \eqref{eq:lee-discrete-cm},
\begin{equation}
\label{eq:appx-lee-lp-lower}
    c^\top \omega=\sum_jy_j\,a_j-\sum_ky_k\,a'_k
    \geq L_1(t,x)-U_0(t,x),
\end{equation}
with $L_1$ and $U_0$ in \eqref{eq:lee-discrete-L} and
\eqref{eq:lee-discrete-U}.
A vector $(a_j)$ with $0\leq a_j\leq \gamma_1(y_j)$ and total $t$
is a sub-measure of $\mu_{1,x}$ with mass $t$, so
\eqref{eq:lee-discrete-L} and \eqref{eq:lee-discrete-U} are
the totals \eqref{eq:lee-arm-lower} and
\eqref{eq:lee-arm-upper}.

Conversely, let $t\in\Pi(x)$, and let $(a_j)$ and $(a'_k)$
attain \eqref{eq:lee-discrete-L} and
\eqref{eq:lee-discrete-U}.
Set $\omega^{\mathrm{as}}_{jk}=a_j\,a'_k/t$, with the value zero
if $t=0$, $\omega^{\mathrm{t}}_j=\gamma_1(y_j)-a_j$,
$\omega^{\mathrm{c}}_k=\gamma_0(y_k)-a'_k$, and
$\omega^{\mathrm{n}}=1-s_1-s_0+t$.
This is the measure \eqref{eq:appx-completion} of
Lemma~\ref{lem:appx-completion}.
All entries are nonnegative because $t\in\Pi(x)$, the three
lines of \eqref{eq:lee-discrete-system} hold, the share is
$m^\top \omega=t$, and
$c^\top \omega=L_1(t,x)-U_0(t,x)$.
Together with \eqref{eq:appx-lee-lp-lower}, this proves
parts 1 and 2.

Part 3.
On the set of laws $\omega\in\mathcal C(x)$ with $m^\top \omega=t$,
the objective equals $c^\top \omega-\lambda t$.
Minimizing first over this set and then over $t\in\Pi(x)$
gives \eqref{eq:lee-discrete-link}.
Taking expectations shows that \eqref{eq:q-level} is the
function \eqref{eq:lee-dinkelbach-function}, read as the
minimum value when the minimizer is not unique, as in
Proposition~\ref{prop:appx-atoms}.

Corollary~\ref{cor:lee-binary} is the case $K=2$ with
$y_1=0$ and $y_2=1$.
The minimum in \eqref{eq:lee-discrete-L} first fills the cell
with outcome zero, which has mass $\gamma_1(0,x)$, so
$L_1(t,x)=(t-\gamma_1(0,x))_+$.
The maximum in \eqref{eq:lee-discrete-U} first fills the
cell with outcome one, so $U_0(t,x)=\min\{t,\gamma_0(1,x)\}$.
\end{proof}

The proof uses a continuity property of the bound, which we
state first.
For a finite signed measure $\mu$, let
$\|\mu\|_{\mathrm{TV}}=\sup_{|f|\leq1}|\int f\,d\mu|$, where
the supremum is over measurable functions bounded by one.
Let $\mathcal P^{0}$ denote the set of distributions of
$W=(Y,D,Z,X)$ that satisfy the conditions of
Theorem~\ref{thm:general-dinkelbach}.
For $P'\in\mathcal P^{0}$, let $b_0(x;P')$, $e_z(x;P')$,
$\underline M(P')$, $G_L(\lambda;P')$, and $\beta_L(P')$
denote the vector of conditional cell probabilities, the
assignment probabilities, the quantity
\eqref{eq:general-delta}, the function \eqref{eq:q-level},
and its root under $P'$.
Let $\mathcal K=\{A\omega:\ \omega\geq0,\ \sum_j\omega_j=1\}$,
and for $b\in\mathcal K$ let
$v(b,\lambda)=\min\{(c-\lambda m)^\top\omega:\
A\omega=b,\ \omega\geq0\}$, so that
$G_L(\lambda;P')=\E_{P'}[v(b_0(X;P'),\lambda)]$.

\begin{lemma}[Continuity of the bound in total variation]
\label{lem:appx-gen-tv}
Let $P\in\mathcal P^{0}$ and $\varepsilon>0$, with
$e_z(X;P)\geq\varepsilon$ almost surely for every $z$.
There are constants $K$ and $\eta>0$, which depend only on
$(A,c,m)$, $\varepsilon$, and $\underline M(P)$, such that
the following holds.
Let $P_1,P_2\in\mathcal P^{0}$ with
$e_z(X;P_2)\geq\varepsilon/3$ almost surely under $P_2$ for
every $z$, and $\|P_1-P\|_{\mathrm{TV}}\leq\eta$.
Then
\begin{equation}
\label{eq:appx-gen-tv}
    |\beta_L(P_1)-\beta_L(P_2)|
    \leq K\,\|P_1-P_2\|_{\mathrm{TV}} .
\end{equation}
\end{lemma}

\begin{proof}[Proof of Lemma~\ref{lem:appx-gen-tv}]
Let $\mu_1$ and $\mu_2$ denote the distributions of $X$ under
$P_1$ and $P_2$, and write $\Delta=\|P_1-P_2\|_{\mathrm{TV}}$.
Fix a row $(z,v)$ of \eqref{eq:discrete-record}.
For $k\in\{1,2\}$, let $e_k(x)=e_z(x;P_k)$ and
$b_k(x)=b_{0,z,v}(x;P_k)$.
These functions are determined $\mu_k$-almost everywhere.
Let $N$ be a Borel set with $\mu_2(N)=0$ that carries the part
of $\mu_1$ that is singular with respect to $\mu_2$, and set
$e_2=e_1$ and $b_2=b_1$ on $N$.

Step 1: conditional probabilities.
For a measurable function $h$ of $x$ with $|h|\leq1$,
\begin{equation}
\label{eq:appx-gen-tv-cells}
    \int h\,e_k\,b_k\,d\mu_k
    =\E_{P_k}\big[h(X)\,\Ind\{Z=z,\,(Y,D)=v\}\big],
    \qquad
    \int h\,e_k\,d\mu_k=\E_{P_k}\big[h(X)\,\Ind\{Z=z\}\big].
\end{equation}
Hence the signed measures $e_1b_1\mu_1-e_2b_2\mu_2$,
$e_1\mu_1-e_2\mu_2$, and $\mu_1-\mu_2$ on the covariate space
have total variation norm at most $\Delta$.
As signed measures,
\begin{equation}
\label{eq:appx-gen-tv-identity}
    e_2\,(b_1-b_2)\,\mu_1
    =(e_1b_1\mu_1-e_2b_2\mu_2)
    -b_1\,(e_1\mu_1-e_2\mu_2)
    +e_2\,(b_1-b_2)\,(\mu_1-\mu_2),
\end{equation}
which follows by expanding the right-hand side.
The functions $b_1$ and $e_2\,(b_1-b_2)$ are bounded by one
in absolute value, so each of the three terms on the
right-hand side has norm at most $\Delta$.
The norm of the left-hand side is
$\int e_2\,|b_1-b_2|\,d\mu_1$.
On $N$ the integrand is zero, and outside $N$,
$e_2\geq\varepsilon/3$ for $\mu_1$-almost every $x$.
Therefore
\begin{equation}
\label{eq:appx-gen-tv-b}
    \int|b_1-b_2|\,d\mu_1\leq\frac{9\,\Delta}{\varepsilon}.
\end{equation}

Step 2: the function $G_L$.
Let $\Lambda=[-\bar g,\bar g]$, which contains $\beta_L(P')$
for every $P'\in\mathcal P^{0}$.
By \eqref{eq:general-dual-value}, $v(\cdot,\lambda)$ is the
maximum of the linear functions $\nu^\top b$ over the
vertices $\nu$ of the dual feasible set.
Let $r_A$ denote the number of rows of $A$.
Every vertex solves a nonsingular system
$A_B^\top\nu=c_B-\lambda\,m_B$ for a set $B$ of $r_A$
columns of $A$, and there are finitely many such sets.
Hence there is a constant $C_0$, which depends only on
$(A,c,m)$, such that every vertex has norm at most $C_0$ for
$\lambda\in\Lambda$, and $v(\cdot,\lambda)$ is Lipschitz on
$\mathcal K$ with the constant $C_0$.
Moreover, $|v(b,\lambda)|\leq2\bar g$ for
$\lambda\in\Lambda$, because every feasible $\omega$ is a
probability vector.
Then
\begin{equation}
\label{eq:appx-gen-tv-G}
\begin{split}
    |G_L(\lambda;P_1)-G_L(\lambda;P_2)|
    \leq{}&\int\big|v(b_0(x;P_1),\lambda)
    -v(b_0(x;P_2),\lambda)\big|\,d\mu_1(x)\\
    &+\Big|\int v(b_0(x;P_2),\lambda)\,d(\mu_1-\mu_2)(x)\Big|\\
    \leq{}&\Big\{\frac{9\,r_A\,C_0}{\varepsilon}+2\bar g\Big\}\,
    \Delta ,
\end{split}
\end{equation}
where the second inequality uses \eqref{eq:appx-gen-tv-b}
for each row.
Let $K_0$ denote the constant in braces.

Step 3: the smallest share.
The quantity \eqref{eq:general-delta} is the mean of
$\min\{m^\top\omega:\ A\omega=b_0(x),\ \omega\geq0\}$.
This is the function $v$ with $m$ in place of $c$ and
$\lambda=0$.
It takes values in $[0,1]$, and by the argument of Step 2 it
is Lipschitz on $\mathcal K$ with a constant $C_1$ that
depends only on $(A,m)$.
Steps 1 and 2 with $P$ in the role of $P_2$, which is
allowed because $e_z(X;P)\geq\varepsilon$, give
\begin{equation}
\label{eq:appx-gen-tv-share}
    |\underline M(P_1)-\underline M(P)|
    \leq K_0'\,\|P_1-P\|_{\mathrm{TV}},
    \qquad
    K_0'=\frac{9\,r_A\,C_1}{\varepsilon}+1 .
\end{equation}
Let $\eta=\underline M(P)/(2K_0')$.
Then $\underline M(P_1)\geq\underline M(P)/2$ whenever
$\|P_1-P\|_{\mathrm{TV}}\leq\eta$.

Step 4: the root.
Both $\beta_L(P_1)$ and $\beta_L(P_2)$ lie in $\Lambda$.
By \eqref{eq:q-slope} under $P_1$ and
$G_L(\beta_L(P_1);P_1)=0$,
\begin{equation}
\label{eq:appx-gen-tv-root}
    \underline M(P_1)\,|\beta_L(P_2)-\beta_L(P_1)|
    \leq|G_L(\beta_L(P_2);P_1)|
    =|G_L(\beta_L(P_2);P_1)-G_L(\beta_L(P_2);P_2)|
    \leq K_0\,\Delta ,
\end{equation}
where the equality uses $G_L(\beta_L(P_2);P_2)=0$.
With Step 3, this gives \eqref{eq:appx-gen-tv} with
$K=2K_0/\underline M(P)$.
\end{proof}

\begin{proof}[Proof of Theorem~\ref{thm:general-efficiency}]
We use Definition~\ref{def:appx-eif}.
Let $\mathcal P$ denote the set of distributions of
$W=(Y,D,Z,X)$ that satisfy the conditions of
Theorem~\ref{thm:general-dinkelbach} and part (i) of
Assumption~\ref{ass:general-regular} for some
$\varepsilon>0$, and let $P\in\mathcal P$ satisfy parts (ii)
and (iii).
Let $\mathcal K=\{A\omega:\ \omega\geq0,\ \sum_j\omega_j=1\}$.
For $b\in\mathcal K$, let
\begin{equation}
\label{eq:appx-gen-value}
    v(b,\lambda)
    =\min\{(c-\lambda m)^\top \omega:\ A\omega=b,\ \omega\geq0\}
    =\max_{\nu\in\mathcal T(\lambda)}\nu^\top b ,
\end{equation}
where the second equality is
\eqref{eq:general-dual-value}.
The set $\mathcal T(\lambda)$ is finite, so $v(\cdot,\lambda)$
is Lipschitz on $\mathcal K$ with a constant $C_\lambda$.
For $P'\in\mathcal P$, write $b_0(x;P')$ for the vector of
conditional probabilities under $P'$ and
$G_L(\lambda;P')=\E_{P'}[v(b_0(X;P'),\lambda)]$.
Write $\beta_0=\beta_L(P)$ and
$m^{e}(W)=m_L^{\mathrm{gen},e}(W,\beta_0,\nu^*,b_0,e)$.

Step 1: paths.
For $\delta>0$, let $\mathcal X_\delta$ be the set of $x$ at
which $b_0(x)=A\omega$ for some probability vector $\omega$ with all
entries at least $\delta$.
Consider the paths $dP_t=(1+t\,a)\,dP$ with
\begin{equation}
\label{eq:appx-gen-score}
    a(W)=a_1(Z,X)+a_2(W)\,\Ind\{X\in\mathcal X_\delta\},
\end{equation}
where $a_1$ and $a_2$ are bounded, $\E[a_1(Z,X)]=0$, and
$\E[a_2(W)\mid Z,X]=0$.
We show that $P_t\in\mathcal P$ for small $|t|$.
Let $|a|\leq\bar a$ and $|t|\leq1/(2\bar a)$.
The assignment probabilities under $P_t$ are at least
$\varepsilon/3$.
The entries of $b_0(x;P_t)$ are
\begin{equation}
\label{eq:appx-gen-bt}
    b_{0,z,v}(x;P_t)
    =\frac{\E[\Ind\{Z=z,\,(Y,D)=v\}\,
    \{1+t\,a(W)\}\mid X=x]}
    {\E[\Ind\{Z=z\}\,\{1+t\,a(W)\}\mid X=x]} .
\end{equation}
If $x\notin\mathcal X_\delta$, then $a$ is a function of
$(Z,X)$, the factor $1+t\,a_1(z,x)$ cancels, and
$b_0(x;P_t)=b_0(x)$.
If $x\in\mathcal X_\delta$, the difference
$d=b_0(x;P_t)-b_0(x)$, formed for the full system
\eqref{eq:discrete-record}, satisfies $|d|\leq C|t|$ for a
constant $C$ that depends only on $\varepsilon$ and
$\bar a$.
Its entries sum to zero over $v$ for each $z$, and they are
zero in every cell that has probability zero under $P$.
By part (iii) of Assumption~\ref{ass:general-regular}, $d$
is then orthogonal to every linear dependence among the rows
of the full system, so $d=\bar A\,u$ for the matrix
$\bar A$ of the full system and a vector $u$ with
$\sum_ju_j=0$ and $|u|\leq C|d|$.
For $\omega$ with entries at least $\delta$ and $A\omega=b_0(x)$, the
vector $\omega+u$ is a probability vector for $|t|$ small, and it
reproduces $b_0(x;P_t)$.
Hence $\mathcal C(x)$ is nonempty under $P_t$ for almost
every $x$.
The function
$b\mapsto\min\{m^\top \omega:\ A\omega=b,\ \omega\geq0\}$ is Lipschitz on
$\mathcal K$ by \eqref{eq:appx-gen-value} with $c=m$ and
$\lambda=0$, so the quantity \eqref{eq:general-delta} under
$P_t$ converges to $\underline M$ and is at least
$\underline M/2$ for small $|t|$.
Hence $P_t\in\mathcal P$.
By part (iii), $\Pr(X\in\mathcal X_\delta)\to1$ as
$\delta\downarrow0$, so the scores
\eqref{eq:appx-gen-score} are dense in the mean-zero
functions in $L_2(P)$.

Step 2: derivative of the moment at a fixed candidate price.
Let $g_t(\lambda)=G_L(\lambda;P_t)$ and
$\bar a(X)=\E[a(W)\mid X]$.
Then
\begin{equation}
\label{eq:appx-gen-gt}
    g_t(\lambda)
    =\E\big[\{1+t\,\bar a(X)\}\,
    v\big(b_0(X;P_t),\lambda\big)\big].
\end{equation}
By \eqref{eq:appx-gen-bt}, each entry of $b_0(x;P_t)$ is
differentiable in $t$ at zero with derivative
\begin{equation}
\label{eq:appx-gen-bdot}
    \dot b_{z,v}(x)
    =\E\Big[\frac{\Ind\{Z=z\}}{e_z(X)}\,
    \big\{\Ind\{(Y,D)=v\}-b_{0,z,v}(X)\big\}\,a(W)
    \ \Big|\ X=x\Big],
\end{equation}
and $|b_0(x;P_t)-b_0(x)-t\,\dot b(x)|\leq C\,t^2$.
By part (ii) of Assumption~\ref{ass:general-regular}, for
almost every $x$ the maximum in \eqref{eq:appx-gen-value}
at $(b_0(x),\beta_0)$ is attained at the single vertex
$\nu^*(x,\beta_0)$.
A maximum of finitely many linear functions with a unique
maximizer is differentiable at that point, with gradient
equal to the maximizer.
Hence
\begin{equation}
\label{eq:appx-gen-pointwise}
    \frac{v(b_0(x;P_t),\beta_0)-v(b_0(x),\beta_0)}{t}
    \to\nu^*(x,\beta_0)^\top\dot b(x),
\end{equation}
and the left-hand side is bounded by a constant because
$v(\cdot,\beta_0)$ is Lipschitz.
By dominated convergence,
\eqref{eq:appx-gen-gt}, and
$v(b_0(X),\beta_0)=\nu^*(X,\beta_0)^\top b_0(X)$,
\begin{equation}
\label{eq:appx-gen-D}
    \frac{d}{dt}\,g_t(\beta_0)\Big|_{t=0}
    =\E\big[\bar a(X)\,v(b_0(X),\beta_0)\big]
    +\E\big[\nu^*(X,\beta_0)^\top\dot b(X)\big]
    =\E[m^{e}(W)\,a(W)].
\end{equation}

Step 3: derivative of the root.
Let $\beta_t=\beta_L(P_t)$, the root of $g_t$.
By \eqref{eq:appx-gen-gt} and the Lipschitz property, $g_t$
converges to $g_0$ at every $\lambda$, and
$g_t(\beta_0)=O(|t|)$ by \eqref{eq:appx-gen-D}.
By \eqref{eq:q-slope} under $P_t$, the function $g_t$
decreases at a rate of at least $\underline M/2$, so
$|\beta_t-\beta_0|\leq C|t|$.
For each $x$, the function
$\lambda\mapsto v(b_0(x),\lambda)$ is concave, and its
one-sided derivatives at $\beta_0$ are the smallest and the
largest value of $-m^\top \omega$ over the minimizers $\omega$.
By part (ii) the minimizer is unique, so these functions are
differentiable at $\beta_0$ with derivative
$-m^\top \omega^*(x,\beta_0)$.
All conditional secant slopes belong to $[-1,0]$ because every share lies in $[0,1]$, so by dominated convergence $g_0$ is
differentiable at $\beta_0$ with
$g_0'(\beta_0)=-M_L$, and
$M_L\geq\underline M>0$.
The functions $g_t$ are concave and converge pointwise to
$g_0$.
For any $h>0$, both endpoints of the moving secant lie
within $h/2$ of $\beta_0$ eventually. By concavity its slope
is bounded above by the slope on $[\beta_0-h,\beta_0-h/2]$
and below by that on $[\beta_0+h/2,\beta_0+h]$.
First take $t_n\to0$ at fixed $h$, then $h\downarrow0$.
Both bounds tend to $-M_L$. Thus whenever
$\beta_{t_n}\ne\beta_0$,
\begin{equation}
\label{eq:appx-gen-secant}
    -g_{t_n}(\beta_0)
    =g_{t_n}(\beta_{t_n})-g_{t_n}(\beta_0)
    =\{-M_L+o(1)\}\,(\beta_{t_n}-\beta_0).
\end{equation}
If $\beta_{t_n}=\beta_0$, then $g_{t_n}(\beta_0)=0$.
Dividing by $t_n$ and using \eqref{eq:appx-gen-D} gives
\begin{equation}
\label{eq:appx-gen-derivative}
    \frac{d}{dt}\,\beta_L(P_t)\Big|_{t=0}
    =\frac{\E[m^{e}(W)\,a(W)]}{M_L}
    =\E[\varphi_L^{\mathrm{gen}}(W)\,a(W)].
\end{equation}
The function $\varphi_L^{\mathrm{gen}}$ is bounded, because
$\nu^*$ takes finitely many values and
$e_z(X)\geq\varepsilon$, and it has mean
$G_L(\beta_0)/M_L=0$.
It is therefore an influence function of $\beta_L$.

\paragraph{Extension to every differentiable path.}
Steps 1 to 3 establish \eqref{eq:appx-gen-derivative} for the
linear paths of Step 1.
We extend it to every path in the sense of
Definition~\ref{def:appx-eif}.
Let $t\mapsto P_t$ be a path in $\mathcal P$ through $P$ that
is differentiable in quadratic mean with score $a$, and let
$a_j$ be scores of the form \eqref{eq:appx-gen-score} with
$\|a-a_j\|_{P,2}\to0$ as $j\to\infty$, which exist by Step 1.
Let $P_{j,t}$ denote the linear path with score $a_j$.
For a function $f$ with $|f|\leq1$,
$\E_{P_{j,t}}[f(W)]=\E_P[f(W)]+t\,\E_P[f(W)\,a_j(W)]$.
By part 1 of Lemma~\ref{lem:appx-regular-paths}, whose proof
uses only differentiability in quadratic mean,
\begin{equation}
\label{eq:appx-gen-ext-tv}
    \|P_t-P_{j,t}\|_{\mathrm{TV}}
    \leq|t|\,\sup_{|f|\leq1}\big|\E_P[f(W)\{a(W)-a_j(W)\}]\big|
    +o(|t|)
    \leq|t|\,\|a-a_j\|_{P,2}+o(|t|),
\end{equation}
and $\|P_t-P\|_{\mathrm{TV}}\to0$ as $t\to0$.
For fixed $j$ and small $|t|$, the assignment probabilities
under $P_{j,t}$ are at least $\varepsilon/3$ by Step 1.
Lemma~\ref{lem:appx-gen-tv} with $P_1=P_t$ and
$P_2=P_{j,t}$ therefore gives
\begin{equation}
\label{eq:appx-gen-ext-root}
    |\beta_L(P_t)-\beta_L(P_{j,t})|
    \leq K\,|t|\,\|a-a_j\|_{P,2}+o(|t|).
\end{equation}
By the triangle inequality,
\begin{equation}
\label{eq:appx-gen-ext-triangle}
\begin{split}
    \Big|\frac{\beta_L(P_t)-\beta_0}{t}
    -\E_P[\varphi_L^{\mathrm{gen}}(W)\,a(W)]\Big|
    \leq{}&\frac{|\beta_L(P_t)-\beta_L(P_{j,t})|}{|t|}\\
    &+\Big|\frac{\beta_L(P_{j,t})-\beta_0}{t}
    -\E_P[\varphi_L^{\mathrm{gen}}(W)\,a_j(W)]\Big|\\
    &+\big|\E_P[\varphi_L^{\mathrm{gen}}(W)\,
    \{a_j(W)-a(W)\}]\big| .
\end{split}
\end{equation}
As $t\to0$ with $j$ fixed, the first term has limit superior
at most $K\,\|a-a_j\|_{P,2}$ by
\eqref{eq:appx-gen-ext-root}, the second converges to zero
by \eqref{eq:appx-gen-derivative}, and the third is at most
$\|\varphi_L^{\mathrm{gen}}\|_{P,2}\,\|a-a_j\|_{P,2}$.
Letting $j\to\infty$ shows that
\eqref{eq:appx-gen-derivative} holds for the path $P_t$.

If the assignment probabilities are known, a path in the
model leaves them unchanged.
For a bounded function $h$ of $x$,
$\E_{P_t}[\{\Ind\{Z=z\}-e_z(X)\}\,h(X)]=0$ for every $t$, and
part 1 of Lemma~\ref{lem:appx-regular-paths} gives
$\E_P[\{\Ind\{Z=z\}-e_z(X)\}\,h(X)\,a(W)]=0$.
Since $h$ is arbitrary, the score satisfies
$\E[a(W)\mid Z,X]=\E[a(W)\mid X]$.
Such a score is of the form $a_X(X)+a_2(W)$ with
$\E[a_2(W)\mid Z,X]=0$.
Truncating $a_X$ and centering it, and truncating $a_2$,
centering it given $(Z,X)$, and multiplying it by
$\Ind\{X\in\mathcal X_\delta\}$, gives scores of the form
\eqref{eq:appx-gen-score} with $a_1$ a function of $x$ alone
that converge to $a$ in $L_2(P)$ as the truncation level
increases and $\delta\downarrow0$.
The argument above then applies within the model with known
assignment probabilities.

Step 4: efficiency.
By step 1, the tangent set is dense in the mean-zero
functions in $L_2(P)$, so the influence function is unique
and $\varphi_L^{\mathrm{gen}}$ is efficient.
If the assignment probabilities are known, the scores
\eqref{eq:appx-gen-score} must satisfy
$\E[a(W)\mid Z,X]=\E[a(W)\mid X]$, and the closed linear
span of the tangent set is the set of mean-zero functions in
$L_2(P)$ with this property.
The residuals in \eqref{eq:general-efficient-moment} have
mean zero given $(Z,X)$, so
\begin{equation}
\label{eq:appx-gen-conditional}
    \E[m^{e}(W)\mid Z,X]
    =\nu^*(X,\beta_0)^\top b_0(X)
    =\E[m^{e}(W)\mid X],
\end{equation}
and $\varphi_L^{\mathrm{gen}}$ lies in this span.
It remains an influence function for the smaller tangent
set.
This proves part 1.

Step 5: part 2.
Subtracting \eqref{eq:general-efficient-moment} from
\eqref{eq:discrete-observed} at
$(\beta_0,\nu^*,b_0,e)$ gives
\begin{equation}
\label{eq:appx-gen-difference}
    m_L^{\mathrm{gen}}(W,\beta_0,\nu^*)-m^{e}(W)
    =\sum_{z\in\mathcal Z}
    \Big\{\frac{\Ind\{Z=z\}}{e_z(X)}-1\Big\}\,\kappa_z(X).
\end{equation}
The right-hand side is a function of $(Z,X)$ with mean zero
given $X$.
It is therefore uncorrelated with every score that
satisfies $\E[a(W)\mid Z,X]=\E[a(W)\mid X]$, so
$m_L^{\mathrm{gen}}(W,\beta_0,\nu^*)/M_L$ is an influence
function when the assignment probabilities are known.
By \eqref{eq:appx-gen-conditional}, the right-hand side of
\eqref{eq:appx-gen-difference} is also uncorrelated with
$m^{e}(W)$, and its variance is the expectation of the
conditional variance in \eqref{eq:general-variance-gap}.
\end{proof}

\subsubsection{Estimation with a finite outcome space}
\label{app:finite-est}

This subsection constructs an estimator of $\beta_L$ in the
finite-outcome model that attains the efficiency bound of
Theorem~\ref{thm:general-efficiency}.
The construction separates two sources of error: a change
of the optimal basis of the linear program as the candidate
price varies, and the error in the estimated cell
probabilities.

\paragraph{Bases and breakpoints.}
Let $r_A$ denote the number of rows of the reduced matrix
$A$, which has full row rank.
A \emph{basis} is a set $B$ of $r_A$ linearly independent
columns of $A$.
Let $A_B$ denote the square matrix of these columns, and let
$c_B$ and $m_B$ denote the corresponding entries of $c$ and
$m$.
For a basis $B$, a candidate price $\lambda$, and a vector
$b$, let
\begin{equation}
\label{eq:appx-basis-solutions}
    u_B(\lambda)=A_B^{-\top}(c_B-\lambda\,m_B),
    \qquad
    w_B(b)=A_B^{-1}b .
\end{equation}
The vector $u_B(\lambda)$ is the basic solution of the dual
program \eqref{eq:clp-dual}, and $w_B(b)$ collects the
entries of the basic solution of the primal program in the
columns of $B$; its other entries are zero.
A basis is \emph{dual feasible at} $\lambda$ if
$A^\top u_B(\lambda)\leq c-\lambda m$, and it is
\emph{primal feasible at} $b$ if $w_B(b)\geq0$.
Dual feasibility depends only on the known matrices and on
the candidate price.
Each of its inequalities is affine in $\lambda$, so the set
$\Lambda_B$ of prices at which $B$ is dual feasible is a
closed interval, which can be empty or unbounded.

Fix a compact interval $\Lambda$ whose interior contains
$[-\bar g,\bar g]$, and hence $\beta_L$.
Let $\mathcal B$ denote the finite set that consists of the
endpoints of $\Lambda$ and of the endpoints of the intervals
$\Lambda_B$ that lie in $\Lambda$.
A \emph{component} is a maximal open interval in
$\Lambda\setminus\mathcal B$.
Let
\begin{equation}
\label{eq:appx-basis-constants}
    C_0=\max_B\sup_{\lambda\in\Lambda}|u_B(\lambda)|,
    \qquad
    C_1=\max_B|A_B^{-\top}m_B| ,
\end{equation}
where the maxima are over the finitely many bases and
$|\cdot|$ is the Euclidean norm.

\begin{lemma}[Bases and components]
\label{lem:appx-bases}
Suppose the conditions of
Theorem~\ref{thm:general-dinkelbach} hold.
\begin{enumerate}
\item The constants $C_0$ and $C_1$ are finite, and
  $|u_B(\lambda)-u_B(\lambda')|\leq C_1|\lambda-\lambda'|$ for
  every basis $B$.
\item On each component, the set of dual feasible bases is
  the same at every price.
\item Let $\mathcal I_0$ be a component and let
  $b\in\mathcal K$.
  There is a basis that is dual feasible on $\mathcal I_0$
  and primal feasible at $b$.
  Let $B_{\mathcal I_0}(b)$ denote the first such basis in a
  fixed ordering of the bases.
  For every $\lambda$ in the closure of $\mathcal I_0$, the
  vector $u_{B_{\mathcal I_0}(b)}(\lambda)$ solves the dual
  program \eqref{eq:clp-dual} with right-hand side $b$, and
  \begin{equation}
  \label{eq:appx-basis-value}
      v(b,\lambda)=u_{B_{\mathcal I_0}(b)}(\lambda)^\top b .
  \end{equation}
  In particular, $v(b,\cdot)$ is affine on the closure of
  $\mathcal I_0$, and $v(\cdot,\lambda)$ is Lipschitz on
  $\mathcal K$ with the constant $C_0$ for every
  $\lambda\in\Lambda$.
  The map $b\mapsto B_{\mathcal I_0}(b)$ is Borel.
\end{enumerate}
\end{lemma}

\begin{proof}[Proof of Lemma~\ref{lem:appx-bases}]
Part 1.
There are finitely many bases, and $u_B(\lambda)$ is affine
in $\lambda$ with slope $-A_B^{-\top}m_B$.

Part 2.
A basis $B$ is dual feasible at $\lambda$ if and only if
$\lambda\in\Lambda_B$.
A component is an open interval that contains no endpoint of
the closed interval $\Lambda_B$, so it is contained in
$\Lambda_B$ or disjoint from it.

Part 3.
Fix $\lambda\in\mathcal I_0$.
The program
$\min\{(c-\lambda m)^\top\omega:\ A\omega=b,\ \omega\geq0\}$
is feasible because $b\in\mathcal K$, and it is bounded
because its feasible set is contained in the unit simplex.
The matrix $A$ has full row rank, so the program has an
optimal basis, that is, a basis that is primal feasible at
$b$ and dual feasible at $\lambda$.
By part 2, this basis is dual feasible on $\mathcal I_0$,
which proves the first claim.
Let $B$ be any basis that is dual feasible on
$\mathcal I_0$ and primal feasible at $b$, and let $\lambda$
belong to the closure of $\mathcal I_0$.
The interval $\Lambda_B$ is closed, so $B$ is dual feasible
at $\lambda$.
The basic primal solution is feasible and has the value
$(c_B-\lambda m_B)^\top A_B^{-1}b=u_B(\lambda)^\top b$.
The dual solution $u_B(\lambda)$ is feasible and has the
same value.
By weak duality, both are optimal, which gives
\eqref{eq:appx-basis-value}.
The right-hand side of \eqref{eq:appx-basis-value} is affine
in $\lambda$.
For the Lipschitz property, \eqref{eq:general-dual-value}
writes $v(\cdot,\lambda)$ as a maximum of linear functions
$\nu^\top b$ over dual vertices $\nu$, and every dual vertex
is of the form $u_B(\lambda)$, so $|\nu|\leq C_0$.
Finally, for each basis $B$, the set of $b$ at which $B$ is
primal feasible is defined by finitely many linear
inequalities, so $\{b:\ B_{\mathcal I_0}(b)=B\}$ is Borel.
\end{proof}

\paragraph{The estimator.}
Let $I_1,\ldots,I_V$ be folds of the sample.
For each fold $I_v$, let $\widehat b_v(x)$ and
$\widehat e_{z,v}(x)$ denote estimates of $b_0(x)$ and
$e_z(x)$ computed from the observations outside $I_v$.
The estimator has four steps.
\begin{enumerate}
\item \emph{Preliminary root.}
  Let
  \begin{equation}
  \label{eq:appx-plugin-crossfit}
      \widehat G_L^{\mathrm{pl}}(\lambda)
      =\frac1n\sum_{v=1}^V\sum_{i\in I_v}
      v\big(\widehat b_v(X_i),\lambda\big)
  \end{equation}
  denote the plug-in criterion \eqref{eq:general-plugin-G}
  with the cross-fitted probabilities, and let
  $\widetilde\lambda\in\Lambda$ satisfy
  $|\widehat G_L^{\mathrm{pl}}(\widetilde\lambda)|
  \leq\inf_{\lambda\in\Lambda}
  |\widehat G_L^{\mathrm{pl}}(\lambda)|+1/n$.
\item \emph{Component.}
  Let $\widehat{\mathcal I}$ denote the component that
  contains $\widetilde\lambda$.
  If $\widetilde\lambda\in\mathcal B$, take the component
  to its left, or to its right if there is none.
\item \emph{Affine criterion.}
  For $i\in I_v$ and $\lambda$ in the closure of
  $\widehat{\mathcal I}$, let
  $\widehat\nu_i(\lambda)
  =u_{B_{\widehat{\mathcal I}}(\widehat b_v(X_i))}(\lambda)$,
  let $\widehat m_i(\lambda)$ denote the moment
  \eqref{eq:general-efficient-moment} evaluated at $W_i$,
  $\widehat\nu_i(\lambda)$, $\widehat b_v$, and
  $\widehat e_v$, and let
  $\widehat H(\lambda)=n^{-1}\sum_{i=1}^n\widehat m_i(\lambda)$.
  The functions $\widehat m_i$ and $\widehat H$ are affine in
  $\lambda$, and we extend them to all prices as affine
  functions.
\item \emph{Root.}
  For any two prices $l<u$, let
  \begin{equation}
  \label{eq:appx-affine-root}
      \widehat J=\frac{\widehat H(l)-\widehat H(u)}{u-l},
      \qquad
      \widehat\beta^{e}=l+\frac{\widehat H(l)}{\widehat J},
      \qquad
      \widehat V=\frac{1}{n\,\widehat J^{2}}
      \sum_{i=1}^n\widehat m_i(\widehat\beta^{e})^2 .
  \end{equation}
  If $\widehat J\leq0$, set
  $\widehat\beta^{e}=\widetilde\lambda$ and $\widehat V=0$.
\end{enumerate}
Because $\widehat H$ is affine, $\widehat J$ is minus its
slope and $\widehat\beta^{e}$ is its root, and neither
depends on the choice of $l$ and $u$.
The data enter the choice of the interval only through the
selected component.

For a covariate value $x$, let $D(x)$ denote the difference
between the largest and the second largest value of
$\nu^\top b_0(x)$ over the dual vertices
$\nu\in\mathcal T(\beta_L)$, with ties counted separately,
so that $D(x)=0$ if two distinct vertices attain the
maximum, and with $D(x)=+\infty$ if there is only one vertex.

\begin{assumption}[Interior price]
\label{ass:appx-interior}
The bound $\beta_L$ does not belong to $\mathcal B$.
\end{assumption}

\begin{assumption}[Margin]
\label{ass:appx-margin}
There are constants $C_D$, $s_0$, and $\alpha>0$ such that
\begin{equation}
\label{eq:appx-affine-margin}
    \Pr\{D(X)\leq s\}\leq C_D\,s^{\alpha},
    \qquad 0<s\leq s_0 .
\end{equation}
\end{assumption}

\begin{assumption}[Sampling and first stage]
\label{ass:appx-affine-first-stage}
\leavevmode
\begin{enumerate}[label=(\roman*)]
\item The observations $W_1,\ldots,W_n$ are i.i.d.\ draws
  from $P$.
  The folds $I_1,\ldots,I_V$ are chosen independently of the
  data, $V$ is fixed, and $n_v/n\geq c_V$ for a constant
  $c_V>0$, where $n_v$ is the number of observations in
  $I_v$.
\item For each fold, $\widehat b_v$ and $\widehat e_v$ are
  measurable functions of the observations outside $I_v$ and
  of auxiliary randomness independent of the data, with
  $\widehat b_v(x)\in\mathcal K$ and
  $\widehat e_{z,v}(x)\geq\varepsilon/2$ for every $x$ and
  $z$.
\item Let
  \begin{equation}
  \label{eq:appx-affine-errors}
      R_v=\operatorname*{ess\,sup}_{x}
      |\widehat b_v(x)-b_0(x)|,
      \qquad
      Q_v=\Big\{\E\Big[\sum_{z\in\mathcal Z}
      \{\widehat e_{z,v}(X)-e_z(X)\}^2\Big]\Big\}^{1/2},
  \end{equation}
  where the essential supremum and the expectation are over
  a draw of $X$ from $P$ that is independent of the sample,
  with the fitted functions held fixed.
  There are deterministic sequences $r_n\to0$ and $q_n\to0$
  with $\max_vR_v=O_p(r_n)$, $\max_vQ_v=O_p(q_n)$, and
  $\sqrt n\,(r_n^{1+\alpha}+r_nq_n)\to0$.
\end{enumerate}
\end{assumption}

Assumption~\ref{ass:appx-interior} excludes a change in the
list of dual feasible bases exactly at the bound.
Under it, $\beta_L$ lies in a component, which we denote by
$\mathcal I_0$, and $d_0=\operatorname{dist}(\beta_L,\mathcal B)$
is positive.
Assumption~\ref{ass:appx-margin} controls the mass of
covariate values at which the maximizing dual vertex is
nearly tied.
It implies that the maximizing vertex is unique for almost
every $x$.

The next lemma collects the properties of the fitted moment
for fixed first-stage functions.
Let $\widetilde b$ be a Borel function with values in
$\mathcal K$, and let $\widetilde e_z$, $z\in\mathcal Z$, be
Borel functions with values in $[\varepsilon/2,1]$.
Let $R$ and $Q$ denote the errors
\eqref{eq:appx-affine-errors} of these functions.
For $\lambda$ in the closure of $\mathcal I_0$, let
\begin{equation}
\label{eq:appx-affine-vertices}
    \widetilde\nu(x,\lambda)
    =u_{B_{\mathcal I_0}(\widetilde b(x))}(\lambda),
    \qquad
    \nu^{0}(x,\lambda)
    =u_{B_{\mathcal I_0}(b_0(x))}(\lambda),
\end{equation}
and let $\widetilde m(W,\lambda)$ and $m^{0}(W,\lambda)$
denote the moment \eqref{eq:general-efficient-moment} at
$(\widetilde\nu,\widetilde b,\widetilde e)$ and at
$(\nu^{0},b_0,e)$.
Let
\begin{equation}
\label{eq:appx-affine-constants}
\begin{split}
    K_1&=C_0\sqrt{r_A}\,\Big(1+\frac2\varepsilon\Big),
    \qquad
    K_2=C_1\sqrt{r_A}\,\Big(1+\frac2\varepsilon\Big),\\
    K_3&=\frac{2C_0}{\varepsilon},
    \qquad
    K_4=2C_0^2\max\Big\{\Big(1+\frac1\varepsilon\Big)^2,
    \frac{4r_A}{\varepsilon^4}\Big\}.
\end{split}
\end{equation}

\begin{lemma}[Fitted moment with fixed first-stage functions]
\label{lem:appx-fitted-moment}
Suppose the conditions of
Theorem~\ref{thm:general-efficiency} and
Assumption~\ref{ass:appx-interior} hold.
\begin{enumerate}
\item For every $\lambda$ in the closure of $\mathcal I_0$,
  $|\widetilde m(W,\lambda)|\leq K_1$ and
  $|m^{0}(W,\lambda)|\leq K_1$.
  Both functions are affine in $\lambda$ with slopes bounded
  by $K_2$ in absolute value.
\item For every $\lambda$ in the closure of $\mathcal I_0$,
  $\E[m^{0}(W,\lambda)]=G_L(\lambda)$ and
  \begin{equation}
  \label{eq:appx-affine-bias}
      \big|\E[\widetilde m(W,\lambda)]-G_L(\lambda)\big|
      \leq 2C_0\,R+K_3\,R\,Q .
  \end{equation}
\item Suppose Assumption~\ref{ass:appx-margin} holds and
  $2C_0R\leq s_0$.
  Then
  \begin{equation}
  \label{eq:appx-affine-vertex-change}
      \Pr\big\{\widetilde\nu(X,\beta_L)\neq\nu^{0}(X,\beta_L)\big\}
      \leq C_D\,(2C_0R)^{\alpha},
  \end{equation}
  \begin{equation}
  \label{eq:appx-affine-bias-root}
      \big|\E[\widetilde m(W,\beta_L)]\big|
      \leq C_D\,(2C_0R)^{1+\alpha}+K_3\,R\,Q ,
  \end{equation}
  and
  \begin{equation}
  \label{eq:appx-affine-L2}
      \E\big[\{\widetilde m(W,\beta_L)-m^{0}(W,\beta_L)\}^2\big]
      \leq K_4\,(R^2+Q^2)+4K_1^2\,C_D\,(2C_0R)^{\alpha}.
  \end{equation}
\end{enumerate}
\end{lemma}

\begin{proof}[Proof of Lemma~\ref{lem:appx-fitted-moment}]
Fix $\lambda$ in the closure of $\mathcal I_0$ and suppress
it.
Vectors in $\mathcal K$ have entries in $[0,1]$, so their
Euclidean norm is at most $\sqrt{r_A}$.

Part 1.
The first term of \eqref{eq:general-efficient-moment} is
bounded by $|\widetilde\nu|\,|\widetilde b|\leq C_0\sqrt{r_A}$.
In the second term, each residual is bounded by one, each
weight $\Ind\{Z=z\}/\widetilde e_z(X)$ by $2/\varepsilon$,
and $\sum_{(z,v)}|\widetilde\nu_{z,v}|\leq\sqrt{r_A}\,C_0$.
This gives the bound $K_1$.
The moment is linear in $\widetilde\nu$, and
$\widetilde\nu(x,\lambda)$ is affine in $\lambda$ with a
slope of norm at most $C_1$ by part 1 of
Lemma~\ref{lem:appx-bases}, which gives the bound $K_2$.
The same argument applies to $m^{0}$, with $e_z\geq\varepsilon$.

Part 2.
The residuals in $m^{0}$ have mean zero given $(Z,X)$, so
$\E[m^{0}(W)\mid X]=\nu^{0}(X)^\top b_0(X)=v(b_0(X),\lambda)$
by \eqref{eq:appx-basis-value}, and
$\E[m^{0}(W)]=G_L(\lambda)$.
For the fitted moment,
$\E[\Ind\{Z=z\}\{\Ind\{(Y,D)=v\}-\widetilde b_{z,v}(X)\}
\mid X]=e_z(X)\{b_{0,z,v}(X)-\widetilde b_{z,v}(X)\}$.
The normalization entries of $\widetilde b$ and $b_0$ are
both equal to one.
Hence
\begin{equation}
\label{eq:appx-affine-conditional-mean}
\begin{split}
    \E[\widetilde m(W)\mid X]
    ={}&\widetilde\nu(X)^\top b_0(X)\\
    &+\sum_{(z,v)}\widetilde\nu_{z,v}(X)\,
    \Big\{\frac{e_z(X)}{\widetilde e_z(X)}-1\Big\}\,
    \big\{b_{0,z,v}(X)-\widetilde b_{z,v}(X)\big\}.
\end{split}
\end{equation}
By part 3 of Lemma~\ref{lem:appx-bases}, $\widetilde\nu(x)$
is a maximizing vertex of the dual program with right-hand
side $\widetilde b(x)$, and $\nu^{0}(x)$ is one with
right-hand side $b_0(x)$.
By \eqref{eq:general-moment-bias} and the Cauchy--Schwarz
inequality,
\begin{equation}
\label{eq:appx-affine-loss}
    0\leq\nu^{0}(x)^\top b_0(x)-\widetilde\nu(x)^\top b_0(x)
    \leq|\nu^{0}(x)-\widetilde\nu(x)|\,
    |b_0(x)-\widetilde b(x)|
    \leq2C_0\,R .
\end{equation}
Since $|e_z/\widetilde e_z-1|\leq(2/\varepsilon)\,
|\widetilde e_z-e_z|$, the second term of
\eqref{eq:appx-affine-conditional-mean} is bounded in
absolute value by
$(2/\varepsilon)\,C_0\,R\,
\{\sum_z(\widetilde e_z(X)-e_z(X))^2\}^{1/2}$, whose mean is
at most $K_3\,R\,Q$.
Taking expectations in
\eqref{eq:appx-affine-conditional-mean} gives
\eqref{eq:appx-affine-bias}.

Part 3.
Let $\lambda=\beta_L$.
Both $\widetilde\nu(x)$ and $\nu^{0}(x)$ are vertices of the
dual feasible set, and $\nu^{0}(x)$ attains the largest
value of $\nu^\top b_0(x)$.
If $\widetilde\nu(x)\neq\nu^{0}(x)$, the loss in
\eqref{eq:appx-affine-loss} is therefore at least $D(x)$, so
$D(x)\leq2C_0R$.
Assumption~\ref{ass:appx-margin} gives
\eqref{eq:appx-affine-vertex-change}.
The loss is zero if the two vertices coincide and at most
$2C_0R$ otherwise, so its mean is at most
$C_D(2C_0R)^{1+\alpha}$.
With $G_L(\beta_L)=0$ and the bound on the second term of
\eqref{eq:appx-affine-conditional-mean}, this gives
\eqref{eq:appx-affine-bias-root}.
On the event $\{\widetilde\nu(X)=\nu^{0}(X)\}$,
\begin{equation}
\label{eq:appx-affine-difference}
\begin{split}
    \widetilde m(W)-m^{0}(W)
    ={}&\nu^{0}(X)^\top\{\widetilde b(X)-b_0(X)\}\\
    &+\sum_{(z,v)}\nu^{0}_{z,v}(X)\,\Ind\{Z=z\}\,
    \rho_{z,v}(W),\\
    \rho_{z,v}(W)
    ={}&\frac{\Ind\{(Y,D)=v\}-\widetilde b_{z,v}(X)}
    {\widetilde e_z(X)}
    -\frac{\Ind\{(Y,D)=v\}-b_{0,z,v}(X)}{e_z(X)} .
\end{split}
\end{equation}
The term $\rho_{z,v}(W)$ equals
$\{\Ind\{(Y,D)=v\}-\widetilde b_{z,v}\}
\{1/\widetilde e_z-1/e_z\}
+\{b_{0,z,v}-\widetilde b_{z,v}\}/e_z$, which is bounded in
absolute value by
$(2/\varepsilon^2)\,|\widetilde e_z-e_z|
+|b_{0,z,v}-\widetilde b_{z,v}|/\varepsilon$.
Hence, on this event,
\begin{equation}
\label{eq:appx-affine-difference-bound}
    |\widetilde m(W)-m^{0}(W)|
    \leq C_0\Big(1+\frac1\varepsilon\Big)R
    +\frac{2\sqrt{r_A}\,C_0}{\varepsilon^2}\,
    \Big\{\sum_z\big(\widetilde e_z(X)-e_z(X)\big)^2\Big\}^{1/2}.
\end{equation}
On the complementary event, the difference is at most
$2K_1$ by part 1.
Squaring, taking expectations, and using
\eqref{eq:appx-affine-vertex-change} gives
\eqref{eq:appx-affine-L2}.
\end{proof}

The next lemma shows that the preliminary root selects the
component of $\beta_L$.
Let $P_n$ denote the empirical measure of the sample, and let
\begin{equation}
\label{eq:appx-affine-Sn}
    S_n=\sup_{\lambda\in\Lambda}
    \big|(P_n-P)\,v(b_0(\cdot),\lambda)\big| .
\end{equation}
Let $K_v=\bar g+\sup_{\lambda\in\Lambda}|\lambda|$ and let
$|\Lambda|$ denote the length of $\Lambda$.

\begin{lemma}[Selection of the component]
\label{lem:appx-component}
Suppose the conditions of
Theorem~\ref{thm:general-dinkelbach},
Assumption~\ref{ass:appx-interior}, and parts (i) and (ii) of
Assumption~\ref{ass:appx-affine-first-stage} hold.
\begin{enumerate}
\item Almost surely,
  \begin{equation}
  \label{eq:appx-prelim-root}
      |\widetilde\lambda-\beta_L|
      \leq\frac{2}{\underline M}\,
      \Big\{C_0\max_vR_v+S_n\Big\}+\frac{1}{n\,\underline M}.
  \end{equation}
\item For every $\tau>0$,
  \begin{equation}
  \label{eq:appx-Sn-bound}
      \Pr\{S_n>3\tau\}
      \leq\Big(\frac{|\Lambda|}{\tau}+1\Big)\,
      \frac{K_v^2}{n\,\tau^2}.
  \end{equation}
\item If the right-hand side of \eqref{eq:appx-prelim-root}
  is smaller than $d_0$, then
  $\widehat{\mathcal I}=\mathcal I_0$.
  Consequently,
  \begin{equation}
  \label{eq:appx-component-prob}
      \Pr\{\widehat{\mathcal I}\neq\mathcal I_0\}
      \leq\Pr\Big\{\max_vR_v>\frac{\underline M\,d_0}{8C_0}\Big\}
      +\Pr\Big\{S_n>\frac{\underline M\,d_0}{8}\Big\}
      +\Ind\Big\{\frac{1}{n\,\underline M}\geq\frac{d_0}{2}\Big\}.
  \end{equation}
\end{enumerate}
\end{lemma}

\begin{proof}[Proof of Lemma~\ref{lem:appx-component}]
Part 1.
An observation $X_i$ with $i\in I_v$ is independent of
$\widehat b_v$, so
$|\widehat b_v(X_i)-b_0(X_i)|\leq R_v$ almost surely.
By part 3 of Lemma~\ref{lem:appx-bases}, for every
$\lambda\in\Lambda$,
\begin{equation}
\label{eq:appx-plugin-error}
    \big|\widehat G_L^{\mathrm{pl}}(\lambda)-G_L(\lambda)\big|
    \leq C_0\max_vR_v
    +\big|(P_n-P)\,v(b_0(\cdot),\lambda)\big|
    \leq C_0\max_vR_v+S_n .
\end{equation}
Let $\Delta$ denote the right-hand side.
By the definition of $\widetilde\lambda$ and
$G_L(\beta_L)=0$,
\begin{equation}
\label{eq:appx-prelim-chain}
    |G_L(\widetilde\lambda)|
    \leq|\widehat G_L^{\mathrm{pl}}(\widetilde\lambda)|+\Delta
    \leq|\widehat G_L^{\mathrm{pl}}(\beta_L)|+\frac1n+\Delta
    \leq2\Delta+\frac1n .
\end{equation}
By \eqref{eq:q-slope},
$|G_L(\lambda)|\geq\underline M\,|\lambda-\beta_L|$, which
gives \eqref{eq:appx-prelim-root}.

Part 2.
By \eqref{eq:appx-general-pointwise-slope}, the function
$\lambda\mapsto v(b_0(x),\lambda)$ is Lipschitz with constant
one, and it is bounded by $K_v$ on $\Lambda$ by
\eqref{eq:appx-general-envelope}.
Let $\lambda_1,\ldots,\lambda_N$ be points of $\Lambda$ such
that every point of $\Lambda$ is within $\tau$ of one of
them, with $N\leq|\Lambda|/\tau+1$.
Then
$S_n\leq\max_k|(P_n-P)\,v(b_0(\cdot),\lambda_k)|+2\tau$.
By Chebyshev's inequality and the union bound, the maximum
exceeds $\tau$ with probability at most
$N\,K_v^2/(n\tau^2)$.

Part 3.
If the right-hand side of \eqref{eq:appx-prelim-root} is
smaller than $d_0$, then $\widetilde\lambda$ is closer to
$\beta_L$ than every point of $\mathcal B$.
It therefore lies in $\mathcal I_0$ and not in $\mathcal B$,
and $\widehat{\mathcal I}=\mathcal I_0$.
If $C_0\max_vR_v\leq\underline M\,d_0/8$,
$S_n\leq\underline M\,d_0/8$, and
$1/(n\underline M)<d_0/2$, the right-hand side is smaller
than $d_0$, which gives \eqref{eq:appx-component-prob}.
\end{proof}

\begin{theorem}[Cross-fitted affine root]
\label{thm:affine-root}
Suppose the conditions of
Theorem~\ref{thm:general-efficiency} and
Assumptions~\ref{ass:appx-interior},
\ref{ass:appx-margin},
and~\ref{ass:appx-affine-first-stage} hold.
Then:
\begin{enumerate}
\item $\Pr\{\widehat{\mathcal I}=\mathcal I_0\}\to1$.
\item $\widehat J\to_pM_L$.
\item With $\varphi_L^{\mathrm{gen}}$ in
  \eqref{eq:general-eif},
  \begin{equation}
  \label{eq:appx-affine-expansion}
      \sqrt n\,(\widehat\beta^{e}-\beta_L)
      =\frac{1}{\sqrt n}\sum_{i=1}^n
      \varphi_L^{\mathrm{gen}}(W_i)+o_p(1)
      \rightsquigarrow
      N\big(0,\E[\varphi_L^{\mathrm{gen}}(W)^2]\big).
  \end{equation}
\item $\widehat V\to_p\E[\varphi_L^{\mathrm{gen}}(W)^2]$.
\end{enumerate}
\end{theorem}

\begin{proof}[Proof of Theorem~\ref{thm:affine-root}]
Let $P_{n,v}$ denote the empirical measure of the
observations in $I_v$, and let $\mathcal T_v$ denote the
observations outside $I_v$ together with the auxiliary
randomness and the folds.
Conditional on $\mathcal T_v$, the functions $\widehat b_v$
and $\widehat e_v$ are fixed, and the observations in $I_v$
are i.i.d.\ draws from $P$.

Step 1: the component.
By part (iii) of
Assumption~\ref{ass:appx-affine-first-stage},
$\max_vR_v\to_p0$.
By \eqref{eq:appx-Sn-bound}, $S_n\to_p0$.
The three terms on the right-hand side of
\eqref{eq:appx-component-prob} therefore converge to zero,
which proves part 1.
Let $l=\beta_L-d_0/2$ and $u=\beta_L+d_0/2$, which lie in
$\mathcal I_0$.
Let $\widehat m_v(W,\lambda)$ denote the moment
$\widetilde m(W,\lambda)$ of
Lemma~\ref{lem:appx-fitted-moment} with
$\widetilde b=\widehat b_v$ and
$\widetilde e=\widehat e_v$.
On the event $\{\widehat{\mathcal I}=\mathcal I_0\}$,
$\widehat m_i(\lambda)=\widehat m_v(W_i,\lambda)$ for
$i\in I_v$, and the statistics
\eqref{eq:appx-affine-root} do not depend on the choice of
the two prices.
Since this event has probability tending to one, it suffices
to prove parts 2 to 4 for the statistics computed with
$\mathcal I_0$, $l$, and $u$.
We keep the notation $\widehat H$, $\widehat J$,
$\widehat\beta^{e}$, and $\widehat V$ for them.

Step 2: the criterion at the bound.
Since $P\,m^{0}(\cdot,\beta_L)=G_L(\beta_L)=0$ by part 2 of
Lemma~\ref{lem:appx-fitted-moment},
\begin{equation}
\label{eq:appx-affine-decomposition}
\begin{split}
    \widehat H(\beta_L)-P_n\,m^{0}(\cdot,\beta_L)
    =\sum_{v=1}^V\frac{n_v}{n}\Big\{
    &(P_{n,v}-P)\,
    \{\widehat m_v(\cdot,\beta_L)-m^{0}(\cdot,\beta_L)\}\\
    &+P\,\widehat m_v(\cdot,\beta_L)\Big\}.
\end{split}
\end{equation}
Conditional on $\mathcal T_v$, the first term in braces has
mean zero and variance at most
$n_v^{-1}P\{\widehat m_v(\cdot,\beta_L)
-m^{0}(\cdot,\beta_L)\}^2$.
On the event $\{2C_0R_v\leq s_0\}$, whose probability tends
to one, \eqref{eq:appx-affine-L2} bounds this second moment
by
$\xi_{n,v}=K_4(R_v^2+Q_v^2)+4K_1^2C_D(2C_0R_v)^{\alpha}$,
and $\xi_{n,v}\to_p0$.
By Chebyshev's inequality, for every $\tau>0$,
\begin{equation}
\label{eq:appx-affine-chebyshev}
    \Pr\Big\{\sqrt n\,\big|(P_{n,v}-P)\,
    \{\widehat m_v(\cdot,\beta_L)-m^{0}(\cdot,\beta_L)\}\big|
    >\tau\ \Big|\ \mathcal T_v\Big\}
    \leq\min\Big\{1,\frac{\xi_{n,v}}{c_V\,\tau^2}\Big\}
\end{equation}
on that event.
The right-hand side is bounded by one and converges to zero
in probability, so its mean converges to zero, and the first
term in braces is $o_p(n^{-1/2})$.
By \eqref{eq:appx-affine-bias-root}, on the same event,
\begin{equation}
\label{eq:appx-affine-bias-rate}
    \big|P\,\widehat m_v(\cdot,\beta_L)\big|
    \leq C_D\,(2C_0R_v)^{1+\alpha}+K_3\,R_v\,Q_v
    =O_p\big(r_n^{1+\alpha}+r_nq_n\big)=o_p(n^{-1/2}).
\end{equation}
Since $V$ is fixed,
\begin{equation}
\label{eq:appx-affine-criterion}
    \widehat H(\beta_L)
    =\frac1n\sum_{i=1}^nm^{0}(W_i,\beta_L)+o_p(n^{-1/2}).
\end{equation}

Step 3: the slope.
Let $\lambda\in\{l,u\}$.
As in \eqref{eq:appx-affine-decomposition},
\begin{equation}
\label{eq:appx-affine-endpoint}
    \widehat H(\lambda)-G_L(\lambda)
    =\sum_{v=1}^V\frac{n_v}{n}\Big\{
    (P_{n,v}-P)\,\widehat m_v(\cdot,\lambda)
    +P\,\widehat m_v(\cdot,\lambda)-G_L(\lambda)\Big\}.
\end{equation}
Conditional on $\mathcal T_v$, the first term has mean zero
and variance at most $K_1^2/n_v$ by part 1 of
Lemma~\ref{lem:appx-fitted-moment}, and the second is at
most $2C_0R_v+K_3R_vQ_v$ in absolute value by
\eqref{eq:appx-affine-bias}.
Both are $o_p(1)$, so
$\widehat H(\lambda)\to_pG_L(\lambda)$ and
\begin{equation}
\label{eq:appx-affine-slope}
    \widehat J\to_p\frac{G_L(l)-G_L(u)}{u-l}.
\end{equation}
By part 3 of Lemma~\ref{lem:appx-bases},
$G_L(\lambda)=\E[v(b_0(X),\lambda)]$ is affine on $[l,u]$.
It is therefore differentiable at $\beta_L$, and by
Proposition~\ref{prop:general-derivative} its slope is
$-M_L$.
The right-hand side of \eqref{eq:appx-affine-slope} is
$M_L$, which is at least $\underline M>0$.
This proves part 2.

Step 4: the root.
The function $\widehat H$ is affine with slope
$-\widehat J$, so
$\widehat H(l)=\widehat H(\beta_L)+\widehat J\,(\beta_L-l)$.
On the event $\{\widehat J>0\}$, whose probability tends to
one,
\begin{equation}
\label{eq:appx-affine-identity}
    \widehat\beta^{e}-\beta_L
    =l-\beta_L+\frac{\widehat H(l)}{\widehat J}
    =\frac{\widehat H(\beta_L)}{\widehat J}.
\end{equation}
By Assumption~\ref{ass:appx-margin}, $D(X)>0$ almost surely,
so the maximizing dual vertex at $\beta_L$ is unique,
$\nu^{0}(X,\beta_L)=\nu^*(X,\beta_L)$ almost surely, and
$m^{0}(W,\beta_L)=M_L\,\varphi_L^{\mathrm{gen}}(W)$.
This function is bounded and has mean zero, so
$n^{-1/2}\sum_im^{0}(W_i,\beta_L)=O_p(1)$.
Combining \eqref{eq:appx-affine-criterion},
\eqref{eq:appx-affine-identity}, and part 2 gives the
expansion in \eqref{eq:appx-affine-expansion}, and the
central limit theorem gives the normal limit.

Step 5: the variance.
By part 1 of Lemma~\ref{lem:appx-fitted-moment},
$|\widehat m_i(\widehat\beta^{e})-\widehat m_i(\beta_L)|
\leq K_2\,|\widehat\beta^{e}-\beta_L|=o_p(1)$, uniformly in
$i$.
Conditional on $\mathcal T_v$, the mean of
$P_{n,v}\{\widehat m_v(\cdot,\beta_L)
-m^{0}(\cdot,\beta_L)\}^2$ is at most $\xi_{n,v}$ on the event
of Step 2, so by Markov's inequality and the argument that
follows \eqref{eq:appx-affine-chebyshev},
\begin{equation}
\label{eq:appx-affine-variance-step}
    \frac1n\sum_{i=1}^n
    \big\{\widehat m_i(\beta_L)-m^{0}(W_i,\beta_L)\big\}^2
    =o_p(1).
\end{equation}
All the moments are bounded by $K_1$.
By the Cauchy--Schwarz inequality and the law of large
numbers,
$n^{-1}\sum_i\widehat m_i(\widehat\beta^{e})^2
\to_p\E[m^{0}(W,\beta_L)^2]
=M_L^2\,\E[\varphi_L^{\mathrm{gen}}(W)^2]$.
Dividing by $\widehat J^2$ and using part 2 proves part 4.
\end{proof}

When $X$ has a fixed finite support, uniqueness of the
maximizing vertex gives a positive minimum of $D(x)$ over
the support, and Assumption~\ref{ass:appx-margin} holds for
every $\alpha$.
Projected empirical frequencies and clipped empirical
assignment probabilities then have errors of order
$n^{-1/2}$.
Assumption~\ref{ass:appx-interior} still has to be checked.
The theorem concerns the root of the affine criterion.
It gives no limit distribution for a sign search over the
criterion \eqref{eq:general-moment-G}, which can be
discontinuous.

\section{Additional results}
\label{app:additional}

This appendix contains the implementation of the first
stage, the proofs of the results of
Sections~\ref{sec:lee-inference}
and~\ref{sec:nuisance-functions} that involve an estimated
propensity score or efficiency, and two additional results.

\subsection{Implementation on a grid of outcomes}
\label{app:ate-grid}

This subsection describes fitted outcome distributions that
satisfy part (i) of Assumption~\ref{ass:ate-first-stage} and
for which the balancing equation is solved exactly.

Let $y_j=\underline y+jh_n$ for $j=0,\ldots,J_n$, with
$h_n=(\overline y-\underline y)/J_n$.
For each interior grid point, let $\bar F^d(y_j,x)$ denote the
prediction from a regression of $\Ind\{Y\leq y_j\}$ on $X$
among selected individuals in arm $d$.
Separate regressions need not be monotone in $j$.
We replace them by the values $z^d_0(x),\ldots,z^d_{J_n}(x)$
that minimize $\max_{0<j<J_n}|z_j-\bar F^d(y_j,x)|$ subject to
\begin{equation}
\label{eq:appx-grid-shape}
    z_0=0,
    \qquad
    z_{J_n}=1,
    \qquad
    \underline f\,h_n\leq z_j-z_{j-1}\leq\overline f\,h_n
    \ \text{ for }j=1,\ldots,J_n .
\end{equation}
This is a linear program.
The fitted distribution function interpolates linearly between
grid points,
\begin{equation}
\label{eq:appx-grid-cdf}
    \widehat F^d(y,x)
    =z^d_{j-1}(x)
    +\{z^d_j(x)-z^d_{j-1}(x)\}\,\frac{y-y_{j-1}}{h_n},
    \qquad y_{j-1}\leq y\leq y_j .
\end{equation}
It has a density between $\underline f$ and $\overline f$ on
$\mathcal Y$.
Its quantile function is piecewise linear with kinks at the
values $z^d_j(x)$.
The true values $F^d(y_j,x)$ satisfy
\eqref{eq:appx-grid-shape}, so the fitted values are at least
as close to the predictions as the true values are, and by the
triangle inequality they are within twice the largest
prediction error of the true values.
Between grid points, $\widehat F^d$ and $F^d$ each differ from
the linear interpolation of their grid values by at most zero
and $\overline f h_n$.
Hence
\begin{equation}
\label{eq:appx-grid-error}
    \sup_y|\widehat F^d(y,x)-F^d(y,x)|
    \leq2\max_{0<j<J_n}|\bar F^d(y_j,x)-F^d(y_j,x)|
    +\overline f\,h_n .
\end{equation}
The rate $\rho_n$ is therefore the rate of the binary
regressions plus $h_n$.
The rate of the regressions must be measured by the $L_2$
norm of the maximum error over the grid points,
$\|\max_j|\bar F^d(y_j,X)-F^d(y_j,X)|\|_2$, where
$\bar F^d(y_j,x)$ denotes the regression fit at $y_j$.
A bound on the maximum over grid points of the $L_2$ norms
need not suffice as the grid grows.
The fitted selection probabilities are clipped to
$[\varepsilon,1-\varepsilon]$, ties in the monotone
projection are broken by a measurable rule, and the fitted
distribution functions are extended by zero and one outside
$\mathcal Y$.

Fix $x$ and $\lambda$.
The fitted balancing function
\begin{equation}
\label{eq:appx-grid-balance}
    \widehat B(q,x,\lambda)
    =\widehat s_1(x)\,\widehat F^1(q+\lambda,x)
    -\widehat s_0(x)\,\{1-\widehat F^0(q,x)\}
\end{equation}
is continuous, nondecreasing, and piecewise linear in $q$.
Its kinks are the points $y_j$, at which the control
distribution has a kink, and the points $y_j-\lambda$, at
which the treated distribution has one.
Sort these $2(J_n+1)$ points into the merged grid
$b_1\leq\cdots\leq b_M$.
Then $\widehat B(b_1,x,\lambda)=-\widehat s_0(x)<0$ and
$\widehat B(b_M,x,\lambda)=\widehat s_1(x)>0$.
Find, by bisection over the index, the $k$ with
$\widehat B(b_k,x,\lambda)\leq0<\widehat B(b_{k+1},x,\lambda)$.
Since $\widehat B$ is linear on $[b_k,b_{k+1}]$, the solution
of the balancing equation is
\begin{equation}
\label{eq:appx-grid-solution}
    \widehat q^\circ(x,\lambda)
    =b_k-(b_{k+1}-b_k)\,
    \frac{\widehat B(b_k,x,\lambda)}
    {\widehat B(b_{k+1},x,\lambda)-\widehat B(b_k,x,\lambda)} .
\end{equation}
Steps 2 to 5 of Algorithm~\ref{alg:nuisance-fitting} then
evaluate $\widehat F^1$ by \eqref{eq:appx-grid-cdf} and the
two quantile functions by its inverse.
No iteration over $q$ is needed, and the solution is exact, so
$a_n=0$ in Assumption~\ref{ass:ate-first-stage}.
The cost per observation and candidate price is of order
$J_n\log J_n$ for the merge and $\log J_n$ for the search.

\subsection{Estimators of the implicitly defined functions}
\label{app:ate-nonstandard}

The selection probabilities and the outcome distributions are
regressions, and Appendix~\ref{app:ate-grid} estimates them
by standard methods.
The balancing cutoff, the share, the two trimming cutoffs,
and the hinge regressions of
Appendix~\ref{app:ate-estimated-propensity} are not
regressions of observed variables.
This subsection gives three ways to estimate them and states
what each must deliver for
Assumption~\ref{ass:ate-first-stage}.

\paragraph{Exact inversion of the fitted distributions.}
Algorithm~\ref{alg:nuisance-fitting} solves the balancing
equation under the fitted selection probabilities and outcome
distributions.
With the piecewise linear distributions of
Appendix~\ref{app:ate-grid}, the solution is exact, the
optimization loss \eqref{eq:appx-optimization-loss} is zero,
and $a_n=0$.
The errors of the share and of the cutoffs are then of the
order of the error $\delta_{n,v}(x)$ of the fitted
distributions, by \eqref{eq:appx-solution-stability}.

\paragraph{A least-squares fit of the balancing cutoff.}
The balancing cutoff can also be approximated directly as a
function of the covariates.
Let $b(x)$ be a vector of basis functions, and for
coefficients $\theta$ let
$q_\theta(x,\lambda)$ be the projection of $b(x)^\top\theta$
onto $\mathcal Y\cap(\mathcal Y-\lambda)$, so that both
cutoffs $q_\theta(x,\lambda)$ and
$q_\theta(x,\lambda)+\lambda$ lie in $\mathcal Y$.
This intersection is a nonempty interval because
$|\lambda|<\overline y-\underline y$.
Let $\widehat B(q,x,\lambda)$ denote the function
\eqref{eq:balance-function} under the fitted distributions.
On the training observations, choose
\begin{equation}
\label{eq:appx-nls-cutoff}
    \widehat\theta(\lambda)
    \in\arg\min_\theta\sum_{i}
    \widehat B\big(q_\theta(X_i,\lambda),X_i,\lambda\big)^2 .
\end{equation}
The coefficients enter the fitted distribution functions
through the cutoff, so this is a nonlinear least-squares
problem.
Set $\check q_0(x,\lambda)=q_{\widehat\theta}(x,\lambda)$ and
$\check q_1(x,\lambda)=q_{\widehat\theta}(x,\lambda)+\lambda$
where the fitted solution is interior, and use the exact
fitted limits and their quantiles elsewhere.
At an approximate solution, the two fitted retained masses
can differ.
Let
\begin{equation}
\label{eq:appx-nls-masses}
\begin{split}
    \check m_1(x,\lambda)
    &=\widehat s_1(x)\,
    \widehat F^1\big(\check q_1(x,\lambda),x\big),\\
    \check m_0(x,\lambda)
    &=\widehat s_0(x)\,
    \big\{1-\widehat F^0\big(\check q_0(x,\lambda),x\big)\big\},
\end{split}
\end{equation}
and let the share be their average, projected onto the
fitted feasible interval,
\begin{equation}
\label{eq:appx-nls-share}
    \check\pi(x,\lambda)
    =\min\Big\{\max\Big\{
    \frac{\check m_1(x,\lambda)+\check m_0(x,\lambda)}{2},\,
    \widehat\pi_L(x)\Big\},\,\widehat\pi_U(x)\Big\}.
\end{equation}
At an exact solution, the two masses coincide, and the
projection leaves the share unchanged.
The squared balance residual controls the loss.
Under the bounds of Assumptions~\ref{ass:ate-overlap} and~\ref{ass:ate-regularity}, the
derivative of $\widehat B(\cdot,x,\lambda)$ lies between
$\varepsilon\,\underline f$ and $2\,\overline f$ on the
region where it is not constant, so for every $q$ in that
region,
\begin{equation}
\label{eq:appx-nls-stability}
    |q-\widehat q^\circ(x,\lambda)|
    \leq\frac{|\widehat B(q,x,\lambda)|}
    {\varepsilon\,\underline f}.
\end{equation}
Where the fitted solution is interior, the slack is zero,
and the loss \eqref{eq:appx-optimization-loss} is at most a
constant times
$\widehat B(\check q_0(x,\lambda),x,\lambda)^2$.
Hence \eqref{eq:appx-rate-a} holds if the expected supremum
over $\lambda\in\Lambda$ of this squared residual, at a new
observation, is of order $a_n^2$.
A small residual on the training observations does not by
itself bound this expectation, and the fitted cutoffs must
also be Lipschitz in $\lambda$ with a deterministic constant.

\paragraph{Hinge regressions.}
The augmented moment \eqref{eq:appx-augmented-moment} needs
$h_1(x,\lambda)$ and $h_0(x,\lambda)$.
They can be computed from the fitted distributions by the
integral formulas \eqref{eq:appx-fitted-hinge-1} and
\eqref{eq:appx-fitted-hinge-0}.
Alternatively, regress the generated response
$S\,(\widehat q_1(X,\lambda)-Y)_+$ on $X$ among the
observations with $D=1$, and
$S\,(Y-\widehat q_0(X,\lambda))_+$ on $X$ among those with
$D=0$, with cutoffs fitted on a separate part of the
training sample.
Observations with $S=0$ stay in the regression with response
zero: restricting it to selected observations would estimate
a mean per selected individual and would omit the selection
rate that $h_d(x,\lambda)$ contains.

\subsection{Estimated propensity score}
\label{app:ate-estimated-propensity}

Section~\ref{sec:nuisance-functions} treats the assignment
probability $e(x)$, also called the propensity score, as
unknown.
This subsection proves
Propositions~\ref{prop:ate-moment} and~\ref{prop:ate-bias}
and Theorems~\ref{thm:ate-if} and~\ref{thm:ate-variance}.
It starts from the moment $m_L$ for a known assignment
probability in Appendix~\ref{app:ate-dual-score}.
If the score is replaced by an estimate in
\eqref{eq:ate-outcome-part}, the conditional mean of the
treated term is multiplied by the ratio of the true to the
estimated score, and that moment is sensitive to first-order
errors in the score.
The moment \eqref{eq:ate-efficient-score} removes this
sensitivity.
It requires two additional regressions.

For candidate cutoffs $q_1(x,\lambda)$ and $q_0(x,\lambda)$,
define the hinge regressions
\begin{equation}
\label{eq:appx-hinge-1}
    h_1(x,\lambda)
    =\E\big[S\,\big(q_1(X,\lambda)-Y\big)_+\mid D=1,X=x\big]
\end{equation}
and
\begin{equation}
\label{eq:appx-hinge-0}
    h_0(x,\lambda)
    =\E\big[S\,\big(Y-q_0(X,\lambda)\big)_+\mid D=0,X=x\big].
\end{equation}
In the notation \eqref{eq:appx-H1} and \eqref{eq:appx-H0},
$h_d(x,\lambda)=H_d(q_d(x,\lambda),x)$.
Let $h_d^*(x,\lambda)=H_d(q_d^*(x,\lambda),x)$ denote their
values at the true cutoffs.
In the notation \eqref{eq:if-hinges} of
Section~\ref{sec:ate-overview},
$h_d^*(x,\lambda)=\bar h_d(\pi^*(x,\lambda),x)$.
For a candidate score $e(\cdot)$, let
$m_L(W,\lambda,\eta;e)$ denote the moment
\eqref{eq:ate-orthogonal-score} with this score in the factors
$D/e(X)$ and $(1-D)/(1-e(X))$ of
\eqref{eq:ate-outcome-part} and
\eqref{eq:if-residuals}.
The augmented moment is
\begin{equation}
\label{eq:appx-augmented-moment}
\begin{split}
    m_L^{e}(W,\lambda,\eta,h,e)
    ={}&m_L(W,\lambda,\eta;e)\\
    &-\Big\{\frac{D}{e(X)}-1\Big\}
    \big\{q_1(X,\lambda)\,\pi(X,\lambda)-h_1(X,\lambda)\big\}\\
    &+\Big\{\frac{1-D}{1-e(X)}-1\Big\}
    \big\{q_0(X,\lambda)\,\pi(X,\lambda)+h_0(X,\lambda)\big\}.
\end{split}
\end{equation}
The two added terms subtract from each arm the conditional
mean of its term in the outcome part, so that the factors
$D/e(X)$ and $(1-D)/(1-e(X))$ multiply residuals only.

\begin{proposition}[Moment with an estimated propensity score]
\label{prop:appx-propensity}
Suppose Assumptions~\ref{ass:ate-overlap} and~\ref{ass:ate-regularity} and the
conditions of Theorem~\ref{thm:lee-dinkelbach} hold.
Let $\widetilde e$ be a candidate score with
$\varepsilon\leq\widetilde e(x)\leq1-\varepsilon$, let
$\widetilde\eta(\lambda)$ and $\delta(x)$ be as in
Proposition~\ref{prop:ate-bias}, and let $\widetilde h_d$ be
candidate hinge regressions.
Write
$\delta_e(x)=|\widetilde e(x)-e(x)|$ and
$\delta_h(x,\lambda)
=\sum_{d}|\widetilde h_d(x,\lambda)-h_d^*(x,\lambda)|$.
For every $\lambda\in\Lambda$ and almost every $x$,
\begin{equation}
\label{eq:appx-propensity-robust}
    \E[m_L^{e}(W,\lambda,\eta_0(\lambda),h^*,\widetilde e)
    \mid X=x]
    =\min_{t\in\Pi(x)}\{\psi_L(t,x)-\lambda t\},
\end{equation}
and
\begin{equation}
\label{eq:appx-propensity-bias}
\begin{split}
    &\Big|\E[m_L^{e}(W,\lambda,\widetilde\eta(\lambda),
    \widetilde h,\widetilde e)\mid X=x]
    -\min_{t\in\Pi(x)}\{\psi_L(t,x)-\lambda t\}\Big|\\
    &\qquad\leq C\,\Big\{\delta(x)^2
    +\delta_e(x)\,\big(\delta(x)+\delta_h(x,\lambda)\big)\Big\}.
\end{split}
\end{equation}
\end{proposition}

The moment \eqref{eq:appx-augmented-moment} is the moment
\eqref{eq:ate-efficient-score} of the main text.
Equation \eqref{eq:appx-propensity-robust} is the first
claim of Proposition~\ref{prop:ate-moment}, and
\eqref{eq:appx-propensity-bias} is
Proposition~\ref{prop:ate-bias}.
Taking expectations in \eqref{eq:appx-propensity-robust} at
$\widetilde e=e$ and applying part 2 of
Theorem~\ref{thm:lee-dinkelbach} gives the second claim of
Proposition~\ref{prop:ate-moment}.

\begin{proof}[Proof of Proposition~\ref{prop:appx-propensity}]
Fix $x$ and $\lambda$, and suppress these arguments.
Collecting the terms of \eqref{eq:appx-augmented-moment} that
involve the treated arm of the outcome part gives
\begin{equation}
\label{eq:appx-propensity-treated}
    \widetilde q_1\widetilde\pi-\widetilde h_1
    +\frac{D}{\widetilde e}\,
    \big\{\widetilde h_1-S\,(\widetilde q_1-Y)_+\big\},
\end{equation}
whose conditional mean is
\begin{equation}
\label{eq:appx-propensity-treated-mean}
    \widetilde q_1\widetilde\pi-H_1(\widetilde q_1)
    +\Big\{\frac{e}{\widetilde e}-1\Big\}
    \big\{\widetilde h_1-H_1(\widetilde q_1)\big\}.
\end{equation}
The control arm gives, in the same way,
\begin{equation}
\label{eq:appx-propensity-control-mean}
    -\widetilde q_0\widetilde\pi-H_0(\widetilde q_0)
    +\Big\{\frac{1-e}{1-\widetilde e}-1\Big\}
    \big\{\widetilde h_0-H_0(\widetilde q_0)\big\}.
\end{equation}
The selection residuals formed with $\widetilde e$ and
$\widetilde s_d$ have conditional means
$(e/\widetilde e)(s_1-\widetilde s_1)$ and
$\{(1-e)/(1-\widetilde e)\}(s_0-\widetilde s_0)$.
Comparing with \eqref{eq:appx-mean-outcome} and
\eqref{eq:appx-mean-share}, the conditional mean of the
augmented moment equals the conditional mean of
$m_L(W,\lambda,\widetilde\eta)$ under the true score plus a
remainder.
The remainder is a sum of terms, each the product of
$e/\widetilde e-1$ or $(1-e)/(1-\widetilde e)-1$ with one of
$\widetilde h_d-H_d(\widetilde q_d)$ or a bounded multiple of
$s_d-\widetilde s_d$.
The first factor is at most $\delta_e/\varepsilon$ in absolute
value.
Since $H_d$ is Lipschitz with constant one,
$|\widetilde h_d-H_d(\widetilde q_d)|
\leq|\widetilde h_d-h_d^*|+|\widetilde q_d-q_d^*|
\leq\delta_h+C\delta$
by \eqref{eq:appx-solution-stability}.
Hence the remainder is at most
$C\delta_e(\delta+\delta_h)$, and
\eqref{eq:appx-propensity-bias} follows from
\eqref{eq:ate-bias}.
At the true functions $\eta_0$ and $h^*$, both
$\widetilde h_d-H_d(\widetilde q_d)$ and
$s_d-\widetilde s_d$ are zero, so the remainder vanishes for
every $\widetilde e$, which is
\eqref{eq:appx-propensity-robust}.
\end{proof}

By \eqref{eq:appx-propensity-robust}, the augmented moment
identifies $G_L(\lambda)$ whether or not the score is correct,
provided the other functions are.
By \eqref{eq:appx-propensity-bias}, errors in the score enter
the bias only through their product with the other errors.
With the piecewise-linear distributions of
Appendix~\ref{app:ate-grid}, the fitted hinge regressions are
available in closed form,
\begin{equation}
\label{eq:appx-fitted-hinge-1}
    \widehat h_1(x,\lambda)
    =\widehat s_1(x)
    \int_{\underline y}^{\widehat q_1(x,\lambda)}
    \widehat F^1(y,x)\,dy
\end{equation}
and
\begin{equation}
\label{eq:appx-fitted-hinge-0}
    \widehat h_0(x,\lambda)
    =\widehat s_0(x)
    \int_{\widehat q_0(x,\lambda)}^{\overline y}
    \{1-\widehat F^0(y,x)\}\,dy ,
\end{equation}
and each integrand is piecewise linear.

The rest of this subsection proves
\eqref{eq:ate-uniform-error} and
Theorems~\ref{thm:ate-if} and~\ref{thm:ate-variance}.
The first step is a stability lemma for the moment
\eqref{eq:ate-efficient-score}, in the setting of
Lemma~\ref{lem:appx-bias}.
Let $\widetilde s_d$ and $\widetilde F^d$ satisfy the bounds of
Assumptions~\ref{ass:ate-overlap}
and~\ref{ass:ate-regularity}, with error $\delta(x)$ in
\eqref{eq:ate-nuisance-distance}, and let
$\widetilde\eta(\lambda)$ be the exact solution of
\eqref{eq:nuisance-balance-foc}, \eqref{eq:balance-to-share},
and \eqref{eq:balance-to-cutoffs} under these functions.
Let $\widetilde H_d$ denote the functions \eqref{eq:appx-H1}
and \eqref{eq:appx-H0} under the candidate functions, and let
\begin{equation}
\label{eq:appx-candidate-hinge}
    \widetilde h_d(x,\lambda)
    =\widetilde H_d\big(\widetilde q_d(x,\lambda),x\big),
    \qquad d\in\{0,1\},
\end{equation}
denote the hinge means of the candidate functions at their
own cutoffs.
For the fitted functions, \eqref{eq:appx-candidate-hinge} is
\eqref{eq:appx-fitted-hinge-1} and
\eqref{eq:appx-fitted-hinge-0}.
Let $\widetilde e$ be a candidate score with values in
$[\varepsilon,1-\varepsilon]$ and error
$\delta_e(x)=|\widetilde e(x)-e(x)|$.
Write
\begin{equation}
\label{eq:appx-efficient-pair}
    \widetilde m^{e}(W,\lambda)
    =m_L^{e}\big(W,\lambda,\widetilde\eta(\lambda),
    \widetilde h,\widetilde e\big),
    \qquad
    m^{e}(W,\lambda)
    =m_L^{e}\big(W,\lambda,\eta_0(\lambda),h^*,e\big).
\end{equation}

\begin{lemma}[Stability of the efficient moment]
\label{lem:appx-efficient-stability}
Suppose Assumptions~\ref{ass:ate-overlap}
and~\ref{ass:ate-regularity} and the conditions of
Theorem~\ref{thm:lee-dinkelbach} hold.
\begin{enumerate}
\item For every $\lambda\in\Lambda$ and almost every $x$,
  \begin{equation}
  \label{eq:appx-hinge-stability}
      \sum_{d=0}^1
      |\widetilde h_d(x,\lambda)-h_d^*(x,\lambda)|
      \leq C\,\delta(x).
  \end{equation}
\item Almost surely, for all $\lambda\in\Lambda$,
  \begin{equation}
  \label{eq:appx-efficient-stability}
      |\widetilde m^{e}(W,\lambda)-m^{e}(W,\lambda)|
      \leq C\,\{\delta(X)+\delta_e(X)\}.
  \end{equation}
\item For every $w$, the functions
  $\lambda\mapsto\widetilde m^{e}(w,\lambda)$ and
  $\lambda\mapsto m^{e}(w,\lambda)$ are bounded by $C$ in
  absolute value and Lipschitz on $\Lambda$ with the constant
  $C$.
\item For every $\lambda\in\Lambda$ and almost every $x$,
  \begin{equation}
  \label{eq:appx-efficient-bias}
      \Big|\E[\widetilde m^{e}(W,\lambda)\mid X=x]
      -\min_{t\in\Pi(x)}\{\psi_L(t,x)-\lambda t\}\Big|
      \leq C\,\big\{\delta(x)^2+\delta_e(x)\,\delta(x)\big\}.
  \end{equation}
\end{enumerate}
\end{lemma}

\begin{proof}[Proof of Lemma~\ref{lem:appx-efficient-stability}]
Write $\ell=\overline y-\underline y$, fix $x$, and suppress
it.

Part 1.
By \eqref{eq:appx-H-derivatives}, $H_1(\underline y)=0$, and
$H_0(\overline y)=0$, for $q\in\mathcal Y$,
\begin{equation}
\label{eq:appx-H-integrals}
    H_1(q)=s_1\int_{\underline y}^{q}F^1(y)\,dy,
    \qquad
    H_0(q)=s_0\int_{q}^{\overline y}\{1-F^0(y)\}\,dy,
\end{equation}
and the same formulas hold for $\widetilde H_d$ with
$\widetilde s_d$ and $\widetilde F^d$.
Hence, for $q\in\mathcal Y$,
\begin{equation}
\label{eq:appx-H-difference}
    |\widetilde H_d(q)-H_d(q)|
    \leq\ell\,\Big\{|\widetilde s_d-s_d|
    +\sup_y|\widetilde F^d(y)-F^d(y)|\Big\}
    \leq\ell\,\delta .
\end{equation}
The derivatives \eqref{eq:appx-H-derivatives} lie in
$[-1,1]$, so $H_d$ is Lipschitz with constant one.
The cutoffs $\widetilde q_d$ and $q_d^*$ lie in $\mathcal Y$
by part 2 of Lemma~\ref{lem:appx-balancing}.
Therefore
\begin{equation}
\label{eq:appx-hinge-stability-proof}
    |\widetilde h_d-h_d^*|
    \leq|\widetilde H_d(\widetilde q_d)-H_d(\widetilde q_d)|
    +|H_d(\widetilde q_d)-H_d(q_d^*)|
    \leq\ell\,\delta+|\widetilde q_d-q_d^*|,
\end{equation}
and \eqref{eq:appx-solution-stability} gives
\eqref{eq:appx-hinge-stability}.

Part 3.
By part 7 of Lemma~\ref{lem:appx-balancing}, which applies to
the candidate functions with the same constants, the share
$\widetilde\pi$ and the cutoffs $\widetilde q_d$ are Lipschitz
in $\lambda$ with a constant that depends only on
$\varepsilon$, $\underline f$, and $\overline f$.
Since $\widetilde H_d$ is Lipschitz with constant one, the
hinge means \eqref{eq:appx-candidate-hinge} are Lipschitz in
$\lambda$ as well.
The share takes values in $[0,1]$, the cutoffs in
$\mathcal Y$, the hinge means in $[0,\ell]$, and the two
factors $D/\widetilde e(X)$ and
$(1-D)/\{1-\widetilde e(X)\}$ in $[0,1/\varepsilon]$.
On these ranges, the moment
\eqref{eq:appx-augmented-moment} is a sum of products of
bounded functions, each of which is Lipschitz in
$(\pi,q_1,q_0,h_1,h_0,\lambda)$; the indicator and the
selection residuals in the share part
\eqref{eq:ate-share-part} do not depend on $\lambda$.
This proves part 3 for $\widetilde m^{e}$.
The function $m^{e}$ is the special case in which the
candidates are the true functions.

Part 2.
Write the difference in \eqref{eq:appx-efficient-stability}
as $T_1+T_2+T_3$, where
\begin{equation}
\label{eq:appx-efficient-T}
\begin{split}
    T_1&=m_L(W,\lambda,\widetilde\eta;\widetilde e)
        -m_L(W,\lambda,\widetilde\eta;e),\\
    T_2&=m_L(W,\lambda,\widetilde\eta;e)
        -m_L(W,\lambda,\eta_0;e),
\end{split}
\end{equation}
and $T_3$ is the difference between the two added terms of
\eqref{eq:appx-augmented-moment} at
$(\widetilde\eta,\widetilde h,\widetilde e)$ and at
$(\eta_0,h^*,e)$.
The score enters $m_L$ only through the factors $D/e(X)$ and
$(1-D)/\{1-e(X)\}$ in \eqref{eq:ate-outcome-part} and
\eqref{eq:if-residuals}.
These factors multiply terms that are bounded by a constant
on the ranges above, and
\begin{equation}
\label{eq:appx-score-lipschitz}
    \Big|\frac{D}{\widetilde e(X)}-\frac{D}{e(X)}\Big|
    +\Big|\frac{1-D}{1-\widetilde e(X)}
    -\frac{1-D}{1-e(X)}\Big|
    \leq\frac{2\,\delta_e(X)}{\varepsilon^2}.
\end{equation}
Hence $|T_1|\leq C\,\delta_e(X)$.
By \eqref{eq:appx-moment-stability} with
$\check\eta=\widetilde\eta$, so that $A(x,\lambda)=0$,
$|T_2|\leq C\,\delta(X)$.
Each added term of \eqref{eq:appx-augmented-moment} is the
product of a factor $D/e(X)-1$ or $(1-D)/\{1-e(X)\}-1$,
which is bounded by $1/\varepsilon$ and satisfies
\eqref{eq:appx-score-lipschitz}, and a term
$q_1\pi-h_1$ or $q_0\pi+h_0$, which is bounded by a constant.
By \eqref{eq:appx-solution-stability} and part 1,
\begin{equation}
\label{eq:appx-added-term}
    \big|\widetilde q_d\,\widetilde\pi-q_d^*\,\pi^*\big|
    +|\widetilde h_d-h_d^*|
    \leq C\,\delta(X),
    \qquad d\in\{0,1\}.
\end{equation}
Hence $|T_3|\leq C\,\{\delta(X)+\delta_e(X)\}$.
The three bounds hold almost surely for each
$\lambda\in\Lambda$.
By part 3, the left-hand side of
\eqref{eq:appx-efficient-stability} is continuous in
$\lambda$, and the right-hand side does not depend on
$\lambda$, so the bound holds for all $\lambda\in\Lambda$
simultaneously.

Part 4.
The candidates $\widetilde\eta$, $\widetilde h$, and
$\widetilde e$ satisfy the conditions of
Proposition~\ref{prop:appx-propensity}, with
$\delta_h(x,\lambda)\leq C\,\delta(x)$ by part 1.
The bound \eqref{eq:appx-propensity-bias} is therefore
\eqref{eq:appx-efficient-bias}.
\end{proof}

\paragraph{Proof of \eqref{eq:ate-uniform-error}.}
Fix a fold $I_v$, and use the notation of
Appendix~\ref{app:rate-details}.
The balancing equation is solved exactly, so
$\widehat\eta_v(\lambda)=\widetilde\eta_v(\lambda)$, and the
fitted hinge means \eqref{eq:appx-fitted-hinge-1} and
\eqref{eq:appx-fitted-hinge-0} are
\eqref{eq:appx-candidate-hinge} under the fitted functions.
Let
\begin{equation}
\label{eq:appx-fitted-efficient}
    \widehat m_v(W,\lambda)
    =m_L^{e}\big(W,\lambda,\widehat\eta_v(\lambda),
    \widehat h_v,\widehat e_v\big)
\end{equation}
denote the moment evaluated at the functions fitted outside
$I_v$.
By parts (i) and (iv) of
Assumption~\ref{ass:ate-first-stage}, these functions satisfy
the conditions of Lemma~\ref{lem:appx-efficient-stability},
with $\delta=\delta_{n,v}$ and
$\delta_e=|\widehat e_v-e|$.
By \eqref{eq:appx-propensity-robust},
$G_L(\lambda)=P\,m^{e}(\cdot,\lambda)$, and the decomposition
\eqref{eq:appx-fold-decomposition} holds with the functions
\eqref{eq:appx-fitted-efficient}.
Condition on the observations outside $I_v$.
By part 4 of Lemma~\ref{lem:appx-efficient-stability}, the
tower property, and the Cauchy--Schwarz inequality,
\begin{equation}
\label{eq:appx-fold-bias-e}
    \sup_{\lambda\in\Lambda}
    |P\,\widehat m_v(\cdot,\lambda)-G_L(\lambda)|
    \leq C\,\Big\{\|\delta_{n,v}\|_2^2
    +\|\widehat e_v-e\|_2\,\|\delta_{n,v}\|_2\Big\},
\end{equation}
which is $O_p(\rho_n^2+\rho_{e,n}\rho_n)$ by parts (iii) and
(iv) of Assumption~\ref{ass:ate-first-stage}.
By part 3 of Lemma~\ref{lem:appx-efficient-stability} and
Lemma~\ref{lem:appx-maximal} with a constant envelope, the
bound \eqref{eq:appx-fold-empirical} holds for the functions
\eqref{eq:appx-fitted-efficient}.
Since $n_v/n$ is bounded away from zero and $V$ is fixed,
Markov's inequality and
\eqref{eq:appx-fold-decomposition} give
\eqref{eq:ate-uniform-error}.

\begin{proof}[Proof of Theorems~\ref{thm:ate-if}
and~\ref{thm:ate-variance}]
Apply Lemma~\ref{lem:appx-root-expansion} with
$m^{0}=m^{e}$ in \eqref{eq:appx-efficient-pair}, the functions
$\widehat m_v$ in \eqref{eq:appx-fitted-efficient}, the share
$\widehat\pi_v$ in $\widehat\eta_v$, and
\begin{equation}
\label{eq:appx-envelope-fold-e}
    F_v(W)=C\,\big\{\delta_{n,v}(X)
    +|\widehat e_v(X)-e(X)|\big\}.
\end{equation}
Condition (a) is \eqref{eq:appx-propensity-robust} at
$\widetilde e=e$.
Condition (b) is part 3 of
Lemma~\ref{lem:appx-efficient-stability}.
Condition (c) follows from part 2 of that lemma and
\eqref{eq:appx-solution-stability}, and
\[
    \|F_v\|_{P,2}
    \leq C\,\big\{\|\delta_{n,v}\|_2
    +\|\widehat e_v-e\|_2\big\}
    =O_p(\rho_n+\rho_{e,n})=o_p(1)
\]
by parts (iii) and (iv) of
Assumption~\ref{ass:ate-first-stage}.
Condition (d) follows from \eqref{eq:appx-fold-bias-e} and
$\sqrt n(\rho_n^2+\rho_n\rho_{e,n})\to0$.
By \eqref{eq:appx-eif},
$\varphi^{0}(W)=(M_L)^{-1}m^{e}(W,\beta_L)=\varphi_L^{e}(W)$
and $V^{0}=V_L$.
The expansion \eqref{eq:appx-generic-expansion} is
Theorem~\ref{thm:ate-if}.
The limits $\widehat V_L\to_pV_L$ and, if $V_L>0$,
\eqref{eq:ate-studentized} are the first two claims of
Theorem~\ref{thm:ate-variance}, and the coverage of the
confidence interval \eqref{eq:ate-ci-def} follows from
\eqref{eq:ate-studentized}.
\end{proof}

Consistency of the fitted score, $\rho_{e,n}\to0$, cannot be
dropped.
The product condition controls the mean of the moment by
\eqref{eq:appx-propensity-bias} and the Cauchy--Schwarz
inequality.
It does not control its variance: with exact selection and
outcome fits and a fitted score that converges to a limit other
than $e$, the product condition holds, the estimator remains
asymptotically normal, and its asymptotic variance differs
from the variance at the true score.

\subsection{Efficiency in the selection model}
\label{app:lee-efficiency}

This subsection shows that the influence function based on
the augmented moment \eqref{eq:appx-augmented-moment} is the
efficient influence function of the sharp lower bound
$\beta_L$ of Section~\ref{sec:lee-selection}.
We use the definitions of
\citet[Section~25.3]{vanderVaart1998}.

\begin{definition}[Efficient influence function]
\label{def:appx-eif}
Let $\mathcal P$ be a set of distributions of $W$, and let
$P\in\mathcal P$.
A \emph{path} is a map $t\mapsto P_t\in\mathcal P$, defined
for $t$ in a neighborhood of zero, with $P_0=P$, that is
differentiable in quadratic mean at $t=0$ with score
$a\in L_2(P)$.
The \emph{tangent set} $\dot{\mathcal P}_P$ is the set of
scores of the paths under consideration.
A functional $\beta:\mathcal P\to\R$ is
\emph{differentiable at $P$ relative to
$\dot{\mathcal P}_P$} if there is a function
$\varphi\in L_2(P)$ with $\E_P[\varphi(W)]=0$ such that, for
every such path,
\begin{equation}
\label{eq:appx-pathwise}
    \frac{d}{dt}\,\beta(P_t)\Big|_{t=0}
    =\E_P[\varphi(W)\,a(W)].
\end{equation}
Every such $\varphi$ is an \emph{influence function} of
$\beta$.
The \emph{efficient influence function} is the unique
influence function that lies in the closed linear span of
$\dot{\mathcal P}_P$.
\end{definition}

Let $\mathcal P^{\mathrm{np}}$ denote the set of distributions
of $W=(X,D,S,SY)$ that satisfy the conditions of
Section~\ref{sec:ate-overview} for some constants
$\varepsilon$, $\underline f$, $\overline f$ and some
interval $\Lambda$, with an unrestricted assignment
probability.
Let $\mathcal P^{e}\subseteq\mathcal P^{\mathrm{np}}$ denote
the subset with a given assignment probability $e(x)$.
Fix $P\in\mathcal P^{e}$.
We call a path $t\mapsto P_t$ in $\mathcal P^{\mathrm{np}}$
\emph{admissible} if, for $t$ in a neighborhood of zero, $P_t$
satisfies Assumptions~\ref{ass:ate-overlap}
and~\ref{ass:ate-regularity} on the support $\mathcal Y$ of
$P$, with constants $\varepsilon$, $\underline f$, and
$\overline f$ that do not depend on $t$.
The tangent set of $\mathcal P^{\mathrm{np}}$ at $P$ is the
set of scores of the admissible paths, and the tangent set of
$\mathcal P^{e}$ is the set of scores of the admissible paths
that lie in $\mathcal P^{e}$.
The leading examples are the linear paths
\begin{equation}
\label{eq:appx-paths}
    dP_t=(1+t\,a)\,dP,
\end{equation}
where $a$ is bounded with $\E_P[a(W)]=0$.
A linear path is differentiable in quadratic mean with score
$a$.
If $|a|\leq\bar a$ and $|t|\leq1/(2\bar a)$, the conditional
distributions under $P_t$ are those under $P$ reweighted by a
factor between $1/3$ and $3$, so every linear path is
admissible.
It lies in $\mathcal P^{e}$ if and only if it leaves the
assignment probability unchanged, which holds if and only if
$\E_P[a(W)\mid D,X]=\E_P[a(W)\mid X]$.
Hence the tangent set of $\mathcal P^{\mathrm{np}}$ contains
every bounded function with mean zero, and the tangent set of
$\mathcal P^{e}$ contains every such function with
$\E_P[a(W)\mid D,X]=\E_P[a(W)\mid X]$.
With $M_L$ in \eqref{eq:if-ML}, let
\begin{equation}
\label{eq:appx-eif}
    \varphi_L^{e}(W)
    =(M_L)^{-1}\,
    m_L^{e}\big(W,\beta_L,\eta_0(\beta_L),h^*,e\big).
\end{equation}
Let $\varphi_L(W)$ denote the influence function
\eqref{eq:ate-influence} of Theorem~\ref{thm:appx-known-if}, and
let
\begin{equation}
\label{eq:appx-kappa}
    \kappa(x)
    =\frac{q_1^*(x,\beta_L)\,\pi^*(x,\beta_L)
    -h_1^*(x,\beta_L)}{e(x)}
    +\frac{q_0^*(x,\beta_L)\,\pi^*(x,\beta_L)
    +h_0^*(x,\beta_L)}{1-e(x)}.
\end{equation}

The function \eqref{eq:appx-eif} coincides with
\eqref{eq:if-general}: at the true functions, the augmented
moment \eqref{eq:appx-augmented-moment} equals the
conditional value
$\psi_L(\pi^*(X,\beta_L),X)-\beta_L\,\pi^*(X,\beta_L)$
plus $\phi_\psi(W;\pi^*(X,\beta_L))$ plus the share part
\eqref{eq:ate-share-part}, and the share part is
$\max\{r^*,0\}\,\phi_{\pi_L}(W)-\max\{-r^*,0\}\,\phi_{\pi_U}(W)$.
Part 1 of the next theorem and
Lemma~\ref{lem:appx-cif} below therefore prove
Proposition~\ref{thm:ate-general-if} and
Theorem~\ref{thm:ate-efficiency}.
Parts 2 and 3 treat a known assignment probability.

The next lemma collects two consequences of differentiability
in quadratic mean.
Write $W=(X,V)$ with $V=(D,S,SY)$.
For a distribution $P'$ that satisfies
Assumptions~\ref{ass:ate-overlap}
and~\ref{ass:ate-regularity}, let $e(x;P')$, $s_d(x;P')$, and
$F^d(y,x;P')$ denote its assignment probability, selection
probabilities, and outcome distributions.

\begin{lemma}[Regular paths]
\label{lem:appx-regular-paths}
Let $t\mapsto P_t$ be a path through $P$ with score $a$.
\begin{enumerate}
\item As $t\to0$,
  \begin{equation}
  \label{eq:appx-L1-expansion}
      \sup_{|f|\leq1}
      \Big|\E_{P_t}[f(W)]-\E_P[f(W)]
      -t\,\E_P[f(W)\,a(W)]\Big|=o(|t|),
  \end{equation}
  where the supremum is over measurable functions bounded by
  one in absolute value.
\item Suppose the path is admissible, and fix versions of
  $e(x)$, $s_d(x)$, and $F^d(y,x)$ under $P$ that satisfy the
  bounds of Assumptions~\ref{ass:ate-overlap}
  and~\ref{ass:ate-regularity} at every $x$.
  Let
  \begin{equation}
  \label{eq:appx-path-distance}
      \delta_t(x)=|e(x;P_t)-e(x)|
      +\sum_{d=0}^1\Big\{|s_d(x;P_t)-s_d(x)|
      +\sup_y|F^d(y,x;P_t)-F^d(y,x)|\Big\}.
  \end{equation}
  Then $\E_{P_t}[\delta_t(X)^2]=O(t^2)$.
\end{enumerate}
\end{lemma}

\begin{proof}[Proof of Lemma~\ref{lem:appx-regular-paths}]
Fix $t$, and let $p_t$ and $p$ be densities of $P_t$ and $P$
with respect to a measure $\mu$ that dominates both.
Let $\|\cdot\|_\mu$ denote the norm of $L_2(\mu)$, and let
$\xi_t=(\sqrt{p_t}-\sqrt p)/t$.
Differentiability in quadratic mean states that
$\|\xi_t-\tfrac12a\sqrt p\|_\mu\to0$ as $t\to0$.
In particular,
\begin{equation}
\label{eq:appx-hellinger-rate}
    \|\sqrt{p_t}-\sqrt p\|_\mu
    \leq|t|\,\Big\{\tfrac12\|a\|_{P,2}
    +\|\xi_t-\tfrac12a\sqrt p\|_\mu\Big\}=O(|t|).
\end{equation}

Part 1.
Since
$p_t-p=t\,\xi_t\,(\sqrt{p_t}+\sqrt p)$,
\begin{equation}
\label{eq:appx-density-expansion}
    p_t-p-t\,a\,p
    =t\,\big(\xi_t-\tfrac12a\sqrt p\big)\,
    (\sqrt{p_t}+\sqrt p)
    +\tfrac12\,t\,a\sqrt p\,(\sqrt{p_t}-\sqrt p).
\end{equation}
By the Cauchy--Schwarz inequality and
$\|\sqrt{p_t}+\sqrt p\|_\mu\leq2$,
\begin{equation}
\label{eq:appx-L1-bound}
    \int|p_t-p-t\,a\,p|\,d\mu
    \leq2\,|t|\,\|\xi_t-\tfrac12a\sqrt p\|_\mu
    +\tfrac12\,|t|\,\|a\|_{P,2}\,
    \|\sqrt{p_t}-\sqrt p\|_\mu ,
\end{equation}
which is $o(|t|)$ by \eqref{eq:appx-hellinger-rate}.
The left-hand side of \eqref{eq:appx-L1-expansion} is at most
the left-hand side of \eqref{eq:appx-L1-bound}.

Part 2.
Let $\nu$ be the measure on the range of $V$ that is counting
measure in $(D,S)$, Lebesgue measure on $\mathcal Y$ in the
outcome when $S=1$, and a point mass at zero when $S=0$.
Under Assumptions~\ref{ass:ate-overlap}
and~\ref{ass:ate-regularity}, the conditional distribution of
$V$ given $X=x$ has a density with respect to $\nu$.
Let $\mu_X$ dominate the distributions of $X$ under $P_t$ and
$P$, with densities $p_{t,X}$ and $p_X$, and let
$p_t(v\mid x)$ and $p(v\mid x)$ be the conditional densities,
the second one built from the fixed versions.
Take $\mu=\mu_X\otimes\nu$, so that
$p_t(x,v)=p_{t,X}(x)\,p_t(v\mid x)$ and
$p(x,v)=p_X(x)\,p(v\mid x)$.
Let
\begin{equation}
\label{eq:appx-conditional-hellinger}
    D_t(x)^2=\int\Big(\sqrt{p_t(v\mid x)}
    -\sqrt{p(v\mid x)}\Big)^2\,d\nu(v).
\end{equation}
The identity
\begin{equation}
\label{eq:appx-hellinger-split}
    \sqrt{p_{t,X}}\,\Big(\sqrt{p_t(v\mid x)}
    -\sqrt{p(v\mid x)}\Big)
    =\big(\sqrt{p_t}-\sqrt p\big)
    -\sqrt{p(v\mid x)}\,
    \big(\sqrt{p_{t,X}}-\sqrt{p_X}\big)
\end{equation}
and the triangle inequality in $L_2(\mu)$ give
\begin{equation}
\label{eq:appx-hellinger-triangle}
    \big\{\E_{P_t}[D_t(X)^2]\big\}^{1/2}
    \leq\|\sqrt{p_t}-\sqrt p\|_\mu
    +\Big\{\int\big(\sqrt{p_{t,X}}-\sqrt{p_X}\big)^2
    \,d\mu_X\Big\}^{1/2}.
\end{equation}
By the Cauchy--Schwarz inequality,
$\int\sqrt{p_t(v\mid x)\,p(v\mid x)}\,d\nu(v)\leq1$, so
$\int\sqrt{p_t\,p}\,d\mu\leq\int\sqrt{p_{t,X}\,p_X}\,d\mu_X$.
Each squared distance on the right-hand side of
\eqref{eq:appx-hellinger-triangle} equals two minus twice the
corresponding integral, so the second term is at most the
first.
By \eqref{eq:appx-hellinger-rate},
\begin{equation}
\label{eq:appx-conditional-hellinger-rate}
    \E_{P_t}[D_t(X)^2]
    \leq4\,\|\sqrt{p_t}-\sqrt p\|_\mu^2=O(t^2).
\end{equation}
It remains to bound $\delta_t(x)$ by a multiple of $D_t(x)$.
For every measurable set $B$,
\begin{equation}
\label{eq:appx-conditional-tv}
    \Big|\int_B\{p_t(v\mid x)-p(v\mid x)\}\,d\nu(v)\Big|
    \leq\tfrac12\,D_t(x)\,
    \Big\{\int\Big(\sqrt{p_t(v\mid x)}
    +\sqrt{p(v\mid x)}\Big)^2d\nu(v)\Big\}^{1/2}
    \leq D_t(x),
\end{equation}
because the integral of $p_t(v\mid x)-p(v\mid x)$ over $B$
and over its complement have the same absolute value.
The assignment probability is the conditional probability of
$\{D=1\}$, so $|e(x;P_t)-e(x)|\leq D_t(x)$.
The selection probability $s_d(x)$ is a ratio of the
conditional probabilities of $\{D=d,S=1\}$ and $\{D=d\}$, and
$F^d(y,x)$ is a ratio of the conditional probabilities of
$\{D=d,S=1,Y\leq y\}$ and $\{D=d,S=1\}$.
For ratios $\alpha_t/\beta_t$ and $\alpha/\beta$ in $[0,1]$,
\begin{equation}
\label{eq:appx-path-ratio-bound}
    \Big|\frac{\alpha_t}{\beta_t}-\frac{\alpha}{\beta}\Big|
    \leq\frac{|\alpha_t-\alpha|}{\beta}
    +\frac{\alpha_t}{\beta_t}\,\frac{|\beta_t-\beta|}{\beta}
    \leq\frac{|\alpha_t-\alpha|+|\beta_t-\beta|}{\beta}.
\end{equation}
Under $P$, the denominators are at least $\varepsilon$ and
$\varepsilon^2$.
Hence, by \eqref{eq:appx-conditional-tv},
\begin{equation}
\label{eq:appx-path-distance-bound}
    \delta_t(x)
    \leq\Big\{1+\frac4\varepsilon
    +\frac4{\varepsilon^2}\Big\}\,D_t(x),
\end{equation}
and part 2 follows from
\eqref{eq:appx-conditional-hellinger-rate}.
\end{proof}

\begin{theorem}[Efficient influence function of the lower bound]
\label{thm:appx-efficiency}
Let $P\in\mathcal P^{e}$.
\begin{enumerate}
\item The functional $P\mapsto\beta_L(P)$ is differentiable
  at $P$ relative to the tangent set of
  $\mathcal P^{\mathrm{np}}$, and $\varphi_L^{e}$ is its
  efficient influence function.
\item The function $\varphi_L^{e}$ is also the efficient
  influence function of $\beta_L$ relative to the tangent set
  of $\mathcal P^{e}$.
\item The function $\varphi_L$ satisfies
  \begin{equation}
  \label{eq:appx-phi-decomposition}
      \varphi_L(W)
      =\varphi_L^{e}(W)
      +(M_L)^{-1}\,\{D-e(X)\}\,\kappa(X).
  \end{equation}
  It is an influence function of $\beta_L$ relative to the
  tangent set of $\mathcal P^{e}$, and
  \begin{equation}
  \label{eq:appx-variance-gap}
      \E[\varphi_L(W)^2]
      =\E[\varphi_L^{e}(W)^2]
      +(M_L)^{-2}\,\E\big[e(X)\{1-e(X)\}\,\kappa(X)^2\big].
  \end{equation}
  It is efficient if and only if $\kappa(X)=0$ almost
  surely.
\end{enumerate}
\end{theorem}

\begin{proof}[Proof of Theorem~\ref{thm:appx-efficiency}]
Write $m^{e}(W,\lambda)$ for
$m_L^{e}(W,\lambda,\eta_0(\lambda),h^*,e)$, the augmented
moment at the functions of $P$, and $G_L(\lambda;P')$ for the
function \eqref{eq:ate-recall-G} under a distribution $P'$.

Step 1.
Fix an admissible path in $\mathcal P^{\mathrm{np}}$ with
score $a$.
Fix versions of the functions of $P$ as in part 2 of
Lemma~\ref{lem:appx-regular-paths}, and define
$m^{e}(\cdot,\lambda)$ with them.
By part 3 of Lemma~\ref{lem:appx-efficient-stability},
$|m^{e}(w,\lambda)|\leq C$ for every $w$ and
$\lambda\in\Lambda$.
Since $|\pi_L(x;P_t)-\pi_L(x)|\leq\delta_t(x)$, both parts of
Lemma~\ref{lem:appx-regular-paths} give
\begin{equation}
\label{eq:appx-eff-share}
    \E_{P_t}[\pi_L(X;P_t)]
    \geq\E_{P_t}[\pi_L(X)]-\E_{P_t}[\delta_t(X)]
    =\E_P[\pi_L(X)]+o(1),
\end{equation}
so $P_t$ satisfies Assumption~\ref{ass:lee-positive-share}
for small $t$, with $\E_{P_t}[\pi_L(X;P_t)]$ bounded away from
zero.
Apply Proposition~\ref{prop:appx-propensity} and
Lemma~\ref{lem:appx-efficient-stability} with $P_t$ as the
distribution of the data and with the functions of $P$ as the
candidates.
The candidate solution is $\eta_0(\lambda)$, the candidate
hinge means \eqref{eq:appx-candidate-hinge} are $h^*$, and the
candidate score is $e$.
The constants do not depend on $t$, because the path is
admissible.
By part 4 of Lemma~\ref{lem:appx-efficient-stability}, for
every $\lambda\in\Lambda$ and almost every $x$ under $P_t$,
the conditional mean of $m^{e}(W,\lambda)$ under $P_t$ differs
from the conditional value under $P_t$ by at most
$C\,\delta_t(x)^2$.
Integrating under $P_t$ and using part 2 of
Lemma~\ref{lem:appx-regular-paths} gives, uniformly in
$\lambda\in\Lambda$,
\begin{equation}
\label{eq:appx-eff-bias}
    \E_{P_t}[m^{e}(W,\lambda)]
    =G_L(\lambda;P_t)+O(t^2).
\end{equation}
The function $m^{e}(\cdot,\lambda)$ does not depend on $t$,
so by part 1 of Lemma~\ref{lem:appx-regular-paths} and
\eqref{eq:appx-propensity-robust}, uniformly in
$\lambda\in\Lambda$,
\begin{equation}
\label{eq:appx-eff-linear}
    \E_{P_t}[m^{e}(W,\lambda)]
    =G_L(\lambda;P)+t\,\E_P[m^{e}(W,\lambda)\,a(W)]+o(|t|).
\end{equation}

Step 2.
Let $\beta_t=\beta_L(P_t)$ and $\beta_0=\beta_L(P)$.
By \eqref{eq:appx-eff-bias} and \eqref{eq:appx-eff-linear} at
$\lambda=\beta_0$, $G_L(\beta_0;P)=0$, and
$|\E_P[m^{e}(W,\beta_0)\,a(W)]|\leq C\,\|a\|_{P,2}$, we have
$G_L(\beta_0;P_t)=O(|t|)$.
The slope bound \eqref{eq:appx-G-linear-bounds} holds under
$P_t$ with $\E_{P_t}[\pi_L(X;P_t)]$, which is bounded away from
zero for small $t$ by \eqref{eq:appx-eff-share}, so
$\beta_t-\beta_0=O(|t|)$, and
$\beta_t\in\Lambda$ for small $t$.
Evaluating \eqref{eq:appx-eff-bias} and
\eqref{eq:appx-eff-linear} at $\lambda=\beta_t$ and using
$G_L(\beta_t;P_t)=0$ gives
\begin{equation}
\label{eq:appx-eff-root}
    G_L(\beta_t;P)
    =-t\,\E_P[m^{e}(W,\beta_t)\,a(W)]+o(|t|).
\end{equation}
By Proposition~\ref{prop:lee-derivative},
$G_L(\beta_t;P)=-M_L\,(\beta_t-\beta_0)+o(|t|)$.
By part 3 of Lemma~\ref{lem:appx-efficient-stability},
$m^{e}(w,\lambda)$ is Lipschitz in $\lambda$ with the constant
$C$, and $\E_P|a(W)|<\infty$, so the map
$\lambda\mapsto\E_P[m^{e}(W,\lambda)\,a(W)]$ is continuous.
Dividing \eqref{eq:appx-eff-root} by $-M_L\,t$ and letting
$t\to0$ gives
\begin{equation}
\label{eq:appx-eff-derivative}
    \frac{d}{dt}\,\beta_L(P_t)\Big|_{t=0}
    =(M_L)^{-1}\,\E_P[m^{e}(W,\beta_0)\,a(W)]
    =\E_P[\varphi_L^{e}(W)\,a(W)].
\end{equation}
The function $\varphi_L^{e}$ is bounded, and
$\E_P[\varphi_L^{e}(W)]=(M_L)^{-1}G_L(\beta_0;P)=0$ by
\eqref{eq:appx-propensity-robust}.
Hence $\varphi_L^{e}$ is an influence function of $\beta_L$
relative to the tangent set of $\mathcal P^{\mathrm{np}}$.

Step 3.
The tangent set of $\mathcal P^{\mathrm{np}}$ contains every
bounded function with mean zero, as the score of a linear
path, and these are dense in the mean-zero functions in
$L_2(P)$.
Two influence functions differ by a function orthogonal to
the tangent set, so the influence function is unique, and
$\varphi_L^{e}$ is the efficient influence function.
This proves part 1.

Step 4.
The tangent set of $\mathcal P^{e}$ is a subset of that of
$\mathcal P^{\mathrm{np}}$, so $\varphi_L^{e}$ is an
influence function relative to it.
Every score in the tangent set of $\mathcal P^{e}$ satisfies
$\E[a(W)\mid D,X]=\E[a(W)\mid X]$.
To see this, let $b$ be a bounded function of $x$.
Along a path in $\mathcal P^{e}$, the assignment probability
is $e(x)$ for every $t$, so
$\E_{P_t}[b(X)\{D-e(X)\}]=0$, and part 1 of
Lemma~\ref{lem:appx-regular-paths} gives
$\E_P[b(X)\{D-e(X)\}\,a(W)]=0$.
Since $b$ is arbitrary,
\begin{equation}
\label{eq:appx-eff-score-restriction}
\begin{split}
    0&=\E_P[\{D-e(X)\}\,a(W)\mid X]\\
    &=e(X)\{1-e(X)\}\,
    \big\{\E_P[a(W)\mid D=1,X]-\E_P[a(W)\mid D=0,X]\big\},
\end{split}
\end{equation}
and $e(X)\{1-e(X)\}>0$.
Conversely, the tangent set contains every bounded mean-zero
function with this property, as the score of a linear path.
Its closed linear span is therefore the set of mean-zero
functions
$a\in L_2(P)$ with $\E[a(W)\mid D,X]=\E[a(W)\mid X]$.
In \eqref{eq:appx-augmented-moment} at the functions of $P$,
the factors $D/e(X)$ and $(1-D)/(1-e(X))$ multiply residuals
with mean zero given $(D,X)$, and the selection residuals
\eqref{eq:if-residuals} have mean zero given
$(D,X)$.
Hence
\begin{equation}
\label{eq:appx-eff-conditional}
    \E[m^{e}(W,\beta_0)\mid D,X]
    =\min_{t\in\Pi(X)}\{\psi_L(t,X)-\beta_0\,t\}
    =\E[m^{e}(W,\beta_0)\mid X],
\end{equation}
so $\varphi_L^{e}$ lies in the closed linear span of the
tangent set of $\mathcal P^{e}$.
This proves part 2.

Step 5.
Subtracting \eqref{eq:appx-augmented-moment} from
\eqref{eq:ate-orthogonal-score} at the functions of $P$ and
using $D/e-1=(D-e)/e$ and $(1-D)/(1-e)-1=-(D-e)/(1-e)$ gives
\eqref{eq:appx-phi-decomposition}.
For every $a$ in the tangent set of $\mathcal P^{e}$,
\begin{equation}
\label{eq:appx-eff-orthogonal}
    \E\big[\{D-e(X)\}\,\kappa(X)\,a(W)\big]
    =\E\big[\kappa(X)\,\E[a(W)\mid X]\,
    \E[D-e(X)\mid X]\big]=0,
\end{equation}
so $\varphi_L$ satisfies \eqref{eq:appx-pathwise} for these
paths and is an influence function.
The same calculation with $\varphi_L^{e}$ in place of $a$,
which is allowed by \eqref{eq:appx-eff-conditional}, shows
that the two terms in \eqref{eq:appx-phi-decomposition} are
uncorrelated.
The variance of the second term is
$(M_L)^{-2}\,\E[e(X)\{1-e(X)\}\kappa(X)^2]$, which gives
\eqref{eq:appx-variance-gap}.
The last claim follows because $e(X)\{1-e(X)\}$ is bounded
away from zero.
\end{proof}

The next lemma verifies that the corrections
\eqref{eq:if-profile} and \eqref{eq:if-limits} are
conditional influence functions in the sense of
Definition~\ref{def:cif} and that such functions are unique.
The paths are the linear paths \eqref{eq:appx-paths} with
$\E[a(W)\mid X]=0$, and we write the path parameter as
$\epsilon$, as in Definition~\ref{def:cif}.
Definition~\ref{def:cif} asks for a derivative at almost
every covariate value, which differentiability in quadratic
mean does not deliver, so conditional influence functions are
defined through linear paths.
By part 4 of the lemma, this class of paths determines them
uniquely.
For a distribution $P'$ of the data, a share $t>0$, and
$H_d(q,x;P')$ the functions \eqref{eq:appx-H1} and
\eqref{eq:appx-H0} under $P'$, let
\begin{equation}
\label{eq:appx-psi-extended}
    \psi_L(t,x;P')
    =\max_{q\in\mathcal Y}\{q\,t-H_1(q,x;P')\}
    -\min_{q\in\mathcal Y}\{q\,t+H_0(q,x;P')\}.
\end{equation}
If the outcome distributions under $P'$ are supported on
$\mathcal Y$ and $t\leq\pi_U(x;P')$, the optimal cutoffs in
\eqref{eq:lee-ru} lie in $\mathcal Y$, and
\eqref{eq:appx-psi-extended} is the profile
$\psi_L(t,x)$ under $P'$.
The definition \eqref{eq:appx-psi-extended} extends the
profile to shares above $\pi_U(x;P')$, which is needed
because a path can lower the upper limit below a fixed share.

\begin{lemma}[Conditional influence functions in the selection model]
\label{lem:appx-cif}
Suppose Assumptions~\ref{ass:ate-overlap}
and~\ref{ass:ate-regularity} hold.
\begin{enumerate}
\item For $d\in\{0,1\}$ and almost every $x$,
  \begin{equation}
  \label{eq:appx-cif-selection}
      \frac{d}{d\epsilon}\,s_d(x;P_\epsilon)\Big|_{\epsilon=0}
      =\E[R_d(W)\,a(W)\mid X=x].
  \end{equation}
\item At almost every $x$ with $s_0(x)+s_1(x)\neq1$, the
  function $\phi_{\pi_L}$ in \eqref{eq:if-limits} satisfies
  \eqref{eq:cif-definition} for $\tau=\pi_L$.
  At almost every $x$ with $s_0(x)\neq s_1(x)$, the function
  $\phi_{\pi_U}$ in \eqref{eq:if-limits} satisfies
  \eqref{eq:cif-definition} for $\tau=\pi_U$.
\item For almost every $x$ and every
  $t\in(0,\pi_U(x)]$, the function $\phi_\psi(\cdot\,;t)$ in
  \eqref{eq:if-profile} satisfies
  \eqref{eq:cif-definition} for
  $\tau(x;P')=\psi_L(t,x;P')$.
\item If $\phi$ and $\phi'$ have conditional mean zero given
  $X$ and finite variance, and
  $\E[\phi(W)\,a(W)]=\E[\phi'(W)\,a(W)]$ for every bounded
  $a$ with $\E[a(W)\mid X]=0$, then $\phi(W)=\phi'(W)$ almost
  surely.
\end{enumerate}
\end{lemma}

\begin{proof}[Proof of Lemma~\ref{lem:appx-cif}]
Let $|a|\leq\bar a$ and $|\epsilon|\leq1/(2\bar a)$.
Since $\E[a(W)\mid X]=0$, the distribution of $X$ under
$P_\epsilon$ is that under $P$, and for every bounded
function $g$,
\begin{equation}
\label{eq:appx-cif-conditional}
    \E_{P_\epsilon}[g(W)\mid X=x]
    =\E\big[g(W)\,\{1+\epsilon\,a(W)\}\mid X=x\big].
\end{equation}

Part 1.
By \eqref{eq:appx-cif-conditional}, the assignment
probability under $P_\epsilon$ is
$e_\epsilon(x)=e(x)+\epsilon\,\E[D\,a(W)\mid X=x]$, which is
at least $\varepsilon/2$, and
\begin{equation}
\label{eq:appx-cif-s1}
    s_1(x;P_\epsilon)
    =\frac{\E[D\,S\,\{1+\epsilon\,a(W)\}\mid X=x]}
          {e_\epsilon(x)} .
\end{equation}
Differentiating at $\epsilon=0$ gives
\begin{equation}
\label{eq:appx-cif-s1-derivative}
    \frac{\E[D\,S\,a(W)\mid X=x]
    -s_1(x)\,\E[D\,a(W)\mid X=x]}{e(x)}
    =\E[R_1(W)\,a(W)\mid X=x].
\end{equation}
The control arm is the same with $1-D$ and $1-e(x)$.

Part 2.
By \eqref{eq:appx-cif-s1}, $s_d(x;P_\epsilon)$ is continuous
in $\epsilon$.
If $s_0(x)+s_1(x)>1$, then
$\pi_L(x;P_\epsilon)=s_0(x;P_\epsilon)+s_1(x;P_\epsilon)-1$
for small $\epsilon$, and part 1 gives the derivative
$\E[\{R_1(W)+R_0(W)\}\,a(W)\mid X=x]$.
If $s_0(x)+s_1(x)<1$, then $\pi_L(x;P_\epsilon)=0$ for small
$\epsilon$.
If $s_1(x)<s_0(x)$, then
$\pi_U(x;P_\epsilon)=s_1(x;P_\epsilon)$ for small $\epsilon$,
and if $s_0(x)<s_1(x)$, then
$\pi_U(x;P_\epsilon)=s_0(x;P_\epsilon)$.
In both cases part 1 gives the derivative
$\E[R_{d^\dagger(x)}(W)\,a(W)\mid X=x]$.

Part 3.
Fix $x$ and $t\in(0,\pi_U(x)]$, and suppress $x$.
By \eqref{eq:appx-cif-conditional},
\begin{equation}
\label{eq:appx-cif-H1}
    H_1(q;P_\epsilon)
    =\frac{\E[D\,S\,(q-Y)_+\,\{1+\epsilon\,a(W)\}\mid X=x]}
          {e_\epsilon(x)} .
\end{equation}
The numerator and the denominator are affine in $\epsilon$
with bounded coefficients, and the denominator is at least
$\varepsilon/2$.
Hence, for a constant $C$ and every $q\in\mathcal Y$,
\begin{equation}
\label{eq:appx-cif-H1-expansion}
    \big|H_1(q;P_\epsilon)-H_1(q)-\epsilon\,b_1(q)\big|
    \leq C\,\epsilon^2,
    \qquad
    b_1(q)=\E\Big[\frac{D}{e(X)}\,
    \big\{S\,(q-Y)_+-H_1(q)\big\}\,a(W)\ \Big|\ X=x\Big].
\end{equation}
The function $b_1$ is continuous in $q$.
Let $g_\epsilon(q)=q\,t-H_1(q;P_\epsilon)$, and let
$q_\epsilon$ be a maximizer of $g_\epsilon$ over
$\mathcal Y$.
The derivative of $g_0$ is strictly decreasing on $\mathcal Y$ by the density lower bound, so
its unique maximizer over $\mathcal Y$ is the cutoff
$\bar q_1(t,x)$ in \eqref{eq:if-cutoffs}, which we denote by
$\bar q_1$.
By \eqref{eq:appx-cif-H1-expansion}, $g_\epsilon$ converges
to $g_0$ uniformly on the compact set $\mathcal Y$, so
$q_\epsilon\to\bar q_1$ as $\epsilon\to0$.
Comparing the two maximal values at each other's maximizer
gives
\begin{equation}
\label{eq:appx-cif-sandwich}
    -\{H_1(\bar q_1;P_\epsilon)-H_1(\bar q_1)\}
    \leq\max_{q\in\mathcal Y}g_\epsilon(q)
    -\max_{q\in\mathcal Y}g_0(q)
    \leq-\{H_1(q_\epsilon;P_\epsilon)-H_1(q_\epsilon)\}.
\end{equation}
By \eqref{eq:appx-cif-H1-expansion}, the left-hand side is
$-\epsilon\,b_1(\bar q_1)+O(\epsilon^2)$ and the right-hand
side is $-\epsilon\,b_1(q_\epsilon)+O(\epsilon^2)$.
Dividing by $\epsilon$ and using
$b_1(q_\epsilon)\to b_1(\bar q_1)$ shows that the first term
of \eqref{eq:appx-psi-extended} has derivative
$-b_1(\bar q_1)$ at $\epsilon=0$.
The same argument for the control arm, with
$H_0(q;P_\epsilon)$, the factor $(1-D)/\{1-e(X)\}$, and the
minimizer $\bar q_0(t,x)$, shows that the second term has
derivative $b_0(\bar q_0)$, where
\begin{equation}
\label{eq:appx-cif-b0}
    b_0(q)=\E\Big[\frac{1-D}{1-e(X)}\,
    \big\{S\,(Y-q)_+-H_0(q)\big\}\,a(W)\ \Big|\ X=x\Big].
\end{equation}
Since $H_d(\bar q_d(t,x),x)=\bar h_d(t,x)$ in
\eqref{eq:if-hinges}, the derivative of
$\psi_L(t,x;P_\epsilon)$ at $\epsilon=0$ is
$-b_1(\bar q_1)-b_0(\bar q_0)
=\E[\phi_\psi(W;t)\,a(W)\mid X=x]$.
The function $\phi_\psi(W;t)$ is bounded and has conditional
mean zero given $(D,X)$.

Part 4.
Let $\Delta=\phi-\phi'$.
For $K>0$, let $g_K(W)=\Delta(W)\,\Ind\{|\Delta(W)|\leq K\}$
and $a_K(W)=g_K(W)-\E[g_K(W)\mid X]$, which is bounded and
has conditional mean zero given $X$.
Since $\E[\Delta(W)\mid X]=0$,
\begin{equation}
\label{eq:appx-cif-unique}
    0=\E[\Delta(W)\,a_K(W)]
    =\E\big[\Delta(W)^2\,\Ind\{|\Delta(W)|\leq K\}\big].
\end{equation}
Letting $K\to\infty$ gives $\Delta(W)=0$ almost surely.
\end{proof}

\begin{proof}[Proof of Proposition~\ref{thm:ate-general-if}]
By part 4 of Lemma~\ref{lem:appx-cif}, conditional influence
functions are unique.
For the profile, apply uniqueness first at positive rational
shares on $\{t\leq\pi_U(X)\}$, multiplying the test scores by
the indicator of this set. Continuity in the share then gives a
common version up to the random upper endpoint.
By parts 2 and 3, the functions $\phi_\psi$,
$\phi_{\pi_L}$, and $\phi_{\pi_U}$ in
Proposition~\ref{thm:ate-general-if} are therefore the functions
\eqref{eq:if-profile} and \eqref{eq:if-limits}, at every
covariate value at which the limit in question is
differentiable.
By parts 3 to 5 of Lemma~\ref{lem:appx-balancing} at
$\lambda=\beta_L$, the slack $r^*(x,\beta_L)$ is positive only
if $s_0(x)+s_1(x)-1\geq c_2>0$, and it is negative only if
$|s_1(x)-s_0(x)|\geq c_1>0$.
Hence each limit is differentiable at every covariate value
at which its weight in \eqref{eq:if-general} is nonzero, and
the function \eqref{eq:if-general} is the function
\eqref{eq:appx-eif}, as shown before
Theorem~\ref{thm:appx-efficiency}.
Part 1 of that theorem shows that it satisfies
\eqref{eq:if-definition} for every admissible path, and in
particular for the linear paths \eqref{eq:appx-paths}.
\end{proof}

By \eqref{eq:appx-H1} and \eqref{eq:appx-H0}, the two
numerators in \eqref{eq:appx-kappa} are the treated trimmed
total $L_1(\pi^*(x,\beta_L),x)$ and the control trimmed total
$U_0(\pi^*(x,\beta_L),x)$.
The estimator of Theorem~\ref{thm:appx-known-if}, which uses
the known assignment probability without the hinge
means, is therefore not efficient in general.
The estimator of Section~\ref{sec:nuisance-functions}, based on
the moment \eqref{eq:ate-efficient-score}, attains the
efficiency bound.

\subsection{When is the bound a sequential program?}
\label{app:general-sequential}
\label{sec:general-sequential}

In Proposition~\ref{lem:lee-no-monotonicity}, the bound is computed
in sequence.
The share of the target population is chosen from an
interval that depends on the selection probabilities alone,
and the outcomes are then allocated by trimming.
This subsection characterizes when the program
\eqref{eq:q-level} has this form, and when the observed
outcomes restrict the response types.
The outcome is discrete, as in
Section~\ref{sec:general-main-result}.

Maintain two conditions.
The restriction $\mathcal R_0$ concerns the treatment
response type $R_t$ alone, and the target population is
$\{R_t\in\mathcal R_t'\}$ for a set $\mathcal R_t'$ of
treatment response types.
A \emph{type table} at $x$ is a vector $\rho=(\rho_r)$ of
probabilities of the treatment response types.
Let $\mathcal P_0(x)$ denote the set of type tables that
reproduce the observed treatment probabilities,
\begin{equation}
\label{eq:seq-P0}
    \sum_{r:\,r(z)=d}\rho_r=\Pr(D=d\mid Z=z,X=x)
    \qquad\text{for all }z\in\mathcal Z,\ d\in\mathcal D,
\end{equation}
where $r(z)$ is the treatment taken by type $r$ under
assignment $z$.
Let $\mathcal P_1(x)\subseteq\mathcal P_0(x)$ denote the set
of type tables of the laws in $\mathcal C(x)$.
The corresponding sets of shares of the target population
are
\begin{equation}
\label{eq:seq-Pi}
    \Pi_0(x)=\Big\{\sum_{r\in\mathcal R_t'}\rho_r:\
    \rho\in\mathcal P_0(x)\Big\},
    \qquad
    \Pi_1(x)=\Big\{\sum_{r\in\mathcal R_t'}\rho_r:\
    \rho\in\mathcal P_1(x)\Big\}.
\end{equation}
The set $\Pi_0(x)$ uses the treatment data alone, and
$\Pi_1(x)$ is the set $\Pi(x)$ in
\eqref{eq:general-share-set}.
The observed outcomes restrict the types at $x$ when
$\mathcal P_1(x)$ is a strict subset of $\mathcal P_0(x)$.

For a treatment configuration $d$, the outcome $Y(d)$ of
type $r$ is revealed under the assignments $z$ with
$r(z)=d$.
Let
\begin{equation}
\label{eq:seq-cell}
    \xi_{z,d,x}(B)=\Pr(D=d,\,Y\in B\mid Z=z,X=x)
\end{equation}
denote the observed outcome measure of the cell $(z,d)$.
Form the matrix with one row for each assignment $z$ and
one column for each type $r$, with entry $\Ind\{r(z)=d\}$.
Discard the zero columns, group the types with identical
columns, and retain one column for each group.
Denote the resulting matrix by $B_d$, the groups by
$g\in\mathcal G_d$, and the share of group $g$ under a type
table $\rho$ by $s_g(\rho)=\sum_{r\in g}\rho_r$.

\begin{theorem}[Sequential representation]
\label{thm:general-sequential}
Suppose the conditions of
Theorem~\ref{thm:general-dinkelbach} and the two conditions
above hold.
For almost every $x$:
\begin{enumerate}
    \item A type table $\rho\in\mathcal P_0(x)$ belongs to
    $\mathcal P_1(x)$ if and only if, for every
    $d\in\mathcal D$, there are nonnegative measures
    $\sigma_g$, $g\in\mathcal G_d$, on $\mathcal Y$ with
    \begin{equation}
    \label{eq:seq-system}
        \sum_{g\in\mathcal G_d}(B_d)_{z,g}\,\sigma_g
        =\xi_{z,d,x}
        \quad\text{for all }z\in\mathcal Z,
        \qquad
        \sigma_g(\mathcal Y)=s_g(\rho)
        \quad\text{for all }g\in\mathcal G_d .
    \end{equation}
    \item If $B_d$ has full column rank for every
    $d\in\mathcal D$, then
    $\mathcal P_1(x)=\mathcal P_0(x)$ and
    $\Pi_1(x)=\Pi_0(x)$.
    \item Let $\mu_{d,x}$ and $\mu_{d',x}$ be finite measures
    on $\mathcal Y$ with mass at least $\sup\Pi_1(x)$, and
    let $L_d(t,x)$ and $U_{d'}(t,x)$ denote the smallest
    total of a sub-measure of $\mu_{d,x}$ with mass $t$ and
    the largest total of a sub-measure of $\mu_{d',x}$ with
    mass $t$.
    Let $\psi_L(t,x)$ be the function
    \eqref{eq:general-profile}.
    The representation
    \begin{equation}
    \label{eq:seq-representation}
        \min_{\omega\in\mathcal C(x)}(c-\lambda m)^\top \omega
        =\min_{t\in\Pi_1(x)}
        \{L_d(t,x)-U_{d'}(t,x)-\lambda t\}
    \end{equation}
    holds for every $\lambda\in\R$ if and only if
    \begin{equation}
    \label{eq:seq-profile-equality}
        \psi_L(t,x)=L_d(t,x)-U_{d'}(t,x)
        \qquad\text{for every }t\in\Pi_1(x).
    \end{equation}
\end{enumerate}
\end{theorem}

Part 1 states that the joint law of types and outcomes never
has to be chosen jointly across treatment configurations.
A type table extends to a compatible law exactly when, for
each $d$ separately, the cell measures of $Y(d)$ decompose
into group measures with the masses that the table
prescribes.
The system \eqref{eq:seq-system} is where the outcomes can
restrict the types.
Part 2 gives a condition under which they cannot: with full
column rank, the group masses are determined by the cell
masses, and every type table in $\mathcal P_0(x)$ passes.
Part 3 states that the two-step form of
Proposition~\ref{lem:lee-no-monotonicity} holds exactly when the
profile equals the difference of the two trims at every
feasible share.
Joint attainability of arbitrary pairs of sub-measures, as in
the completion argument of Lemma~\ref{lem:appx-completion},
is sufficient for this equality.
The equality by itself does not imply it.

The examples fall into three cases.
In the selection model of Section~\ref{sec:lee-selection}
and in mediation models with a single mediator category,
each observed potential outcome of a given type is revealed in only one assignment cell, every $B_d$ has full column rank, and the
outcomes do not restrict the types.
The representation \eqref{eq:seq-representation} holds with
$\Pi_1(x)=\Pi_0(x)$ and with the two selected-outcome
measures.
In Example~\ref{ex:kline-walters}, the rank condition also
holds, the share is a single point, and
\eqref{eq:seq-representation} holds with $\mu_{h,x}$ equal
to the pooled complier measure $\xi_{1,h,x}-\xi_{0,h,x}$.
In Example~\ref{ex:cheng-small}, the four types generate
four distinct columns for $Y(0)$ and only three control
cells, so $B_0$ does not have full column rank.
The control outcomes then restrict the share of joint
compliers: the interval \eqref{eq:cs-share-interval} is
$\Pi_1(x)$, and it can be a strict subset of $\Pi_0(x)$.
The representation \eqref{eq:seq-representation} still holds
on $\Pi_1(x)$, by the unrestricted coupling of the active outcomes in \eqref{eq:discrete-active}.
It can fail if $\Pi_1(x)$ is replaced by the interval
$\Pi_0(x)$ computed from the treatment probabilities alone.

\begin{proof}[Proof of Theorem~\ref{thm:general-sequential}]
Fix $x$ outside a null set on which $\mathcal C(x)$ is empty.

Part 1.
Let $\omega\in\mathcal C(x)$ have type table $\rho$.
For a configuration $d$ and a group $g\in\mathcal G_d$, let
$\sigma_g(B)$ be the probability under $\omega$ that the type
belongs to $g$ and $Y(d)\in B$.
Then $\sigma_g(\mathcal Y)=s_g(\rho)$.
Under assignment $z$, the cell $(z,d)$ consists of the types
with $r(z)=d$, which are the groups with $(B_d)_{z,g}=1$, and
their outcome is $Y(d)$.
Hence \eqref{eq:discrete-record} gives the first equation in
\eqref{eq:seq-system}.
Conversely, let $\rho\in\mathcal P_0(x)$, and for every $d$ let
$(\sigma_g)_{g\in\mathcal G_d}$ solve \eqref{eq:seq-system}.
For a type $r$ with $\rho_r>0$ that belongs to a group
$g\in\mathcal G_d$, let $F_{r,d}=\sigma_g/s_g(\rho)$, a
probability measure on $\mathcal Y$.
For a type whose column for $d$ is zero, let $F_{r,d}$ be
any probability measure on $\mathcal Y$.
For zero-probability types choose arbitrary marginals.
In the calculation below omit groups of zero mass from the
middle sum, since their measures vanish.
Define $\omega$ by drawing the type from $\rho$ and, given the type
$r$, drawing the outcomes $Y(d)$, $d\in\mathcal D$,
independently from $F_{r,d}$.
This law is supported on $\mathcal R_0$, because
$\mathcal R_0$ restricts the treatment response type alone.
The outcome measure of the cell $(z,d)$ under $\omega$ is
\begin{equation}
\label{eq:appx-seq-cell}
    \sum_{r:\,r(z)=d}\rho_r\,F_{r,d}
    =\sum_{g\in\mathcal G_d}(B_d)_{z,g}
    \sum_{r\in g}\rho_r\,\frac{\sigma_g}{s_g(\rho)}
    =\sum_{g\in\mathcal G_d}(B_d)_{z,g}\,\sigma_g
    =\xi_{z,d,x},
\end{equation}
so $\omega$ satisfies \eqref{eq:discrete-record} and
$\omega\in\mathcal C(x)$ with type table $\rho$.

Part 2.
Let $\omega^0\in\mathcal C(x)$, with type table $\rho^0$ and group
measures $\sigma^0_g$ for the configuration $d$, as in the
first half of part 1.
Let $\rho\in\mathcal P_0(x)$.
Both $\rho$ and $\rho^0$ satisfy \eqref{eq:seq-P0}, and the total
mass of the cell $(z,d)$ is $\Pr(D=d\mid Z=z,X=x)$, so
\begin{equation}
\label{eq:appx-seq-masses}
    \sum_{g\in\mathcal G_d}(B_d)_{z,g}\,s_g(\rho)
    =\sum_{g\in\mathcal G_d}(B_d)_{z,g}\,s_g(\rho^0)
    \qquad\text{for all }z\in\mathcal Z .
\end{equation}
If $B_d$ has full column rank, then $s_g(\rho)=s_g(\rho^0)$ for
every $g\in\mathcal G_d$.
The measures $\sigma^0_g$ therefore solve
\eqref{eq:seq-system} for the table $\rho$.
This holds for every $d$, so $\rho\in\mathcal P_1(x)$ by
part 1.
The equality of the share sets follows.

Part 3.
By Proposition~\ref{prop:general-convexity}, $\Pi_1(x)$ is a
compact interval, and the function $\psi_L(\cdot,x)$ is
convex and continuous on it.
By part 3 of Lemma~\ref{lem:appx-extremal}, the function
$t\mapsto L_d(t,x)-U_{d'}(t,x)$ is convex and continuous on
$\Pi_1(x)$.
Let $f_1$ equal $\psi_L(\cdot,x)$ on $\Pi_1(x)$ and $+\infty$
elsewhere, and let $f_2$ equal $L_d(\cdot,x)-U_{d'}(\cdot,x)$
on $\Pi_1(x)$ and $+\infty$ elsewhere.
Both are proper, convex, and lower semicontinuous.
Grouping the laws in $\mathcal C(x)$ by their share gives
\begin{equation}
\label{eq:appx-seq-conjugate}
    \min_{\omega\in\mathcal C(x)}(c-\lambda m)^\top \omega
    =\min_{t\in\Pi_1(x)}\{\psi_L(t,x)-\lambda t\}
    =-f_1^*(\lambda),
\end{equation}
where $f^*(\lambda)=\sup_t\{\lambda t-f(t)\}$ is the convex
conjugate.
The right-hand side of \eqref{eq:seq-representation} is
$-f_2^*(\lambda)$.
Hence \eqref{eq:seq-representation} holds for every
$\lambda$ if and only if $f_1^*=f_2^*$.
A proper, convex, lower semicontinuous function equals the
conjugate of its conjugate, so $f_1^*=f_2^*$ if and only if
$f_1=f_2$, which is \eqref{eq:seq-profile-equality}.
\end{proof}

\subsection{Inference in Example~\ref{ex:kline-walters}}
\label{app:kw-inference}

The bound \eqref{eq:kw-bound} is an explicit ratio, and it
has a standard limit theory when the outcome is continuous.
Suppose the outcome takes values in a compact interval
$\mathcal Y$, the pooled complier measure
$\xi_{1,h,x}-\xi_{0,h,x}$ has a density that is positive on $\mathcal Y$ and bounded
above by $\overline f$, and
$\varepsilon\leq e_z(x)\leq1-\varepsilon$.
Take the assignment probabilities as known. Let $\iota_z(W)=\Ind\{Z=z\}/e_z(X)$, let
$\gamma_{z}(x)=\Pr(D=j\mid Z=z,X=x)$, so that
$\pi_j(x)=\gamma_0(x)-\gamma_1(x)$, and let $\tau(x)$ be the cutoff
below which the pooled complier measure has mass $\pi_j(x)$.
For candidate functions $(\tau,\gamma_0,\gamma_1)$, define the share
moment
\begin{equation}
\label{eq:appx-kw-d}
    d_j(W)
    =\gamma_0(X)-\gamma_1(X)
    +\iota_0(W)\{\Ind\{D=j\}-\gamma_0(X)\}
    -\iota_1(W)\{\Ind\{D=j\}-\gamma_1(X)\}
\end{equation}
and the numerator moment
\begin{equation}
\label{eq:appx-kw-n}
\begin{split}
    n_j(W)
    ={}&\tau(X)\,d_j(W)
    -\{\iota_1(W)-\iota_0(W)\}\,
    \Ind\{D=h\}\,\big(\tau(X)-Y\big)_+\\
    &-\{\iota_0(W)-\iota_1(W)\}\,\Ind\{D=j\}\,Y .
\end{split}
\end{equation}

\begin{corollary}[Inference for the sub-LATE bound]
\label{cor:appx-kw}
Under the conditions above and
\eqref{eq:kw-monotonicity}, suppose $\E[\pi_j(X)]>0$.
\begin{enumerate}
\item At the true functions,
  $\E[d_j(W)]=\E[\pi_j(X)]$ and $\E[n_j(W)]$ equals the
  numerator of \eqref{eq:kw-bound}.
\item For candidate functions
  $(\widetilde\tau,\widetilde\gamma_0,\widetilde\gamma_1)$ with
  $\widetilde\tau(x)\in\mathcal Y$,
  \begin{equation}
  \label{eq:appx-kw-bias}
      \big|\E[\widetilde n_j(W)\mid X=x]
      -\E[n_j(W)\mid X=x]\big|
      \leq\frac{\overline f}{2}\,
      \{\widetilde\tau(x)-\tau(x)\}^2,
  \end{equation}
  and $\E[\widetilde d_j(W)\mid X=x]=\pi_j(x)$.
\item Let $\widehat\beta_{L,j}$ be the ratio of the
  cross-fitted sample averages of $n_j$ and $d_j$, with the
  folds of Section~\ref{sec:nuisance-functions}.
  If the fitted functions are bounded as above,
  $\|\widehat\tau_v-\tau\|_2=o_p(n^{-1/4})$, and
  $\|\widehat\gamma_{z,v}-\gamma_z\|_2=o_p(1)$ for every fold, then
  \begin{equation}
  \label{eq:appx-kw-clt}
      \sqrt n\,(\widehat\beta_{L,j}-\beta_{L,j})
      \rightsquigarrow N\Big(0,\
      \frac{\E[\{n_j(W)-\beta_{L,j}\,d_j(W)\}^2]}
      {\E[\pi_j(X)]^2}\Big).
  \end{equation}
\end{enumerate}
\end{corollary}

\begin{proof}[Proof of Corollary~\ref{cor:appx-kw}]
Fix $x$ and write $\xi^{h}=\xi_{1,h,x}-\xi_{0,h,x}$ and
$H(\tau)=\int(\tau-y)_+\,d\xi^{h}(y)$.
Since $\E[\iota_z(W)\Ind\{D=k\}g(Y)\mid X=x]
=\int g\,d\xi_{z,k,x}$, the conditional mean of
$\widetilde d_j(W)$ is
$\widetilde\gamma_0-\widetilde\gamma_1+(\gamma_0-\widetilde\gamma_0)
-(\gamma_1-\widetilde\gamma_1)=\pi_j(x)$ for every candidate, and the
conditional mean of $\widetilde n_j(W)$ is
\begin{equation}
\label{eq:appx-kw-mean}
    \widetilde\tau(x)\,\pi_j(x)-H(\widetilde\tau(x))
    -\int y\,d(\xi_{0,j,x}-\xi_{1,j,x})(y).
\end{equation}
By part 2 of Lemma~\ref{lem:appx-extremal},
$\max_\tau\{\tau\,\pi_j(x)-H(\tau)\}=L^{h}(\pi_j(x),x)$, with
the maximum attained at $\tau(x)$.
This gives part 1.
The function $\tau\mapsto\tau\,\pi_j(x)-H(\tau)$ is concave
with derivative $\pi_j(x)-\xi^{h}((-\infty,\tau])$, which is
zero at $\tau(x)$ and has Lipschitz constant $\overline f$.
A second-order expansion gives \eqref{eq:appx-kw-bias}.
For part 3, condition on the observations outside a fold.
The fitted moments are bounded, and they converge to the
true ones in $L_2(P)$, because the hinge is Lipschitz in the
cutoff and the residuals are linear in the fitted
probabilities.
By part 2, the conditional mean of the fitted numerator
differs from that of the true one by
$O(\|\widehat\tau_v-\tau\|_2^2)=o_p(n^{-1/2})$, and the
conditional mean of the fitted share moment has no error.
Chebyshev's inequality, applied fold by fold, shows that the
cross-fitted averages of $n_j$ and $d_j$ equal the averages
of the true moments up to $o_p(n^{-1/2})$.
The central limit theorem and the delta method for a ratio
with denominator $\E[\pi_j(X)]>0$ give
\eqref{eq:appx-kw-clt}.
\end{proof}

\section{Uniform inference under a margin condition}
\label{app:uniform}

Theorem~\ref{thm:affine-root} fixes the distribution $P$ as the
sample size increases. We now allow the data-generating process
to change with the sample size. Write $N$ for the sample size
(denoted by $n$ above). In row $N$ we observe
$W_{N1},\ldots,W_{NN}$ drawn independently from a common law
$P_N\in\mathcal P_N$. Both the law of $X$ and the conditional
law of $(Y,D,Z)$ given $X$ may change with $N$. We impose no
convergence of $P_N$ to a limiting distribution.

We study the usual two-sided Wald interval for the sharp lower
endpoint in the finite-outcome model of
Section~\ref{sec:general-dinkelbach}. The estimator is the
cross-fitted affine root of Appendix~\ref{app:finite-est}.
Throughout this appendix $P$ denotes a possible law in row $N$.
Write $\beta_P=\beta_L(P)$, $M_P=M_L(P)$ and
$\varphi_P=\varphi_L^{\mathrm{gen}}$ evaluated at $P$ as in
\eqref{eq:general-eif}. Let $V_P=\E_P[\varphi_P^2]$.
All centering and scaling below use the law in the current row.

For a fixed price the conditional program chooses a dual vertex
by comparing its value with those of the other vertices.
Let $D_P(x)$ be the difference between the two largest values of
$\nu^\top b_P(x)$ among distinct vertices
$\nu\in\mathcal T(\beta_P)$, where $b_P$ is the true right-hand
side. Count ties separately, so the gap is zero at a tie for
first place. Set the gap to infinity if there is only one
vertex. A small gap means that a small error in the estimated
cell probabilities may change the maximizing vertex.

\begin{assumption}[Uniform regularity and margin]
\label{ass:uniform-discrete}
Maintain the conditions of Theorem~\ref{thm:general-efficiency}
for each $P\in\mathcal P_N$. The finite response-type system
$(A,c,m)$, the retained rows and the ordering of bases are fixed.
The following conditions hold with constants independent of
$N$ and $P$.
\begin{enumerate}[label=(\roman*)]
\item There are $\varepsilon,m_0,v_0>0$ such that
\[
 \min_z e_{z,P}(X)\geq\varepsilon\quad P\text{-a.s.},
 \qquad \underline M(P)\geq m_0,\qquad V_P\geq v_0,
\]
where $\underline M(P)$ is defined in \eqref{eq:general-delta}.
\item Fix a compact price interval $\Lambda$ containing the extreme
gains in its interior. Let $\mathcal B$ consist of its endpoints
and all prices in $\Lambda$ at which the list of dual feasible
bases is not locally constant. For some $d_0>0$,
$\operatorname{dist}(\beta_P,\mathcal B)\geq d_0$.
\item For some $C_D,s_0,\alpha>0$,
\begin{equation}
\label{eq:uniform-margin}
 P\{D_P(X)\leq s\}\leq C_Ds^\alpha,
 \qquad 0<s\leq s_0 .
\end{equation}
\item Use a fixed number of folds, independent of the data,
with sizes at least a fixed positive fraction of $N$.
Each fit uses only the corresponding training observations
and independent auxiliary randomness. The fitted probabilities
satisfy $\widehat b_v\in\mathcal K$ and
$\widehat e_{z,v}\geq\varepsilon/2$ almost surely. For common
deterministic rates $r_N,q_N\to0$,
\begin{align*}
 \max_v\|\widehat b_v-b_P\|_{P,\infty}&=O_{\mathcal P}(r_N),&
 \max_v\|\widehat e_v-e_P\|_{P,2}&=O_{\mathcal P}(q_N),\\
 \sqrt N\,(r_N^{1+\alpha}+r_N q_N)&\longrightarrow0 .
\end{align*}
Here $\mathcal K$ is the convex hull of the columns of $A$.
The norms refer to a fresh draw of $X$ under $P$, holding the
fits fixed. The first is the essential supremum of the Euclidean
error. For known assignment take $\widehat e_v=e_P$ and $q_N=0$.
\end{enumerate}
\end{assumption}

We write $T_N=O_{\mathcal P}(a_N)$ if for every $\eta>0$
there is a finite $K$ such that
$\sup_{P\in\mathcal P_N}\Pr_P(|T_N|>Ka_N)<\eta$
for all sufficiently large $N$. For $o_{\mathcal P}(a_N)$ the
probability tends to zero for each $K>0$. Here $\Pr_P$ includes
the randomness of the sample, the partition and the fits.

Relative to Theorem~\ref{thm:affine-root}, part (i) keeps
identification, overlap and the asymptotic variance uniformly
away from zero. Part (ii) gives a neighborhood of common width
around each root. The roots may lie in different components of
$\Lambda\setminus\mathcal B$. Part (iii) controls near ties
across covariate values at the true price. Pointwise uniqueness
alone allows an increasing fraction of observations to approach
a tie as $N$ grows. Part (iv) requires the same first-stage
rates over the whole class. For instance, with $\alpha=1$ and
known assignment, $r_N=o(N^{-1/4})$ suffices.

Let $\widehat m_i(\lambda)$ denote the fitted moment
\eqref{eq:general-efficient-moment} used in
$\widehat H(\lambda)$. Define
\[
 \widehat V=\frac{1}{N\widehat J^2}
 \sum_{i=1}^N\widehat m_i(\widehat\beta^e)^2,
 \qquad
 C_N=\left[\widehat\beta^e\ \pm\
 z_{1-\eta/2}\sqrt{\widehat V/N}\right],
 \qquad 0<\eta<1 .
\]
Use the affine continuation of the fitted moments from the
selected component. If the preliminary root or its component
cannot be selected uniquely, or studentization is undefined,
report $\Lambda$ and set undefined statistics to zero.
These events have uniformly vanishing probability.

\begin{theorem}[Uniform Wald inference]
\label{thm:uniform-discrete}
Under Assumption~\ref{ass:uniform-discrete},
\[
 \sqrt N(\widehat\beta^e-\beta_P)
 =\frac{1}{\sqrt N}\sum_{i=1}^N\varphi_P(W_{Ni})
 +o_{\mathcal P}(1),
 \qquad \widehat V-V_P=o_{\mathcal P}(1).
\]
Furthermore,
\[
 \sup_{P\in\mathcal P_N}\sup_{z\in\R}
 \left|\Pr_P\left\{
 \frac{\sqrt N(\widehat\beta^e-\beta_P)}{\sqrt{\widehat V}}
 \leq z\right\}-\Phi(z)\right|\longrightarrow0 ,
\]
where $\Phi$ is the standard normal distribution function.
In particular, the interval is honest for the lower endpoint,
\[
 \liminf_{N\to\infty}\inf_{P\in\mathcal P_N}
 \Pr_P\{\beta_L(P)\in C_N\}\geq1-\eta .
\]
\end{theorem}

\begin{proof}[Proof of Theorem~\ref{thm:uniform-discrete}]
The proof follows that of Theorem~\ref{thm:affine-root} and
uses the bounds of Lemmas~\ref{lem:appx-fitted-moment}
and~\ref{lem:appx-component}, which are not asymptotic.
The constants $C_0$, $C_1$, $K_1,\ldots,K_4$, and $K_v$ of
Appendix~\ref{app:finite-est} depend only on $(A,c,m)$,
$\Lambda$, and $\varepsilon$, and therefore not on $P$ or
$N$.
For $P\in\mathcal P_N$, let $\mathcal I_P$ denote the
component that contains $\beta_P$, and let
$l_P=\beta_P-d_0/2$ and $u_P=\beta_P+d_0/2$, which lie in
$\mathcal I_P$ by part (ii) of
Assumption~\ref{ass:uniform-discrete}.
Let $m_P(W)$ and $\widehat m_v(W,\lambda)$ denote the moments
$m^{0}(W,\beta_P)$ and $\widetilde m(W,\lambda)$ of
Lemma~\ref{lem:appx-fitted-moment} under $P$, with
$\mathcal I_P$ in place of $\mathcal I_0$,
$\widetilde b=\widehat b_v$, and
$\widetilde e=\widehat e_v$, so that
$\varphi_P=m_P/M_P$.
Let $R_v$ and $Q_v$ denote the errors
\eqref{eq:appx-affine-errors} under $P$, and let
$\mathcal T_v$ be as in the proof of
Theorem~\ref{thm:affine-root}.
We use the following fact repeatedly.
If $0\leq p_N\leq\min\{1,\xi_N\}$ and
$\xi_N=o_{\mathcal P}(1)$, then
$\sup_{P\in\mathcal P_N}\E_P[p_N]\to0$, because
$\E_P[p_N]\leq\tau+\Pr_P\{\xi_N>\tau\}$ for every $\tau>0$.

Step 1: the component.
By \eqref{eq:appx-component-prob} with
$\underline M(P)\geq m_0$ and
$\operatorname{dist}(\beta_P,\mathcal B)\geq d_0$,
\begin{equation}
\label{eq:uniform-component}
    \Pr_P\{\widehat{\mathcal I}\neq\mathcal I_P\}
    \leq\Pr_P\Big\{\max_vR_v>\frac{m_0d_0}{8C_0}\Big\}
    +\Pr_P\Big\{S_N>\frac{m_0d_0}{8}\Big\}
    +\Ind\Big\{\frac{1}{N\,m_0}\geq\frac{d_0}{2}\Big\}.
\end{equation}
The first term converges to zero uniformly in $P$, because
$\max_vR_v=O_{\mathcal P}(r_N)$ and $r_N\to0$.
By \eqref{eq:appx-Sn-bound} with $\tau=m_0d_0/24$, the
second term is at most
$(|\Lambda|/\tau+1)\,K_v^2/(N\tau^2)$, which does not depend
on $P$ and converges to zero.
The third term is zero for large $N$.
Hence
$\sup_{P\in\mathcal P_N}
\Pr_P\{\widehat{\mathcal I}\neq\mathcal I_P\}\to0$.
On the event $\{\widehat{\mathcal I}=\mathcal I_P\}$, the
statistics $\widehat J$, $\widehat\beta^{e}$, and
$\widehat V$ coincide with those computed with
$\mathcal I_P$, $l_P$, and $u_P$.
It therefore suffices to prove the theorem for the latter,
for which we keep the same notation.

Step 2: the criterion at the bound.
The decomposition \eqref{eq:appx-affine-decomposition} holds
with $\beta_P$, $m_P$, and $N$ in place of $\beta_L$,
$m^{0}(\cdot,\beta_L)$, and $n$.
Let
$\xi_{N,v}=K_4(R_v^2+Q_v^2)+4K_1^2C_D(2C_0R_v)^{\alpha}$.
By part (iv) of Assumption~\ref{ass:uniform-discrete},
$\xi_{N,v}=o_{\mathcal P}(1)$ and
$\Pr_P\{2C_0R_v>s_0\}\to0$ uniformly in $P$.
By \eqref{eq:appx-affine-L2} and Chebyshev's inequality, on
the event $\{2C_0R_v\leq s_0\}$ and for every $\tau>0$,
\begin{equation}
\label{eq:uniform-chebyshev}
    \Pr_P\Big\{\sqrt N\,\big|(P_{N,v}-P)\,
    \{\widehat m_v(\cdot,\beta_P)-m_P\}\big|>\tau
    \ \Big|\ \mathcal T_v\Big\}
    \leq\min\Big\{1,\frac{\xi_{N,v}}{c_V\,\tau^2}\Big\},
\end{equation}
where $c_V$ is the lower bound on the fold proportions.
By the fact stated above, the unconditional probability
converges to zero uniformly in $P$.
By \eqref{eq:appx-affine-bias-root}, on the same event,
\begin{equation}
\label{eq:uniform-bias}
    \sqrt N\,\big|P\,\widehat m_v(\cdot,\beta_P)\big|
    \leq\sqrt N\,\big\{C_D(2C_0R_v)^{1+\alpha}
    +K_3R_vQ_v\big\}
    =O_{\mathcal P}\big(\sqrt N\,(r_N^{1+\alpha}+r_Nq_N)\big)
    =o_{\mathcal P}(1).
\end{equation}
Since the number of folds is fixed,
\begin{equation}
\label{eq:uniform-criterion}
    \sqrt N\,\widehat H(\beta_P)
    =\frac{1}{\sqrt N}\sum_{i=1}^Nm_P(W_{Ni})
    +o_{\mathcal P}(1).
\end{equation}

Step 3: the slope.
Let $\lambda\in\{l_P,u_P\}$.
In the decomposition \eqref{eq:appx-affine-endpoint}, the
first term in braces has conditional mean zero and
conditional variance at most $K_1^2/(c_VN)$, so by
Chebyshev's inequality it exceeds $\tau$ in absolute value
with probability at most $K_1^2/(c_VN\tau^2)$, uniformly in
$P$.
By \eqref{eq:appx-affine-bias}, the second term is at most
$2C_0R_v+K_3R_vQ_v=o_{\mathcal P}(1)$.
Hence
$\widehat H(\lambda)-G_{L,P}(\lambda)=o_{\mathcal P}(1)$ at
both prices.
By part 3 of Lemma~\ref{lem:appx-bases} and
Proposition~\ref{prop:general-derivative}, $G_{L,P}$ is
affine on $[l_P,u_P]$ with slope $-M_P$, and
$u_P-l_P=d_0$ does not depend on $P$.
Therefore
\begin{equation}
\label{eq:uniform-slope}
    \widehat J-M_P
    =\frac{\{\widehat H(l_P)-G_{L,P}(l_P)\}
    -\{\widehat H(u_P)-G_{L,P}(u_P)\}}{d_0}
    =o_{\mathcal P}(1).
\end{equation}
Since $M_P\geq\underline M(P)\geq m_0$,
$\sup_{P\in\mathcal P_N}\Pr_P\{\widehat J\leq m_0/2\}\to0$.

Step 4: the expansion.
On the event $\{\widehat J>0\}$, the identity
\eqref{eq:appx-affine-identity} gives
$\widehat\beta^{e}-\beta_P=\widehat H(\beta_P)/\widehat J$.
Let $Z_N=N^{-1/2}\sum_im_P(W_{Ni})$.
The function $m_P$ has mean zero under $P$ and is bounded by
$K_1$, so $\E_P[Z_N^2]\leq K_1^2$ and
$Z_N=O_{\mathcal P}(1)$.
By \eqref{eq:uniform-criterion} and
\eqref{eq:uniform-slope},
\begin{equation}
\label{eq:uniform-expansion}
    \sqrt N\,(\widehat\beta^{e}-\beta_P)
    =\frac{Z_N+o_{\mathcal P}(1)}{M_P+o_{\mathcal P}(1)}
    =\frac{Z_N}{M_P}+o_{\mathcal P}(1)
    =\frac{1}{\sqrt N}\sum_{i=1}^N\varphi_P(W_{Ni})
    +o_{\mathcal P}(1),
\end{equation}
where the second equality uses $M_P\geq m_0$.
This is the first claim of the theorem.

Step 5: the variance.
By part 1 of Lemma~\ref{lem:appx-fitted-moment} and
\eqref{eq:uniform-expansion},
$\max_i|\widehat m_i(\widehat\beta^{e})-\widehat m_i(\beta_P)|
\leq K_2\,|\widehat\beta^{e}-\beta_P|=o_{\mathcal P}(1)$.
Conditional on $\mathcal T_v$ and on the event
$\{2C_0R_v\leq s_0\}$, the mean of
$P_{N,v}\{\widehat m_v(\cdot,\beta_P)-m_P\}^2$ is at most
$\xi_{N,v}$, so by Markov's inequality and the fact stated
above,
$N^{-1}\sum_i\{\widehat m_i(\beta_P)-m_P(W_{Ni})\}^2
=o_{\mathcal P}(1)$.
The variables $m_P(W_{Ni})^2$ are bounded by $K_1^2$, so by
Chebyshev's inequality
$N^{-1}\sum_im_P(W_{Ni})^2-\E_P[m_P^2]
=O_{\mathcal P}(N^{-1/2})$.
All the moments are bounded by $K_1$, so the Cauchy--Schwarz
inequality gives
$N^{-1}\sum_i\widehat m_i(\widehat\beta^{e})^2
-\E_P[m_P^2]=o_{\mathcal P}(1)$.
Dividing by $\widehat J^2$ and using \eqref{eq:uniform-slope},
$M_P\geq m_0$, and $V_P=\E_P[m_P^2]/M_P^2$ gives
$\widehat V-V_P=o_{\mathcal P}(1)$.

Step 6: the normal approximation.
The summands $\varphi_P(W_{Ni})$ are i.i.d.\ under $P$ with
mean zero, variance $V_P\geq v_0$, and absolute value at
most $K_1/m_0$.
By the Berry--Esseen inequality, with an absolute constant
$C_{\mathrm{BE}}$,
\begin{equation}
\label{eq:uniform-berry-esseen}
    \sup_{z\in\R}\Big|\Pr_P\Big\{
    \frac{1}{\sqrt{N\,V_P}}\sum_{i=1}^N\varphi_P(W_{Ni})\leq z
    \Big\}-\Phi(z)\Big|
    \leq\frac{C_{\mathrm{BE}}\,(K_1/m_0)^3}{v_0^{3/2}\sqrt N}.
\end{equation}
Let $U_N$ denote the standardized sum in
\eqref{eq:uniform-berry-esseen} and $T_N$ the studentized
statistic of the theorem.
By \eqref{eq:uniform-expansion}, Step 5, and
$V_P\geq v_0$,
$T_N=U_N\,(V_P/\widehat V)^{1/2}+o_{\mathcal P}(1)
=U_N+o_{\mathcal P}(1)$, because $U_N=O_{\mathcal P}(1)$.
For every $\tau>0$ and $z\in\R$,
\begin{equation}
\label{eq:uniform-smoothing}
    \Pr_P\{U_N\leq z-\tau\}-\Pr_P\{|T_N-U_N|>\tau\}
    \leq\Pr_P\{T_N\leq z\}
    \leq\Pr_P\{U_N\leq z+\tau\}+\Pr_P\{|T_N-U_N|>\tau\}.
\end{equation}
The function $\Phi$ is Lipschitz with constant
$(2\pi)^{-1/2}$, so by \eqref{eq:uniform-berry-esseen} the
two outer terms differ from $\Phi(z)$ by at most
$\tau+C_{\mathrm{BE}}(K_1/m_0)^3v_0^{-3/2}N^{-1/2}
+\Pr_P\{|T_N-U_N|>\tau\}$, uniformly in $z$.
Taking the supremum over $P\in\mathcal P_N$, letting
$N\to\infty$, and then $\tau\downarrow0$ gives the uniform
normal approximation.
The coverage statement follows by evaluating it at
$z=\pm z_{1-\eta/2}$.
\end{proof}

\section{\texorpdfstring{Estimating the general bound with a scalar\\ continuous outcome}{Estimating the general bound with a scalar continuous outcome}}
\label{app:continuous-Q}

Theorem~\ref{thm:general-measures} expresses the sharp lower
bound as the root of an average of conditional programs over
probability measures. When the outcome is scalar, one can
approximate each program by a finite linear program. The
regressions needed for this implementation are conditional
probabilities of observed events. We give a consistency result
for a fixed data-generating process as the outcome grid becomes
finer.
The construction parallels the partition of the outcome
support in \citet[Section~5]{BaiMoon}, who use it to test a
hypothesized value of the parameter.

Maintain the assumptions of Theorem~\ref{thm:general-measures},
including the additional conditions in part 4. Take
$\mathcal Y=[a,b]$ with $a<b$, and write $L=b-a$.
The restriction $\mathcal R_0$ may involve the potential
outcomes. Membership in the target population depends only
on the treatment response type. For the contrast
$g(r)=y(d)-y(d')$, all possible effects lie in $[-L,L]$.

\subsection{From conditional distributions to a finite program}

For each assignment $z$ and treatment $k$, define
\[
 F_{zk}(y,x)=\Pr(Y\leq y,D=k\mid Z=z,X=x).
\]
The mass $F_{zk}(b,x)$ is the probability of receiving $k$
under assignment $z$. Normalizing each curve to end at one
would discard this information.

Choose thresholds $a=y_0<y_1<\cdots<y_J=b$ with mesh
$h=\max_j(y_j-y_{j-1})$. Use bins $[a,y_1]$ and
$(y_{j-1},y_j]$ for $j\geq2$. Form a cell by fixing the
treatment response type and the bin of each potential outcome.
Keep a cell only if it intersects $\mathcal R_0$. For every
retained cell $s$ choose one admissible representative $r_s$
in the intersection. Write $k_s(z)$ for its treatment under
$z$ and $Y_s(k)$ for its potential outcome under $k$.
Define
\[
 A_{zkj,s}=\Ind\{k_s(z)=k,\ Y_s(k)\leq y_j\},
 \qquad m_s=m(r_s),\qquad c_s=m_s g(r_s).
\]
The matrix and the two vectors can be computed once per grid.
With restrictions across potential outcomes, independently
rounding each coordinate to its bin midpoint can produce an
inadmissible response type. Choosing representatives in the
intersection avoids this problem.

For an array $f=(f_{zkj})$, tolerance $t\geq0$ and price
$\lambda$, solve
\begin{equation}
\label{eq:cont-grid}
 v_h(f,t,\lambda)=
 \min_{w\geq0,\ \sum_s w_s=1}
 \left\{\sum_s(c_s-\lambda m_s)w_s:
 \left|\sum_s A_{zkj,s}w_s-f_{zkj}\right|\leq t
 \quad\forall z,k,\ 1\leq j\leq J\right\}.
\end{equation}
Each absolute value gives two linear inequalities. The unknown
$w_s$ is the conditional probability of cell $s$. When
$f=F_h(x):=(F_{zk}(y_j,x))_{zkj}$ and $t=0$, differencing
successive rows gives exactly the observed bin probabilities.

Every compatible conditional law induces feasible cell masses
for the exact grid. Replacing its outcomes by the representatives
preserves its target share and changes its numerator by at most
$2h$ times that share. The converse need not hold. For example,
a single bin can conceal differences in the outcome distributions
of people receiving the same treatment under two assignments.
The finite program can therefore admit allocations that cannot
reproduce the full outcome distributions. The $2h$ calculation
alone does not bound the absolute error of the optimized endpoint.

\subsection{Estimation}

Draw an i.i.d.\ sample of size $N$ and use the data-independent
folds of Section~\ref{sec:nuisance-functions}. Fix a deterministic
grid with mesh $h_N$ and a tolerance $t_N>0$.

\begin{enumerate}
\item Outside each fold $v$, regress
$\Ind\{D=k,Y\leq y_j\}$ on $X$ among observations with $Z=z$,
for every $z,k,j$. Denote the fitted array by
$\widehat F_v(x)$. Distribution regression or a single model
for the joint bin and treatment probabilities can be used.
For finite $X$, within-cell empirical frequencies suffice.
\item For $i$ in fold $v$, set $f_i=\widehat F_v(X_i)$.
Use the constraints in \eqref{eq:cont-grid} with tolerance
$t_N$ at every price. If the constraints are infeasible, use
the simplex of retained cells alone for this observation and
record the failure. Denote the resulting value by
$\widehat v_i(\lambda)$.
\item Compute $\widehat G_N(\lambda)=N^{-1}\sum_i
\widehat v_i(\lambda)$. Minimize $\sum_s m_s w_s$ over each
of the same feasible sets and average the minima to obtain
$\widehat{\underline M}_N$. If this is positive, bisect
$[-L,L]$ to find the zero of $\widehat G_N$ to price accuracy
$\epsilon_N$. Return zero as a convention if the estimated
minimum share is zero. For the upper endpoint, repeat with
$-g$ and negate the resulting lower endpoint.
\end{enumerate}

The tolerance allows for estimation error in the observed
probabilities. It is measured in probability units and is
separate from the mesh in outcome units. With finite support
for $X$ and positive arm probabilities in every supported
stratum, the empirical subdistribution functions have uniform
error $O_p(N^{-1/2})$ even on a growing grid. Indeed, within
each arm and stratum, replace $Y$ by $b+1$ when $D\ne k$
and apply the empirical CDF maximal bound to the resulting
scalar variable. There are finitely many such groups and their
sample sizes grow proportionally to $N$. Thus $t_N=N^{-1/3}$
is one possible choice in this case.

\begin{proposition}[Consistency under grid refinement]
\label{prop:cont-grid}
Maintain the conditions above. Suppose $h_N,t_N,\epsilon_N\to0$
and, for a fresh draw of $X$ with the fitted functions held fixed,
\begin{equation}
\label{eq:cont-grid-fit}
 \max_v\E_X\left[\max_{z,k,j}
 |\widehat F_{v,zkj}(X)-F_{zk}(y_j,X)|\right]=o_p(t_N).
\end{equation}
Then the fraction of infeasible fitted programs converges in
probability to zero,
$\widehat{\underline M}_N\to_p\underline M$, and
\[
 \sup_{|\lambda|\leq L}|\widehat G_N(\lambda)-G_L(\lambda)|
 \to_p0,\qquad
 \widehat\beta_{L,N}\to_p\beta_L .
\]
\end{proposition}

\begin{proof}
Fix $x$ at which the compatible set is nonempty. Write
$v(x,\lambda)$ for the conditional infimum in
\eqref{eq:general-separation}. First consider the deterministic
relaxation
$u_N(x,\lambda)=v_{h_N}(F_{h_N}(x),2t_N,\lambda)$.
Mapping a compatible optimizer to its cells gives
$u_N(x,\lambda)\leq v(x,\lambda)+2h_N$.

For the reverse limit, regard optimizing weights as probability
measures on the representatives. Along a subsequence attaining
the lower limit, compactness of $\mathcal R_0$ gives a further
weakly converging subsequence with limit $\omega$.
We verify all the observed restrictions for this limit.
For a fixed $z,k$, let $H_N$ denote the subdistribution of the
outcome on the event $D(z)=k$ under the optimizing weights.
At grid thresholds its distance from $F_{zk}(\cdot,x)$ is
at most $2t_N$. At each interior continuity point $y$ of
$F_{zk}(\cdot,x)$, monotonicity bounds $H_N(y)$ between
the true values at the adjacent thresholds minus and plus
$2t_N$, respectively. Both bounds converge to $F_{zk}(y,x)$.
The last threshold also gives convergence of the total mass.
This proves weak convergence of the submeasures, including
when there are atoms at the support endpoints.
Since $O_z$ is continuous on the response space, the limit
law $\omega$ induces precisely those submeasures. Thus
$\omega\in\mathcal C(x)$. Continuity of $c-\lambda m$ now
gives $\liminf_N u_N(x,\lambda)\geq v(x,\lambda)$.
The same proof applies to the minimum share with objective $m$.

Call observation $i$ good if the maximum error in its fitted
array is at most $t_N$. By \eqref{eq:cont-grid-fit} and
conditional Markov's inequality, the conditional probability
of a bad observation in each evaluation fold is $o_p(1)$.
A second application of Markov's inequality within each fold
shows that the empirical fraction of bad observations is
$o_p(1)$. On good observations the exact grid constraints imply
the fitted constraints, which in turn imply the deterministic
relaxation. In particular the fitted program is feasible and
\[
 u_N(X_i,\lambda)\leq\widehat v_i(\lambda)
 \leq v(X_i,\lambda)+2h_N .
\]
All values are bounded by $2L$ in absolute value, including
on bad observations. For fixed $\lambda$, dominated convergence
gives $\E|u_N(X,\lambda)-v(X,\lambda)|\to0$.
Averaging the bounds and applying the law of large numbers
to $v(X_i,\lambda)$ proves pointwise consistency. The same
argument for $m$, bounded by one, gives consistency of the
minimum share by Theorem~\ref{thm:general-measures}.

Every feasible share belongs to $[0,1]$, so both criteria are
one-Lipschitz in price. A finite net on $[-L,L]$ gives uniform
convergence. With probability tending to one the estimated
minimum share exceeds $\underline M/2>0$, so the sample
criterion is strictly decreasing. Its signs at $-L$ and $L$
are weakly positive and weakly negative, respectively, since
$|c_s|\leq Lm_s$. By \eqref{eq:general-slope-measures},
\[
 |\widehat\beta_{L,N}-\beta_L|
 \leq \epsilon_N+
 \frac{\sup_{|\lambda|\leq L}
 |\widehat G_N(\lambda)-G_L(\lambda)|}{\underline M}
\]
on this event. This proves the result.
\end{proof}

The number of columns can grow as $J^{|\mathcal D|}$ per
treatment response type. Whenever a trimming formula is
available, it avoids this enumeration. In applications we
recommend reporting the grid, the tolerance, the fraction
of infeasible programs and the sensitivity of both endpoints
to refinement. Proposition~\ref{prop:cont-grid} gives
consistency for the continuous target. Appendix~\ref{app:uniform}
holds the matrix fixed. Applying its Wald interval to a
refining grid would require additional control of approximation
bias, dual solutions and first-stage errors as the matrix grows.

\end{document}